\documentclass[12pt]{article}
\def\paperclasspreloaded{}
\def\findingsinconclusion{}
\ifdefined\paperclasspreloaded\else
\documentclass[12pt]{article}
\fi
\usepackage{paperstyle}
\usepackage{mathcommands}
\usepackage{titling}
\usepackage{placeins}

\usepackage{listings}
\usepackage{xcolor}

\newcommand{\numHiringDeclineExplained}{20\%} 
\newcommand{\numSwitchingDeclineExplained}{4.7\%} 
\newcommand{\numEntryExperienceSeniorityOneShare}{59\%} 
\newcommand{\numEntryExperienceSeniorityTwoShare}{23\%} 
\newcommand{\numCPSHiringExposureDecline}{4.5\%} 
\newcommand{\numRevelioEntryHiringCounterfactualIncrease}{10\%} 
\newcommand{\numRevelioRelativeHiringDeclineExplainedExact}{20.3\%} 
\newcommand{\numRevelioEntryHiringDeclineExplained}{7.8\%} 
\newcommand{\numRevelioEntrySwitchingDecline}{17.2\%} 
\newcommand{\numRevelioEntrySwitchingDeclineExplainedExact}{49.0\%} 
\newcommand{\numRevelioEntryWorkerShareTwentyTwentyFive}{6.3\%} 
\newcommand{\numCPSYoungWorkerShareTwentyTwentyFive}{8.1\%} 
\newcommand{\numRevelioAllSwitchingDeclineExplained}{3.1\%} 
\newcommand{\numRevelioAllSwitchingCPSAdjustedDeclineExplained}{4.7\%} 
\newcommand{\numValidationCorrelationRounded}{0.61} 
\newcommand{\numIntroDefensivenessIncrease}{0.28 SD} 
\newcommand{\numGlassdoorRevelioHireCorrelation}{0.58} 
\newcommand{\numGlassdoorDateReportedShare}{62\%} 
\newcommand{\numNewHireEntryShare}{64\%} 
\newcommand{\numInternalEntryShare}{32\%} 
\newcommand{\numReturnerEntryShare}{4.2\%} 
\newcommand{\numSurveyResumeAIShare}{59\%} 
\newcommand{\numSurveyAssessmentAIShare}{13\%} 
\newcommand{\numPreChatGPTAIShare}{1.2\%} 
\newcommand{\numExpertWordsBaselineGap}{19\%} 
\newcommand{\numExpertWordsTopIncrease}{14.56 index points} 
\newcommand{\numExpertWordsBottomIncrease}{26.70 index points} 
\newcommand{\numTextDistanceDecline}{6.3\%} 
\newcommand{\numAITextRTwoDeclinePercent}{17.5\%} 
\newcommand{\numRTwoMatchedPreHard}{0.423} 
\newcommand{\numRTwoMatchedPreTextOnly}{0.313} 
\newcommand{\numRTwoMatchedPreFull}{0.456} 
\newcommand{\numRTwoMatchedPreIncremental}{0.033} 
\newcommand{\numQDValidationPostingCount}{170,038 US job postings} 
\newcommand{\numDefensivenessIncrease}{0.28 SDs} 
\newcommand{\numNextWageLegibilityEntryDefensivenessIncrease}{0.24 SD} 
\newcommand{\numFigFiveEntryRoleEntrantsDecline}{5.1\%} 
\newcommand{\numFigFiveEntryHeadcountDecline}{0.4\%} 
\newcommand{\numCodingAssessmentFirstStageIncrease}{0.16} 
\newcommand{\numVideoAssessmentFirstStageIncrease}{0.19} 
\newcommand{\numTraditionalShareObserved}{35\%} 
\newcommand{\numTraditionalShareCounterfactual}{25\%} 
\newcommand{\numTraditionalShareIncreaseVsCounterfactual}{39\%} 
\newcommand{\numAggregateSwitchingDecline}{0.52 percentage points} 
\newcommand{\numAggregateSwitchingBaseline}{5.56\%} 
\newcommand{\numEntryHiringExposureDecline}{4.7\%} 
\newcommand{\numSwitchRateExposureDecline}{0.24pp} 
\newcommand{\numSwitchRateBaseline}{4.83\%} 
\newcommand{\numSwitchRateRelativeDecline}{4.9\%} 
\newcommand{\numAppendixGlassdoorFirms}{9,781 firms} 
\newcommand{\numQDValidationOccupationCount}{23} 
\newcommand{\numQDValidationPearson}{0.58} 
\newcommand{\numQDValidationSpearman}{0.61} 
\newcommand{\numQDValidationSlope}{0.40} 
\newcommand{\numQDValidationSlopeSE}{0.12} 
\newcommand{\numFigFiveEntryLevelExperienceEstimate}{0.08 SD} 
\newcommand{\numFigFiveEntryLevelExperienceEffectPercentOfPreMean}{2.6\%} 
\newcommand{\numFigFiveEntryLevelEducationEstimate}{0.05 SD} 
\newcommand{\numFigFiveEntryLevelEducationEffectPercentOfPreMean}{0.9\%} 
\newcommand{\numFigFiveEntryLevelWomenShareEstimate}{0.04 SD} 
\newcommand{\numFigFiveEntryLevelWomenShareEffectPercentOfPreMean}{1.9\%} 
\newcommand{\numFigFiveEntryLevelHiresEstimate}{0.04 SD} 
\newcommand{\numFigFiveEntryLevelHiresNaturalEffect}{5.7\%} 
\newcommand{\numFigFiveEntryLevelRetentionEstimate}{0.13 SD} 
\newcommand{\numFigFiveEntryLevelRetentionEffectPercentOfPreMean}{0.9\%} 
\newcommand{\numFigSevenCodingTestHumanRoundsEffectPercentOfPreMean}{7.1\%} 
\newcommand{\numFigSevenCodingTestHiresEstimate}{0.05 SD} 
\newcommand{\numFigSevenCodingTestHiresNaturalEffect}{7.9\%} 
\newcommand{\numFigSevenCodingTestEducationEstimate}{0.20 SD} 
\newcommand{\numFigSevenCodingTestTraditionalShareEstimate}{0.18 SD} 
\newcommand{\numFigSevenCodingTestTraditionalShareEffectPercentOfPreMean}{7.7\%} 
\newcommand{\numFigSevenOneWayVideoHumanRoundsEffectPercentOfPreMean}{3.6\%} 
\newcommand{\numFigSevenOneWayVideoHiresEstimate}{0.04 SD} 
\newcommand{\numFigSevenOneWayVideoHiresNaturalEffect}{6.3\%} 
\newcommand{\numFigSevenOneWayVideoHumanIntervieweesEstimate}{0.22 SD} 
\newcommand{\numFigSevenOneWayVideoHumanIntervieweesNaturalEffect}{27\%} 
\newcommand{\numFigSevenOneWayVideoExperienceNaturalEffect}{0.18 years} 
\newcommand{\numFigSevenOneWayVideoExperiencePreMean}{5.89 years} 
\newcommand{\numFigSevenOneWayVideoExperienceEffectPercentOfPreMean}{3.0\%} 
\newcommand{\numFigSevenOneWayVideoPromotionEstimate}{0.16 SD} 
\newcommand{\numFigSevenOneWayVideoPromotionEffectPercentOfPreMean}{6.4\%} 
\newcommand{\numFigSevenOneWayVideoRetentionEstimate}{0.13 SD} 
\newcommand{\numFigSevenOneWayVideoRetentionEffectPercentOfPreMean}{0.5\%} 
\newcommand{\numFigSevenOneWayVideoTraditionalShareEstimate}{0.13 SD} 
\newcommand{\numFigSevenOneWayVideoTraditionalShareEffectPercentOfPreMean}{8.2\%} 
\newcommand{\numFigEightFirmSwitchingEntryLevelFirmSwitchingYearTwentyTwentyFiveEffectPercentOfPreMean}{4.9\%} 
\newcommand{\numFigEightHiresEntryLevelHiresYearTwentyTwentyFiveNaturalEffect}{4.7\%} 
\newcommand{\numFigEightHiresExperiencedHiresYearTwentyTwentyFiveNaturalEffect}{1.7\%} 

\newcommand{\numPangramAccuracy}{93\%} 
\newcommand{\numRawGlassdoorInterviews}{2.8 million interviews} 
\newcommand{\numRawGlassdoorFirms}{13,000 Glassdoor firm webpages} 
\newcommand{\numGlassdoorRestrictionsRemovedShare}{60\%} 
\newcommand{\numInterviewTextExtractionCoverage}{95\%} 
\newcommand{\numRevelioJobPositions}{426 million job positions} 
\newcommand{\numRevelioUsers}{96 million users} 
\newcommand{\numEditedPositionDescriptionShare}{28\%} 
\newcommand{\numEmbeddingPositionCoverage}{80\%} 
\newcommand{\numEmbeddingHistoricalCoverage}{64\%} 
\newcommand{\numPangramPositionCoverage}{53\%} 
\newcommand{\numPangramProfileCoverage}{68\%} 
\newcommand{\numUnileverVideoShareBefore}{7\%} 
\newcommand{\numUnileverVideoShareAfter}{25\%} 
\newcommand{\numAppendixGlassdoorInterviews}{1.2m total English-language interviews} 
\newcommand{\numInitialLargeGlassdoorFirms}{2,000} 
\newcommand{\numMatchedLargeFirmsAdded}{4,000} 
\newcommand{\numAshbyFirmsAdded}{500} 
\newcommand{\numOccupationSearchFirms}{800 firms} 
\newcommand{\numOccupationCoverageFirmsAdded}{3,000 firms} 

\lstdefinestyle{prompt}{
    basicstyle=\ttfamily\small,
    breaklines=true,
    breakatwhitespace=true,
    columns=fullflexible,
    keepspaces=true,
    frame=single,
    rulecolor=\color{black!30},
    backgroundcolor=\color{black!3},
    xleftmargin=0.5em,
    xrightmargin=0.5em,
    framexleftmargin=0.5em,
    framexrightmargin=0.5em,
    aboveskip=0.75em,
    belowskip=0.75em,
    showstringspaces=false
}

\ifdefined\introonly
\fi
\begin{document}

\pagenumbering{gobble}
\title{Adversarial Hiring\thanks{We are especially grateful to Daron Acemoglu, David Autor, Danielle Li, Sendhil Mullainathan, and Frank Schilbach for their invaluable advice. We thank Lukas Althoff, Isaiah Andrews, Abhijit Banerjee, Andrew Komo, Nick Bloom, Basil Halperin, John Horton, Peter McCrory, Abhishek Nagaraj, Shakked Noy, Ashesh Rambachan, Lindsey Raymond, Nina Roussille, Tobias Salz, Charlotte Siegmann, Scott Stern, Keyon Vafa and participants at the MIT Labor, Behavioral, and Applied Micro Lunches, and the OpenAI AGI Economy conference for helpful comments. We thank Cara Brennan Allamano, Glen Cathey, Anshul Gupta, Dave Hui, Barb Hyman, Allison Joyce, Paula Judge, Athena Karp, Mason Swofford, Diana Tsai, and participants at the Accel People Conference for their insights on hiring. We thank Adam Benayoun, Brendan Moore, Matt Rosca-Hamalgean, Lisa Simon, and Ben Zweig for data assistance, and Shreya Kalyan for excellent research assistance. We acknowledge financial support from the George and Obie Shultz Fund. Zhang acknowledges support from the Jerry A. Hausman Dissertation Fellowship and the National Science Foundation Graduate Research Fellowship under Grant No. 1745302. Ramani acknowledges support from the Stripe Economics of AI Fellowship.}} 
\author{Arjun Ramani\thanks{%
Department of Economics, MIT, Cambridge, MA 02142, asramani@mit.edu} \and Whitney Zhang\thanks{%
Department of Economics, MIT, Cambridge, MA 02142, zhangww@mit.edu} \\ Job Market Paper}
\date{\today} 

\maketitle

\vspace{-2em}

\begin{center}
    First draft: October 2026 \\
    \ifdefined\findingsinconclusion
    Please see \href{https://drive.google.com/file/d/1_u30ecKI2NnLjyE7fbSLbcpKF-njASfb/view?usp=drive_link}{here} for latest version.
    \else
    Please see \href{https://drive.google.com/file/d/1ZPVd6xNJ5fmGWNWShzdBnYE0TZsAcgb7/view?usp=drive_link}{here} for latest version.
    \fi
\end{center}

\begin{abstract}
\noindent We study the labor market consequences of technologies that affect signals in hiring across two contrasting settings: applicant use of generative AI since 2023 and firm adoption of automated assessments in the 2010s. We model screening as a game in which technology choices alter the information environment and firms endogenously set screening policies. The model distinguishes signal-enhancing from signal-eroding technologies, and makes opposing predictions for their impacts on hiring. We test the model using a new panel linking hiring processes and outcomes for nearly 10,000 firms, comprising 12\% of US employment. Tracking changes in workers’ resumes over time, we find that AI erodes signal in text. For entry-level roles in occupations with few AI-proof signals, firms defend against signal erosion by hiring more through traditional channels like recruiters and referrals, relying more on experience and credentials, intensifying interviews, and reducing hiring. Conversely, when firms previously adopted automated assessments that enhanced signals, they expanded hiring and improved diversity on some dimensions. Our results offer a unified account of how technology has changed hiring across two eras—including explaining one-fifth of the relative slowdown in entry-level hiring since 2023—and show that technologies can worsen welfare in adversarial settings. 
\end{abstract}

\clearpage
\pagenumbering{arabic}

\ifdefined\introonly
\input{intro-preview-refs}
\input{\introonly}
\else
\addtocontents{toc}{\protect\setcounter{tocdepth}{-1}}
\section{Introduction} \label{sec:introduction}
New technologies can add or destroy surplus, depending on their nature and use. In hiring, technological developments have typically been viewed positively, albeit with some qualification such as concerns about discrimination. Matching technologies like the internet reduced search costs \citep{autor2001wiring, stevenson2009internet}. Similarly, evaluative technologies like standardized assessments and one-way video interviews enabled more accurate screening \citep{autor2008does, hoffman2018discretion, jabarian2026voice}. This outlook has changed with the proliferation of generative AI.

Today, about two-thirds of workers report using generative AI in the job search process,\footnote{Authors' calculations using data provided by \cite{hartley2024labor}.} including to write application materials and complete assessments. Nearly 40\% of new text on LinkedIn is now AI-written (Figure \ref{fig:ai-text-share}). Workers can costlessly generate seemingly high-quality applications, regardless of actual ability or interest. Commentators express worry that this is leading to an escalating ``arms race'' between applicants and firms as firms adjust to applicant behavior.\footnote{See for example the \textit{Financial Times} in August 2026: \href{https://www.ft.com/content/eeaee74a-3852-441e-81df-f7c4177dd863?}{``Why recruiting is going retro in the age of AI''}, \textit{The Wall Street Journal} in August 2025: \href{https://www.wsj.com/lifestyle/careers/ai-job-interview-virtual-in-person-305f9fd0}{``AI is Forcing the Return of the In-Person Job Interview''}, \textit{The Economist} in January 2026: \href{https://www.economist.com/business/2026/01/12/job-applicants-are-winning-the-ai-arms-race-against-recruiters}{``Job applicants are winning the AI arms race against recruiters''}.} Indeed, firms have reverted to traditional sourcing channels like referrals and recruiters; Figure \ref{fig:overview-online-share} shows the share of hires from online applications in Glassdoor data has declined from 72\% to 59\% since 2023.

Classic labor models of matching and screening focus on negative externalities \textit{among} firms or among workers, such as congestion or wasteful signaling effort \citep{hosios1990efficiency, spence1973job}. Because firms adjust to changes in signals purely through belief updating, these models do not incorporate strategic interactions \textit{between} firms and workers. In practice, firms may make costly changes to their hiring policies---including acquiring additional information---in response to worker technology choices. As a result, generative AI can create an ``adversarial equilibrium,'' where one party's technology use undermines the objective of another, leading to a costly response that reduces total welfare.

\begin{figure}[!htbp]
\centering
\caption{AI use on LinkedIn and online application share of hires over time}
\begin{subfigure}[t]{0.48\textwidth}
  \centering
  \includegraphics[width=\linewidth]{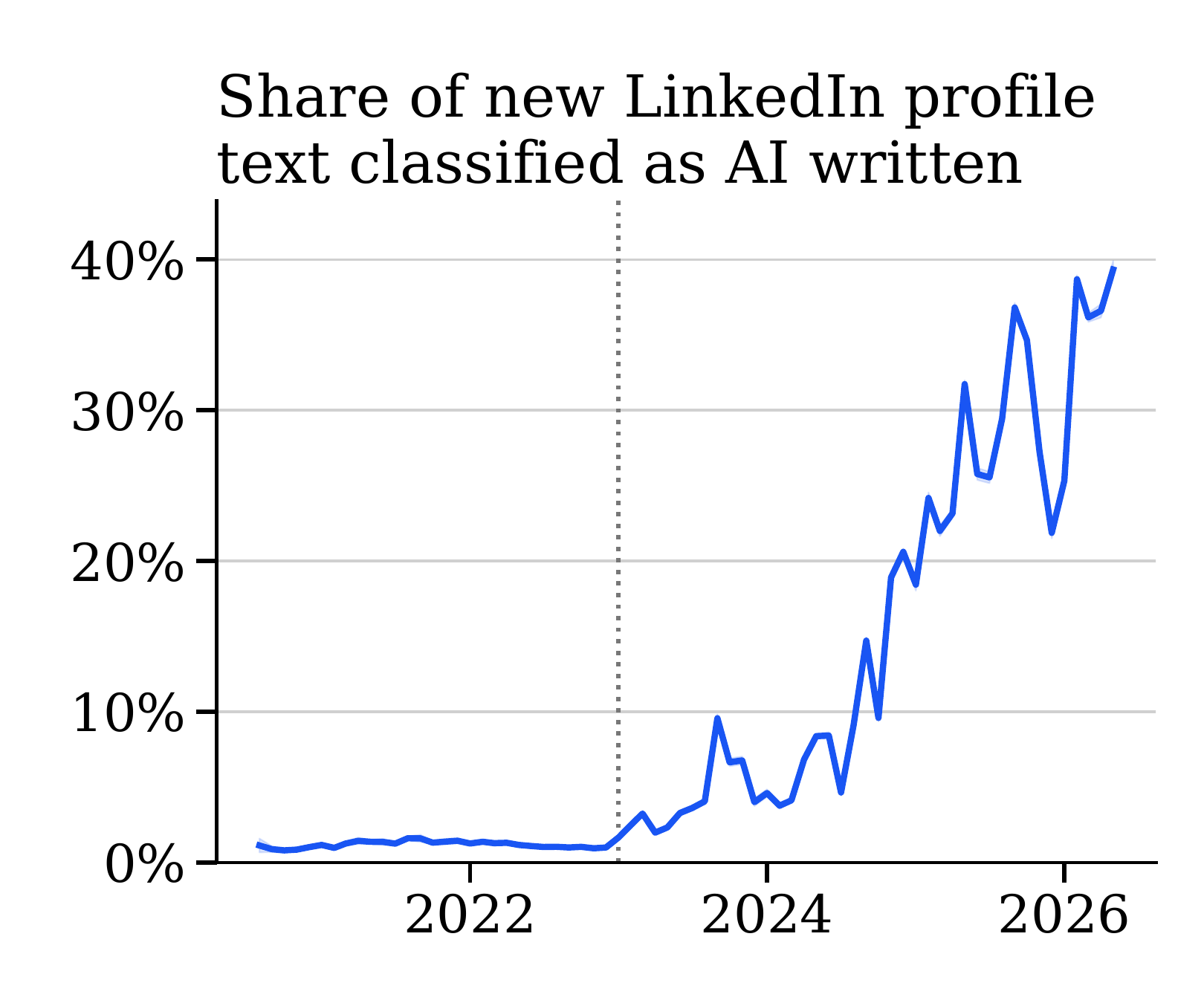}
  \caption{Share of text AI-written}
  \label{fig:ai-text-share}
\end{subfigure}\hfill
\begin{subfigure}[t]{0.48\textwidth}
  \centering
  \includegraphics[width=\linewidth]{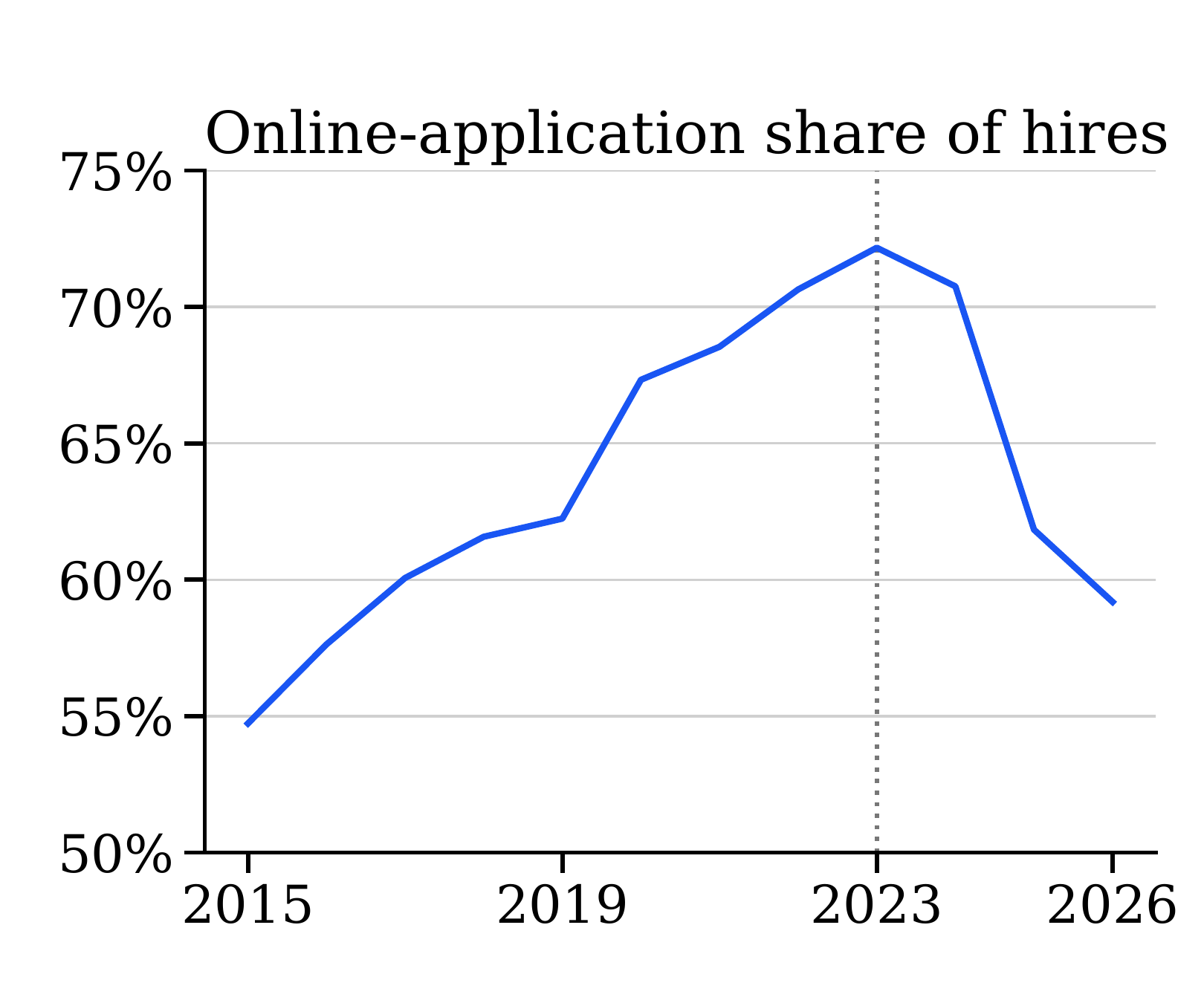}
  \caption{Online-application share of hires}
  \label{fig:overview-online-share}
\end{subfigure}

\label{fig:ai-online-over-time}

\vspace{0.4em}
\begin{minipage}{0.98\textwidth}
\footnotesize
\textit{Notes:} Panel (a) plots the monthly share of newly-written text (including edits of at least 10 words) on US LinkedIn profiles that is AI-written as classified by OpenPangram. Panel (b) plots the composition-adjusted annual U.S. Glassdoor share of hires from online applications. Non-online sources include recruiters, referrals, college, in person, staffing agency, and other. Composition adjustment uses occupation $\times$ industry $\times$ seniority and year fixed effects with fixed 2015--2022 cell weights; 2026 ends in September. Dotted vertical lines mark 2023.
\end{minipage}
\end{figure}

This paper models the hiring process as a game between applicants and firms, where technologies affect the information environment and induce strategic firm responses. We evaluate our model's predictions using labor-market wide data in two contrasting eras: candidate usage of generative AI (2023-2026) and firm adoption of assessment tools (2010-2022). We show that firm responses to AI-induced signal erosion can help explain recent declines in hiring among new labor market entrants. 

In our framework, worker and firm technology choices can either increase the standardized distance between the average signals of low and high type workers, enhancing signal, or decrease the distance, eroding it. The key innovation in our model is we introduce a costly intensive margin to screening, where the firm chooses how deeply it screens a given candidate in response to initial technology choices. When technology choices erode existing ``soft'' signals, such as the informativeness of a cover letter or an assessment, the game results in an adversarial equilibrium, consisting of three responses. First, firms rely more on technology-proof ``hard'' signals, like referrals and credentials. Second, firms acquire additional ``deep'' signals, such as through conducting more reference checks or more intensive interviews. Third, because existing signal is eroded and information acquisition is costly, firms reduce hiring. These responses generate negative welfare impacts on both firms and workers.

Our empirical analysis starts by establishing that generative AI erodes signal in text on LinkedIn profiles, which today act as de facto online resumes. We see both the current state of profiles and the full edit history going back to 2020 \citep{bloom2026time}. We use OpenPangram, an open source version of Pangram's AI detection model, to identify which edits are made by AI versus by humans. Descriptively, the text of high and low-wage workers becomes more similar after generative AI became widely available in 2023, as measured by the distance between text embedding centroids. To test whether this reduces signal informativeness, we use a result from our model: a soft signal's informativeness is monotonic in its incremental $R^2$---that is, how much additional variance in applicant type the signal can explain on top of hard signals alone. Restricting to text of positions prior to 2023, we find that AI-written edits reduce the incremental $R^2$ by \numAITextRTwoDeclinePercent{} when predicting wage at the next job, a proxy for worker ability; we see no such fall after human-written edits. We find the same pattern when predicting other proxies for worker ability like retention, promotion, and longer run wage growth.

How do firms respond to signal erosion? There are two empirical challenges. First, we require data on firm hiring processes. Second, we require variation in exposure to signal erosion, but the release of ChatGPT and similar tools was a singular shock that made generative AI available to everyone. 

We address the measurement challenge by building a novel panel of firm interview process features extracted from the text of 700,000 Glassdoor interview reports across nearly 10,000 firms---which collectively employ at least 12\% of the US workforce---that allow us to measure how firms source, assess, and interview workers.\footnote{Based on Revelio data, the Glassdoor firms collectively employ 18.2 million US workers. However, this is likely an underestimate given that Revelio only covers 39\% of the US workforce.} 

To address the identification challenge, we exploit variation across occupations in the availability of hard signals that are likely ``AI-proof,'' such as previous job experience and credentials. Some occupations have standardized career pathways, while others do not. For example, doctors must attend medical school and residency and pass board exams, but salespeople face no comparable requirements. These pathways make applicant suitability easier to assess, both by providing direct certification and by generating additional information such as school transcripts. We call this feature occupational ``legibility.''\footnote{Our use of the term legibility is inspired James C. Scott's famous coinage in the book \textit{Seeing Like a State} \citep{scott1998seeing}. Just as land registries and censuses made societies more legible to states and easier to govern, informative hard credentials like occupational licenses and past work experience make applicants' job suitability more legible to firms and thus easier to hire.} To measure it, we train a logistic classifier to predict workers' occupations and calculate the reduction in log loss from adding job history and credentials. Our measure is orthogonal to measures of AI and remote work exposure. 

We use this variation to test the three predictions of our model. In event studies, we compare how high versus low legibility occupations evolve after 2022. We control for industry by time fixed effects to control for industry-level hiring shocks; our results are also robust to controlling for measures of AI and remote work exposure.

Our first two predictions concern the hiring process: firms rely more on hard signals and increase the depth of screening. In the data, hiring processes adjust in entry-level roles, where firms have the least hard signal from experience to rely on, and not in experienced roles. To summarize changes in the hiring process, we construct a ``defensive screening index'' that combines the share of interviewees sourced through channels other than online applications, such as referrals and recruiters, and three measures of interview intensity: interview difficulty, interview duration conditional on receiving an offer, and number of human rounds conditional on receiving an offer. Among entry level roles, a one-standard-deviation lower occupational legibility at the occupation level---and therefore higher exposure to signal erosion---leads firms to increase the defensiveness of their hiring processes for entry level applicants by \numIntroDefensivenessIncrease{}s. Firms also hire workers with more education and experience, consistent with relying more on these features in screening. 

As a result of these adjustments, firms are able to preserve the quality of hires, based on promotion and retention rates. However, because these adjustments are costly, our model delivers the third prediction that hiring falls. We find that one standard deviation lower legibility is associated with a \numFigFiveEntryLevelHiresNaturalEffect{} fall in hiring for entry-level roles.

Our model makes opposing predictions for firm responses when signals are enhanced instead of eroded. To test these predictions, we analyze the effects of firm adoption of coding tests and one-way video interviews from 2010-2022, which added new signal. We find effects opposite to those of signal erosion: firms shift sourcing towards online applications and decrease the number of human rounds required to receive an offer. Moreover, following coding test adoption, the education level of hires falls, and following one-way video adoption, the years of experience of hires falls. Assessment adoption also facilitates increases in hire quantity and quality. These results show that technologies can have opposing effects on hiring policies and outcomes depending on their underlying properties and how they are used.

Having validated our model with evidence in two eras, we connect it to broader labor market trends. Specifically, we quantify how much signal erosion can explain recent declines in hiring for new labor market entrants, defined as workers with fewer than three years of experience. Since 2023, the new-hire rate of workers ages 22-25 has fallen by 8 index points more than that of older workers. Part of the slowdown reflects falling job-to-job transitions, a symptom of a broader decline in labor market dynamism.\footnote{Appendix Figure \ref{fig:cps-hiring-flow-decomposition}
 plots the new-hire rate and job-to-job transition rate by age group. See Atlanta Fed discussion on \href{https://www.atlantafed.org/research-and-data/publications/policy-hub-macroblog/2026/10/06/rising-labor-market-anxiety-and-declining-quits}{low churn} and St. Louis Fed discussion of \href{https://www.stlouisfed.org/on-the-economy/2026/mar/effects-low-fire-low-hire-economy-workers}{``Low hire, low fire''} labor market.}

Due to both less hiring in entry-level roles and increased demand for experience in those roles, a one standard deviation increase in signal erosion causes hiring to decline by \numFigEightHiresEntryLevelHiresYearTwentyTwentyFiveNaturalEffect{} and firm-to-firm switches to decline by \numFigEightFirmSwitchingEntryLevelFirmSwitchingYearTwentyTwentyFiveEffectPercentOfPreMean{}, among workers with fewer than three years of experience. There is little to no effect on experienced workers. We include industry by year fixed effects, and the results are robust to including time-varying controls for AI automation exposure and remote work exposure. Our counterfactual exercises suggest that signal erosion can explain \numHiringDeclineExplained{} of the relative decline in entry-level versus more experienced hiring and \numSwitchingDeclineExplained{} of the total decline in job switching rates.

Taken together, these results provide new insights into trends in hiring policies and outcomes over the past few decades. From the mid-1990s until 2022, the internet and new assessment tools facilitated cheaper, more expansive hiring. In contrast, generative AI has reversed many of these trends. These changes have most heavily impacted new entrants to the labor market, leading to a slowdown in entry-level hiring and labor market dynamism.

\ifdefined\findingsinconclusion\else
Our findings have implications for workers, firms, and industries. For workers, our results suggest that entry-level workers will benefit from targeting careers in occupations that are more “legible” to firms and spending greater effort seeking out referrals. For firms, the greater difficulty of hiring externally makes fostering internal labor markets more relevant. Lower churn rates also may increase the value of training existing hires. For industries, our results suggest that there is a need to develop new “hard signals”, like infrastructure for certifying applicant ability and skills that is portable across employers. Industry-level coordination would reduce firms' individual screening costs and help workers advance their careers. Relatedly, technology platforms may consider developing their own certifications.\footnote{For example, the \href{https://www.velocitynetwork.foundation/}{Velocity Network Foundation}, a consortium of global HR and tech leaders like Korn Ferry, Oracle, and Randstad, has begun deploying verifiable digital credentials using a blockchain network. Or, consider Salesforce, which has developed \href{https://trailhead.salesforce.com/}{Trailhead}, a learning and certification program that allows workers to signal proficiency with its software.} Finally, our findings suggest a path toward improving AI's impacts on hiring. Specifically, firms can develop new ways to enhance signal with AI such as through doing extensive background research on candidates or conducting more adaptive one-way interviews.

\fi

More broadly, our results show that the welfare effects of technology depend on its interaction with strategic incentives \citep{barnetthansen1996}. Surplus-destroying technological arms races are well-known in settings like high-frequency trading or in cybersecurity, where the same technology can be used by competing firms or by attackers and defenders, inducing higher investment without improved welfare \citep{budish2015, brundage2018}. Generative AI has introduced a similar dynamic to hiring by undermining firms' existing screening technologies and processes.\footnote{This dynamic is related to a literature in computer science on ``adversarial classification'' and ``strategic classification'', on how to build a classifier when data is adversarially manipulated to produce a given classification outcome \citep{dalvi2004, hardt2015strategicclassification}.} Beyond hiring, we see these adversarial dynamics in public claims, with decision-making algorithms pitted against AI-generated filings, and in academic publishing, with concern about AI usage by both researchers and reviewers \citep{CaldaraFernandezVillaverde2026}. Because AI is able to both generate and evaluate, it is especially well-suited for encouraging such behavior, which may weigh on the technology's productivity benefits \citep{acemoglu2024, korinek2024, russell2015}.

\paragraph{Related Literature.}
Our work contributes to a large literature on the information firms use to hire workers. Papers on the ``supply'' of information study how applicants generate and manipulate signals. Our framework relates to classic signaling models like \citet{fudenberg1986signal, holmstrom1982managerial, spence1973job, stein1989efficient}; \citet{ashlagi2026labor} also develop a model of hiring responses to AI-induced signal erosion. In our model, signal destruction cannot be compensated by changes in firm beliefs alone. Rather, signal may only be fully recoverable through costly additional screening, such as more intensive interviews. 

The closest empirical literature uses lab experiments, field experiments, and natural experiments on freelancer platforms to evaluate how generative AI affects worker signaling in job search \citep{abbasnejad2026, canagasuriam2025, cowgill2026does, cui2025signaling, galdin2025making, robie2026, wiles2024algorithmic}. We provide labor-market wide evidence showing that generative AI is, on average, signal eroding. Furthermore, we show how firms adjust to signal erosion through changing their hiring policies, and how this leads to aggregate changes in hiring.

The literature on the ``demand'' for signals studies sources of information firms use to evaluate workers, including assessments, referrals, and labor market intermediaries, and how these impact hiring outcomes \citep{autor2001temporary, autor2008does, ash2025interviews, bills2017, burks2015value, brown2016informal, fernandez2000, hoffman2018discretion, jabarian2026voice, leibbrandt2026brave, pallais2016referential, pedullapager2019, rivera2012, stanton2016landing, tambe2019artificial}. We extend this literature by generating new measurements of firm adoption of assessment tools across the labor market, and by evaluating impacts of adoption on the aggregate quantity and composition of hires. We also provide new evidence on how the availability of signals in job applications changes firms' reliance on different sources of information. 

The endogenous response of firms to changing signals connects our paper to work on firm recruiting intensity. Most of this literature in economics treats recruiting intensity as a ``black box'' of strategies firms can take to increase hires per vacancy, and focuses on modeling how effort varies with business cycles \citep{davis2012recruiting, davis2013establishment, gavazza2018aggregate, wolthoff2018applications}. Other papers like \citet{birinci2025job} and \citet{bagga2026job} focus on the extensive margin of screening intensity, showing how technologies that increase the number of applications can lead to congestion and increased selectivity. To our knowledge, the only economics papers that directly explore the intensive margin are \citet{rees1966information}, \citet{barron1985extensive}, and \citet{barron1985employer}, which discuss firms' purchase of a continuous quantity of information per applicant and survey firms on hours spent recruiting per applicant. On the other hand, there is an extensive management and personnel literature that studies how firms choose specific strategies in screening workers \citep{ployhart2006staffing, phillips2015multilevel, dineen2023recruitment, vaniddekinge2023personnel}. We bring these intensive-margin choices into our screening model through our notion of screening depth and provide new evidence on depth at the market level using a large panel of firms' interview processes. In doing so, we connect detailed evidence on firms' screening practices from management and personnel research to economic models of screening.

Finally, we contribute to a rapidly growing set of papers that has attempted to explain the recent slowdown in entry-level hiring \citep{brynjolfsson2026canaries, hosseinimaasoum2025seniority, frank2026aiexposed, lambert2026broken}. Explanations include automation due to AI, remote work, and rising interest rates. We show that changing hiring technologies is an additional explanation.

\paragraph{Outline.} Section \ref{sec:model} introduces our conceptual framework. Section \ref{sec:data} describes the construction of the data on interview processes and hiring outcomes. Sections \ref{sec:signal-erosion} and \ref{sec:signal-expansion} present empirical results for applicant usage of generative AI and firm adoption of assessment tools, respectively. Section \ref{sec:impacts} quantifies aggregate hiring impacts from signal erosion. Section \ref{sec:conclusion} concludes.

\section{Theoretical Framework} 
\label{sec:model}
The model features a firm that seeks to hire from a set of exogenous applicants. For each vacancy the firm opens, it can hire at most one applicant. The firm has access to three forms of information across two screening stages, where the first stage is free but the second stage is costly.   

At the initial screening stage, the firm has hard information on each of the applicants. This reflects information that is not modifiable by the applicant and is visible at no cost to the firm, such as credentials and job history. At this stage, the firm also gathers soft signals on each of the applicants. Soft signals, such as cover letters or coding test results, are generated by the applicant. The accuracy of soft signals depends on the availability of technology and how it is used. If the technology allows the firm to better distinguish applicant types, it is signal \textit{enhancing}; otherwise, it is signal \textit{eroding}. For example, some forms of generative AI use by workers erode the signal available in cover letters or coding tests. On the other hand, firms that introduce new evaluative tools like one-way interviews can enhance the accuracy of the signal. The firm relies on both the hard information and soft signals to decide which candidates to advance to the next stage.

At this second screening stage, which we call ``deep screening'', the firm can pay for an additional signal from its most promising applicant, whom we call the finalist. The firm chooses the depth of deep screening, which determines the accuracy of the additional signal. For example, a deeper process may reflect a longer or more difficult interview process, or additional verification like background checks and reference checks. Finally, the firm hires at most one applicant.

The firm makes decisions at three levels. First, how many vacancies to open; second, conditional on opening a vacancy, the choice of finalist and how deeply to screen them; third, conditional on its deep screening policy, which applicant to hire, if any.

The depth at which to screen the finalist is the key new channel in our model. Our main result is that applicant use of signal eroding technologies can generate an \textit{adversarial equilibrium}, where firms may have to pay to increase depth to defend against the loss of signal in the initial stage. This mechanism differs from the standard Holmstr{\"o}m signal jamming model, in which firms can simply adjust their posterior beliefs to account for equilibrium signal manipulation \citep{holmstrom1982managerial}. In our model, applicant use of signal-eroding technologies imposes a negative information externality on firms which is costly for firms to offset.

Because it is costly for the firm to undo the negative information externality, the value of a vacancy decreases, leading firms to open fewer vacancies. Moreover, increasing screening depth may reduce the likelihood the firm is able to fill the vacancy. Both of these responses generate a fall in hiring.

Our analysis proceeds as follows. First, in Sections \ref{model:sec:setup} through \ref{model:sec:equilibrium} we set up the model and characterize features of the equilibrium. Then, in Section \ref{model:sec:main_results} we present comparative statics on how applicant usage of signal-eroding technologies leads firms to rely more on hard signals, deep screen more intensively, and ultimately reduce hiring. 

\subsection{Setup}\label{model:sec:setup}
Consider a Bayesian firm with a unit mass of potential vacancies. Potential vacancy $j$ has opening cost $f_j \sim U[0, \bar{f}], \bar{f} > 1$. Opening costs are independent across potential vacancies and independent of applicant characteristics. 

Conditional on opening a vacancy, the firm faces an exogenous set of $N$ applicants.\footnote{For simplicity, we maintain an exogenous set of initial applicants. In Appendix Section \ref{sec:model-endog-applicants} we extend the model to allow for endogenous applications, where generative AI can both (1) erode signal and  (2) decrease the cost of applying for everyone. As a result, generative AI also makes the \textit{act} of applying less informative about worker type, compounding signal erosion. In practice, we think this type of adverse selection is an important source of loss of signal for firms.} Applicant $i$ has type $Y_i \in \{H, L\}$. Ultimately hiring an applicant of type $H$ delivers a value of 1 to the firm, while hiring an applicant of type $L$ delivers a value of $-\kappa<0$. $\kappa$ captures the relative downside of a bad hire compared to the upside of a good hire. When the downside of hiring a bad worker is greater than the upside of hiring a good worker ($\kappa > 1)$, ensuring quality becomes more important. Both worker types obtain surplus $B > 0$ from being hired. 

\subsubsection{Initial screening} \label{sec:model:initial_screen}

\paragraph{Prior.} Hard information $Z_i$, like credentials or job history, generates the prior $q_i^0 \equiv \Pr(Y_i = H | Z_i)$, where prior log-odds are normally distributed, $\logit q_i^0 \overset{iid}{\sim}
\mathcal{N}(m, \nu^2)$ with $\nu > 0$. Let $D_i \equiv \mathbf{1}\{Y_i =H\}$. Then $D_i | q_i^0 \sim \text{Bernoulli}(q_i^0)$ independently across applicants.

\paragraph{Soft signal.} The soft signal depends on applicant type and on technology $T \in \R$, where $T = 0$ means no technology, similar to \citet{cowgill2026does}. Soft signals include cover letters and assessment results; in Appendix \ref{sec:model-endog-applicants} we extend the model so that soft signals include also the amount of interest or ability signaled by the act of applying. Conditional on applicants' types and hard information, latent soft signals are drawn independently across applicants from the following type-specific logistic distributions:
\begin{align}\label{model:eqn:soft_index}
    X_i(T) \mid Y_i = y
    \sim \mathrm{Logistic}\big(\mu_y(T), \sigma(T)\big),
    \qquad
    \sigma(T) > 0,
    \qquad
    \mu_H(T) > \mu_L(T).
\end{align}
where $\mu_y(T)$ is the mean soft signal for type $y$ and the scale parameter $\sigma(T)$
governs the amount of noise in the signal. We choose a logistic distribution for the latent soft signal for algebraic simplicity.

Equation \ref{model:eqn:soft_index} illustrates that technology can change the informativeness of the soft signal through two forces: first, it may change the separation between the signal distribution means of high and low types $\mu_H(T) - \mu_L(T)$; second, it may change the amount of noise in the signal $\sigma(T)$. The parameter $T$ abstracts away from firm and applicant choices to adopt technology. We assume firms can impose some technologies (like coding tests and one-way videos), while technologies that applicants choose (like generative AI) are costless and privately beneficial, so that applicant signals are always generated using technology.\footnote{A simple microfoundation for universal applicant use is to let
$a_i \in \{0,1\}$ denote applicant $i$'s use of the technology and suppose
$X_i(a_i,T)\mid Y_i=y
\sim
\operatorname{Logistic}\!\left(
(1 - a_i) \mu_y(0)+a_i \mu_y(T),\,\sigma(T)
\right)$. If $\mu_y(T)>\mu_y(0)$ for $y\in\{H,L\}$, using the technology shifts either
type's soft-signal distribution to the right. Holding the firm's screening
policy and the aggregate technology environment $T$ fixed, an atomistic applicant therefore
weakly increases their hiring probability by using the technology.}

For tractability, we collapse the latent soft signal $X_i(T)$ in Equation \ref{model:eqn:soft_index} into a binary signal where $S_i^0 = 1$ if and only if $X_i(T) \geq \frac{\mu_H(T) + \mu_L(T)}{2}$, the midpoint of high versus low types, and $S_i^0 = -1$ otherwise. Let $\Lambda(x) \equiv \frac{1}{1 + e^{-x}}$, the CDF of the standard logistic distribution. Define soft-signal informativeness as the distance from either type-specific mean to the midpoint scaled by the dispersion of the signals: 
\begin{align}\label{model:eqn:theta}
    \theta(T) \equiv \frac{\mu_H(T) - \mu_L(T)}{2\sigma(T)}
\end{align}

Then the accuracy of the binary initial signal is
\begin{align}\label{model:eqn:rho_technology}
    \Pr(S_i^0 = s|H,T) = \Lambda(s\theta(T)), \qquad \Pr(S_i^0 = s|L, T) = \Lambda(-s\theta(T)), \qquad s\in \{-1,1\}
\end{align}
Equation \ref{model:eqn:rho_technology} shows that $\theta(T)$ is a sufficient statistic for how the primitives affect the binary soft signal. We say that $T$ is ``signal eroding'' if $\theta(T) < \theta(0)$ and ``signal enhancing'' if $\theta(T) > \theta(0)$. From Equation \ref{model:eqn:theta}, we see that for a technology to reduce the accuracy of the initial signal, it must reduce the standardized distance between the two types' soft signal means.\footnote{There are two standard ways to microfound the change in standardized distance. In costly-signaling models, separation narrows when the technology lowers the cost of producing quality more for low types \citep{spence1973job}. In signal-jamming models, separation narrows when the technology's improvement is larger for low types \citep{holmstrom1982managerial, cowgill2026does}. Either is reasonable in our setting.} For homogenization to lead to signal erosion, it must reduce separation between high and low types more than it reduces overall noise. 

\paragraph{Initial screening posterior.} From the prior $q^0$ and the soft signal from Equation \ref{model:eqn:rho_technology}, the firm generates the posterior for the initial screening stage $q_i \equiv \Pr(Y_i = H | q_i^0, S_i^0; T)$.

\paragraph{Selecting and advancing a finalist.} After observing initial posteriors $q_i$, the firm either rejects all applicants and keeps the vacancy unfilled or selects a single applicant, the finalist, to advance to deep screening.

\subsubsection{Deep screening}
If the firm advances a finalist, the firm can deep screen at positive depth $d > 0$ or hire without additional screening, ie. set $d = 0$. Deep screening costs $\tau > 0$ per unit of depth, for a total cost of $\tau d$. Each deep screened applicant receives an independent binary signal $S_i^d \in \{1, -1\}$. The type-specific probabilities of a favorable evaluation are
\begin{align}\label{model:eqn:deep_signal}
    h(d) \equiv \Pr(S_i^d=1\mid H,d)=e^{-d}, \qquad
    l(d) \equiv \Pr(S_i^d=1\mid L,d)=e^{-(1+\delta)d}, \qquad \delta>0.
\end{align}
Deeper screening makes a favorable evaluation less likely for both types, but its probability falls faster for low types. $\delta$ governs how much more quickly low types lose a favorable evaluation than high types. A harder interview, for example, makes low types relatively less likely to be rated highly. Therefore, Equation  \ref{model:eqn:deep_signal} implies that if the firm screens more deeply to gain more confidence in the quality of hire, the firm will be more likely to reject any given applicant and will incur higher screening costs. 

The firm hires based on the final posterior $p_i(q_i, d) \equiv \Pr(Y_i = H | q_i, S_i^d, d)$. Denote $p_i^+$ as the posterior from $S_i^d = 1$ and $p_i^-$ as the posterior from receiving $S_i^d = -1$.

\subsection{Timing}
Timing is as follows: 
\begin{enumerate}
    \item \textbf{Vacancy creation.} Technology $T$ is available and adopted, determining the soft signal environment. For each potential vacancy $j$, the vacancy-opening cost \(f_j\) is realized, and the firm chooses whether to open the vacancy.
    \item \textbf{Initial screening.} If the vacancy is opened, $N$ applicants and their hard information priors $q_i^0$ are realized. Soft signals $S_i^0$ are realized under technology $T$. The firm forms initial posteriors $q_i$ and decides whether to advance a finalist to deep screening. If no finalist is advanced, the vacancy is left unfilled. 
    \item \textbf{Deep screening.} The firm chooses a single finalist $i$ and deep screens at depth $d \geq 0$ for total cost $\tau d$.
    \item \textbf{Hiring decision.} The finalist's deep signal $S_i^d$ is realized. The firm forms final posterior $p_i$, and either hires the finalist or leaves the vacancy unfilled.
\end{enumerate}

\subsection{Firm objective and policy choice}\label{model:sec:firm_objective}
Henceforth, we suppress the technology argument and write $\theta \equiv \theta(T)$ when characterizing firm behavior. Denote the expected value of hiring the finalist conditional on deep screening $\pi(q, d)$ and the unconditional value of the finalist as $\Pi(q)$:
\begin{equation}\label{model:eqn:pi_value}
    \pi(q,d) \equiv q h(d) - \kappa(1 - q)l(d) - \tau d, \qquad \Pi(q) \equiv \max\left\{ 0, \max_{d\geq0}\pi(q,d) \right\}.
\end{equation}
$\Pi(q) = 0$ if no finalist is advanced and $\Pi(q) = \pi(q, d)$ otherwise. 

Thus, the ex-ante value of an opened vacancy is 

\begin{equation}\label{model:eqn:vacancy_value}
    V(\theta) = \mathbb{E}\left[\max_{i \in \{1, ...N\}} \Pi(q_i(\theta))\right].
\end{equation}

where the maximum is over which applicant to select as the finalist. 

The firm opens vacancy $j$ if and only if $f_j \leq V(\theta)$. Since $f_j \sim U[0, \bar{f}]$ and we have a unit mass of potential vacancies, the mass of opened vacancies is $V(\theta) / \bar{f}$. 

Separately, we can decompose the vacancy value into the fill probability $P(\theta)$, which is the probability of a hire conditional on a vacancy; quality conditional on hire $Q(\theta) \equiv \Pr(Y_i = H | \text{hire})$; and the cost of deep screening $C(\theta) \equiv E_{\theta}[\tau d]$. Since a $H$ hire yields 1 and an $L$ hire yields $-\kappa$, and an unfilled vacancy yields zero, the vacancy value is equivalently
\begin{align}\label{model:eqn:value_components}
    V(\theta) = P(\theta)Q(\theta) - \kappa P(\theta)(1-Q(\theta)) - C(\theta)
\end{align}

Notice in Equation \ref{model:eqn:value_components} that when $\kappa$ is higher, increasing $Q$ delivers more value relative to $P$---when relative cost of a bad hire increases, the firm values quality of hire more than filling the vacancy. Moreover, the firm is more willing to spend to preserve fill and quality when the cost of depth $\tau$ is cheaper. 

\subsection{Equilibrium definition and properties}\label{model:sec:equilibrium}
\begin{definition}[Equilibrium]
For a given available technology, an equilibrium consists of a vacancy-opening rule $v^*(f)$, a choice of finalist $i^*(\bm{q})$, a decision of whether to advance the finalist, conditional on advancing the finalist a screening depth $d^*(q_{i^*(\bm{q})}) \geq 0$, and a final hiring rule such that:
\begin{enumerate}
    \item Beliefs: after observing $S_i^0$, the firm forms initial posterior $q_i$; after observing $S_i^d$, the firm forms final posterior $p_i$.
    \item Vacancy creation: The firm opens a vacancy if and only if $f\le V(\theta)$.
    \item Deep screening policy: conditional on an opened vacancy and realized $\mathbf q$, the choice of finalist $i^*(\bm{q})$, the decision whether to advance them, and deep screening depth $d^*(q_{i^*(\bm{q})})$ attains the maximum in Equation \ref{model:eqn:vacancy_value}.
    \item Hiring: after the finalist's deep screening signal $S_i^d$ is realized, the firm hires the finalist if the finalist has nonnegative expected value; otherwise, it leaves the vacancy unfilled.
\end{enumerate}
\end{definition}
 
Next, we discuss how the firm updates its beliefs and characterize features of how the firm screens that will be useful for proving equilibrium existence and uniqueness and for developing comparative statics. In general, we denote the $i$th highest initial screening posterior worker as $q_{(i)}$, i.e. $q_{(1)} > q_{(2)} > ... > q_{(N)}$. 

\paragraph{Belief formation.} The firm's screening and hiring decisions depend on how it forms posterior beliefs. We will use the following equations in Section \ref{model:sec:main_results} to derive how the firm responds to changes in the soft signal. From Equation \ref{model:eqn:rho_technology}, Bayes' rule gives 
\begin{align}\label{model:eqn:initial_update}
    \logit q_i(\theta) = \logit q_i^0 + S_i^0 \theta
\end{align}
where $\logit(p) \equiv \log(\frac{p}{1-p})$. Therefore, $\theta$ mediates how much weight the firm puts on the soft signal $S_i^0$ relative to the hard-information prior $q_i^0$ in forming its initial posterior. 

For the firm's final posterior after deep screening, the relevant region is in which a candidate can be hired only if they receive a positive deep screening signal. Otherwise the deep signal is inconsequential, and the firm would choose depth $d=0$. When $S_i^d = 1$, Equation \ref{model:eqn:deep_signal} implies 
\begin{align}\label{model:eqn:deep_update}
    \logit p_i^{+} = \logit q_i(\theta) + \delta d = \logit q_i^0 + S_i^0 \theta + \delta d.
\end{align}
In forming the final posterior, the firm draws from three sources of information: the initial hard information, the initial soft signal, and the deep screening signal. A positive signal $S_i^d$ is more informative if deep screening is better at distinguishing types (higher $\delta$) and if depth $d$ is greater.

\begin{lemma}[Screening rules]\label{model:lemma:screen_rule} Suppose the firm opens a vacancy. Then

\begin{itemize}
    \item[i.] \textbf{Hiring rule.} The firm hires finalist $i$ if $p_i \geq \bar{p} \equiv \frac{\kappa}{1 + \kappa}$ and otherwise leaves the vacancy unfilled. 
    \item[ii.] \textbf{Depth.} If the firm advances a finalist with posterior $q$, its optimal depth is the unique maximizer $d^*(q) = \argmax\limits_{d} \pi(q, d)$. Optimal depth $d^*$ is strictly decreasing in $q$ unless zero, and is positive if and only if the marginal benefit of depth is greater than its marginal cost: $\kappa(1 + \delta)(1 - q) - q > \tau$. 
    \item[iii.] \textbf{Advancement.} The firm advances the finalist if and only if deep screening generates positive expected payoff $\pi(q, d^*(q)) > 0$. This holds if and only if $q > q^S \equiv \inf\{q \in (0,1) : \pi(q, d^*(q)) > 0\}$; otherwise the firm rejects without deep screening.
    \item[iv.] \textbf{Finalist selection.} The firm selects as finalist the applicant with the highest initial posterior, so $V(\theta) = \mathbb{E}[\Pi(q_{(1)}(\theta))]$.
\end{itemize}
\end{lemma}

Proof is in Appendix Section \ref{sec:model-appendix}.

\begin{proposition}[Existence and uniqueness]\label{model:prop:equilibrium} For any technology environment $T$, there exists a unique equilibrium.
\end{proposition}

Proof is in Appendix Section \ref{sec:model-appendix}.

\subsection{Main Results}\label{model:sec:main_results}
In this section, we develop predictions that we will test in the data.

\subsubsection{Empirical test of signal erosion}
To characterize a technology's effects, we first must establish whether it is signal eroding or enhancing. Equation \ref{model:eqn:rho_technology} shows that technologies that increase the standardized distance between the mean signals of low and high types are signal enhancing, while technologies that reduce that distance are signal eroding. We now derive an empirical test that distinguishes between the two cases. 

Let $D_i\equiv\mathbf 1\{Y_i=H\}$. For any information set $\mathcal I$, use the law of total variance to define the population $R^2$ for predicting applicant type as 
\begin{align}\label{model:eqn:population_r2}
R^2(\mathcal I)
\equiv
1-\frac{\mathbb E\!\left[(D_i-\mathbb E[D_i\mid\mathcal I])^2\right]}{\Var(D_i)}
=
\frac{\Var\!\left(\mathbb E[D_i\mid\mathcal I]\right)}{\Var(D_i)}.
\end{align}

Define the incremental $R^2$ of the soft signal as
\begin{align}\label{model:eqn:incremental_r2}
\Delta R^2(T)
\equiv
R^2(Z_i,S_i^0;T)-R^2(Z_i).
\end{align}

\begin{proposition}[Incremental $R^2$ of the soft signal] \label{model:prop:R2}
A technology is signal eroding if and only if it reduces the incremental population $R^2$ of the soft signal: For any two technology environments $T$ and $T'$, $\Delta R^2(T')>\Delta R^2(T) \iff \theta(T')>\theta(T)$. 
\end{proposition}
Proof is in Appendix Section \ref{sec:model-appendix}. Intuitively, if the signal is eroded, the firm has a harder time distinguishing between low types and high types. Empirically, we estimate the analogue of this population object using out-of-sample $R^2$ from predictive models with only hard information characteristics, like job history and credentials, versus with both hard information and LinkedIn profile text. This serves as a direct test of whether generative AI is signal eroding.

Now that we can identify whether technologies are signal eroding, we next develop comparative statics on how the firm defends against signal erosion and show erosion may lead to declines in hiring.

\subsubsection{Effects on firm screening and hiring}

When the soft signal erodes, the firm has two ways to compensate. First, it can rely more on hard information. Second, it can screen more deeply at the deep screening stage. 

We begin by characterizing the first response. From Equation \ref{model:eqn:rho_technology} it follows that signal erosion reduces the share of high types among applicants receiving a positive signal. Moreover, Equation \ref{model:eqn:initial_update} implies that when $\theta$ falls, the posterior is more dependent on the initial prior $q_i^0$. This leads the ranking of applicants in the initial stage to be more dependent on hard information.

\begin{proposition}[Reliance on hard information]\label{model:prop:hard_information} Suppose applicant $i$ has stronger hard information than applicant $j$, $q_i^0>q_j^0$, but receives an unfavorable
soft signal, $S_i^0=-1$, while applicant $j$ receives a favorable soft signal, $S_j^0=1$. As $\theta$ falls, a smaller hard-information differential $\logit q_i^0-\logit q_j^0$ is required for $i$ to have a weakly higher posterior: $q_i(\theta)\geq q_j(\theta) \quad\Longleftrightarrow\quad
\logit q_i^0-\logit q_j^0\geq 2\theta$.
\end{proposition}

\begin{proof}
Equation \ref{model:eqn:initial_update} gives
$\logit q_i(\theta)=\logit q_i^0-\theta, 
\logit q_j(\theta)=\logit q_j^0+\theta.$
Because the logit transformation is strictly increasing,
$q_i(\theta)\geq q_j(\theta)$ if and only if 
$\logit q_i^0-\logit q_j^0\geq 2\theta$.
\end{proof}

Proposition \ref{model:prop:hard_information} formalizes the firm's first line of defense against signal erosion: as the soft signal becomes less informative, the firm's choice of who to screen deeply depends more on hard information. If the realized soft signals and the size of the screening set were fixed, Proposition \ref{model:prop:hard_information} and Lemma \ref{model:lemma:screen_rule} together would imply that the deep screening set shifts to consisting of individuals with stronger hard information. In practice, however, the realized soft signals and size of the screening set are themselves endogenous, so we cannot fully sign the change in the composition of the deep screening pool. 

For example, if generative AI renders cover letters a less accurate signal of communication skills, the firm might rely more on whether the candidate has had previous job experience in a role that required communication skills. Similarly, firms might rely more on recruiters or referrals. This may lead the deep screening set, and thus the downstream hires, to shift towards candidates who have more experience and education or who come from recruiters or referrals. Moreover, if minority workers have less access to recruiting networks or other hard signals, erosion of soft signals can also lead to less diverse hires. In the data, we measure the share of interviewees from referrals and recruiters, as well as the experience, education, and demographics of hires.

Next, we ask how signal erosion changes the firm's second line of defense, its deep screening policy. Throughout, we will consider two environments $\theta'<\theta$, ie. moving from $\theta$ to $\theta'$ is signal erosion. We first introduce an assumption on the stringency of the rule of whether to advance the finalist that depends on signal informativeness in the non-signal-eroded environment $\theta$. 

\begin{assumption}[Selective deep screening]\label{model:ass:selective}
The cutoff $q^S$ for whether to advance the finalist to deep screening satisfies $\logit q^S\geq \max\{\theta, m\}$.
\end{assumption}

For applicants who initially receive a positive signal, signal erosion makes it more likely they will receive a negative signal, while for applicants who initially receive a negative signal, the opposite is true. Assumption \ref{model:ass:selective} guarantees that the initial screening rule is sufficiently selective such that signal erosion reduces rather than increases the likelihood of the finalist receiving a positive initial signal. The condition $\logit q^S \geq m$ says that an applicant with the mean prior log-odds $m$ would need a positive initial signal to advance, while the condition $\logit q^S \geq \theta$ says that an applicant with a positive initial signal needs at least a neutral prior $\logit q^0 = 0$ to advance. A necessary condition to satisfy Assumption \ref{model:ass:selective} is that $\log \kappa \geq \max\{\theta,m\}$: the downside of a bad hire must be sufficiently large.

Assumption \ref{model:ass:selective} allows us to characterize how features of the finalist change under signal erosion. 
\begin{lemma}[Finalist response]\label{model:lemma:finalist_response} Suppose $\theta' < \theta$ and Assumption \ref{model:ass:selective} holds. Then: 
\begin{itemize}
    \item[i.] The finalist is strictly more likely to clear the cutoff under $\theta$: $\Pr(q_{(1)}(\theta) > q^S) > \Pr(q_{(1)}(\theta') > q^S)$.
    \item[ii.] Among finalists with posteriors above the cutoff $q^S$, initial posteriors are strictly first-order stochastically dominant under $\theta$: for every $q > q^S$, $$\Pr(q_{(1)}(\theta) \geq q | q_{(1)}(\theta) > q^S) > \Pr(q_{(1)}(\theta') \geq q | q_{(1)}(\theta') > q^S).$$
\end{itemize}
\end{lemma}

Proof is in Appendix Section \ref{sec:model-appendix}.

\begin{proposition}[Defensive depth response]\label{model:prop:dmin} Suppose $\theta' < \theta$ and Assumption \ref{model:ass:selective} holds. Then, conditional on advancing a finalist, the distribution of depth $d$ under $\theta'$ first order stochastically dominates the distribution under $\theta$: for every $x \geq 0$, 
$$\Pr(d^*(q_{(1)}(\theta')) \geq x | q_{(1)}(\theta') > q^S) \geq \Pr(d^*(q_{(1)}(\theta)) \geq x | q_{(1)}(\theta) > q^S),$$
with strict inequality for every $x \in (0, d^*(q^S))$.\footnote{The inequality is strict at every nontrivial depth. At $x = 0$, both probabilities equal 1, while at or above $d^*(q^S)$, both probabilities equal 0.}
\end{proposition}

Proof is in Appendix Section \ref{sec:model-appendix}. There are two relevant forces. First, conditional on the finalist receiving a positive soft signal, erosion lowers their posterior in log-odds by $\theta - \theta'$. Intuitively, when promising candidates are less likely to receive a positive soft signal, the firm must recover this information loss by deepening screening. For example, suppose that generative AI substantially erodes the value of a cover letter as a signal of communication ability. Then, the firm may have to conduct a more involved interview to be certain that an applicant is a good communicator. Second, erosion changes which applicants are finalists. Assumption \ref{model:ass:selective} guarantees that finalists are more likely to be candidates who receive positive, than negative, initial soft signals so that this force pushes depth in the same direction. In the data, we measure depth as interview intensity, a combination of number of interview rounds, interview duration, and interview difficulty.

Next, we show that signal erosion reduces the firm's value of posting a vacancy, a channel that leads to fewer total hires. 
\begin{lemma}[Vacancy value]\label{model:lemma:vacancy_value} If $\theta' <\theta$, then the value of a vacancy weakly decreases i.e. $V(\theta')\leq V(\theta)$.
\end{lemma}

\begin{proof}
If $\theta' < \theta$, then the experiment under $\theta$ Blackwell-dominates the experiment under $\theta'$. By Blackwell's theorem, the firm can achieve a weakly higher optimized payoff in Equation \ref{model:eqn:vacancy_value} under $\theta$ than under $\theta'$, so $V(\theta')\leq V(\theta)$. 
\end{proof}

Lemma \ref{model:lemma:vacancy_value} states that when signal erodes, the value of a vacancy falls. Because the mass of opened vacancies is $\frac{V(\theta)}{\bar{f}}$, vacancy creation moves in the same direction as $V(\theta)$. Therefore, signal erosion leads the firm to reduce the number of vacancies.

\begin{lemma}[Fill rate]\label{model:lemma:fill_rate} Suppose $\theta' < \theta$ and Assumption \ref{model:ass:selective} holds. Then signal erosion strictly lowers the possibility of filling an opened vacancy: $P(\theta') < P(\theta)$. 
\end{lemma}

Proof is in Appendix Section \ref{sec:model-appendix}. Intuitively, there are three forces that contribute to the fall in the fill rate. First, fewer applicants clear the finalist cutoff (Lemma \ref{model:lemma:finalist_response}.i). Second, among finalists who advance, initial posteriors are lower (Lemma \ref{model:lemma:finalist_response}.ii). Third, firms screen more deeply, which reduces the likelihood of passing the screen (Proposition \ref{model:prop:dmin}).

Total hires is simply the mass of vacancies times the fill rate for each vacancy: 
\begin{align}\label{model:eqn:hiring}
    H(\theta) = \frac{V(\theta)}{\bar{f}}P(\theta)
\end{align}
Thus, signal erosion can reduce hiring through two channels: it reduces the value of a vacancy, which results in less vacancy posting, and it may lower the probability that an opened vacancy is filled. 

\begin{proposition}[Hiring impact]\label{model:prop:hiring_impact}
Suppose $\theta'<\theta$.
\begin{itemize}
    \item[i.] Aggregate hiring falls under signal erosion if and only if the fall in vacancy creation is not offset by a rise in the fill rate: $V(\theta')P(\theta')<V(\theta)P(\theta)$.
    \item[ii.] If Assumption \ref{model:ass:selective} holds, aggregate hiring strictly falls: $\mathcal H(\theta')<\mathcal H(\theta)$.
\end{itemize}
\end{proposition}

\begin{proof}
Part (i) follows from $\mathcal H(\theta)=V(\theta)P(\theta)/\bar f$ (Equation \ref{model:eqn:hiring}). For part (ii), Lemma \ref{model:lemma:vacancy_value} gives $V(\theta')\leq V(\theta)$, and, under Assumption \ref{model:ass:selective}, Lemma \ref{model:lemma:fill_rate} gives $P(\theta')<P(\theta)$. Moreover, $V(\theta)>0$: with full-support priors, the top applicant's posterior exceeds $\bar p$ with positive probability, and such an applicant can be hired profitably without deep screening. Hence $V(\theta')P(\theta')\leq V(\theta)P(\theta')<V(\theta)P(\theta)$, and by part (i), $\mathcal H(\theta')<\mathcal H(\theta)$.
\end{proof}

Thus, if there is signal erosion, aggregate hiring falls whenever the fill rate falls or whenever the decline in vacancy creation outweighs any offsetting increase in the fill rate. We cannot see vacancies or fill rates in the data, but we do measure the change in aggregate hires. 

\subsection{Welfare}
Having characterized firms' screening and employment responses, we next account for welfare on both sides of the market. 

\begin{proposition}[Welfare]\label{model:prop:welfare} Suppose $\theta' < \theta$. A decline in hiring $H(\theta') < H(\theta)$ implies that total welfare falls.
\end{proposition}

\begin{proof}
    Aggregating across potential vacancies and subtracting vacancy-opening costs, firm surplus is $\int_{0}^{V(\theta)}[V(\theta) - f] \frac{1}{\bar{f}}df = \frac{V(\theta)^2}{2\bar{f}}$. By Lemma \ref{model:lemma:vacancy_value}, this quantity falls under signal erosion.
\end{proof}

Firm welfare falls because the value of a vacancy falls. Furthermore, because workers receive a fixed benefit from being hired, worker welfare also falls. Therefore, total welfare decreases. One caveat is that in the setup, we only accounted for firm costs, but in practice workers may incur costs from both generating the initial signal and from going through the interview process. Technologies can directly change worker costs either positively or negatively: for example, generative AI may reduce the cost of producing cover letters, while the introduction of assessments like coding tests requires more worker time and effort in applying. Technologies also indirectly change worker costs if firms endogenously change screening, such as lengthening the interview process in response to applicant usage of generative AI. While our data does not allow us to measure many components that affect the cost of applying, like the time it takes to generate a cover letter or a resume, we are able to quantify changes in assessments and the interview process. 

In sum, we have established that the existence of technologies that are individually beneficial to applicants but are in aggregate signal eroding can lead to an \textit{adversarial} equilibrium: firms may respond by increasing screening depth and reducing hiring, potentially reducing overall welfare. In contrast, when technologies enhance available signal, firms may reduce screening intensity and expand hiring, potentially improving overall welfare. Importantly, Proposition \ref{model:prop:welfare} is a statement about aggregate welfare, not about individual applicants; because the firm may not increase the depth of screening enough to totally undo signal erosion, some individual low-type workers may still be better off when signal-eroding technologies are available.

\section{Data} \label{sec:data}
We have two main sources of data. First, we use Glassdoor to collect data on interview processes. This allows us to develop new measures of interview intensity to understand how signal erosion is changing screening depth. We also use Glassdoor data to measure the source of interviewees (i.e. online applications, referrals, etc.), quantity of interviewees, offers, and accepted offers. Second, we use LinkedIn data provided by Revelio Labs. We use historical LinkedIn text data that allows us to track profiles as they were originally written and subsequently updated. These profiles serve as a proxy for text relevant to job search to examine how AI usage is changing the informativeness of text. We also use structured characteristics from LinkedIn to quantify number of hires and their characteristics. 

\subsection{Interview processes}\label{data:sec:interview}
Glassdoor is an online platform where workers anonymously share information about jobs, including their interview experience. Users share information in order to gain access to the information other visitors have shared. 

When writing an interview report, users are required to disclose their employer, job title, interview result (accepted offer, no offer, or declined offer) and to write free-text describing the interview process. In addition, users have the option to provide a rating of the difficulty of the interview process on a 1-5 scale, their geographic location, the duration of the interview process, and the source of the interview. The source options are online application, referral, recruiter, college, staffing agency, and other. \numGlassdoorDateReportedShare{} of reviews include the date of the interview; for the remaining interviews, we impute the interview date using the median gap between the interview and review dates. We extract these fields for an initial set of \numRawGlassdoorInterviews{} from 2003 to 2026 across \numRawGlassdoorFirms{} using OpenWebNinja, an API that allows us to easily access public Glassdoor data in bulk. For more detail on the sampling process, see Appendix \ref{sec:data-appendix}. 


We then proceed in several steps to produce our final sample. First, we manually de-duplicate employer webpages that represent the same employer (e.g. CVS / CVS Health, TJ Maxx / TJX). Second, we use the Google Places API to label the self-reported locations with their associated country. Third, we use the langdetect Python package to detect whether posts are written in English or a foreign language. We keep only US-based English interview reviews. 

Fourth, we generate the occupation (O*NET code) and seniority code associated with the raw job title. We label the O*NET code in two stages. First, we generate a set of five candidate O*NET codes for each unique job title using the O*NET Web Services API. Then, we use GPT-5-mini to select the best O*NET code and provide a confidence score. We keep only interview posts associated with a high confidence occupation code. For example, we are able to accurately label job titles like ``developerr [sic]'' as a software engineer, but exclude job titles like ``intern'', which do not include a clear indication of occupation. We code seniority using a GPT-5-mini prompt based on Revelio Labs' LinkedIn 7-level taxonomy. For example, job titles like ``sales associate'' are classified as entry-level, whereas job titles like ``sales manager'' are classified as experienced. Altogether, these restrictions remove \numGlassdoorRestrictionsRemovedShare{} of the raw sample. We provide all of our exact GPT prompts in Appendix \ref{sec:gpt-appendix}. 

Finally, we use GPT-5-mini to extract features from the text data. We code each round of the interview with whether there was an assessment or human interview, and if there is an assessment, the type of assessment (game, coding test, generic online assessment, one way video, AI chat). We successfully extract features for \numInterviewTextExtractionCoverage{} of text observations. 

We conduct two validation exercises to confirm the accuracy of these data. First, we compare the share of individuals who receive offers from online versus traditional sources to the share reported in the Survey of Consumer Expectations (SCE) in Appendix Figure \ref{fig:glassdoor-validation-sources}. Trends in the share of online and traditional hires over the 2013-2021 period where SCE data is available are remarkably similar. Second, we compare the number of accepted offers in our Glassdoor sample firms to the number of hires in the Revelio data, both in time series and across firms (Appendix Figure \ref{fig:glassdoor-validation-hires}) and find a correlation of \numGlassdoorRevelioHireCorrelation{}. Additionally, \cite{ash2025interviews} validate Glassdoor offers and acceptances using internal Glassdoor data on user resumes.

We also compare broad patterns in interview processes across firms in our data to previously collected survey data. Appendix Table \ref{tab:pregpt-wages-screening} shows regressions of the intensity of interviews and the number of interviewees on wages and firm size. Measures of interview intensity and number of interviewees are positively correlated with wage, similar to \citet{barron1985employer}. Interview duration has a positive relationship with size, consistent with \citet{barron1985extensive}, but other measures of intensity are uncorrelated.




\begin{table}[!htbp]
\centering
\caption{Worker Composition Across Data Sources}
\label{tab:sample-composition}
\resizebox{\textwidth}{!}{%
\begin{tabular}{lccc}
\toprule
 & Glassdoor & LinkedIn & Admin data \\
\midrule
Number of firms & 9,689 & 7,607,372 &  \\
Number of respondents/workers & 698,019 & 80,788,348 &  \\
\addlinespace
\multicolumn{4}{l}{\textit{Panel A: Industry}} \\
Manufacturing & 16.6\% & 14.3\% & 9.4\% \\
Retail trade & 15.4\% & 8.8\% & 11.4\% \\
Health care and social assistance & 5.6\% & 8.9\% & 16.5\% \\
Professional and technical services & 9.1\% & 10.5\% & 7.9\% \\
Finance and insurance & 13.8\% & 10.7\% & 4.9\% \\
Other & 39.5\% & 46.8\% & 50.0\% \\
\addlinespace
\multicolumn{4}{l}{\textit{Panel B: Occupation}} \\
Sales & 15.1\% & 10.0\% & 8.6\% \\
Management & 11.2\% & 21.4\% & 8.0\% \\
Office and administrative support & 8.8\% & 8.0\% & 11.4\% \\
Business and financial operations & 15.6\% & 9.2\% & 6.6\% \\
Computer and mathematical & 24.2\% & 10.9\% & 3.2\% \\
Other & 25.1\% & 40.5\% & 62.3\% \\
\addlinespace
\multicolumn{4}{l}{\textit{Panel C: Firm size}} \\
1--49 employees & 2.9\% & 26.4\% & 25.8\% \\
50--199 employees & 2.0\% & 13.3\% & 13.0\% \\
200--999 employees & 9.0\% & 16.1\% & 12.9\% \\
1,000--4,999 employees & 23.2\% & 17.2\% & 12.6\% \\
5,000 or more employees & 62.9\% & 27.0\% & 35.8\% \\
\addlinespace
\multicolumn{4}{l}{\textit{Panel D: Seniority}} \\
Entry-level (1) & 32.9\% & 34.7\% &  \\
Mid-level (2--3) & 53.4\% & 36.9\% &  \\
Senior (4--7) & 13.7\% & 28.4\% &  \\
\bottomrule
\end{tabular}
}

\vspace{0.5em}
\begin{minipage}{0.98\linewidth}
\footnotesize
\textit{Notes:} The table compares worker composition across Glassdoor interview reports, LinkedIn profiles from Revelio Labs, and administrative data. The rows with counts report unique firms, interview reports, or workers appearing in at least one observation from 2017--2025. The Glassdoor column uses U.S. interview reports where we can identify the applicant's occupation with an LLM classifier. The LinkedIn column uses all U.S. profiles with an active job on January 1 of at least one year from 2017 through 2025; each worker contributes up to one job per year. We take equal-weighted averages of the annual shares over the 2017--2025 period. Firm size is calculated by assigning active U.S. workers to their longest job-spell firm on January 1 of each year and then counting workers within each firm. Admin data industry and occupation shares use the 2024 BLS National Employment Matrix; admin data firm-size shares are employment-weighted annual averages from the 2017--2022 Census Statistics of U.S. Businesses. We display the top five industry and occupation groups based on the average rank across the three sources. Appendix Tables~\ref{tab:industry-distributions} and~\ref{tab:occupation-distributions} show the full distributions.
\end{minipage}
\end{table}

\subsection{Hiring outcomes from LinkedIn}
We utilize the universe of profiles on LinkedIn from Revelio Labs, constituting over \numRevelioJobPositions{} for \numRevelioUsers{}. For each position, we have the firm, O*NET code, seniority, industry, location, start date, end date, and Revelio's salary imputation. Revelio generates salaries by building a predictive model using available structured attributes on the firm, position, and worker like level of experience, job title, industry, geography, and more.\footnote{See \href{https://www.data-dictionary.reveliolabs.com/data.html}{Revelio's website} for more info on salary prediction. Revelio reports an out-of-sample RMSE of 14\% when predicting over 200m salaries from job postings and labor certification applications. \citet{dorn2025multidimensional} find a correlation of 0.89 between occupation-level earnings in the ACS and Revelio.} Additionally, for each worker, we have their education history, including the year of their degree, the field of their degree, and their school, as well as Revelio's prediction of their sex and ethnicity. We define underrepresented minority as Black, Hispanic or Native American. 


For our main analyses, we consider a new or external hire to be a worker who joins a firm for the first time. We also define internal hires, who are workers whose last position was at the same firm, which could represent either a lateral transfer or a promotion, and ``returners'', who are workers who previously held a position at the firm, then left and rejoined. Of all entries into positions, \numNewHireEntryShare{} are new hires, \numInternalEntryShare{} are internal transfers or promotions, and \numReturnerEntryShare{} are returners.

We define a quit as a worker exiting the firm and a promotion as any internal move where the seniority level increments by at least one. 

\subsection{Historical LinkedIn snapshots}\label{data:sec:linkedin}
To measure signal erosion in Section \ref{sec:signal-erosion}, we utilize historical snapshots of LinkedIn profiles to ``time travel'' back to pre-Generative AI text. These snapshots allow us to see changes to profiles as far back as August 2020. Snapshots are frequent; the median days between snapshots is 46 days with an interquartile range of 28-95 days. We proxy the date any given text was written with the first date that we see a snapshot of the text. For further discussion of when individuals make changes to their profiles, see \citet{bloom2026time}.

There are two main sets of text on LinkedIn profiles that we use. The ``profile description'' is an individual worker's biography, and typically states information about the worker's area of expertise and interests. The ``position description'' is tied to each job position. Typically, the position description consists of brief points on the tasks or accomplishments in that position description, similar in form to a resume. Importantly, we are able to see both new text and edits to existing text. We consider text to have undergone an edit if at least 10 words are modified between two snapshots. \numEditedPositionDescriptionShare{} of position descriptions ever undergo an edit in our data. 

To extract the semantic content of the text, we use 768-dimension text embeddings using the e5-base-v2 language model \citep{wang2022text}. The model is an English language text encoder trained contrastively on text pairs, i.e. the embeddings are designed to minimize the cosine distance between semantically similar sentences and maximize the distance between dissimilar sentences. We generate embeddings from all text that is at least 20 words in length, which constitutes \numEmbeddingPositionCoverage{} of position descriptions. \numEmbeddingHistoricalCoverage{} of all historical text descriptions are both English-language and at least 20 words long.

We also label each text based on whether it was AI generated. We use Pangram's Llama-based open source detector on text with at least 50 words, which constitutes \numPangramPositionCoverage{} of position descriptions and \numPangramProfileCoverage{} of profile descriptions. Pangram's open source detector has \numPangramAccuracy{} accuracy relative to Pangram's paid state-of-the-art detector. \citet{jabarian2025artificial} find 99\% accuracy of paid Pangram in detecting AI usage in resumes. We feel additional confidence in that only \numPreChatGPTAIShare{} of text before November 30th, 2022 (the launch of ChatGPT) is classified as AI-generated, and Pangram's AI detection is highly correlated with other common measures of AI text like em dashes. 


\subsection{Discussion of sample composition}
Table \ref{tab:sample-composition} shows summary statistics comparing our Glassdoor sample, LinkedIn sample, and admin data. Panels (a) and (c) on industry and firm size examine the industry and firm size distributions of each dataset. Panels (b) and (d) examine the occupation and seniority distributions of each dataset. For industry and occupation, the table shows the top five categories by average rank. Table \ref{tab:industry-distributions} shows the full industry distribution of the three datasets and Table \ref{tab:occupation-distributions} shows the full occupation distribution.

Relative to official statistics, both the Glassdoor and LinkedIn samples are overrepresented in manufacturing and white-collar professional services firms, and underrepresented in health care firms. Across occupations Glassdoor and LinkedIn are again overrepresented among white-collar professionals like computer and mathematical employees. Relative to each other, Glassdoor is more concentrated in sales and business operations whereas LinkedIn is more concentrated in management. Nonetheless, there is still a substantial amount of cross-occupation and cross-industry variation in both datasets. Both datasets (especially Glassdoor) are concentrated in large firms. The concentration of our sample in large firms may be useful because such firms are plausibly more likely to receive large volumes of applications and be the target of AI-assisted applications, making the initial screening stage particularly important.

For the LinkedIn dataset we aggregate Revelio's pre-existing seniority classification to three groups. Entry-level roles are seniority 1, mid-level roles are seniority 2-3 and senior roles are 4-7. This captures Revelio's own labels (1: entry-level, 2: junior, 3: associate, 4: manager, 5: director, 6: executive, 7: senior executive) while smoothing over misclassifications. For Glassdoor, we use seniority levels that we generated, as discussed in Section \ref{data:sec:interview}. For some analyses, we aggregate to just entry-level (1) and experienced (2-7) seniority levels because there are very few interview reports from senior-level workers. See Appendix \ref{sec:data-appendix} for details. 

\section{Generative AI as a signal eroding technology} \label{sec:signal-erosion}


In this section, we ask how generative AI has affected soft signals and subsequent firm hiring responses. We first establish that generative-AI is a signal-eroding technology using the text of LinkedIn profiles. Then we introduce a novel machine-learning based measure of exposure to signal erosion at the occupation level. Finally, we use this measure to estimate our main empirical results, the impact of signal erosion on firms' interview processes and hiring outcomes.

\subsection{Measuring signal erosion} \label{sec:signal-erosion:measurement}
Since the release of ChatGPT, it has become increasingly common for applicants to use generative AI in job search. Using data from a large-scale survey conducted by \citet{hartley2024labor}, we tabulate that two-thirds of job seekers report using AI in their job search process. In our own surveys of job seekers, \numSurveyResumeAIShare{} report using AI to write resumes and cover letters, and \numSurveyAssessmentAIShare{} report using AI tools to complete assessments. Job seekers increasingly use tools like LazyApply and BulkApply which automatically complete and submit applications. While much less frequent, others go further and game video interviews using tools like Cluely.

We do not have access to actual job applications across the labor market, so we instead use text on LinkedIn. LinkedIn has increasingly become the de-facto online resume for professional workers, as recruiters will often review LinkedIn profiles when sourcing and screening candidates. We identify whether text is AI- or human-written using OpenPangram, as discussed in Section \ref{data:sec:linkedin}. 

Has this increase in usage of generative AI by jobseekers improved or eroded the signal available in screening applicants? Theoretically, it is ambiguous. Generative AI could remove noise, helping applicants clarify their work experience and why they are a good fit for the job. On the other hand, generative AI could remove meaningful signal that separates high and low type workers, by allowing low types to produce applications that look like those of high types. 

We conduct three tests of whether generative AI is eroding signal in LinkedIn text. In our first two exercises, we ask whether generative AI makes the text of low wage workers look more like the text of high wage workers. Yet, as we showed in Section \ref{sec:model:initial_screen}, even if there is convergence, reduction in text variance \textit{within} high and low type workers could act in the opposite direction, making generative AI signal enhancing rather than eroding. Therefore, in our third test, we directly apply Proposition \ref{model:prop:R2}: if the incremental $R^2$ of the text when predicting worker ability falls, then generative AI is signal eroding. 

\paragraph{Expert language.} In our first exercise, we utilize the notion that higher ability workers tend to use more expert language, similar to \citet{autor2025expertise}. We first obtain a corpus of ``rare'' words, which appear fewer than once per 100,000 English words (based on the wordfreq python package). From this corpus, we define ``expert words'' as up to 50 of the most-used rare words within the descriptions of workers in the top wage quartile within a given occupation by industry cell in 2020H2. For example, for healthcare practitioners, expert words include ``therapeutic'' and ``interventions'', while for sales occupations, expert words include ``prospective'', ``consultative'', and ``merchandising''. 

At baseline, workers in the bottom wage quartile within a given occupation by industry by seniority cell use \numExpertWordsBaselineGap{} fewer expert words than workers in the top wage quartile. In Figure \ref{fig:ai-text-expert-words}, use of expert language increases by \numExpertWordsTopIncrease{} among top quartile workers following the introduction of ChatGPT. The increase is even higher, at \numExpertWordsBottomIncrease{}, for lowest quartile workers, indicating that lowest wage workers are converging to top quartile workers in their usage of expert language. 

\paragraph{Convergence.} We test this convergence more directly in our second exercise. For each occupation by industry by seniority by half-year cell, we compute the centroid over the text embeddings of the Q1 and Q4 wage quartiles within that cell. We then compute the cosine distance between the centroids at each half-year. Less distance indicates that the text is more semantically similar. The distance between the top and bottom quartile of text is stable from 2020 through 2023, but then falls by \numTextDistanceDecline{}, indicating that low and high wage workers write more similar text following the widespread use of AI (Figure \ref{fig:signal-erosion-text-convergence}). Appendix Figure \ref{fig:signal-erosion-text-convergence-decomposition} decomposes the change into the change within AI and within human text; the rising homogeneity is driven by falling distance within AI-classified text as AI usage becomes more popular.

\begin{figure}[!htbp]
\centering
\caption{Signal erosion in LinkedIn profiles}
\begin{subfigure}[t]{0.48\textwidth}
  \centering
  \includegraphics[width=\linewidth]{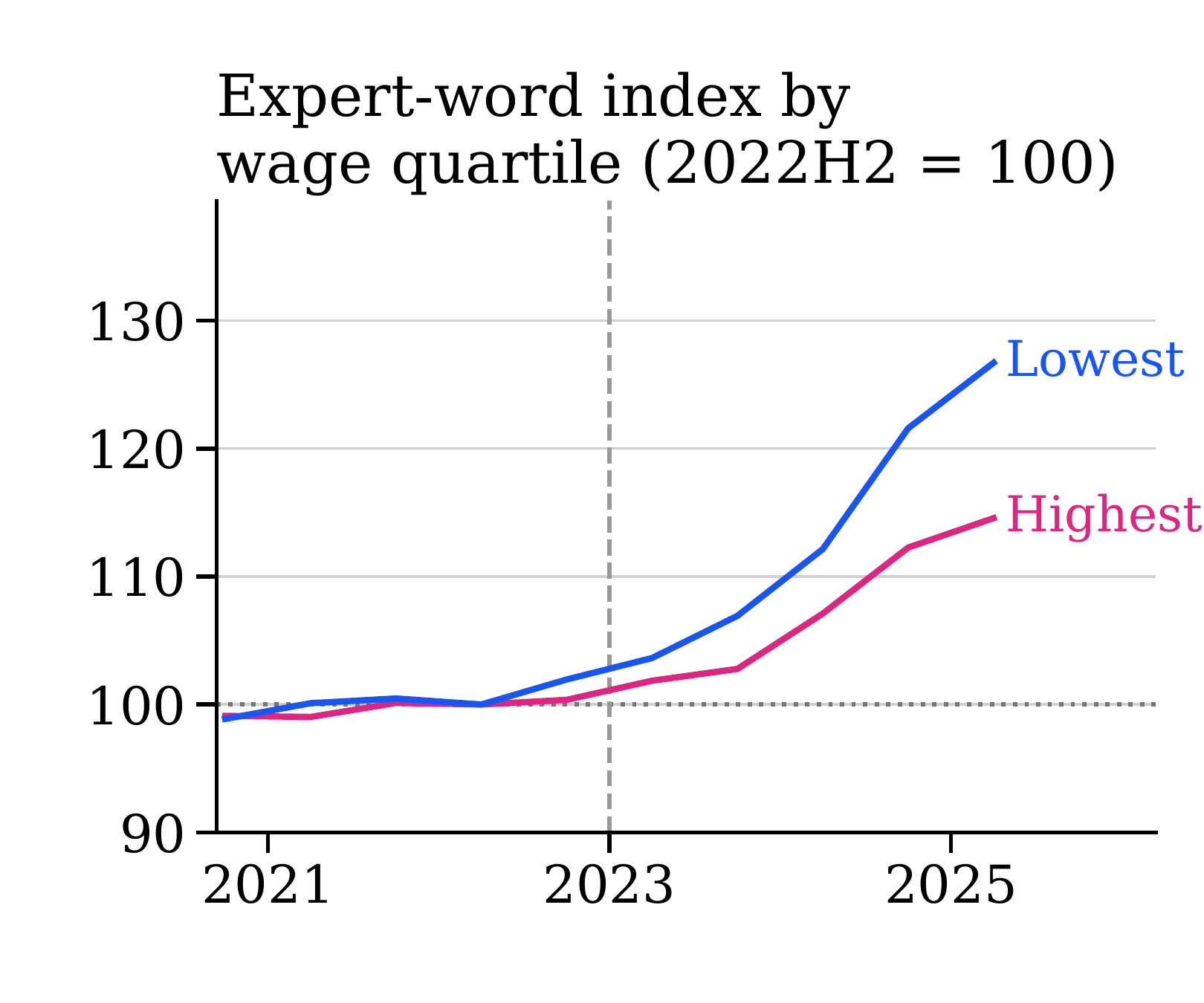}
  \caption{Everyone looks more like an expert}
  \label{fig:ai-text-expert-words}
\end{subfigure}\hfill
\begin{subfigure}[t]{0.48\textwidth}
  \centering
  \includegraphics[width=\linewidth]{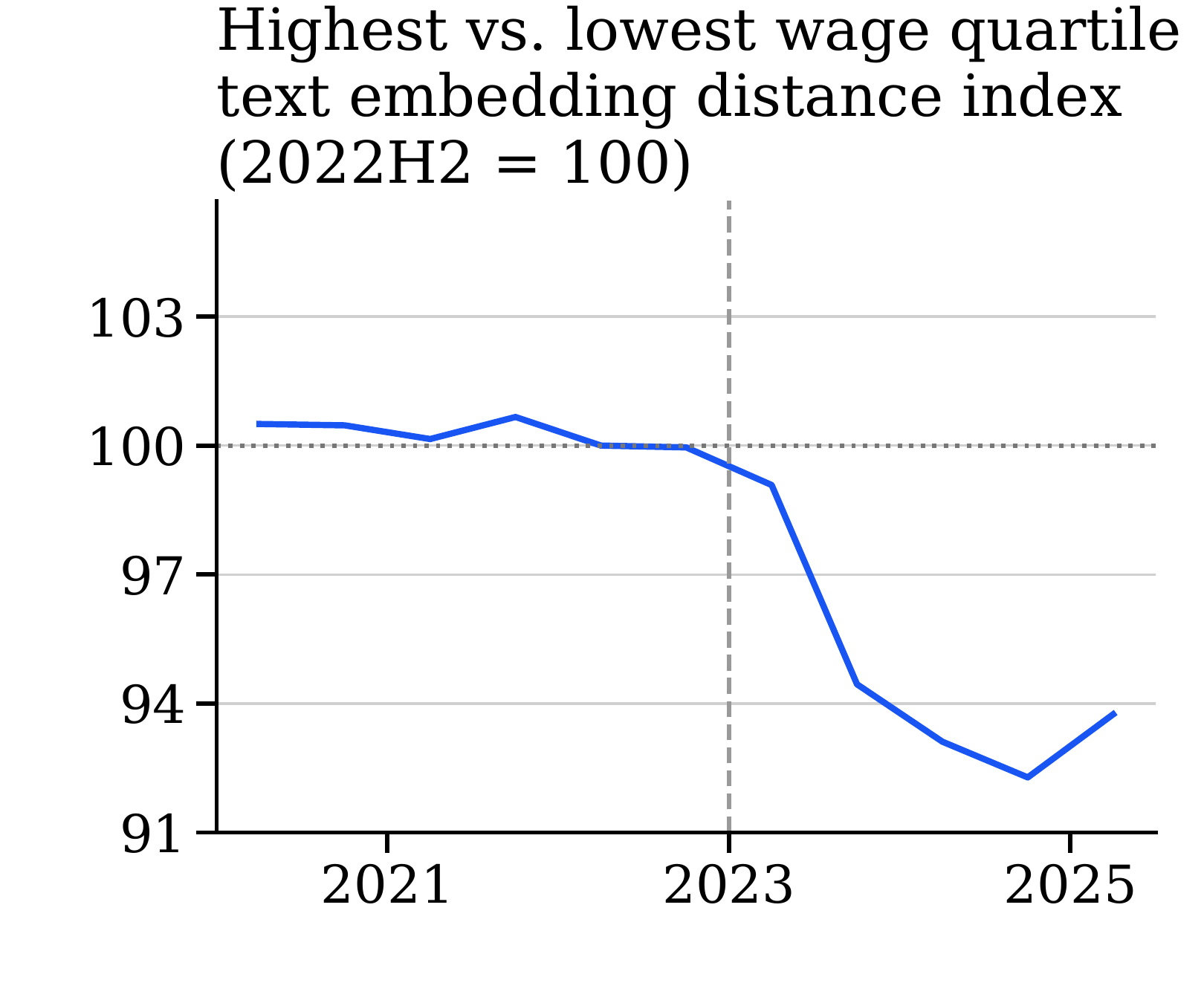}
  \caption{Embedding convergence}
  \label{fig:signal-erosion-text-convergence}
\end{subfigure}

\vspace{0.5em}
\begin{subfigure}[t]{0.98\textwidth}
  \centering
  \includegraphics[width=\linewidth]{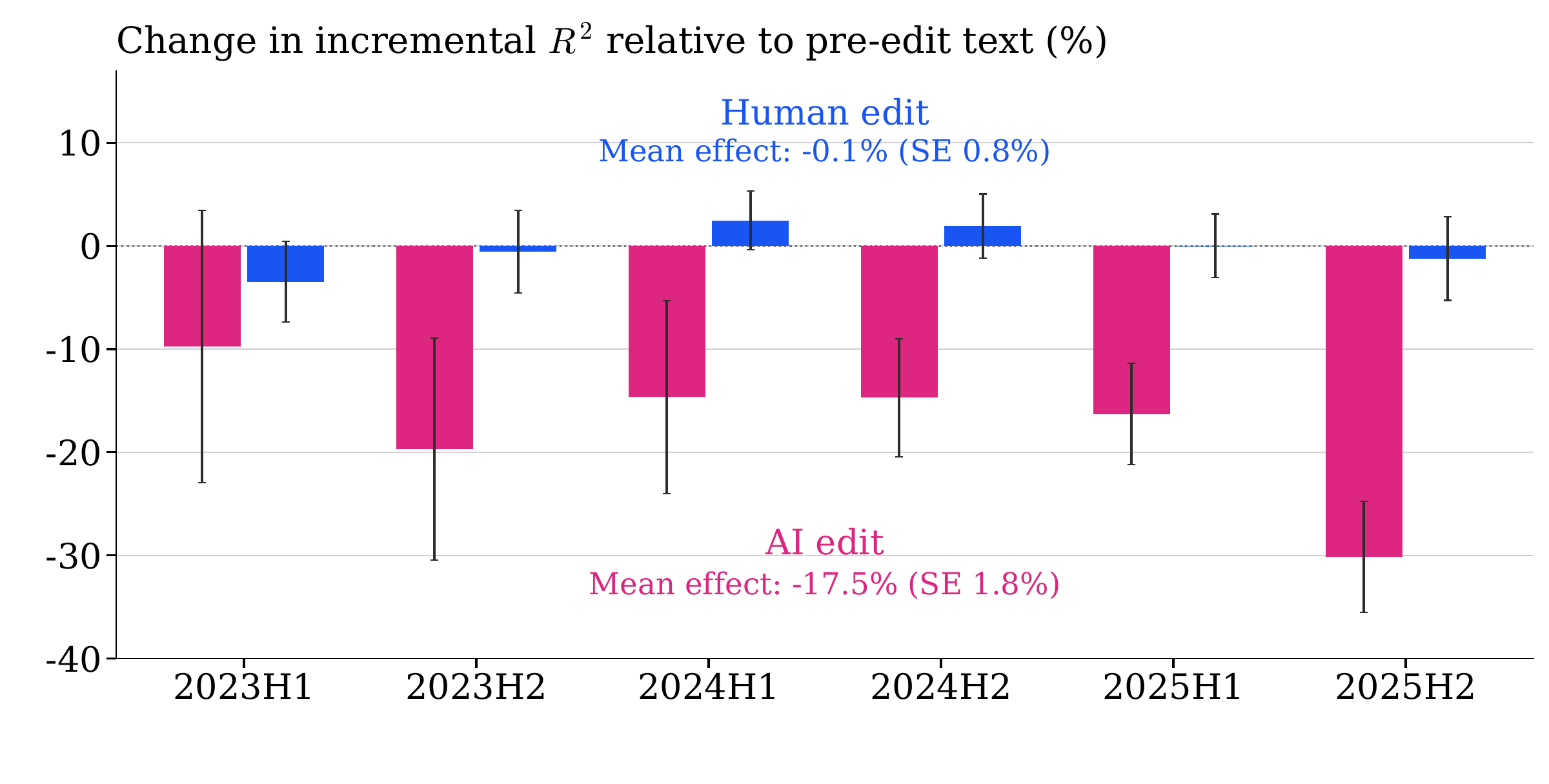}
  \caption{Change in text predictiveness following edits}
  \label{fig:signal-erosion-text-predictiveness}
\end{subfigure}

\label{fig:signal-erosion-text}

\vspace{0.4em}
\begin{minipage}{0.98\textwidth}
\footnotesize
\textit{Notes:} Panel (a) defines ``expert words'' as up to 50 rare words most used in top-wage-quartile descriptions in 2020H2, computes their frequency by wage quartile within occupation $\times$ industry $\times$ seniority cells, aggregated using 2022H1 cell-weights, and normalized so 2022H2=100. Panel (b) plots the cosine distance between e5-base-v2 text-embedding centroids for the top and bottom wage quartiles within occupation $\times$ industry $\times$ seniority cells. Distances are aggregated using 2022H1 cell-weights and normalized so 2022H2=100. Panel (c) plots the percentage change in incremental $R^2$ after an edit by the half-year of the edit. Incremental $R^2$ compares a structured-only boosted tree with an additive predictor combining a boosted tree on structured characteristics and a regularized linear text embedding. The historical next position starts before November 30, 2022. Pre-edit text is restricted to human-classified text, and AI edits are first AI-classified transitions. Human edits are reweighted to match AI edits within half-year $\times$ occupation $\times$ seniority cells. The displayed means weight the six post-GPT half-years equally. Error bars are estimates plus or minus 1.96 worker-bootstrap standard errors from 1,000 draws, holding fitted models and matching weights fixed.
\end{minipage}
\end{figure}

\paragraph{Incremental R\textsuperscript{2}.} Our final test requires building a predictor of worker type. Drawing from the employer learning literature, we use wage growth as our proxy of worker ability \citep{altonji2001employer, farber1996learning}. This literature shows that all else equal, higher ability workers experience faster wage growth than low ability workers because employers learn over time about worker ability.

We construct a panel of tuples of \{worker job position, edit date, edit method, text description prior to edit, text description after edit, next position\}, where the edit may be human or AI generated. For example, a worker may have a position from 2017-2018 and then edits that text in 2024 using AI; we see both the pre-edit and post-edit text.

We restrict to text edits where the text prior to the edit is human written. We also restrict to positions that have a next position starting prior to 2023. This allows us to predict next wage without contamination from direct effects of AI on job tasks or hiring decisions. Next positions can be within the same firm or a move to a new firm; most next positions are in new firms. 

We train two predictors of the next position's wage, one with both the text description of the current position and a set of structured covariates (current wage, detailed occupation, seniority group, industry), and another with only the structured covariates. The structured covariates enter in a gradient-boosted tree, while the text enters in a regularized linear model, and the two are combined additively. Each position-edit pair consists of the position and text prior to edit, as well as the position and text after editing. Appendix Section \ref{sec:predictive-models:text-informativeness} includes more details on the training process. 

We group the position-edit pairs into occupation $\times$ seniority $\times$ edit method (AI or human) $\times$ half-year cells and compute the total incremental $R^2$ for each cell. Then, we compute the percentage change in incremental $R^2$ from before to after editing. (See Appendix \ref{sec:predictive-models}
for more details on the computation of the change in incremental $R^2$ of each cell.) Figure \ref{fig:signal-erosion-text-predictiveness} plots this change for each half-year, aggregated across occupation by seniority cells, where the human edits are re-weighted to match the composition of the AI edits. The effect of human edits on incremental $R^2$ is null, but AI edits cause incremental $R^2$ to fall by \numAITextRTwoDeclinePercent{}, indicating signal erosion.

\paragraph{Robustness.} There are three concerns with the incremental $R^2$ exercise. First, the wage at the next job may be a poor proxy for ability. This is most worrying if the worker is high ability, but because they do not have AI to help them reveal that, they end up in a low wage job. To address this concern, we build additional predictors for promotions, quits, and longer-run wage growth, which are less affected by immediate job-finding ability. In five of six cases, we find that AI written text reduces the incremental $R^2$ of text by more than human written text. The one exception is promotions at the next job which shows no significant change for either type (Appendix Figure \ref{fig:ai-text-additional-evidence}). Another reason the wage at the next job may be a poor proxy is if workers are revising their descriptions to tailor to jobs they are targeting in their job search. In this case, we would expect the edited text to be more informative about the job following the edit. We do this prediction exercise and indeed find that while human edits lead to a significant increase in incremental $R^2$, AI edits see no such improvement (Appendix Figure \ref{ai-text-wage-following-edit}). 

Second, workers who use AI may be selected relative to those who do not, in a way that is correlated with falling incremental $R^2$. We take several approaches to test this, as shown in Figure \ref{fig:ai-text-earlier-edits}. In panel (B), we subset to individuals who also make pre-2023 edits. We find that edits prior to 2023 among workers who later use AI do not have a consistent drop in incremental $R^2$. In panel (C), we additionally compare by whether it is the worker's first, second, third, or fourth edit, and find similar declines in $R^2$. Finally, in panel (D), we compare edits within individual and within the same half-year that are made by hand versus by AI. Again, there is information loss only in the AI edits and not in the human ones. 

Third, we may be concerned that by pooling human and AI text across time, the model may learn better on one sample than another. Figure \ref{fig:ai-text-scorer-robustness} shows alternatives, including a pooled model with a balanced sample of AI and human texts, models that are separately trained on AI and on human text, and models that are trained separately by half-year. Across almost all variations, AI edits lead to drops in incremental $R^2$, while there is little change due to human edits, indicating that it is the semantic content and not simply the length that is driving differences in informativeness.

Overall, the LinkedIn text evidence points to candidate AI usage causing signal erosion by making the text of low types and high types more difficult to distinguish. A caveat to our findings is that text in applications is only one source of soft signal. There are many others that we cannot measure: for example, the act of applying may be less of an indicator of interest if applications can be completed by AI, or candidates may use AI to complete assessments like coding tests and one way video interviews. If candidate usage of AI in these cases also leads to signal erosion, our estimates are a lower bound on overall signal erosion from applicant usage of generative AI. 

\subsection{Quantifying exposure to signal erosion} \label{sec:signal-erosion:exposure}
Now that we have provided evidence that on net, generative AI erodes signal,  we seek to measure its effects on hiring. The key challenge is identifying variation in exposure to signal erosion, when generative AI was quickly adopted across all segments of job seekers. Similarly, other sources of variation, like model capabilities across countries or languages, are confounded by macroeconomic differences in labor markets. 

We exploit the fact that some occupations have more hard signals than others, due to requiring more distinctive credentials or a more standardized career path. Because these occupations have more informative hard signals, hiring in these occupations is less reliant on soft signals, and thus less vulnerable to the effects of signal erosion. For example, doctors are required to go to medical school, go to residency, and pass a board exam. In contrast, there are no such standardized credentials or career paths for salespeople; a good account executive may not have a formal degree or training in communications. Standardization not only directly produces signals like certificates of whether an applicant can do a job, but also means that other forms of information are more readily available and useful. For example, if all doctors have to go to medical school, then prospective employers can utilize school transcripts during the screening process.

How do we measure how available hard signals are for each occupation? When an occupation requires a more distinctive set of credentials or career path, it is easier to predict one's occupation based on one's job history and worker characteristics. Returning to the example, if we see someone has gone to medical school and residency, it is straightforward to infer that they are a doctor. In contrast, if we see someone has a communications degree and an analytics certificate, they could be a salesperson, a data analyst, or a public relations manager. 

We operationalize this notion of an occupation's ``legibility'' at scale by comparing the log-loss between two logistic classifiers $c$ for each occupation $o$ by seniority $s$ cell, where occupation is at the O*NET code level. One model includes only year, while the other uses year, education covariates, and job history covariates. The covariates include the degree, degree field, and transformations of previous occupations and months of experience. Each pair of occupation models shares one training and test set for each of five repetitions. The training set consists of 1,600 job-starts within the target occupation and 8,000 job-starts in other occupations; the test set consists of 400 job-starts within the target occupation and 2,000 job-starts in other occupations. The objective of the model is to predict whether each job-start is in the target occupation or not. We use only job-starts prior to November 2022 to exclude AI-induced changes in job requirements. For more details on the training process, see Appendix \ref{sec:predictive-models}. 

Legibility is the proportional change in log loss from the year-only model to the rich model:
\begin{equation}
    \mathcal{L}_{osc} = 1 - \frac{\ell_{osc}^{year + JH}}{\ell_{osc}^{year}}
\end{equation}
where $\ell_{osc}^{year}$ is the log-loss of the year-only model and $\ell_{osc}^{year + JH}$ is the log-loss of the rich model. If $\mathcal{L}=0$, there is no out-of-sample improvement from adding education and job history. Higher $\mathcal{L}$ indicates that the rich model has lower log-loss than the year only model. Higher $\mathcal{L}$ in one occupation than another indicates that that occupation is more predictable from job history.

Figure \ref{fig:qualification-distinctiveness} shows the legibility measure for different occupations, aggregated to 2-digit O*NET job families. Highly licensed professions like architects, healthcare workers and legal occupations are at the top, whereas occupations with more varied backgrounds from sales to administration are at the bottom. Notably, across all occupations, the classifier has greater accuracy for experienced than for entry-level occupations. This matches intuition: longer job histories provide more hard signals which employers can use in the hiring process. 

To validate our measure, we randomly sample \numQDValidationPostingCount{} from May 2021 to November 2022 across occupations. From each occupation, we extract qualification requirements from the posting text, such as ``High school diploma or general education degree (GED)'', ``Knowledge of Microsoft Office'', or ``Excellent verbal and written communication skills''. We use GPT-5.4 to rate each requirement on a 0-3 scale based on verifiability, where 3 is objectively verifiable from an external record with little evaluator discretion, like a degree or license; 2 is directly testable or demonstrable like a work sample or coding test; 1 is assessable only indirectly such as through an interview, like leadership or communication skills; and 0 is not meaningfully assessable like ``being a rockstar.'' For each posting, we average the verifiability score, and then average across postings within each occupation. For full details on the extraction pipeline, see Appendix \ref{sec:qd-validation}. We find a correlation of \numValidationCorrelationRounded{} between the ranking of occupation families by legibility and the ranking by verifiability. 

\begin{figure}[!htbp]
\centering
\caption{Legibility across occupations and seniority groups}
\includegraphics[width=0.90\textwidth]{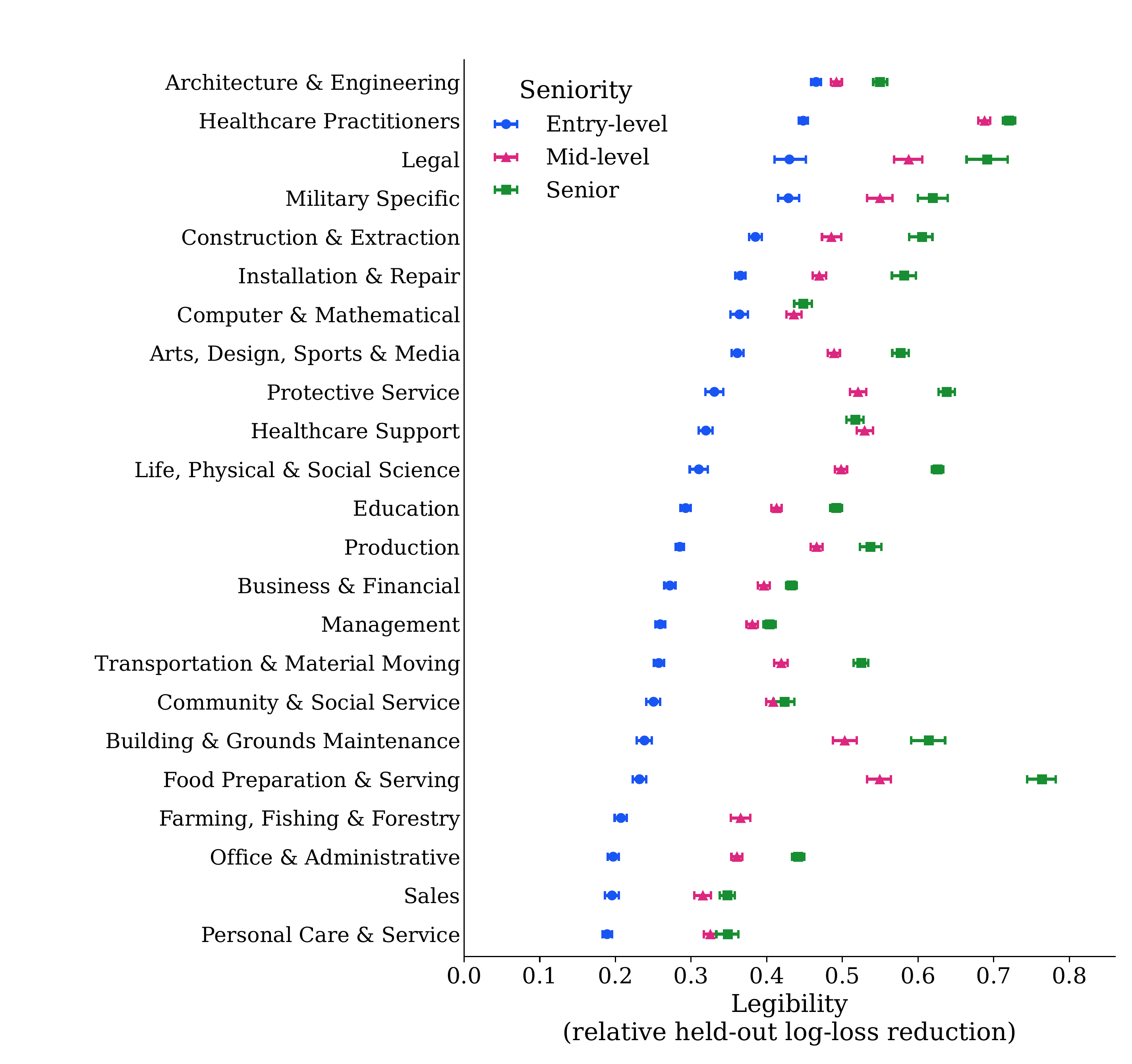}
\label{fig:qualification-distinctiveness}

\vspace{0.4em}
\begin{minipage}{0.98\textwidth}
\footnotesize
\textit{Notes:} The figure shows the legibility measure computed from US LinkedIn profiles broken into three seniority groups: entry-level (seniority 1), mid-level (seniority 2--3), and senior (seniority 4--7) for each O*NET-2 occupation, as defined by Revelio. We train separate logistic classifiers to predict profiles' detailed O*NET occupations using prior job history, education, and year of position start, in addition to a baseline classifier that uses year of position start only. Legibility $\mathcal{L}$ is defined as one minus the ratio of the classifier's held-out log loss to the benchmark model's held-out log loss so larger values represent more predictable occupations. We average detailed occupation scores weighted by sample size to get an O*NET-2-level measure. Standard errors are bootstrapped at the user level with 1,000 draws. Error bars are 95\% confidence intervals.
\end{minipage}
\end{figure}

\begin{figure}[!htbp]
\centering
\caption{Defensive screening index over time}
\includegraphics[width=0.90\textwidth]{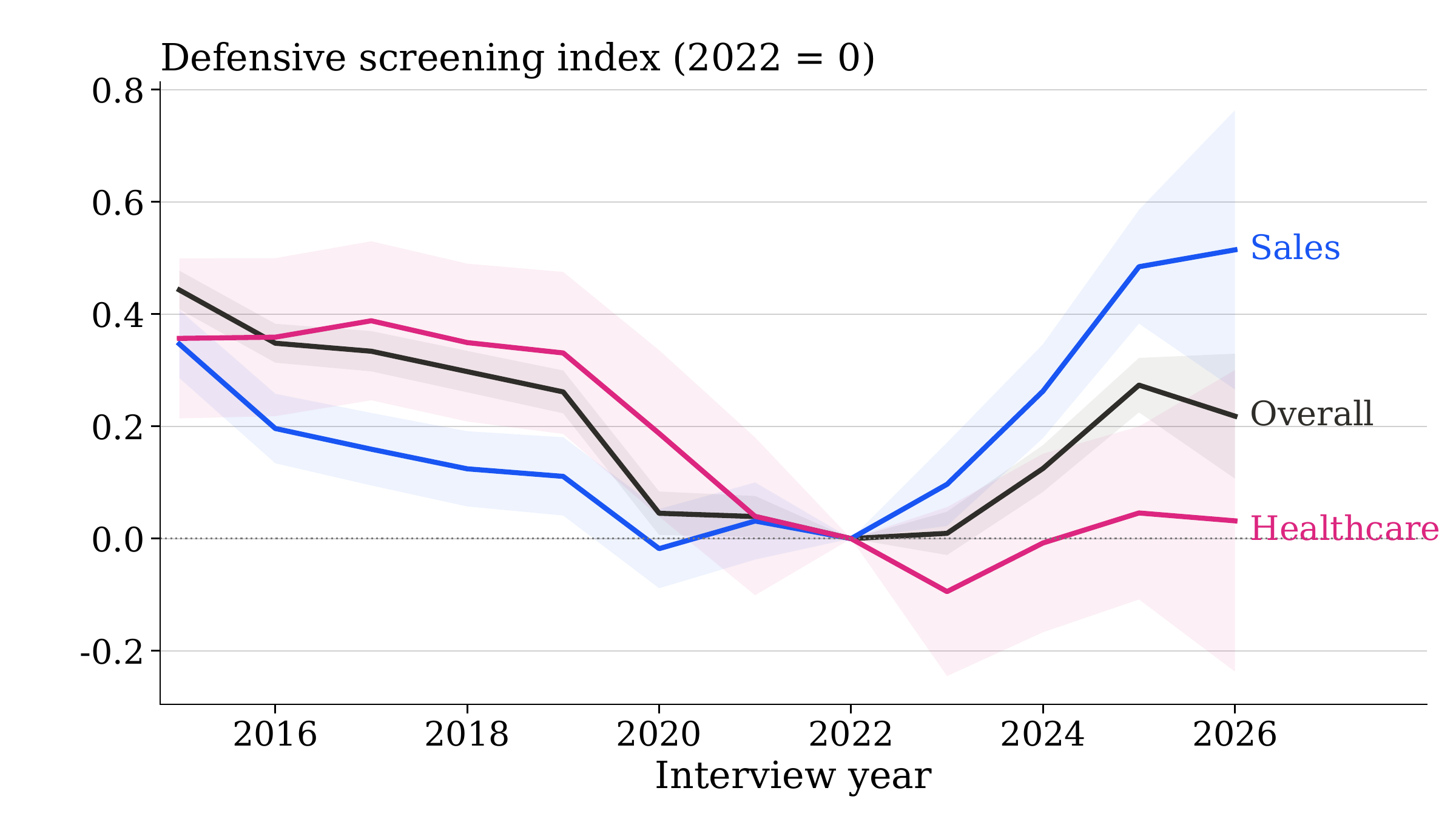}
\label{fig:defensiveness-index-time-series}

\vspace{0.4em}
\begin{minipage}{0.98\textwidth}
\footnotesize
\textit{Notes:} The figure plots the defensiveness index for Sales, Healthcare, and all occupations limited to entry-level workers. Healthcare pools Healthcare Practitioners and Healthcare Support. The index combines traditional-source share, interview difficulty, log interview duration conditional on an offer, and human interview rounds conditional on an offer. For the overall series we adjust for composition by estimating occupation and year fixed effects for each component, and then re-aggregating cells using fixed pre-GPT cell weights. All components are standardized based on their pre-GPT distributions and then equally averaged. We vertically shift the series so 2022 values are set to 0. Time series for individual components of the index appear in Appendix Figure~\ref{fig:aggregate-defensiveness-components}.
\end{minipage}
\end{figure}

\subsection{The impact of signal erosion on hiring policies and outcomes} \label{sec:signal-erosion:impacts}
We compare occupations by legibility in an event study regression
\begin{equation}
    Y_{oit}^{s} = \sum_{\tau \neq 2022} \beta_{\tau}^{s} 1\{t = \tau\} \times (-\mathcal{L}_{os}^Z) + \alpha_{oi}^{s} + \gamma_{it}^{s} + \varepsilon_{oit}^{s},
\end{equation}

where $Y_{oit}^{s}$ gives the outcome of interest for occupation $o$ and seniority group $s$ in industry $i$ at time $t$. $\mathcal{L}_{os}^Z$ is the standardized legibility measure, $\alpha_{oi}^s$ is an occupation by industry fixed effect, and $\gamma_{it}^s$ is an industry by year fixed effect. We estimate the equation separately for entry-level and experienced roles, so the event-study coefficients and fixed effects are allowed to differ across the two groups. The key assumption is that occupations with high and low legibility have parallel trends in the outcomes of interest within each seniority group. We expect larger effects on entry-level workers, because firms have less job history to rely on. Because our Glassdoor sample is smaller, for our main results with interview outcomes we aggregate occupations to the 2-digit O*NET code level. For hiring outcomes, which rely on the Revelio data, we conduct all regressions at the full eight-digit O*NET code level.

\paragraph{Policy response.} Our main outcome is an index of firm policy responses to signal erosion. Recall from Section \ref{sec:model} that we predict two main responses in firm policy. First, Proposition \ref{model:prop:hard_information} states that firms will rely more on hard signals than soft signals. Referrals and recruiter vetting are an additional hard signal relative to workers who simply apply online. Therefore, we expect firms to interview more applicants from traditional channels, and fewer from online applications. Second, Proposition \ref{model:prop:dmin} states that firms may increase the depth of their screening, such as through longer and more difficult interviews.

We construct a ``defensive screening index'' consisting of Z-scored variables that capture the components of these responses: interview difficulty, log interview duration conditional on offer, mean number of human rounds conditional on offer, and share of interviewees from traditional sources. Figure \ref{fig:defensiveness-index-time-series} shows the defensive index over time. Throughout the 2010s, firms reduced the defensiveness of their interviews; in contrast, starting in 2023, following the introduction of generative AI, this trend reversed. 

Figure \ref{fig:defensiveness-index-time-series} also shows two example occupations, sales and healthcare, which have low and high legibility, respectively. Although both increase in defensiveness after 2023, the increase is sharper for sales than for healthcare. Sales also continues increasing through 2026, while healthcare plateaus. The event study provides an aggregation of these cross-occupation comparisons over all occupations. 

Figure \ref{fig:signal-erosion-defensiveness} shows the event study results for entry-level and experienced workers. Reassuringly, there is no pre-trend prior to 2023. We see an increase in the defensive screening index for entry-level workers starting in 2025, matching when we see an increase in the share of AI written descriptions, reaching \numDefensivenessIncrease{} by 2026. In contrast, there is no change for experienced workers. 

We decompose the index into individual components' responses in Figure \ref{fig:signal-erosion-responses} panel A. All confidence intervals use a Bonferroni correction for multiple hypothesis testing within outcomes of each section. 

The first panel shows outcomes on firms' screening policies from Glassdoor data, pooling the 2025-2026 coefficients from the event study. Consistent with the theory, depth increases for entry-level workers. The two statistically significant increases are in traditional-source share and in difficulty. Human rounds does not increase, suggesting that firms are lengthening or intensifying individual rounds, but not adding additional rounds. We also examine the effect on the number of assessment rounds, and find no effect. The expected effect is ambiguous, as signal erosion could increase the ordeal value of assessments, but decrease their informativeness about skill. The number of interviewees that reach a human round falls more for entry-level workers than for experienced workers, though neither effect is significant.

\paragraph{Hiring outcomes.} Next, we present effects on the quantity and quality of hires in Figure \ref{fig:signal-erosion-responses} panel B. The theory predicts that vacancy posting will decline, and if the fill rate per vacancy does not rise to compensate, signal erosion should lead to a decline in hiring quantity (Proposition \ref{model:prop:hiring_impact}). Consistent with the theory, we find that total hires fall---albeit insignificantly after multiple hypothesis correction---by \numFigFiveEntryLevelHiresEstimate{}, or \numFigFiveEntryLevelHiresNaturalEffect{}, among entry-level roles. Reassuringly, we do not find a decline in ``internal hires'', employees that were already hired by the firm but have transitioned into the new role, suggesting that declines are not due to changes in overall labor demand. However, the null also suggests that firms are unable to compensate for signal erosion by simply reallocating workers internally. This leads to an overall decline in the total number of workers who enter a given role in any year by \numFigFiveEntryRoleEntrantsDecline{}.

Firms successfully maintain the quality of hires through their increased screening investment. There is no change in twelve-month promotion rates. Twelve-month retention rates increase by \numFigFiveEntryLevelRetentionEffectPercentOfPreMean{}, or \numFigFiveEntryLevelRetentionEstimate{}. The retention result should be interpreted with caution though---improved retention may reflect a deterioration in the ability of workers to find new jobs. We explore this hypothesis more in Section \ref{sec:impacts}. The increase in retention offsets the decline in hiring, giving a decline in total headcount of \numFigFiveEntryHeadcountDecline{} per 1 SD of signal erosion, as shown in Appendix Figure \ref{fig:signal-erosion-hiring-flows}.

\begin{figure}[!htbp]
\centering
\caption{Differential change in defensive screening by exposure to signal erosion}
\includegraphics[width=0.90\textwidth]{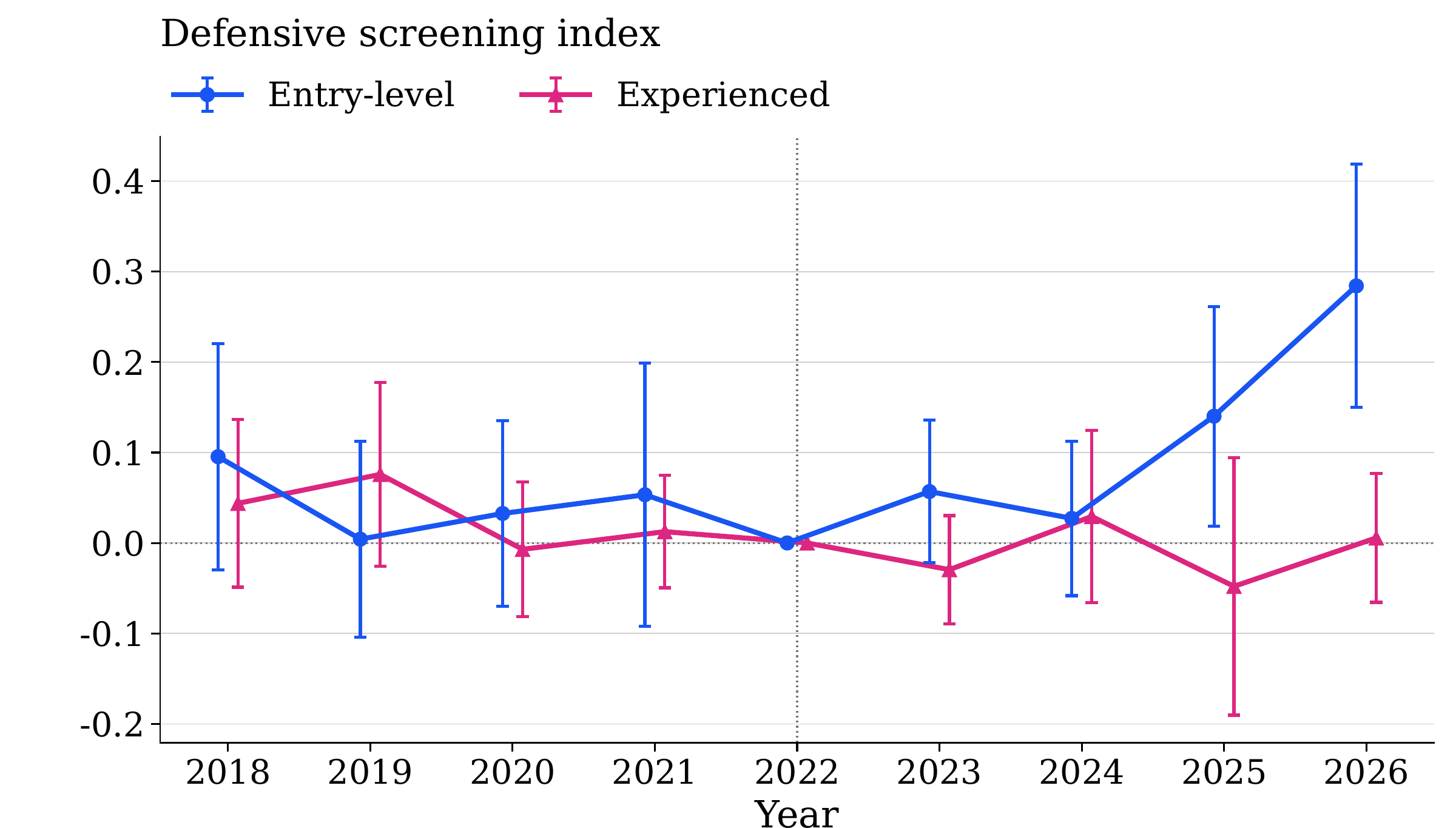}
\label{fig:signal-erosion-defensiveness}

\vspace{0.4em}
\begin{minipage}{0.98\textwidth}
\footnotesize
\textit{Notes:} The figure plots 2018--2026 continuous-exposure event-study coefficients separately for entry-level (seniority 1) and experienced (seniority 2--7) workers; 2022 is omitted. The dependent variable is the defensiveness index, the equal average of pre-period-standardized traditional-source share, interview difficulty, log interview duration conditional on an offer, and human rounds conditional on an offer. The four components use common support. The exposure measure is negative standardized legibility. The estimation unit is O*NET-2 $\times$ NAICS-2 $\times$ year, estimated separately for entry-level and experienced workers. Regressions include O*NET-2 $\times$ NAICS-2 fixed effects and NAICS-2 $\times$ year fixed effects, give every occupation-year equal weight, and cluster standard errors at the O*NET-2 level. The 2026 data end in September. Error bars are 95\% confidence intervals.
\end{minipage}
\end{figure}

Figure \ref{fig:signal-erosion-responses} panel C examines how signal erosion changes the characteristics of hires. Proposition \ref{model:prop:hard_information} predicts that firms shift toward relying on hard signals over soft signals in the initial selection stage, which may then shift hires towards workers with more experience and credentials. We see that entry-level hires indeed shift towards individuals with stronger hard signals, with negative consequences for diversity. Years of experience and education increase by \numFigFiveEntryLevelExperienceEstimate{}, or \numFigFiveEntryLevelExperienceEffectPercentOfPreMean{}, and \numFigFiveEntryLevelEducationEstimate{}, or \numFigFiveEntryLevelEducationEffectPercentOfPreMean{}, respectively. This is equivalent to an increase in over two months of additional experience for the average hire. The decline in the share of women is also significant, at \numFigFiveEntryLevelWomenShareEstimate{}, or \numFigFiveEntryLevelWomenShareEffectPercentOfPreMean{}.

\begin{figure}[!htbp]
\centering
\caption{Hiring responses to signal erosion}
\includegraphics[width=0.90\textwidth]{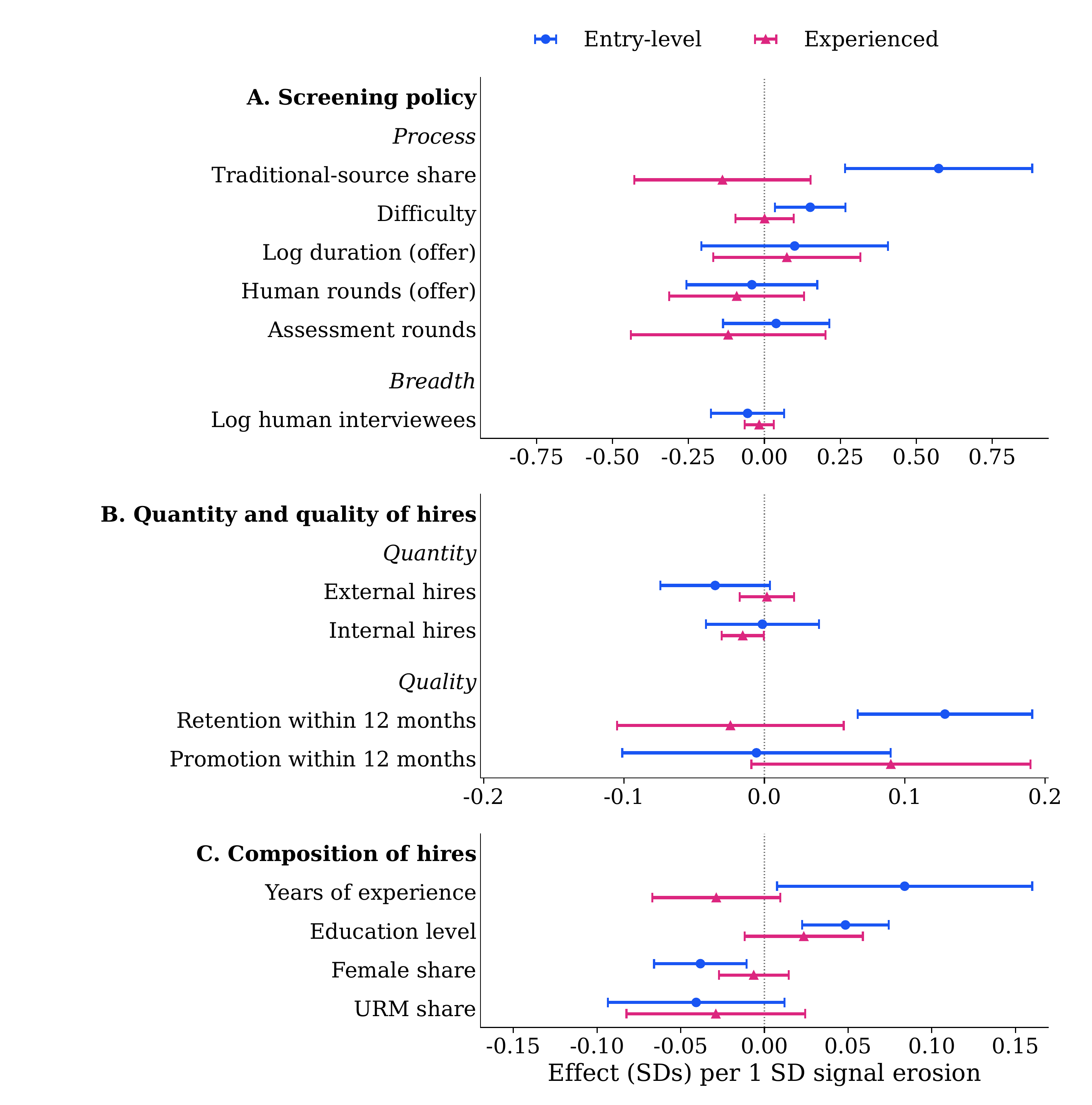}
\label{fig:signal-erosion-responses}

\vspace{0.4em}
\begin{minipage}{0.98\textwidth}
\footnotesize
\textit{Notes:} The figure reports effects of a one-standard-deviation increase in signal erosion, measured as negative standardized legibility. Glassdoor (screening policy) coefficients compare the 2025--2026 average with the 2019--2022 average; Revelio coefficients compare the 2024--2025 average with the 2019--2022 average. Outcomes are scaled by their seniority-specific 2019--2022 standard deviation. The estimation unit is occupation $\times$ industry $\times$ year. Models include occupation by industry and industry by year fixed effects and give every occupation-year equal weight for OLS and every occupation-year-industry equal weight for PPML. Each Glassdoor component requires at least 10 interviews. Glassdoor outcomes use seniority 1 and pooled seniority 2--7. Revelio outcomes are estimated for seniority 1, 2--3, and 4--7; experienced coefficients equally average the latter two using their joint occupation-clustered covariance. External and internal hires impute zeros for missing cells and are estimated with PPML; the remaining outcomes use OLS in levels. The Revelio sample contains U.S. non-intern entrants. Standard errors clustered at the occupation level. Error bars are 95\% confidence intervals. A Bonferroni correction is applied to all outcomes within each outcome block. Event study visualizations of these coefficients appear in Appendix Figures~\ref{fig:signal-erosion-screening-policy-event-studies} and~\ref{fig:detailed-qd-signal-erosion-responses}.
\end{minipage}
\end{figure}

\paragraph{Robustness.} There are a few concerns with our main design. One is whether our measure of occupation legibility properly captures how much hard signals reveal applicant type. We generated the measure by predicting a worker's occupation using their job and educational history. Another aspect that may be important is the applicant's ability relative to the set of other applicants who are in the same occupation. We construct an alternative notion of legibility based on how well hard information predicts a worker's \textit{wage} within an occupation, rather than occupation itself.\footnote{We implement this by constructing two predictors of wage, one that utilizes only year, and another that utilizes job history, education, and year. We calculate the proportional change in log loss on a 20\% holdout set from a year-only model to a rich model including job history and education. A large reduction in log loss indicates it is easier to distinguish high-wage and low-wage workers within a given role based on hard information alone.}Appendix Figure \ref{fig:alternative-signal-erosion-zhang-wage}
shows that results are broadly similar though there is a weak pre-trend before 2020, with a 1SD increase in signal erosion causing a \numNextWageLegibilityEntryDefensivenessIncrease{} increase in defensiveness. There is no effect on experienced roles.

Another concern is if our results depend on a few smaller occupation cells like healthcare where we have less coverage in the Glassdoor data. Appendix Figure \ref{fig:alternative-signal-erosion-zhang-qd-weighted} presents a cell-weighted version of the main Figure \ref{fig:signal-erosion-defensiveness} event study and finds a similar result. Appendix Figure \ref{fig:signal-erosion-defensiveness-leave-one-out} performs a leave-one-occupation-out exercise, where occupations are removed one at a time from the event study. The coefficients are similar across left out occupations, indicating that no single occupation is driving the results. Figure \ref{fig:signal-erosion-responses} is robust to alternative weightings, as shown in Appendix Figure \ref{fig:signal-erosion-response-robustness}. For the Revelio data, we also re-estimate results on the full sample, rather than just the matched Glassdoor-Revelio firms, and find similar results, as shown in Appendix Figure \ref{fig:signal-erosion-responses-full-revelio}.

A third concern is that there may be other post-2022 cross-occupation shocks that are correlated with our legibility measure. For example, many commentators have pointed to AI automation and remote work as other forces that have changed the labor market for entry-level workers. Perhaps those forces changed hiring practices too. In Appendix Figure \ref{fig:legibility-exposure-orthogonality}, we show that our legibility measure is orthogonal to AI exposure in work tasks, as as measured by \citet{massenkoffmccrory2026labor}, and to remote work exposure, as measured by \citet{dingel2020many}. Appendix Figure \ref{fig:signal-erosion-defensiveness-exposure-robustness} also directly tests these alternative explanations. Panel (a) replaces the legibility measure with AI exposure and panel (b) replaces it with remote work exposure. Both event studies show insignificant effects. Panel (c) shows that the legibility coefficients survive the inclusion of AI exposure and remote work exposure as controls (interacted with year) in the event study specification. The effect size is nearly the same as the main Figure \ref{fig:signal-erosion-defensiveness} effect. Finally, panel (d) shows the effect remains when using the alternative next-wage based legibility measure and both the AI exposure and remote work exposure controls.

\section{Signal enhancing technologies} \label{sec:signal-expansion}
We contrast the adversarial effects of signal-eroding technologies with the expansionary effects of firm adoption of signal-enhancing technologies, like automated resume screeners, coding tests, and one-way video interviews, which were introduced in the late 2000s and became widely used in the 2010s. New uses of generative-AI can also enhance signals, such as through dynamic AI-generated test questions and AI interview bots. These signal-enhancing technologies allow firms to collect soft signals cheaply at scale. 

We construct firm adoption events of signal-enhancing technologies used for evaluation from the Glassdoor data. In this section, we focus on coding tests and one-way video interviews among entry-level and mid-level workers (seniority levels 1-3). We say a firm has an adoption event within an occupation group when the share of interviews with an assessment increases by at least five percentage points from below 10\% for all years prior to the event to above 10\% for three of the next four years. Our definition identifies events that match public reporting. For example, in June 2017 the \textit{Wall Street Journal} reported on Unilever's adoption of HireVue, a one-way video interview platform; we find that the share of interviews reporting a one-way video jumps from \numUnileverVideoShareBefore{} to over \numUnileverVideoShareAfter{} from 2017 to 2018 (Appendix Figure \ref{fig:assessment-adoption-measurement}). We focus on computer and mathematical occupations for coding tests, which account for 98\% of all coding test adoption. For one-way videos, we include all occupations with at least ten adoption events.\footnote{These occupations are management, business and financial operations, computer and mathematical, architecture and engineering, healthcare practitioners, sales, and office and administrative support.}  Appendix Table \ref{tab:glassdoor-summary-statistics} presents summary statistics on our sample of firms.  

The theory predicts that because these technologies improve the soft signals available to firms, firms' vacancy values should rise, leading to more screening and hiring, and potentially higher quality matches (Lemma \ref{model:lemma:vacancy_value} and Proposition \ref{model:prop:hiring_impact}). The theory also predicts that firms should rely less on hard signals, therefore expanding more into online application pools and potentially increasing the diversity of hires (Proposition \ref{model:prop:hard_information}). We test these predictions in the data in a matched cohort-stacked event study comparing adopters to non-adopters.

For every treated firm by occupation cell, we form a stack using nearest-neighbor matching with replacement. Potential controls are firm by occupation cells at firms that never adopt the assessment. We first match exactly on adoption year, occupation (2-digit O*NET level), and industry (2-digit NAICS level). Then, within each stratum, we compute the standardized Euclidean distance in the mean log number of interview reports in the three years prior to the adoption event. We require at least three controls per treatment cell, and utilize up to ten control units per treatment cell.

We estimate 
\begin{align}
    Y_{fst} = \sum_{\tau \neq -1} \beta_\tau \mathbf{1}\{f \text{ is treated in } s\}\mathbf{1}\{t-G_s=\tau\} + \alpha_{fs} + \delta_{st} + \varepsilon_{fst}.
\end{align}
where $f$ indexes firm by occupation cells, $s$ indexes treated-cell stacks, and $G_s$ denotes the treated cell's adoption year. The stack by year fixed effect $\delta$ controls for yearly shocks common to the stack, including occupation and industry-level shocks to hiring demand or supply. Within each stack, the treated cell receives weight one and each control cell is inverse weighted by the number of control cells. 

Figure \ref{fig:assessment-adoption-first-stage} shows the first stage of our event study: prior to adoption, there is no difference in the assessment shares of adopters and non-adopters; following an adoption event, the share increases by \numCodingAssessmentFirstStageIncrease{} for coding tests and \numVideoAssessmentFirstStageIncrease{} for one-way video. This should be considered a lower bound on the share of adoption. Based on our discussions with industry professionals, firms tend to apply uniform screening policies for applicants. However, Glassdoor self-reports may omit the initial screening stages from their reporting, focusing on the later human interview components. 

Next, we turn to outcomes. To interpret our estimates as causal effects of adoption, we would have to assume that absent adoption, firms would have followed parallel trends in their hiring policies and outcomes. The main threat is that firms who planned to increase hiring select into adopting these tools. Under that interpretation, firms choose to use the tools because they facilitate hiring, but the tools do not cause it.

\begin{figure}[!htbp]
\centering
\caption{Automated assessment adoption events}
\includegraphics[width=0.90\textwidth]{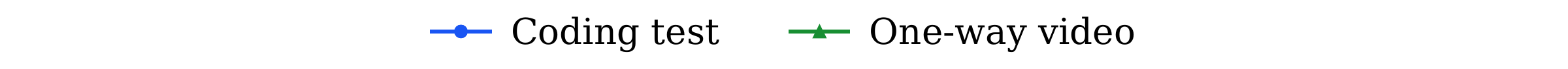}
\vspace{-0.5em}

\begin{subfigure}[t]{0.48\textwidth}
  \centering
  \includegraphics[width=\linewidth]{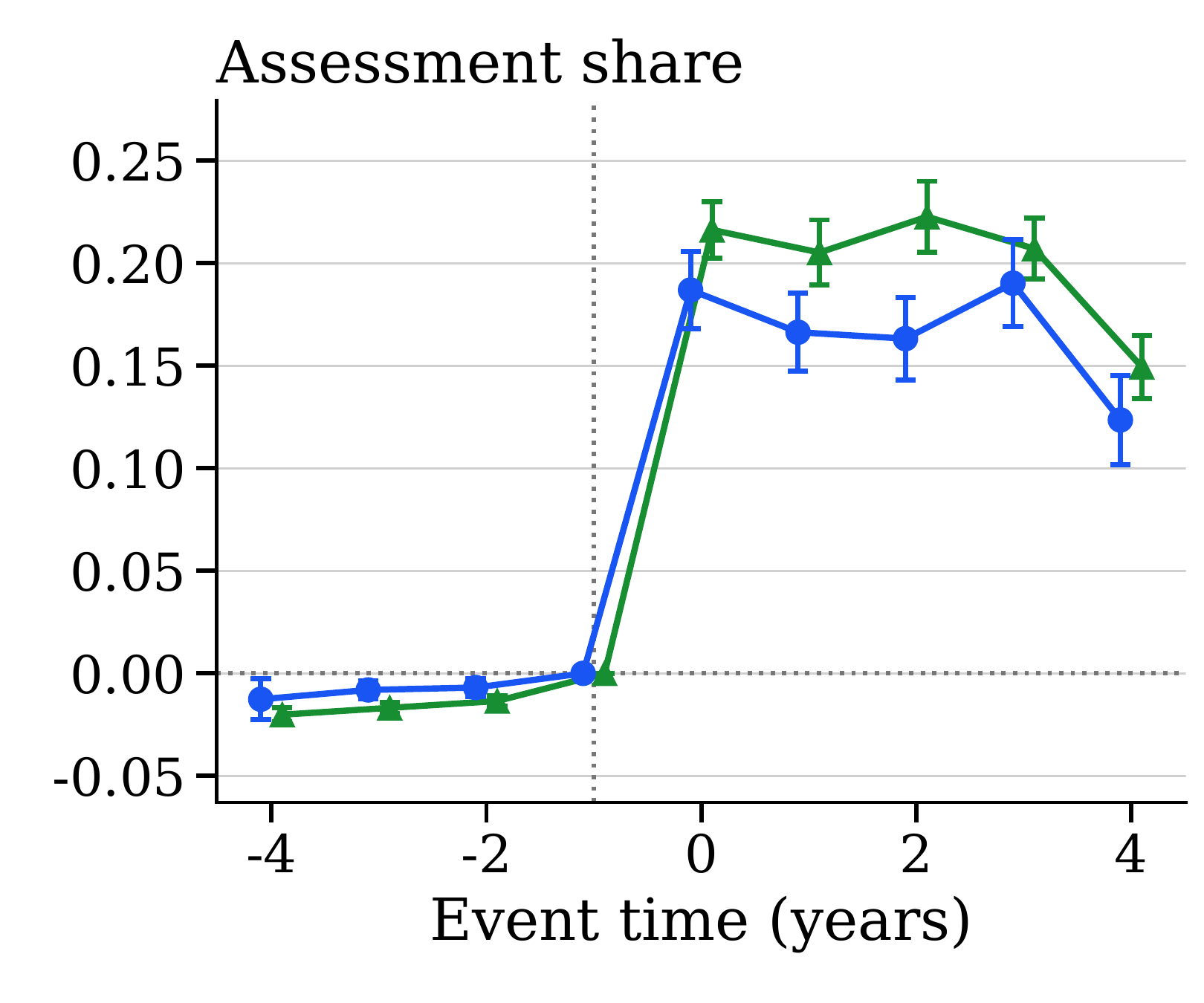}
  \caption{Assessment use around adoption}
  \label{fig:assessment-adoption-first-stage}
\end{subfigure}\hfill
\begin{subfigure}[t]{0.48\textwidth}
  \centering
  \includegraphics[width=\linewidth]{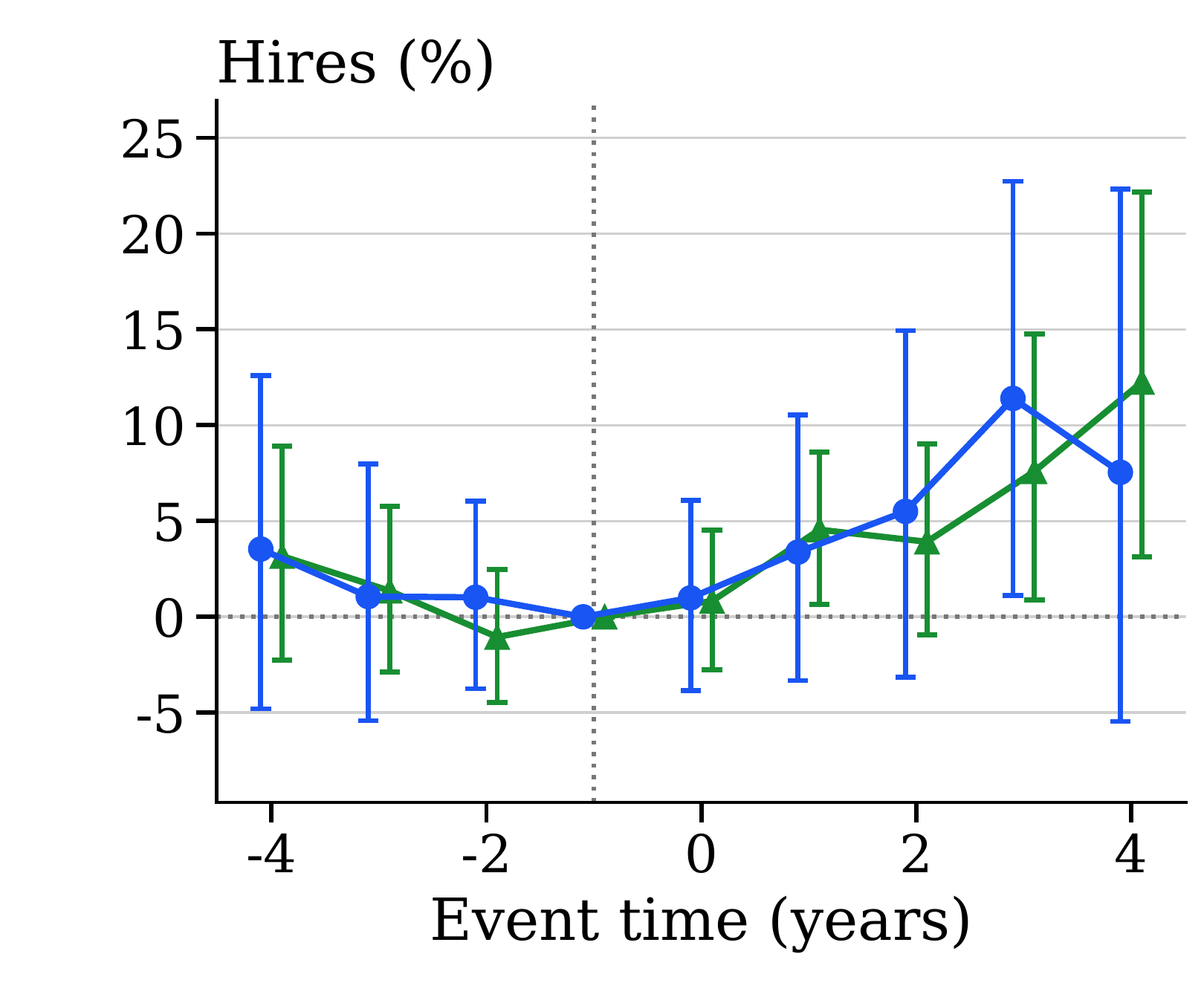}
  \caption{Change in hires around adoption}
  \label{fig:assessment-adoption-hires}
\end{subfigure}

\label{fig:assessment-adoption-first-stages}

\vspace{0.4em}
\begin{minipage}{0.98\textwidth}
\footnotesize
\textit{Notes:} The panels report U.S. firm-by-O*NET-2 stacked event studies around assessment adoption. Panel (a) plots assessment use for all seniorities; panel (b) plots the event study coefficients for the change in hires, estimated using PPML with zeros imputed for missing cells. Adopters are matched to three to ten strict never-adopter cells exactly by adoption year, O*NET-2, and NAICS-2 and to nearest neighbors on mean log interview reports in years $-3$ to $-1$. Models include stack-by-firm-occupation and stack-by-year fixed effects, weight each control set equally to its treated cell, and cluster standard errors at the firm level. Error bars are 95\% confidence intervals.
\end{minipage}
\end{figure}

\begin{figure}[!htbp]
\centering
\caption{Hiring responses to assessment adoption}
\includegraphics[width=0.98\textwidth]{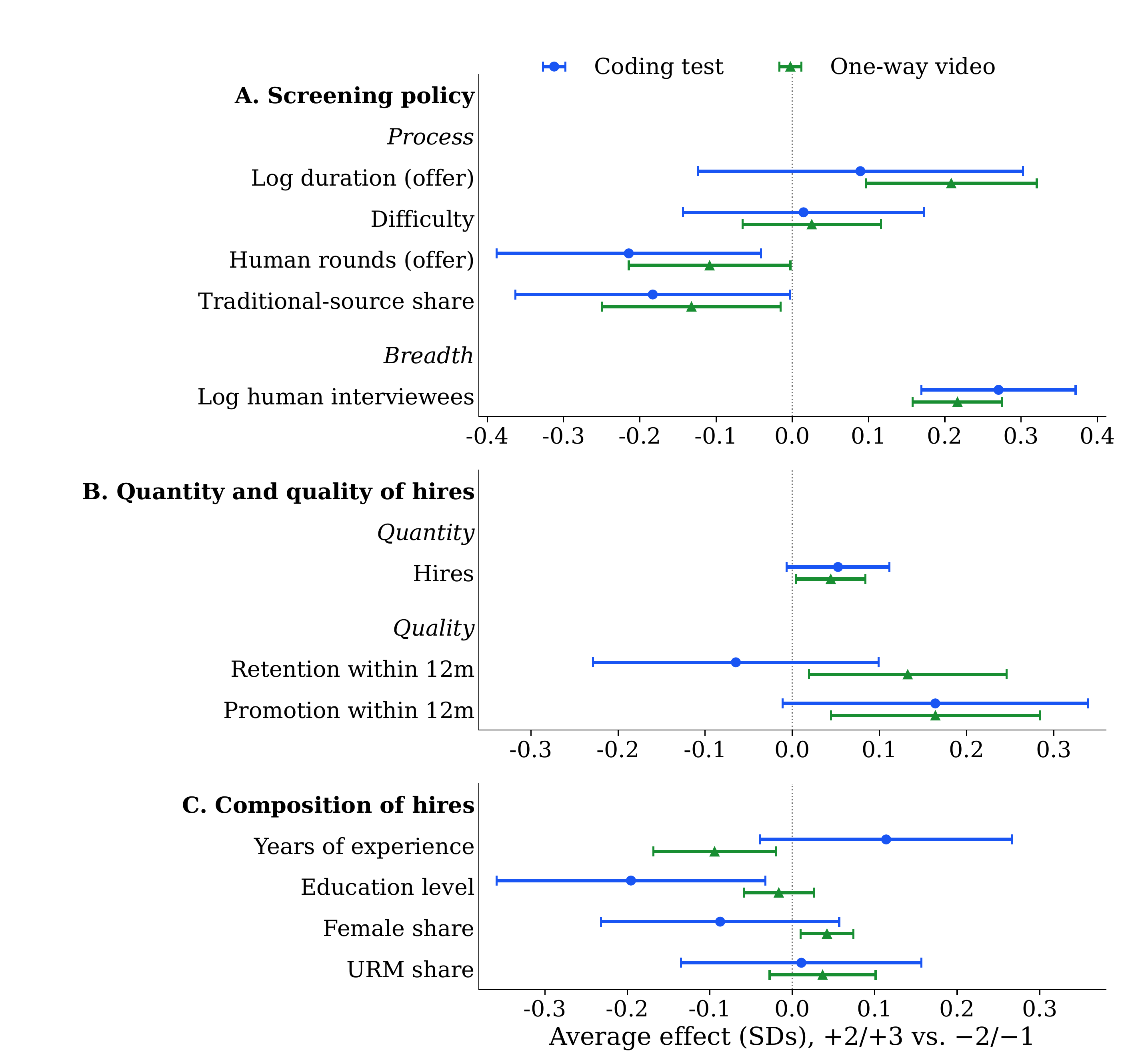}
\label{fig:assessment-adoption-responses}

\vspace{0.4em}
\begin{minipage}{0.98\textwidth}
\footnotesize
\textit{Notes:} The figure reports averaged event study coefficients for years $+2$ and $+3$ relative to $-2$ and $-1$, using the Figure~\ref{fig:assessment-adoption-first-stages} matched stacks and stack-by-firm-occupation and stack-by-NAICS-2-by-year fixed effects. Corresponding event studies appear in Appendix Figure~\ref{fig:assessment-adoption-response-event-studies}. We impute zeros for missing cells and estimate the hires model with PPML. Other outcomes are estimated with OLS. Effects are scaled by their group-specific pre-period outcome standard deviations. Standard errors clustered at the firm level. Error bars are 95\% confidence intervals. A Bonferroni correction is applied to all outcomes within each outcome block. Difficulty and duration include the assessment round in addition to human interview rounds.
\end{minipage}
\end{figure}

\paragraph{Policy response.} Figure \ref{fig:assessment-adoption-responses} panel A shows that two to three years following adoption of evaluative tools, firms increase the number of interviewees that reach a human interview by \numFigSevenOneWayVideoHumanIntervieweesNaturalEffect{} or \numFigSevenOneWayVideoHumanIntervieweesEstimate{}, for one-way videos; the coefficient for coding tests is also positive, but there is a pre-trend. The duration of interviews increases, but because interview reports account for the assessment stage, we interpret this as reflecting the added assessment step rather than an adjustment in human screening. The number of human rounds required to receive an offer decreases for both assessment types, by \numFigSevenCodingTestHumanRoundsEffectPercentOfPreMean{} for coding tests and \numFigSevenOneWayVideoHumanRoundsEffectPercentOfPreMean{} for one-way videos, or about a sixth of a round. Less depth is required now that the initial stage is more informative. Firms expand their screening of online applicants, reducing the share of traditionally-sourced candidates by \numFigSevenCodingTestTraditionalShareEffectPercentOfPreMean{} or \numFigSevenCodingTestTraditionalShareEstimate{}, for coding tests, and \numFigSevenOneWayVideoTraditionalShareEffectPercentOfPreMean{} or \numFigSevenOneWayVideoTraditionalShareEstimate{}, for one-way videos. 

\paragraph{Hiring outcomes.} Figure \ref{fig:assessment-adoption-hires} and Figure \ref{fig:assessment-adoption-responses} panel B shows that hiring increases by \numFigSevenCodingTestHiresEstimate{} or \numFigSevenCodingTestHiresNaturalEffect{}, for coding tests and \numFigSevenOneWayVideoHiresEstimate{} or \numFigSevenOneWayVideoHiresNaturalEffect{}, for one-way video interviews. Quality, as measured by both promotions and quits, remains similar for coding tests, but significantly increases for one-way video: twelve-month retention rates increase by \numFigSevenOneWayVideoRetentionEffectPercentOfPreMean{} or \numFigSevenOneWayVideoRetentionEstimate{}, and twelve-month promotion rates increase by \numFigSevenOneWayVideoPromotionEffectPercentOfPreMean{} or \numFigSevenOneWayVideoPromotionEstimate{}. 

Finally, Proposition \ref{model:prop:hard_information} suggests that the adoption of screening technologies should reduce reliance on hard signals like experience and education, perhaps inducing changes in hires along these dimensions. We show evidence consistent with reduced reliance on hard signals in Figure \ref{fig:assessment-adoption-responses} panel C. We see strongest effects for one-way video adoption reducing years of experience, and for coding tests reducing education levels. For one-way video, years of experience falls by an average of \numFigSevenOneWayVideoExperienceNaturalEffect{}, a \numFigSevenOneWayVideoExperienceEffectPercentOfPreMean{} reduction on a baseline of \numFigSevenOneWayVideoExperiencePreMean{}. For coding tests, the average education level falls by \numFigSevenCodingTestEducationEstimate{}. Interestingly, coding tests increase the mean years of experience of hires, perhaps reflecting that additional experience assists coding test performance. The coefficient for coding tests on female share is also negative, but the estimate has a substantial pre-trend. The effect on minority share for both coding tests and one-way video is null.

Thus overall, tool adoption seems to enhance the soft signals firms have about candidates, increasing the number of interviewees and the share of interviewees from online sources, leading to an increase in hires and modest increases in hire quality and diversity.

\paragraph{Robustness.} We also implement the estimators of \citet{sun2021estimating} and \citet{callaway2021difference}, adapted to PPML where necessary. Figure \ref{fig:assessment-breadth-alternative-estimators} shows the alternative event study estimates for hiring, as well as effects split by the number of pre-adoption hires. The estimates for hiring using the alternative estimators are near identical to the matched stacks. However, when splitting by fim size, there is a pre-trend for the smallest firms, indicating there may be some sensitivity to how stacks are weighted. Table \ref{tab:assessment-alt-estimators} shows the results on downstream outcomes. The significant results from Figure \ref{fig:assessment-adoption-responses} are robust to alternative specifications.

\section{Effects on aggregate hiring} \label{sec:impacts}

We showed in Section \ref{sec:signal-erosion} that signal erosion induced by generative AI has forced firms to screen more deeply to maintain quality, increasing hiring costs and reducing hiring. We established in Proposition \ref{model:prop:welfare} that total welfare decreases if hires decrease and worker costs increase. We have already shown that hiring decreases in entry-level roles as a result of signal erosion. We now quantify how much worker and firm costs have increased, and then examine macroeconomic implications for entry-level hiring and labor market dynamism.

\subsection{Cost quantification}
Workers face costs from producing initial soft signals and from the interview process. In the data, we have good visibility into the interview process, where we can see duration, difficulty, and human rounds. In contrast, we observe less of the process of producing initial soft signals. We can see assessment rounds, but we cannot see the cost to workers of producing materials like cover letters and resumes. If generative AI reduces the cost of producing these materials, then our accounting overstates the total cost to workers. On the other hand, if there are additional costs that we cannot see, like time preparing for interviews or doing more networking to obtain referrals, we underestimate worker costs.

On the firm side, we also have only partial visibility into total costs. In our model, the main cost object for firms is the cost per vacancy. Because we cannot observe vacancies, we instead quantify the cost per hire. The components we can see are duration, difficulty, number of human rounds, and the share of interviews from traditional sources. Increasing interview difficulty and sourcing more candidates from traditional channels are costly because the firm must spend more effort generating interview questions, seeking referrals, and sending recruiters to conduct outreach. We interpret our results as a lower bound on the total increase in firms' hiring costs, given there are many components of the hiring process we cannot see in our data. For example, we do not see the effort firms put into reference checks, which anecdotally have become increasingly common.

Following \citet{dinardo1996labor} and \citet{bell2019becomes}, we conduct a counterfactual exercise where we calculate how each component would have changed had it evolved similarly to that of the top 20\% of occupations by our legibility measure. We compare to the top quintile because we have a missing intercept problem, where we do not have any occupations that were not at all exposed to signal erosion. The thought experiment in mind is if interview processes of occupations like salespeople evolved like those of healthcare professionals and lawyers. Given that the estimates of the effects of signal erosion on these individual components are imprecise, we take these estimates as suggestive rather than definitive.

Table \ref{tab:defensive-screening-counterfactuals} shows the results of this exercise. Each row is a component contributing to worker and firm costs. Column (i) is for applications that receive offers, column (ii) is for applications that report on Glassdoor but do not receive an offer. For four of five components, interview processes have gotten more costly relative to the counterfactual. For example, under our procedure, the share of traditionally sourced candidates conditional on receiving an offer is \numTraditionalShareObserved{} when it otherwise would have been \numTraditionalShareCounterfactual{}, or \numTraditionalShareIncreaseVsCounterfactual{} higher than the counterfactual. Comparing columns (i) and (ii), most of the increase is for candidates who do eventually receive an offer, indicating that firms are increasing screening depth for the most promising applicants, rather than all applicants. Column (iii) is expressed in terms of costs per hire as that is what firms experience; all five cost components increase relative to the counterfactual.

\begin{table}[!htbp]
\centering
\caption{Defensive Screening Outcomes}
\label{tab:defensive-screening-counterfactuals}
\begingroup
\renewcommand{\arraystretch}{1.12}
\resizebox{\textwidth}{!}{%
\begin{tabular}{lrrrrrr}
\toprule
 & \multicolumn{2}{c}{Conditional on offer} & \multicolumn{2}{c}{Conditional on no offer} & \multicolumn{2}{c}{Total per hire} \\
\cmidrule(lr){2-3}\cmidrule(lr){4-5}\cmidrule(lr){6-7}
 & 2022 & 2025--26 & 2022 & 2025--26 & 2022 & 2025--26 \\
\midrule
Interview duration, days* & 18.84 & 20.09 & 22.74 & 21.71 & 35.67 & 43.93 \\
\quad Change vs. counterfactual (\%) &  & 25.0 &  & 2.6 &  & 19.3 \\
\addlinespace[0.45em]
Interview difficulty, points & 2.18 & 2.33 & 2.83 & 2.90 & 4.41 & 5.49 \\
\quad Change vs. counterfactual (\%) &  & 4.5 &  & 0.4 &  & 4.4 \\
\addlinespace[0.45em]
Traditionally sourced share & 0.25 & 0.35 & 0.21 & 0.27 & 0.44 & 0.68 \\
\quad Change vs. counterfactual (\%) &  & 38.8 &  & 4.7 &  & 37.4 \\
\addlinespace[0.45em]
Human rounds* & 1.31 & 1.38 & 1.30 & 1.41 & 2.42 & 2.97 \\
\quad Change vs. counterfactual (\%) &  & -2.5 &  & 3.2 &  & 0.9 \\
\addlinespace[0.45em]
Assessment rounds* & 0.09 & 0.11 & 0.24 & 0.25 & 0.26 & 0.35 \\
\quad Change vs. counterfactual (\%) &  & 12.8 &  & 3.9 &  & 10.2 \\
\bottomrule
\end{tabular}
}
\endgroup

\vspace{0.5em}
\begin{minipage}{0.98\linewidth}
\footnotesize
\textit{Notes:} The table reports results from a counterfactual exercise for interview-process components that contribute to firm and worker costs. Outcomes with * should be interpreted with caution given the estimates are not statistically significant. For each component we show the actual values in 2022 and 2025--26 and the percentage difference in the observed 2025--26 value relative to the counterfactual. We assign O*NET-2 occupations below the 80th legibility percentile to the mean exposure above that percentile. We estimate the response using the difference between the mean 2025--2026 coefficient and the mean 2019--2022 coefficient from 2018--2026 entry-level O*NET-2-by-year event studies, with 2022 omitted, O*NET-2 and year fixed effects, equal-cell weights, and each outcome's own support of at least 10 observations after pooling across industries . The subrows report $(Y^{obs}-Y^{cf})/Y^{cf}$ in percent, where $Y^{obs}$ is the observed outcome and $Y^{cf}$ is the counterfactual outcome. Conditional-on-offer columns average reports ending in an accepted or declined offer; conditional-on-no-offer columns average reports without an offer. Total-per-hire entries sum observed or imputed values for each component across accepted-offer, declined-offer, and no-offer reports and divide by accepted-offer reports. Duration is restricted to 1--365 days, difficulty uses the 1--5 scale, traditionally sourced excludes unknown sources, and human and assessment rounds are restricted to 0--10. Total-per-hire outcomes additionally require at least 10 valid outcomes and 10 accepted-offer reports; missing values are imputed using observed means within O*NET-2 occupation-by-year-by-offer-outcome cells, assuming missing at random within these cells. The 2026 data end in September.
\end{minipage}
\end{table}

\subsection{Macroeconomic impacts}
Our results indicate that workers and firms are trapped in an adversarial equilibrium. Workers individually benefit from using AI to apply to jobs. However, this erodes the signal available to differentiate workers. Firms therefore defend themselves through hiring practices that are costly for both sides, including hiring less. As we saw in Figure \ref{fig:signal-erosion-responses}, the workers who are hurt the most are entry-level workers with fewer credentials and less access to traditional hiring networks, like recruiters and referrals. These workers face the largest increase in screening costs and are less likely to be hired at all. More broadly, our results suggest that generative AI has shifted the labor market from an ``expansionary'' period, in which assessments allowed firms to make good use of the internet to consider a broad diversity of workers, to a ``defensive'' period that privileges experience, credentials, and networks.

This adversarial equilibrium has important macroeconomic consequences. A much-discussed feature of the US labor market circa 2026 has been the slowdown in entry-level hiring. As shown in Appendix Figure~\ref{fig:cps-hiring-flow-decomposition}, there has been a general slowdown in hiring, but it has affected entry-level workers the most, generating an 8 index point gap in new-hire rates between those ages 22--25 and those age 26 and above, relative to 2022 levels. The other panels of that figure decompose the underlying CPS time series into employment-to-employment (E--E), unemployment-to-employment (U--E), and nonemployment-to-employment (N--E) transitions. The relative decline for young workers is clearest in E--E transitions. This relates to a broader fall in labor-market dynamism, where job-to-job switching has fallen by \numAggregateSwitchingDecline{} from a baseline of \numAggregateSwitchingBaseline{} even as unemployment has stayed relatively stable (Appendix Figure \ref{fig:aggregate-labor-market-changes}).

Economists have proposed a number of explanations for this labor market sluggishness. One popular theory is automation due to AI, or at least the anticipation thereof. Others point to a cooldown after a period of overhiring from 2020-22, or the consequences of persistent remote work \citep{brynjolfsson2026canaries, hosseinimaasoum2025seniority, frank2026aiexposed, lambert2026broken}. Our results suggest an additional mechanism---signal erosion. Entry-level workers have few hard signals given their lack of experience, and also have less access to recruiters and referral networks.

In Section \ref{sec:signal-erosion} we showed that occupations most exposed to signal erosion have reduced hiring among entry-level roles and shifted hiring in those roles toward more experienced workers. We now quantify the effect of signal erosion on hiring among the universe of workers in Revelio by comparing outcomes for entry-level and experienced workers. We define entry-level workers as those with less than three years of job history on LinkedIn, and experienced workers as those with at least three years of job history. We also quantify the effects on job-to-job transitions for entry-level and experienced workers. We define a transition as a move to a position at a different firm that begins after the prior position ends but no more than one year later.

For each experience group $g$, our main specification is

\begin{equation}\label{impacts:eqn:event_study}
    Y_{oit}^{g} = \sum_{\tau \neq 2022} \beta_{\tau}^{g} 1\{t = \tau\} \times (-\mathcal{L}_{o}^Z) + \alpha_{oi}^{g} + \gamma_{it}^{g} + \varepsilon_{oit}^{g},
\end{equation}

$Y_{oit}^{g}$ is either log hires or the firm-switching rate for detailed eight-digit O*NET occupation $o$, two-digit NAICS industry $i$, experience group $g$, and year $t$. $\mathcal{L}_{o}^Z$ is the standardized legibility measure estimated across seniority and experience levels.\footnote{We also show robustness to alternative legibility measures. We choose to pool across seniority levels since workers with less than 3 years of experience span all seniority levels, although \numEntryExperienceSeniorityOneShare{} are in seniority 1 and \numEntryExperienceSeniorityTwoShare{} are in seniority 2.} We include the industry-by-year fixed effect $\gamma_{it}^{g}$ to absorb changes in labor demand that are due to overall industry changes. We estimate the equation separately for workers with fewer than three years of experience and workers with at least three years of experience.

We find that a 1SD increase in exposure to signal erosion leads to a \numFigEightHiresEntryLevelHiresYearTwentyTwentyFiveNaturalEffect{} reduction in hiring of new labor market entrants by 2025. Hiring declines by a modest \numFigEightHiresExperiencedHiresYearTwentyTwentyFiveNaturalEffect{} for more experienced workers; this decline is driven by experienced workers who are switching occupations into new entry-level roles. In Appendix Figure \ref{fig:signal-erosion-same-occupation-experience}, we count only experience accumulated in the worker's destination two-digit O*NET occupation and the experienced-worker decline disappears. Signal erosion is also associated with a \numSwitchRateExposureDecline{} reduction in the entry-level firm-switching rate, from a baseline of \numSwitchRateBaseline{}, or a \numSwitchRateRelativeDecline{} drop. In contrast, the experienced-worker switching estimate is close to zero.

\begin{figure}[!htbp]
\centering
\caption{Signal erosion, hiring, and labor-market dynamism}
\includegraphics[width=0.90\textwidth]{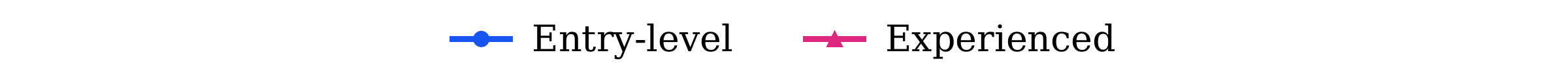}
\vspace{-0.5em}

\begin{subfigure}[t]{0.48\textwidth}
  \centering
  \includegraphics[width=\linewidth]{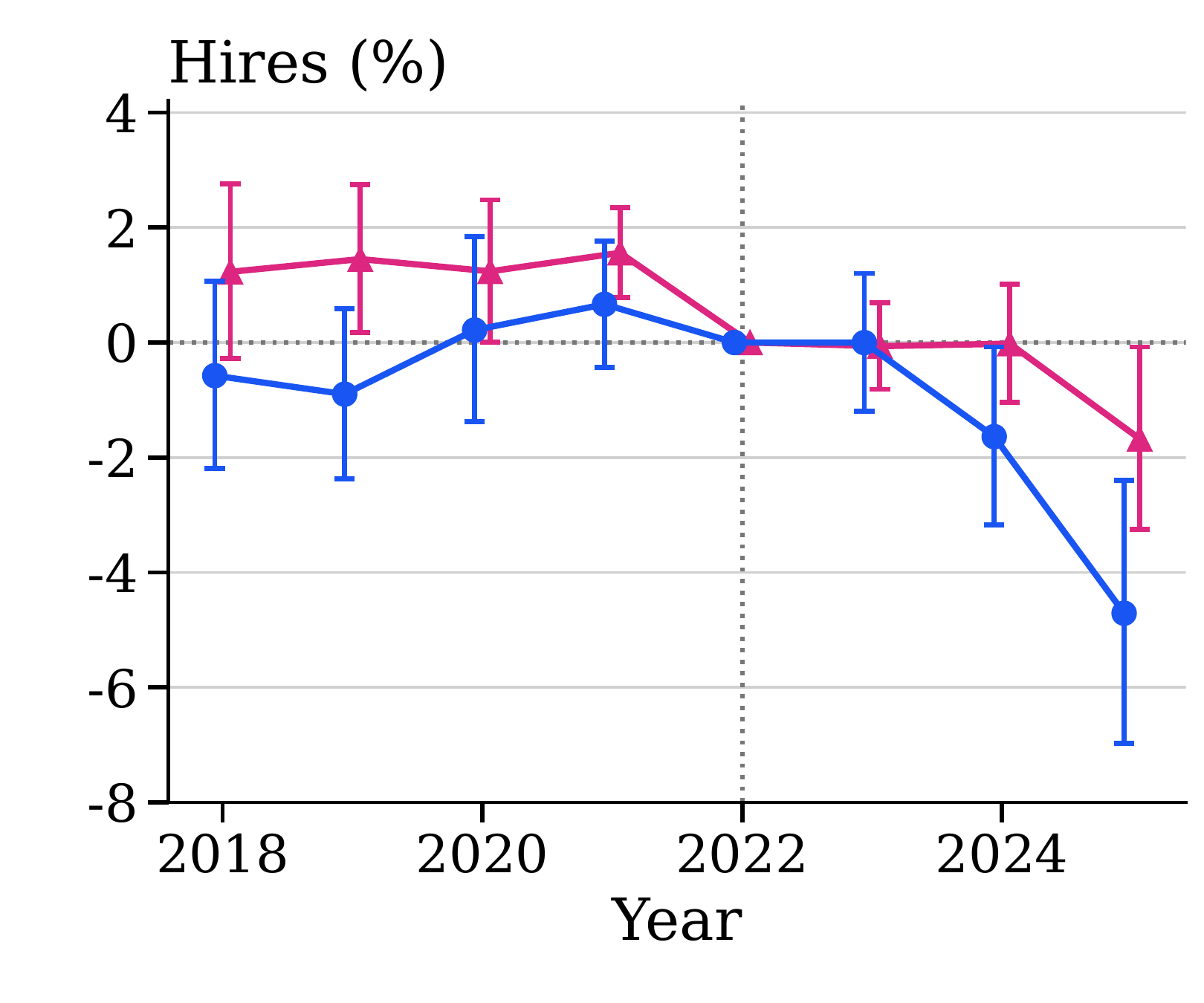}
  \caption{Revelio hires by observed experience}
  \label{fig:signal-erosion-dynamism-hiring}
\end{subfigure}\hfill
\begin{subfigure}[t]{0.48\textwidth}
  \centering
  \includegraphics[width=\linewidth]{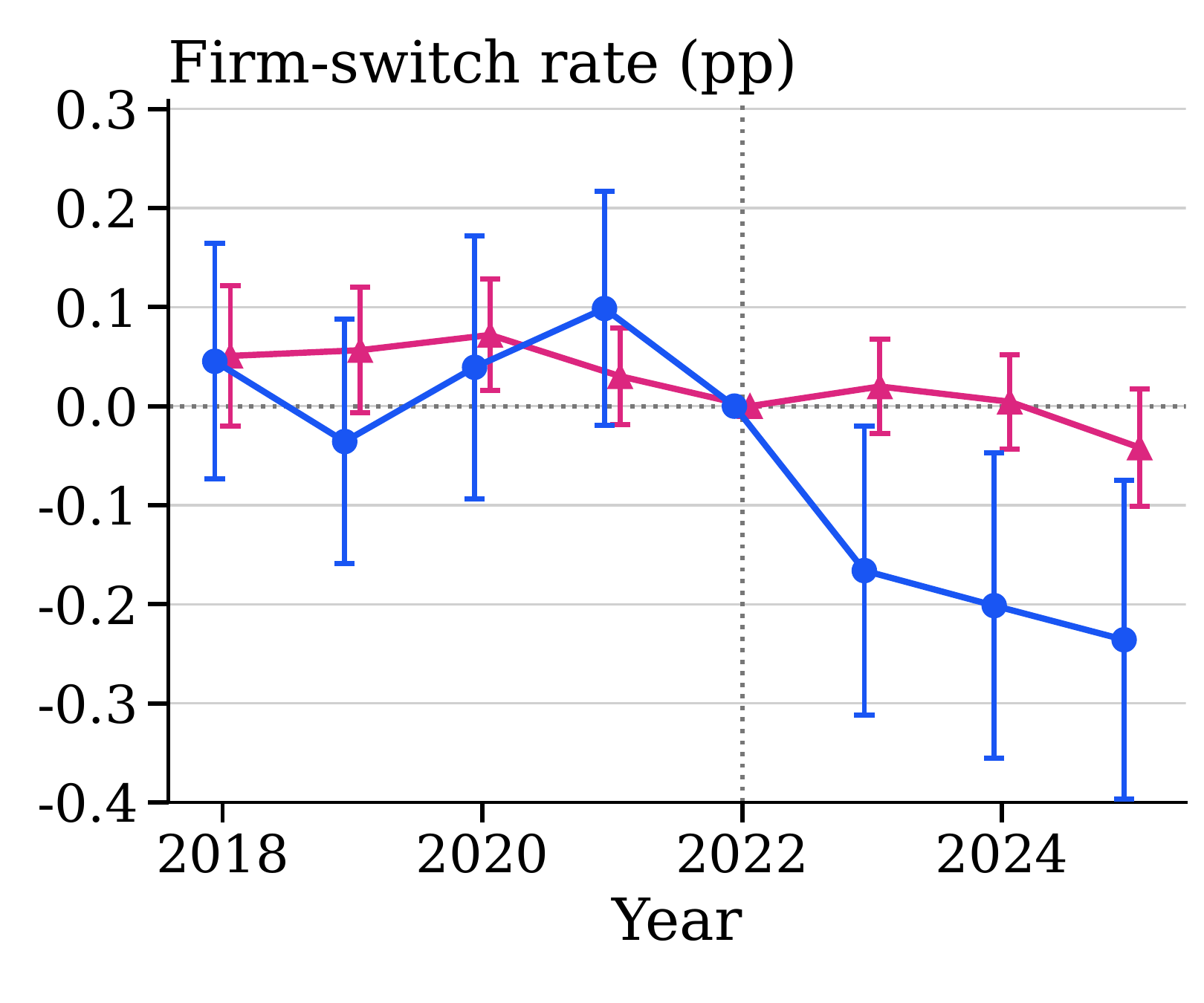}
  \caption{Firm-switching rate by destination occupation}
  \label{fig:signal-erosion-dynamism-switching}
\end{subfigure}

\label{fig:signal-erosion-dynamism}

\vspace{0.4em}
\begin{minipage}{0.98\textwidth}
\footnotesize
\textit{Notes:} The figure plots 2018--2025 continuous-exposure event-study coefficients, with 2022 omitted. Each coefficient is the effect of a one-standard-deviation increase in negative standardized legibility. Legibility is measured once for each detailed eight-digit O*NET occupation after pooling workers across experience and seniority levels. Entry-level workers have fewer than three years since their first observed job start; experienced workers have at least three years. Panel (a) estimates OLS in log hires and reports percentage changes using $100(\exp(\widehat\beta)-1)$. Panel (b) estimates the U.S. destination-occupation firm-switching rate by OLS and reports percentage-point effects. A switch is defined as when a worker's next position is at a different firm and begins after the previous position ends, but no more than 365 days later. The unti of analysis is O*NET $\times$ NAICS2 $\times$ year. Regressions are estimated separately by experience group, include detailed-O*NET $\times$ NAICS2 and NAICS2 $\times$ year fixed effects, and equally weight cells. We retain cells observed in all years 2018--2025. Standard errors clustered at the detailed O*NET level. Error bars are 95\% confidence intervals.
\end{minipage}
\end{figure}

The results survive accounting jointly for occupation-level AI exposure from \citet{massenkoffmccrory2026labor} and remote-work exposure from \citet{dingel2020many}, each interacted with year. Appendix Figure \ref{fig:signal-erosion-dynamism-exposure-controls} shows that the entry-level hiring and job-switching paths are nearly identical, with slight increases in precision, after adding these controls. 

\paragraph{Robustness.} We show robustness to several potential concerns. 

First, the results are robust to alternative definitions of entry-level, job-switching, and legibility. Appendix Figure \ref{fig:signal-erosion-dynamism-robustness} reports results from comparing workers with less than four years of experience to those with at least four years of experience; the estimated entry-level decline is slightly attenuated but follows the same post-2022 pattern. The same figure includes estimates using alternative legibility measures. Appendix Figure \ref{fig:signal-erosion-switch-definitions} shows that the job-switching decline is present under broader transition definitions, including any new job position, any new job position with a different start date, and any non-overlapping consecutive position.

Second, the results are also robust to alternative specifications. Appendix Figure \ref{fig:signal-erosion-dynamism-weighting} tests weighting cells by the number of pre-period hires in Revelio, as well as by the share of workers employed in each cell based on national Occupational Employment and Wage Statistics in May 2022. The figure also presents a specification that pools across industries, with both equal occupation weights and hire-based weights. The entry-level decline is present across these choices, although weighting by pre-period hires is noisy given the relative concentration in entry-level workers on LinkedIn in a few large occupations and industries. Additionally, Appendix Figure \ref{fig:signal-erosion-dynamism-leave-one-out} successively leaves out individual two-digit O*NET occupation groups and shows that the 2025 hiring result is not driven by any particular occupation family alone.

Third, we use Census Current Population Survey (CPS) data as an alternative to Revelio. This both allows us to test whether the Revelio data is representative and also to conduct placebo tests with previous hiring slowdowns. We conduct placebo tests around COVID-19 in 2020, the great recession in 2008, the dot-com recession in 2001, the 1990 recession, and the 1981 recession. We compute the hiring rate within each occupation as the number of workers who enter a new job in a given occupation divided by the total number of workers. Given the substantially smaller sample, we aggregate to two-digit occupations and omit industry fixed effects. Appendix Figure \ref{fig:cps-hiring-age} shows results. In the main event study (``ChatGPT'' panel A), the 2025 coefficient is remarkably close, at -\numCPSHiringExposureDecline{} compared to the Revelio estimate of -\numEntryHiringExposureDecline{}. The aggregate hiring estimates have a slight but statistically insignificant pre-trend in 2020 and 2021 due to an increase in U--E and N--E transitions. The E--E series does not exhibit the same pre-trend and shows a relative post-2022 decline among workers ages 22--25. There is no effect in the placebo event studies. 

\paragraph{} What share of the overall decline in entry-level hiring and job transitions can be explained by signal erosion? Because we do not have any occupations that we know face zero signal erosion, we have a missing intercept problem. Thus to estimate aggregate effects, we take as a benchmark the top 20\% of occupations by legibility, which were the least affected. This constitutes a lower bound if even the least exposed occupations experienced some signal erosion. We find that on average, hiring would have been about \numRevelioEntryHiringCounterfactualIncrease{} higher had there not been signal erosion. Appendix Figure \ref{fig:onet2-hiring-counterfactuals} presents counterfactuals for each individual 2-digit O*NET occupation family. 

In Table \ref{tab:qualification-distinctiveness-counterfactuals} Panel A, we index hiring in 2022 to 100 and show observed versus counterfactual hiring effects. In the first column, we see that workers with fewer than three years of experience would have experienced a \numRevelioEntryHiringDeclineExplained{} smaller decline. The experienced-worker hiring counterfactual is close to the observed value. In the third column, we compare the relative decline in hiring between new and experienced workers and find that the relative entry-level hiring decline would have been \numRevelioRelativeHiringDeclineExplainedExact{} smaller had there not been signal erosion.\footnote{The decline in observed levels for both new and experienced workers is much larger in the Revelio data than in CPS, likely due to reporting bias on LinkedIn; there is a secular downward trend in hiring in the Revelio data. This is an additional reason to focus on the relative decline rather than the absolute decline in hiring.}

\begin{table}[!htbp]
\centering
\caption{Occupation legibility and the Post-2022 Hiring and Job-Switching Slowdown}
\label{tab:qualification-distinctiveness-counterfactuals}
\begingroup
\renewcommand{\arraystretch}{1.12}
\noindent
\begin{tabular*}{\textwidth}{@{\extracolsep{\fill}}lccc}
\toprule
\multicolumn{4}{l}{\textit{Panel A: Revelio hiring (2022 = 100)}} \\
\midrule
 & \shortstack{\textless 3 years\\experience} & \shortstack{3+ years\\experience} & \shortstack{\textless 3 / 3+ years\\index ratio} \\
Observed 2025 level & 43.11 & 62.40 & 69.09 \\
Counterfactual 2025 level & 47.56 & 63.11 & 75.35 \\
Share of 2022--2025 decline avoided & 7.8\% & 1.9\% & 20.3\% \\
\bottomrule
\end{tabular*}

\vspace{1em}

\noindent
\begin{tabular*}{\textwidth}{@{\extracolsep{\fill}}lcccc}
\toprule
\multicolumn{5}{l}{\textit{Panel B: Revelio job-to-job switching rate (2022 = 100)}} \\
\midrule
 & \shortstack{\textless 3 years\\experience} & \shortstack{3+ years\\experience} & All & \shortstack{All, CPS\\adjusted} \\
Observed 2025 level & 82.76 & 68.94 & 67.35 & 71.25 \\
Counterfactual 2025 level & 91.21 & 68.94 & 68.35 & 72.59 \\
Share of decline avoided & 49.0\% & -- & 3.1\% & 4.7\% \\
\bottomrule
\end{tabular*}
\endgroup

\vspace{0.5em}
\begin{minipage}{0.98\linewidth}
\footnotesize
\textit{Notes:} Both panels use Revelio workers with fewer than three completed years of career experience versus workers with three or more years. Each column indexes its 2022 value to 100. In Panel A, the final column is 100 times the entry-level hiring index divided by the experienced hiring index; it measures the change in entry-level hiring relative to experienced hiring. The hiring counterfactual uses the 2025 coefficient from the event study in Equation \ref{impacts:eqn:event_study}. In Panel B, switching is the rate of strict destination job-to-job moves per active worker-half-year, and the counterfactual uses the preferred 2025 Figure~\ref{fig:signal-erosion-dynamism} entry-level switching coefficient. In both panels, occupations below the 80th legibility percentile receive the mean legibility of occupations in the top quantile. Experienced outcomes in Panel B do not have a counterfactual given the null job-to-job switching post-period estimates. The ``All'' switching column uses Revelio's annual experience-group shares. ``All, CPS adjusted'' applies CPS population shares for ages 22--25 and ages 26 and older in each year to the Revelio group-specific switching rates and counterfactual; it does not use CPS switching outcomes or effect estimates. In every column, the share of the decline avoided is $(Y^{cf}_{2025}-Y_{2025})/(100-Y_{2025})$; dashes indicate a group held fixed by construction.
\end{minipage}
\end{table}

In Table \ref{tab:qualification-distinctiveness-counterfactuals} Panel B, we index job-to-job switching rates in 2022 to 100 and show observed versus counterfactual effects on job transitions. As shown in the first column, the switching rate for workers with fewer than three years of experience declined by \numRevelioEntrySwitchingDecline{} in the Revelio data, and signal erosion accounts for \numRevelioEntrySwitchingDeclineExplainedExact{} of this decline. In the third and fourth columns, we show how much of the total decline in the switching rate this accounts for. Workers with fewer than three years of experience account for \numRevelioEntryWorkerShareTwentyTwentyFive{} of Revelio active worker-half-years in 2025, and signal erosion accounts for \numRevelioAllSwitchingDeclineExplained{} of the total decline in the switching rate. Applying the CPS population share for workers ages 22--25, \numCPSYoungWorkerShareTwentyTwentyFive{} in 2025, raises the share of the total decline accounted for to \numRevelioAllSwitchingCPSAdjustedDeclineExplained{}. Therefore, although the effect of signal erosion on job-to-job transitions among entry-level workers is stark, because they are a small fraction of the total labor market, the total impact is relatively small.

In summary, our results provide a new explanation for the recent slowdown in entry-level hiring and loss of dynamism in the US labor market that is robust to accounting for AI automation exposure and remote work exposure.

\section{Discussion} \label{sec:conclusion}
New technologies have repeatedly transformed labor markets. This paper provides labor-market wide evidence on the impacts of two important technologies: assessment tools, which have provided new signals for screening, and generative AI, which has eroded the signal available in job applications. We find that automated assessments enabled an ``expansive'' era of hiring in which hiring efficiency improved and firms hired workers from more varied backgrounds. In contrast, generative AI has led to a contraction in hiring, as firms spend more to defend against signal erosion by reverting to traditional credentials and hiring channels, and by increasing screening intensity. These changes have led to a decline in entry-level hiring and reduced dynamism in the labor market, harming both firms and workers. 

Our model of hiring as a game between workers and firms rationalizes why we see opposite effects from applicant usage of generative AI and firm adoption of automated assessments. Applicants' use of generative AI undermines firms' abilities to extract signal from applications. As a result, firms must rely on alternative signals and increase screening intensity, which is costly to both sides. In contrast, firm adoption of automated assessments improves the information environment. These contrasting effects illustrate how, in strategic settings, the welfare impact of a technology depends on whether individual adoption complements or undermines the objectives of others. When individual adoption imposes a negative externality on others that can only be undone through costly investment, it results in an adversarial equilibrium that worsens overall welfare.

\ifdefined\findingsinconclusion
Our findings have implications for workers, firms, and industries. For workers, our results suggest that entry-level workers will benefit from targeting careers in occupations that are more “legible” to firms and spending greater effort seeking out referrals. For firms, the greater difficulty of hiring externally makes fostering internal labor markets more relevant. Lower churn rates also may increase the value of training existing hires. For industries, our results suggest that there is a need to develop new “hard signals”, like infrastructure for certifying applicant ability and skills that is portable across employers. Industry-level coordination would reduce firms' individual screening costs and help workers advance their careers. Relatedly, technology platforms may consider developing their own certifications.\footnote{For example, the \href{https://www.velocitynetwork.foundation/}{Velocity Network Foundation}, a consortium of global HR and tech leaders like Korn Ferry, Oracle, and Randstad, has begun deploying verifiable digital credentials using a blockchain network. Or, consider Salesforce, which has developed \href{https://trailhead.salesforce.com/}{Trailhead}, a learning and certification program that allows workers to signal proficiency with its software.} Finally, our findings suggest a path toward improving AI's impacts on hiring. Specifically, firms can develop new ways to enhance signal with AI such as through doing extensive background research on candidates or conducting more adaptive one-way interviews.

\fi

This work is subject to some qualifications and raises avenues for future research. First, we focus on signal erosion in LinkedIn text. While we believe this is a good proxy for job application text, effects may differ across other job application components, especially as firms defensively adapt requirements in job applications. Second, while we are able to document a substantial portion of worker and firm costs through interview components, we miss other key factors, like initial application costs, time spent networking for referrals, time spent conducting reference checks, and so forth. We hope that future work will be able to construct more comprehensive measures of the intensive margin of hiring costs. Finally, we recognize that technology will continue to change. Firms may develop new and better AI-based hiring practices that allow them to extract more signal at lower cost. At the same time, applicants will also continue to adopt newer and better AI models. We do not take a strong stance on what the longer-run equilibrium will look like. But, it appears likely it will involve continued investment in technology on both sides of the labor market.

\printbibliography
\clearpage
\appendix
\addtocontents{toc}{\protect\setcounter{tocdepth}{2}}
\begin{center}
    {\Large\bfseries Appendix}
\end{center}
\label{sec:appendix}
\tableofcontents
\clearpage
\setcounter{figure}{0}
\setcounter{table}{0}
\setcounter{equation}{0}
\renewcommand{\thefigure}{\thesection\arabic{figure}}
\renewcommand{\thetable}{\thesection\arabic{table}}
\renewcommand{\theequation}{\thesection\arabic{equation}}

\section{Proofs for main text results}\label{sec:model-appendix}
\newtheorem{modelresult}{Result}
\renewcommand{\themodelresult}{A\arabic{modelresult}}
\newtheorem{modellemma}[modelresult]{Lemma}
\newtheorem{modelproposition}[modelresult]{Proposition}
\renewcommand{\themodellemma}{\themodelresult}
\renewcommand{\themodelproposition}{\themodelresult}
\newtheorem{modelsubcorollary}{Corollary}[modelresult]
\renewcommand{\themodelsubcorollary}{\themodelresult.\arabic{modelsubcorollary}}

\textbf{\textit{Proof of Lemma \ref{model:lemma:screen_rule}.}}\label{model:app:proof_screen_rule}\par
We prove the parts by backward induction. 

\begin{itemize}
    \item[i.] \textbf{Hiring rule.} After observing a final posterior $p$, hiring yields payoff $p-\kappa(1-p)$, which is nonnegative if and only if $p\geq\bar p$.
    \item[ii.] \textbf{Depth.} Substituting into Equation \ref{model:eqn:pi_value} the type-specific probabilities from Equation \ref{model:eqn:deep_signal} and taking the first derivative of profit with respect to depth gives

$\pi_d(q,d)
= e^{-d}\left[
\kappa(1+\delta)(1-q)e^{-\delta d}
-q-\tau e^d
\right].$
Define
$$F(q,d)
=\kappa(1+\delta)(1-q)e^{-\delta d}
-q-\tau e^d.$$

Since $e^{-d}>0$, the sign of $\pi_d$ equals the sign of $F$. Moreover,
$F_d
=-\kappa\delta(1+\delta)(1-q)e^{-\delta d}
-\tau e^d<0$,
so $F$ is strictly decreasing in $d$, with
$F(q,d)\to-\infty$ as $d\to\infty$.
Thus, if $F(q,0)>0$, there is a unique interior
solution to $F(q,d)=0$, which uniquely maximizes
profit. Otherwise, profit is maximized at $d=0$.

$F(q,0)=\kappa(1+\delta)(1-q)-q-\tau$
is strictly decreasing in $q$. Let $\hat q=\frac{\kappa(1+\delta)-\tau}
{1+\kappa(1+\delta)}$. When $q<\hat q$, positive depth is optimal, while if $\hat q\leq 0$, optimal depth is zero for all $q$.

Since $F_d<0$,
the implicit function theorem gives
\[
\frac{\partial d^*(q)}{\partial q}
=-\frac{F_q}{F_d}<0,
\]
where $F_q=-\kappa(1+\delta)e^{-\delta d}-1<0$.
Thus, optimal depth is strictly decreasing
wherever it is positive.

Moreover, as $q$ approaches $\hat q$ from
below, $d^*(q)$ approaches zero: at
$q=\hat q$, $F(\hat q,0)=0$, and since
$F_d<0$, no positive depth can satisfy
$F(\hat q,d)=0$. By continuity of $F$,
the positive solutions must therefore
converge to zero. Hence $d^*(q)$ is
continuous and weakly decreasing on $(0,1)$,
and strictly decreasing wherever positive.

\item[iii.] \textbf{Advancement.} Let
$G(q)\equiv\max_{d\geq0}\pi(q,d).$

For every $d$, $\pi(q,d)$ is strictly increasing
in $q$, since
$\pi_q(q,d)=h(d)+\kappa l(d)>0.$
It follows that $G(q)$ is strictly increasing.
Moreover, since
$|\pi(q',d)-\pi(q,d)|
\leq(1+\kappa)|q'-q|$
uniformly in $d$, $G$ is continuous.

Since $G(0)<0$ and
$G(\bar p)\geq\pi(\bar p,0)=0$,
there exists a unique threshold
$q^S\in(0,\bar p]$ satisfying $G(q^S)=0$.
The firm therefore advances the finalist if
and only if $q>q^S$, screening at depth
$d^*(q)$ (possibly zero). Otherwise, it
does not advance. Furthermore, $\Pi(q)$
is continuous and weakly increasing, and strictly
increasing wherever positive.

Finally, $\pi(q,d)$ is weakly decreasing in
$\kappa$ and $\tau$, and weakly increasing in
$\delta$, at every $(q,d)$. These properties
are preserved when maximizing over $d$.
Consequently, $q^S$ weakly increases in
$\kappa$ and $\tau$, and weakly decreases
in $\delta$.
    \item[iv.] \textbf{Finalist selection.} By (iii), the value of selecting applicant $i$ as the finalist is $\Pi(q_i)$. Since $\Pi$ is weakly increasing, selecting the applicant with the highest initial posterior is optimal,so $i^*(\mathbf q)$ is that applicant and $V(\theta)=\mathbb E[\Pi(q_{(1)}(\theta))]$. \qed
\end{itemize}

\addvspace{\baselineskip} \noindent
\textbf{\textit{Proof of Proposition \ref{model:prop:equilibrium}.}}\label{model:app:equilibrium_existence}\par

Fix a technology environment $T$, and hence soft-signal informativeness  $\theta$. We construct the equilibrium backward and show that each component is uniquely determined.

\begin{enumerate}
    \item[i.] \textbf{Beliefs.} Given $(q_i^0,S_i^0)$, the initial posterior $q_i$ is determined by Bayes' rule, following Equation \ref{model:eqn:initial_update}. Given $S_i^d$ and $d$, the final posterior is also determined by Bayes' rule. When the signal is positive, $p_i^+$ is given by Equation \ref{model:eqn:deep_update}.
    \item[ii.] \textbf{Hiring.} From the hiring rule in Lemma \ref{model:lemma:screen_rule}.i, hiring if and only if the final posterior exceed the cutoff $\bar p$ is optimal.
    \item[iii.] \textbf{Deep screening policy.} Fix realized initial posteriors $\mathbf q$. Selecting applicant $i$ as the finalist and screening at depth $d$, followed by the optimal hiring rule, yields at most $1-\tau d$. This payoff is continuous in $d$ and negative for $d>1/\tau$, so a maximum over $d\geq0$ exists. By Lemma \ref{model:lemma:screen_rule}.iii and its proof, the maximal value from selecting applicant $i$ is $\Pi(q_i)$, and the maximum over applicants is $\Pi(q_{(1)})$.
 
For uniqueness, consider two cases. If $\Pi(q_{(1)})>0$, any applicant with $q_i<q_{(1)}$ yields strictly less, because $\Pi$ is strictly increasing wherever positive (by the proof of Lemma \ref{model:lemma:screen_rule}.iii). Moreover, the unique optimal depth is $d^*(q_{(1)})$
(by Lemma \ref{model:lemma:screen_rule}.ii). If $\Pi(q_{(1)})=0$, not advancing the finalist attains the maximum. Ties among applicants with the highest posterior occur with probability zero, because normal priors make posteriors continuously distributed, and are broken by index. So the finalist and depth are unique and attain the maximum in Equation \ref{model:eqn:vacancy_value}.

    \item[iv.] \textbf{Vacancy creation.} The vacancy value $V(\theta)=\mathbb E[\Pi(q_{(1)}(\theta))]$ is a well-defined number in $[0,1]$, because $0\leq\Pi(q)\leq q\leq1$. The cutoff rule $f\leq V(\theta)$ is therefore uniquely determined.
 
\end{enumerate}
 
Combining these steps, an equilibrium exists and is unique. \qed
 
\addvspace{\baselineskip} \noindent
\textbf{\textit{Proof of Proposition \ref{model:prop:R2}.}}\label{model:app:proof_prop_incremental_R2}\par

Let $D_i\equiv\mathbf 1\{Y_i=H\}$, $q_i^0=\mathbb E[D_i\mid Z_i]$, and $q_i(\theta)=\mathbb E[D_i\mid Z_i,S_i^0;\theta]$. Then
\begin{align}\label{model:app:eqn:incremental_r2}
\Delta R^2(\theta)=\frac{\mathbb E[(q_i(\theta)-q_i^0)^2]}{\Var(D_i)}.
\end{align}

Because $\mathbb E[q_i(\theta)\mid Z_i]=q_i^0$, the law of total variance gives
\begin{align*}
\Var(q_i(\theta))=\Var(\mathbb{E}[q_i(\theta) | Z_i]) + \mathbb{E}[\Var(q_i(\theta)|Z_i)] = \Var(q_i^0)+\mathbb E[(q_i(\theta)-q_i^0)^2].
\end{align*}
By the population $R^2$ definition in Equation \ref{model:eqn:population_r2}, the hard-plus-soft and hard-only coefficients of determination are $\Var(q_i(\theta))/\Var(D_i)$ and $\Var(q_i^0)/\Var(D_i)$, respectively. Subtracting them and substituting our expression for $\Var(q_i(\theta))$ above gives Equation \ref{model:app:eqn:incremental_r2}.

A larger $\theta$ makes the binary initial experiment strictly more informative in the Blackwell sense. Because the baseline hard-information posterior lies in $(0,1)$ with positive probability, the posterior distribution is a strict mean-preserving spread conditional on the hard prior i.e. variances increase while the mean stays constant. Hence conditional posterior variance, and therefore incremental $R^2$, is strictly increasing in $\theta$, and vice versa. \qed

\addvspace{\baselineskip} \noindent
\textbf{\textit{Proof of Lemma \ref{model:lemma:finalist_response}.}}\label{model:app:finalists}\par
 
\paragraph{Overview.} The proof has three steps. Step 1 shows that, for a single applicant, a more informative soft signal raises the probability that the initial posterior exceeds any level at or above $q^S$, proving part (i) of the lemma. Step 2 shows that, among single applicants whose initial posterior exceeds $q^S$, a more informative signal shifts posteriors up. Step 3 combines the two steps to obtain part (ii) of the lemma.

\paragraph{Notation.} For informativeness $\vartheta\in(0,\theta]$, an applicant's initial posterior log-odds are $\logit q_i(\vartheta)=\logit q_i^0+\vartheta S_i^0$ (Equation \ref{model:eqn:initial_update}). Write $\bar G_\vartheta(x)\equiv\Pr(\logit q_i(\vartheta)>x)$ for the upper tail of one applicant's initial posterior log-odds and $g_\vartheta$ for its density; initial posteriors are independent across applicants. Write $\varphi$ for the density of prior log-odds $\logit q_i^0$, which are distributed $\mathcal N(m,\nu^2)$. By Equation \ref{model:eqn:rho_technology}, an applicant with prior $q_i^0$ receives a favorable soft signal with probability
\[
\Pr(S_i^0=1\mid q_i^0)=q_i^0\,\Lambda(\vartheta)+(1-q_i^0)\,\Lambda(-\vartheta),\qquad\text{so}\qquad\frac{\partial\Pr(S_i^0=1\mid q_i^0)}{\partial\vartheta}=\Lambda'(\vartheta)\,(2q_i^0-1).
\]
So $\logit q_i(\vartheta)>x$ if and only if either $S_i^0=1$ and $\logit q_i^0>x-\vartheta$, or $S_i^0=-1$ and $\logit q_i^0>x+\vartheta$.

\paragraph{Step 1: a more informative signal raises the probability of the initial posterior exceeding any level at or above $q^S$.} Erosion affects whether an applicant's initial posterior exceeds a given level through two channels. The \emph{posterior response effect} changes how much the firm updates in response to a given signal: holding each applicant's signal fixed, a less informative signal moves the posterior by less. The \emph{signal realization effect} changes the assignment of favorable and unfavorable signals across applicants. We show that, for levels at or above $q^S$, the condition $\logit q^S\geq m$ signs the posterior response effect and the condition $\logit q^S\geq\theta$ signs the signal realization effect (Assumption \ref{model:ass:selective}).

Fix $x\geq\logit q^S$. Then
\[
\bar G_\vartheta(x)=\mathbb E\Big[\Pr(S_i^0=1\mid q_i^0)\,\mathbf 1\{\logit q_i^0>x-\vartheta\}+\Pr(S_i^0=-1\mid q_i^0)\,\mathbf 1\{\logit q_i^0>x+\vartheta\}\Big].
\]
Differentiating with respect to $\vartheta$ gives $\partial\bar G_\vartheta(x)/\partial\vartheta=\Delta^{\mathrm{post}}_\vartheta(x)+\Delta^{\mathrm{sig}}_\vartheta(x)$, where
\begin{align*}
\Delta^{\mathrm{post}}_\vartheta(x)&\equiv\varphi(x-\vartheta)\Pr\big(S_i^0=1\mid\logit q_i^0=x-\vartheta\big)-\varphi(x+\vartheta)\Pr\big(S_i^0=-1\mid\logit q_i^0=x+\vartheta\big),\\
\Delta^{\mathrm{sig}}_\vartheta(x)&\equiv\Lambda'(\vartheta)\,\mathbb E\Big[(2q_i^0-1)\,\mathbf 1\{x-\vartheta<\logit q_i^0\leq x+\vartheta\}\Big].
\end{align*}
The term $\Delta^{\mathrm{post}}_\vartheta(x)$ is the posterior response channel. Holding signal realizations fixed, a more informative signal moves some applicants with positive signals above the threshold $x$ and some applicants with negative signals below it. The two terms capture these opposing effects. The term $\Delta^{\mathrm{sig}}_\vartheta(x)$ is the signal realization channel. The derivative of $\Pr(S_i^0=1\mid q_i^0)$ enters the two terms of $\bar G_\vartheta(x)$ with opposite signs, so only applicants with prior log-odds between $x-\vartheta$ and $x+\vartheta$ contribute: those whose posterior exceeds $x$ if and only if their signal is positive.

\textit{Signal realization channel.} Every applicant in the range of $\Delta^{\mathrm{sig}}_\vartheta(x)$ has $\logit q_i^0>x-\vartheta\geq\logit q^S-\theta\geq0$, so $q_i^0>\tfrac12$. Hence $\Delta^{\mathrm{sig}}_\vartheta(x)>0$. This uses $\logit q^S\geq\theta$.

\textit{Posterior response channel.} Direct calculation gives
\[
\frac{\varphi(x-\vartheta)}{\varphi(x+\vartheta)}=\exp\Big(\frac{2\vartheta(x-m)}{\nu^2}\Big)
\qquad\text{and}\qquad
\frac{\Pr(S_i^0=1\mid\logit q_i^0=x-\vartheta)}{\Pr(S_i^0=-1\mid\logit q_i^0=x+\vartheta)}=\frac{1+e^{x+\vartheta}}{e^\vartheta+e^x}.
\]
The first ratio is at least one because $x\geq\logit q^S\geq m$. The second is at least one because $x>0$: $(1+e^{x+\vartheta})-(e^\vartheta+e^x)=(e^x-1)(e^\vartheta-1)$. Hence $\Delta^{\mathrm{post}}_\vartheta(x)\geq0$. This uses $\logit q^S\geq m$, together with $\logit q^S>0$, which follows from $\logit q^S\geq\theta$.

So $\partial\bar G_\vartheta(x)/\partial\vartheta>0$ for every $\vartheta\in(0,\theta]$, and integrating from $\theta'$ to $\theta$ gives $\bar G_{\theta'}(x)<\bar G_\theta(x)$ for every $x\geq\logit q^S$.

\paragraph{Step 2: among applicants whose initial posterior exceeds $q^S$, a more informative signal shifts posteriors up.} Step 1 shows that more applicants exceed $q^S$ under the more informative signal; this step shows that those applicants have stronger posteriors.

\textit{Density.} By the description of $\logit q_i(\vartheta)$ in the notation paragraph,
\[
g_\vartheta(x)=\varphi(x-\vartheta)\Pr\big(S_i^0=1\mid\logit q_i^0=x-\vartheta\big)+\varphi(x+\vartheta)\Pr\big(S_i^0=-1\mid\logit q_i^0=x+\vartheta\big).
\]
Direct calculation gives $\Pr(S_i^0=1\mid\logit q_i^0=x-\vartheta)=(1+e^x)/[(1+e^{x-\vartheta})(1+e^\vartheta)]$ and $\Pr(S_i^0=-1\mid\logit q_i^0=x+\vartheta)=e^\vartheta(1+e^x)/[(1+e^{x+\vartheta})(1+e^\vartheta)]$. Using $1/(1+e^z)=e^{-z/2}/(2\cosh(z/2))$,
\[
g_\vartheta(x)=\frac{\cosh(x/2)}{\cosh(\vartheta/2)}\cdot\frac{\Psi(x,\vartheta)}{2},\qquad \Psi(x,\vartheta)\equiv\chi(x-\vartheta)+\chi(x+\vartheta),\qquad \chi(z)\equiv\frac{\varphi(z)}{\cosh(z/2)}.
\]
The factor $\cosh(x/2)$ is common to both environments. So it suffices to show $\partial^2\log\Psi/\partial x\,\partial\vartheta>0$ for $x\geq\logit q^S$ and $\vartheta\in(0,\theta]$.

Let $v\equiv\log\chi$, so $v'(z)=-(z-m)/\nu^2-\tfrac12\tanh(z/2)$ and $v''(z)=-1/\nu^2-\tfrac14\operatorname{sech}^2(z/2)<0$. Write $w_\mp\equiv\chi(x\mp\vartheta)/\Psi$, and $v'_\mp$, $v''_\mp$ for $v'$, $v''$ evaluated at $x\mp\vartheta$. Then $\partial_x\log\Psi=w_-v'_-+w_+v'_+$ and $\partial_\vartheta w_+=-\partial_\vartheta w_-=w_+w_-(v'_++v'_-)$, so
\[
\frac{\partial^2\log\Psi}{\partial x\,\partial\vartheta}=w_-\big(-v''_-\big)-w_+\big(-v''_+\big)+w_+w_-\,(v'_+-v'_-)(v'_++v'_-).
\]
For $x\geq\logit q^S$, which implies $x>0$ and $x\geq m$, each piece has the needed sign:
\begin{itemize}
    \item $w_-\geq w_+$. Since $x\geq m$, $\varphi(x-\vartheta)\geq\varphi(x+\vartheta)$. Since $x\geq0$, $\cosh((x-\vartheta)/2)\leq\cosh((x+\vartheta)/2)$.
    \item $-v''_->-v''_+>0$, because $|x-\vartheta|<x+\vartheta$ for $x>0$ and $\operatorname{sech}^2$ is strictly decreasing in distance from zero. Together with $w_-\geq w_+$, the first two terms sum to at least $w_+\big[(-v''_-)-(-v''_+)\big]>0$.
    \item $v'_+-v'_-\leq0$, by concavity of $v$.
    \item $v'_++v'_-=-2(x-m)/\nu^2-\tfrac12\big[\tanh((x+\vartheta)/2)+\tanh((x-\vartheta)/2)\big]\leq0$, since $x\geq m$ and $\tanh((x+\vartheta)/2)\geq|\tanh((x-\vartheta)/2)|$ for $x\geq0$. So the last term is nonnegative.
\end{itemize}
Hence $\partial_x\log[\Psi(x,\theta)/\Psi(x,\theta')]=\int_{\theta'}^{\theta}\partial^2_{x\vartheta}\log\Psi\,d\vartheta>0$, so $g_\theta(x)/g_{\theta'}(x)$ is strictly increasing on $[\logit q^S,\infty)$.

\textit{Ordering above $q^S$.} For $x\geq\logit q^S$, let $G^S_\vartheta(x)\equiv\Pr\big(\logit q_i(\vartheta)\leq x\mid \logit q_i(\vartheta)>\logit q^S\big)$ denote the distribution of an applicant's initial posterior log-odds conditional on exceeding $\logit q^S$. Its density on $(\logit q^S,\infty)$ is $g_\vartheta/\bar G_\vartheta(\logit q^S)$, so the likelihood ratio of these conditional distributions under $\theta$ and $\theta'$ is strictly increasing. A strictly increasing likelihood ratio implies strict first-order stochastic dominance, so $G^S_\theta(x)<G^S_{\theta'}(x)$ for every $x>\logit q^S$.

\paragraph{Step 3: with higher $\theta$, the top applicant's posterior is more likely to clear $q^S$ and, conditional on doing so, any higher threshold.} From Step 1, each applicant is more likely to clear $q^S$, so the probability that at least one applicant clears it also increases. Conditional on at least one applicant clearing $q^S$, two forces raise the posterior of the top applicant. First, the number of applicants clearing $q^S$ is stochastically higher. Second, by Step 2, each of these applicants has a stochastically higher posterior. Together, these forces make the top applicant more likely to clear any higher threshold.

Let $K_\vartheta$ be the number of applicants whose initial posterior exceeds $q^S$. Since applicants are independent, $K_\vartheta\sim\mathrm{Binomial}\big(N,\bar G_\vartheta(\logit q^S)\big)$, and $q_{(1)}(\vartheta)>q^S$ if and only if $K_\vartheta\geq1$. Conditional on $K_\vartheta=k\geq1$, the top applicant's initial posterior log-odds are the maximum of $k$ independent draws from $G^S_\vartheta$. So, for $x>\logit q^S$,
\[
\Pr\big(\logit q_{(1)}(\vartheta)>x\mid K_\vartheta\geq1\big)=\mathbb E\big[1-G^S_\vartheta(x)^{K_\vartheta}\mid K_\vartheta\geq1\big].
\]
By Step 1, $\bar G_\theta(\logit q^S)>\bar G_{\theta'}(\logit q^S)$. Binomial distributions with the same number of trials are ordered by likelihood ratio in the success probability, and conditioning on $K\geq1$ preserves this ordering. So $K_\theta$ conditional on $K_\theta\geq1$ first-order stochastically dominates $K_{\theta'}$ conditional on $K_{\theta'}\geq1$. By Step 2, $G^S_\theta(x)<G^S_{\theta'}(x)$. Since $1-h^k$ is increasing in $k$, and strictly decreasing in $h\in(0,1)$ for $k\geq1$,
\[
\mathbb E\big[1-G^S_\theta(x)^{K_\theta}\mid K_\theta\geq1\big]>\mathbb E\big[1-G^S_{\theta'}(x)^{K_\theta}\mid K_\theta\geq1\big]\geq\mathbb E\big[1-G^S_{\theta'}(x)^{K_{\theta'}}\mid K_{\theta'}\geq1\big].
\]

\paragraph{Conclusion.} Part (i): $\Pr(q_{(1)}(\vartheta)>q^S)=\Pr(K_\vartheta\geq1)=1-\big(1-\bar G_\vartheta(\logit q^S)\big)^N$, which is strictly increasing in $\bar G_\vartheta(\logit q^S)$, and $\bar G_\theta(\logit q^S)>\bar G_{\theta'}(\logit q^S)$ by Step 1. Part (ii): Step 3 with $x=\logit q$ gives the conditional probabilities in part (ii) for every $q>q^S$. Because posteriors are continuously distributed, strict and weak inequalities in these events are interchangeable. \qed

\addvspace{\baselineskip} \noindent
\textbf{\textit{Proof of Proposition \ref{model:prop:dmin}.}}\label{model:app:depth_proof}\par
 
By Lemma \ref{model:lemma:finalist_response}.ii, conditional on having an initial posterior higher than the advancement cutoff $q^S$,
the finalist's initial posterior under $\theta$
strictly first-order stochastically dominates
that under $\theta'$. By Lemma
\ref{model:lemma:screen_rule}.ii, optimal depth
$d^*(q)$ is continuous and weakly decreasing in $q$.
Therefore, the distribution
of optimal depth conditional on advancement under
$\theta'$ first-order stochastically dominates
that under $\theta$.

To establish strictness, consider any
$x\in(0,d^*(q^S))$. Since $d^*(q)$ is continuous
and monotonically decreasing in $q$,
there exists a unique $q_x>q^S$ such that
$d^*(q_x)=x$; furthermore, $d^*(q)\geq x$ if and only if $q\leq q_x$.
Thus, conditional on advancement,
\[
\Pr(d^*(q_{(1)}(\vartheta))\geq x
\mid q_{(1)}(\vartheta)>q^S)
=
1-\Pr(q_{(1)}(\vartheta)>q_x
\mid q_{(1)}(\vartheta)>q^S).
\]
By Lemma \ref{model:lemma:finalist_response}.ii, the
right-hand side is strictly larger under
$\theta'$ than under $\theta$. Thus dominance
is strict for every $x\in(0,d^*(q^S))$.
\qed

\addvspace{\baselineskip} \noindent
\textbf{\textit{Proof of Lemma \ref{model:lemma:fill_rate}.}}\label{model:app:fill_rate_proof}\par
By Lemma \ref{model:lemma:screen_rule}, the firm
advances its top applicant if and only if
$q_{(1)}(\theta)>q^S$. An advanced applicant
with initial posterior $q$ is hired with
probability
\[
r^*(q)=qh(d^*(q))+(1-q)l(d^*(q)).
\]
Thus, the probability of hiring is
\[
P(\theta)
=\underbrace{\Pr(q_{(1)}(\theta)>q^S)}_{
\text{Probability of advancement}}
\cdot
\underbrace{
\mathbb E[r^*(q_{(1)}(\theta))
\mid q_{(1)}(\theta)>q^S]}_{
\text{Hiring probability conditional on advancement}}.
\]
We show that both factors increase with
$\theta$.

First, the probability of advancement
is strictly increasing in $\theta$. This follows directly from Lemma
\ref{model:lemma:finalist_response}.i, which establishes
that a more informative signal strictly raises
the probability that the top applicant's
posterior exceeds $q^S$.

Second, the hiring probability
conditional on advancement is weakly increasing
in $\theta$. By Lemma \ref{model:lemma:finalist_response}.ii,
conditional on advancement, the finalist's
posterior
under $\theta$ is first-order stochastically dominates that under $\theta'<\theta$.
To show that this raises the expected hiring
probability, it suffices to show that
$r^*(q)$ is weakly increasing in $q$.

For any fixed depth $d$, the hiring
probability $r(q,d)=qh(d)+(1-q)l(d)$ is
weakly increasing in $q$, since $h(d)\geq l(d)$.
It is also weakly decreasing in $d$, since both
$h$ and $l$ are decreasing. Moreover,
Lemma \ref{model:lemma:screen_rule}.ii
shows that $d^*(q)$ is weakly decreasing
in $q$. Thus, higher-posterior applicants
are more likely to be hired for two reasons:
they are more likely to be high types \textit{and}
they receive less intense screening.
As a result, $r^*(q)=r(q,d^*(q))$ is
weakly increasing in $q$. If we combine this monotonicity with the
conditional stochastic dominance result
in Lemma \ref{model:lemma:finalist_response}.ii,
we see that the expected hiring probability conditional
on becoming a finalist is weakly increasing in $\theta$.

Thus, the first factor of $P(\theta)$
is strictly increasing in $\theta$, while
the second is weakly increasing and strictly
positive. It follows that
$P(\theta)>P(\theta')$ whenever
$\theta>\theta'$.
\qed

\section{Model extension: Endogenous applicants}\label{sec:model-endog-applicants}
\newtheorem{appproposition}{Proposition}
\renewcommand{\theappproposition}{B\arabic{appproposition}}

In this section, we allow for applicants to endogenously apply to vacancies posted by the firm. We allow technology to affect applications in two ways. First, it reduces application costs for everyone, inducing more applications and adverse selection. Second, it changes signal informativeness, which can also lead to selection. 

There are three key results. First, more applicants, without any changes in selection, are beneficial to the firm and lead to outcomes identical to signal enhancement (Proposition \ref{model:app:applications:prop:more}). Second, cheaper applications draw in disproportionately many low types, resulting in adverse selection. The firm effectively learns less from the act of applying, and so it has the same effects as signal erosion (Proposition \ref{model:app:applications:prop:cost}). Third, signal erosion can also induce adverse selection if it dissuades high types from applying more than low types (Proposition \ref{model:app:applications:prop:erosion}).

\subsection{Setup}\label{model:app:applications:setup}

For any set of applicants, the firm follows the hiring policy from Lemma \ref{model:lemma:screen_rule}. 

\paragraph{Applicants.} Each vacancy has $M$ potential applicants. A share $\Pr(Y_i = H)$ are type $H$ and the remainder are type $L$. As before, each applicant has a hard-information prior $q_i^0=\Pr(Y_i=H\mid Z_i)$, with $\logit q_i^0\sim\mathcal N(m,\nu^2)$ in the population. 

Applying costs $c+k_i$: $c$ is the cost of preparing an application, and $k_i$ is an individual cost drawn independently from a continuous, strictly increasing, log-concave distribution $F$. A potential applicant knows their type but not how their file will be read, gains $B$ if hired, and has rational expectations about $\omega_y$, the probability that a type-$y$ applicant is hired. 

Therefore, applicants apply if and only if $B\omega_y-c\geq k_i$.\footnote{Equivalently, $(c+k_i)/\omega_y\leq B$. Since $\omega_H>\omega_L$, applying costs more per unit of hiring probability for low types a la \citet{spence1973job}. The individual cost $k_i$ makes applying only partially revealing.} So type $y$ applies with probability $A_y\equiv F(B\omega_y-c)$, a potential applicant applies with probability $a\equiv\Pr(Y_i = H)A_H+\Pr(Y_i = L)A_L$, and the number of applicants is $N\sim\mathrm{Binomial}(M,a)$.

\paragraph{Learning from application.} Observing that a worker applied raises the log-odds that they are of type $H$ by $\lambda\equiv\log(A_H/A_L)$. By Bayes' rule, an applicant's initial posterior is
\begin{align}\label{model:app:applications:eqn:posterior}
\logit q_i=\logit q_i^0+\lambda+\theta S_i^0,
\end{align}
and the share of type-$H$ applicants is $\Lambda(\logit\Pr(Y_i = H)+\lambda)$.

\paragraph{Application equilibrium.} Application rates depend on workers' chances of being hired. Let $\bar G(x)\equiv\Pr(\logit q_i>x)$. An applicant with $\logit q_i=x$ is the top applicant and is advanced with probability $s(x)\equiv\mathbf 1\{x>\logit q^S\}(1-a\bar G(x))^{M-1}$, and then passes the interview with probability $h(d^*(\Lambda(x)))$ if of type $H$ and $l(d^*(\Lambda(x)))$ if of type $L$. So
\begin{align}\label{model:app:applications:eqn:omega}
\omega_H=\mathbb E\big[s(x)\,h(d^*(\Lambda(x)))\mid H\big],\qquad\omega_L=\mathbb E\big[s(x)\,l(d^*(\Lambda(x)))\mid L\big],
\end{align}
where $x=\logit q_i$.

\begin{definition}[Application equilibrium]\label{model:app:applications:def:eqm}
Workers apply optimally given their hiring chances: $A_y = F(B \omega_y - c)$ for each type, with $\omega_H$ and $\omega_L$ given by Equation \ref{model:app:applications:eqn:omega}.
\end{definition}

\subsection{Cost-induced adverse selection}\label{model:app:applications:cost}

This subsection changes $c$, holding the informativeness $\theta$ of the soft signal fixed.

\begin{appproposition}[More applicants help the firm]\label{model:app:applications:prop:more}
Suppose applicants do not know their type. Then a fall in $c$ raises the number of applicants without changing their composition. The probability that the top applicant is advanced, the vacancy value, the fill rate, and aggregate hiring rise, and depth falls.
\end{appproposition}

\begin{proof}
Both types apply with the same probability $A$, so $\lambda=0$. Each applicant's hiring chance $\omega$ falls in $A$, because more competitors make each applicant less likely to be the best. So $A=F(B\omega(A)-c)$ has a unique solution, which rises when $c$ falls. The top applicant's posterior satisfies $\Pr(\logit q_{(1)}\leq x)=(1-A\bar G(x))^M$, which falls in $A$, so $q_{(1)}$ is stochastically higher. Advancing, the vacancy value, and the fill rate are expectations of the nondecreasing functions $\mathbf 1\{q>q^S\}$, $\Pi(q)$, and $r^*(q)\mathbf 1\{q>q^S\}$ of $q_{(1)}$, so they rise, and so does hiring. For depth, the number of applicants above the bar, $\mathrm{Binomial}(M,A\bar G(\logit q^S))$, is larger in the likelihood-ratio order, while the distribution of an applicant's posterior given that it clears the bar is unchanged. By Step 3 of the proof of Lemma \ref{model:lemma:finalist_response} in Appendix \ref{sec:model-appendix}, the top applicant's posterior given advancement is stochastically higher, and depth falls by the proof of Proposition \ref{model:prop:dmin} in Appendix \ref{sec:model-appendix}.
\end{proof}

One important caveat: we have assumed there is no cost to the firm of conducting initial screening on applicants. We think this is plausible, given that many firms use automated filtering tools like HiredScore at this stage. If there were a per-applicant cost of initial screening, this would introduce an additional channel through which applicant usage of AI increases hiring costs and potentially reduces hiring.

When applicants know their type, a fall in $c$ results in adverse selection, which worsens hiring in the same way as signal erosion. The intuition is that the act of applying becomes less of a signal that an applicant is a high type. We state this formally below. 

\begin{appproposition}[Adverse selection acts like signal erosion]\label{model:app:applications:prop:cost}
Suppose applicants know their type.
\begin{itemize}
    \item[i.] The direct effect of a fall in cost $c$ is adverse selection, weakly lower $\lambda$.
    \item[ii.] Holding the number of applicants fixed, a fall in $\lambda$ lowers the probability that the top applicant is advanced, the vacancy value, the fill rate, and aggregate hiring.
    \item[iii.] Let $g_L$ be the density among low types of $\logit q_i^0+\theta S_i^0$. Holding the number of applicants fixed, if $g_L$ is log-concave, which holds whenever $\theta(1+\nu^2/4)\leq\nu$, a fall in $\lambda$ raises depth among advanced finalists in the sense of Proposition \ref{model:prop:dmin}.
\end{itemize}
\end{appproposition}

In (i) we consider only the direct effect. In equilibrium, adverse selection also changes hiring chances, which in turn changes who applies; this feedback can either amplify or dampen the direct effect. 

The condition in part (iii) requires the soft signal to explain relatively little of the variation in type relative to the dispersion in hard information. Otherwise the firm can separate applicants by whether their soft signal is positive or negative, and only screen the more promising one, which reverses some of the effects. 

\begin{proof}
\textit{(i)} First, $\omega_H>\omega_L$. An applicant with $\logit q_i=x$ is of type $H$ with probability $\Lambda(x)$, so posteriors are higher in the likelihood-ratio order among high types, and $s(x)$ and the pass probabilities are nondecreasing in $x$, with $h\geq l$. Hence $\omega_H\geq\mathbb E[s\,l(d^*)\mid H]>\mathbb E[s\,l(d^*)\mid L]=\omega_L$. Write $z_y\equiv B\omega_y-c$, so $z_L<z_H$, and $R_y\equiv F'(z_y)/F(z_y)$. Differentiating $\lambda=\log F(z_H)-\log F(z_L)$,
\begin{align}\label{model:app:applications:eqn:dlambda}
d\lambda=(R_L-R_H)\,dc+B\,(R_H\,d\omega_H-R_L\,d\omega_L).
\end{align}
With hiring chances fixed, $d\lambda/dc=R_L-R_H\geq0$, since $F'/F$ is nonincreasing when $F$ is log-concave.

\textit{(ii)} Let $z_i\equiv\logit q_i^0+\lambda$. Among applicants, $z_i$ mixes the type-$H$ and type-$L$ population distributions of $\logit q_i^0$, shifted by $\lambda$, with weight $\Lambda(\logit\Pr(H)+\lambda)$ on type $H$. When $\lambda$ falls, both components shift down and weight moves to the stochastically lower type-$L$ component, so $z_i$ falls stochastically. The probability of a favorable soft signal, $\Lambda(z_i)\Lambda(\theta)+\Lambda(-z_i)\Lambda(-\theta)$, increases in $z_i$, so $\bar G(x)=\mathbb E[\psi_x(z_i)]$ with $\psi_x$ nondecreasing,\footnote{$\psi_x(z)$ is $0$ for $z\leq x-\theta$, the probability of a favorable signal for $z\in(x-\theta,x+\theta]$, and $1$ for $z>x+\theta$.} and $\bar G(x)$ falls. So $\Pr(\logit q_{(1)}\leq x)=(1-a\bar G(x))^M$ rises, and the outcomes fall as in Proposition \ref{model:app:applications:prop:more}.

\textit{(iii)} Let $g_H$ be the analogue of $g_L$ for high types. Because beliefs are correct, $g_H(u)/g_L(u)=e^u\Pr(L)/\Pr(H)$, and the share of type-$H$ applicants, $b$, satisfies $b/(1-b)=e^\lambda\Pr(H)/\Pr(L)$. The density of $\logit q_i$ among applicants is therefore
\[
g(x)=b\,g_H(x-\lambda)+(1-b)\,g_L(x-\lambda)=(1-b)\,(1+e^x)\,g_L(x-\lambda).
\]
So $\lambda$ shifts $g_L$, and the factor $1+e^x$ does not depend on $\lambda$. For $\lambda'<\lambda$, the ratio $g(x;\lambda)/g(x;\lambda')$ is proportional to $g_L(x-\lambda)/g_L(x-\lambda')$, which is nondecreasing in $x$ when $g_L$ is log-concave. So, given that it clears the bar, an applicant's posterior is lower in the likelihood-ratio order under $\lambda'$. By part (ii), fewer applicants clear the bar under $\lambda'$, and the number who do is smaller in the likelihood-ratio order. By Step 3 of the proof of Lemma \ref{model:lemma:finalist_response} in Appendix \ref{sec:model-appendix}, the top applicant's posterior given advancement is stochastically lower, and depth rises by the proof of Proposition \ref{model:prop:dmin} in Appendix \ref{sec:model-appendix}.

For the sufficient condition, $g_L(u)=\Lambda(-\theta)f_L(u-\theta)+\Lambda(\theta)f_L(u+\theta)$, where $f_L$ is the population density of $\logit q_i^0$ among low types. It is proportional to the normal density times $\Lambda(-u)$, so $-(\log f_L)''\in[1/\nu^2,1/\nu^2+1/4]$. For a mixture of two densities, $(\log g_L)''$ equals the weighted average of the components' $(\log f_L)''$ plus the variance of their slopes, which is at most $\frac14(2\theta(1/\nu^2+1/4))^2$. So $(\log g_L)''\leq-1/\nu^2+\theta^2(1/\nu^2+1/4)^2\leq0$ whenever $\theta(1+\nu^2/4)\leq\nu$.
\end{proof}

\subsection{Signal erosion-induced adverse selection}\label{model:app:applications:erosion}

Here, we allow applicants to adjust their application behavior in response to signal erosion $\theta$, holding the cost of applying $c$ fixed. Let $\varepsilon_y\equiv\partial\log A_y/\partial\log\omega_y=B\omega_yF'(B\omega_y-c)/F(B\omega_y-c)$ denote the elasticity of type $y$'s application rate with respect to the change they will be hired. If firms did not adjust hiring in response to $\theta$, low types would be more likely to be hired, generating adverse selection. However, if in response to signal erosion the firm discounts favorable soft signals and screens finalists more deeply, the firm may screen out more low types and reduce adverse selection. We formalize this intuition in Proposition  \ref{model:app:applications:prop:erosion}. 
 
\begin{appproposition}[Signal erosion and adverse selection]\label{model:app:applications:prop:erosion}
Hold the cost of applying $c$ fixed, and let $\theta'<\theta$.
\begin{itemize}
    \item[i.] \textbf{Naive applicants.} If applicants expect firms to act as if signal is unaffected, then $\lambda$ is lower under $\theta'$ than under $\theta$.
    \item[ii.] \textbf{Rational applicants.} If applicants are rational, $\lambda$ can be lower or higher under $\theta'$ than under $\theta$.
    \item[iii.] If $\lambda$ is lower (higher) under $\theta'$ than under $\theta$, then, holding the number of applicants fixed, the probability that the top applicant is advanced, the vacancy value, the fill rate, and aggregate hiring are lower (higher) than when the applicant pool is held fixed, and, if $\theta(1+\nu^2/4)\leq\nu$, depth is higher (lower).
\end{itemize}
\end{appproposition}
 
\begin{proof}
\textit{(i)} Let $w_s(y)$ be the hiring chance, in the original environment, of a type-$y$ applicant with soft signal $s$; $w_{+}(y)>w_{-}(y)$. A naive applicant's perceived hiring chance is $\Lambda(\theta)w_{+}(H)+\Lambda(-\theta)w_{-}(H)$ if of type $H$ and $\Lambda(-\theta)w_{+}(L)+\Lambda(\theta)w_{-}(L)$ if of type $L$. Lowering $\theta$ lowers the first and raises the second, so $A_H$ falls, $A_L$ rises, and $\lambda$ falls.
 
\textit{(ii)} Two examples show that either sign is possible. \emph{$\lambda$ falls:} if interviews perfectly reveal type, low types are never hired, so their decision to apply does not depend on $\theta$, while a high type is hired exactly when they are the top applicant. By Blackwell's theorem, erosion lowers the probability that the top applicant is a high type, so fewer high types apply. \emph{$\lambda$ rises:} if high types always apply, each vacancy has one potential applicant, interviews are uninformative, and the bar is high, a low type is hired only if a favorable signal lifts them above the bar. Erosion makes that boost smaller, and with a high bar this outweighs the higher chance of a favorable signal, so fewer low types apply.
 
\textit{(iii)} The outcome with the pool held fixed is the outcome at $(\theta',\lambda)$; compare it with $(\theta',\lambda')$ using Proposition \ref{model:app:applications:prop:cost}(ii) and (iii) at $\theta'$, or their reverse.
\end{proof}
 
\paragraph{Combining the forces.} Technologies like generative AI may both lower the cost of applying and decrease the informativeness of soft signals, and the propositions above consider these changes one at a time. They can be combined because every firm outcome depends on the applicant pool only through the top applicant's posterior, whose distribution is $\Pr(\logit q_{(1)}\leq x)=(1-a\bar G(x))^M$. A larger pool raises $a$, the number of draws, which makes the top applicant stronger (Proposition \ref{model:app:applications:prop:more}), though this has diminishing returns in the size of the pool. Adverse selection and signal erosion instead weaken each draw. A lower $\lambda$ means a lower share of high types among applicants and lowers $\bar G$ everywhere (Proposition \ref{model:app:applications:prop:cost}). If applicants are fixed, under Assumption \ref{model:ass:selective} a lower $\theta$ also lowers $\bar G$ above the finalist cutoff (Lemma \ref{model:lemma:finalist_response}). These two compound when erosion induces additional adverse selection, and partly offset each other when erosion improves it (Proposition \ref{model:app:applications:prop:erosion}). The net effect on hiring therefore depends on whether signal erosion and adverse selection outweigh the increase in the number of applicants.
\clearpage
\section{Appendix figures}
\begin{figure}[!htbp]
\centering
\caption{CPS hiring flows by workers' prior labor-force status}
\includegraphics[width=0.98\textwidth]{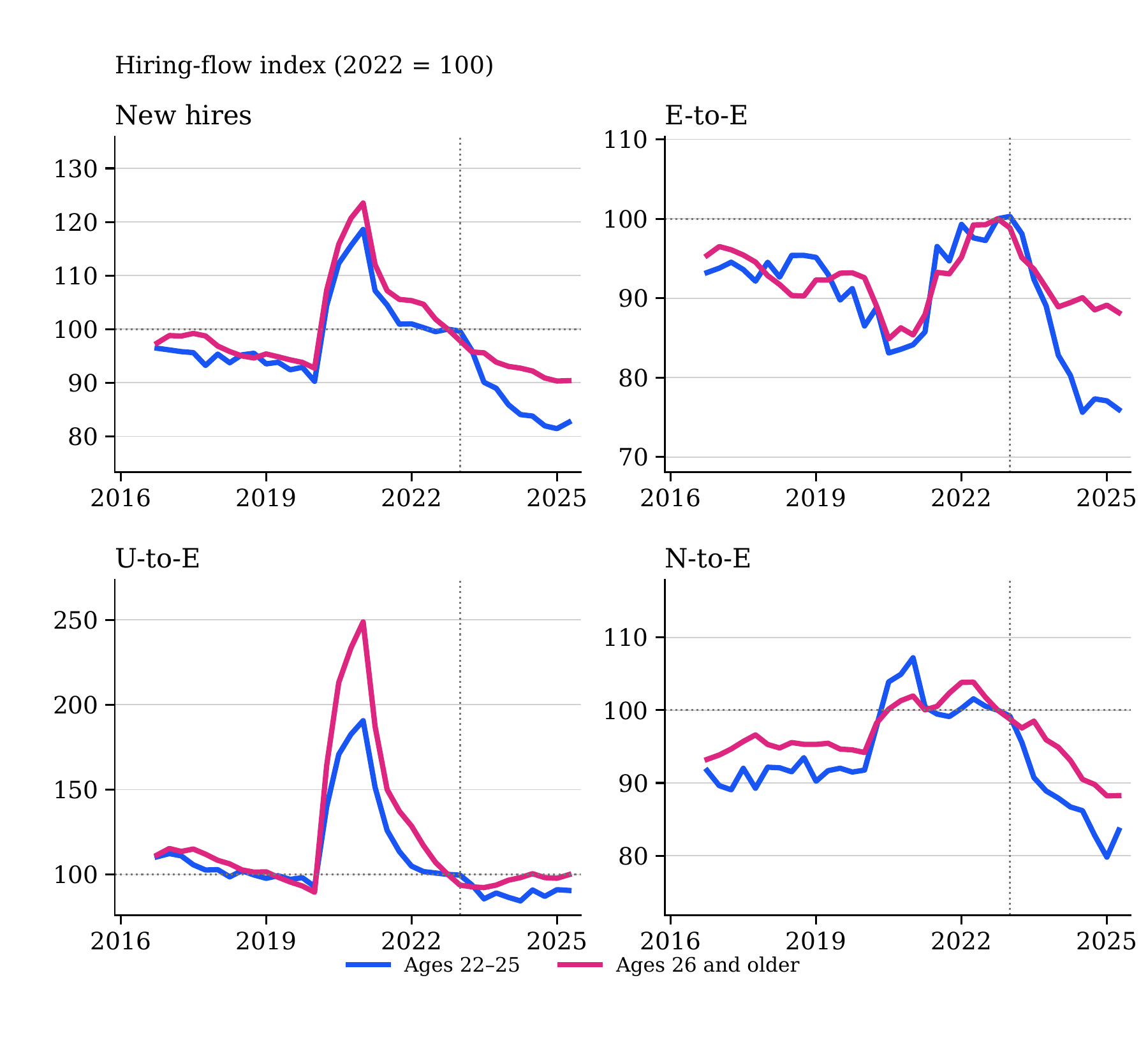}
\label{fig:cps-hiring-flow-decomposition}

\vspace{0.4em}
\begin{minipage}{0.98\textwidth}
\footnotesize
\textit{Notes:} The figure plots quarterly hiring rates from different states in the linked Current Population Survey separately for workers ages 22--25 and ages 26 and older. E---E counts employer-to-employer transitions, U---E counts transitions from unemployment to employment, and N---E counts transitions from out of the labor force to employment. Each series is normalized to its average flow in 2022 and then plotted as a four-quarter moving average. The dotted line marks 2023.
\end{minipage}
\end{figure}

\begin{figure}[!htbp]
\centering
\caption{Validation of Glassdoor hiring measures}
\begin{subfigure}[t]{0.48\textwidth}
  \centering
  \includegraphics[width=\linewidth]{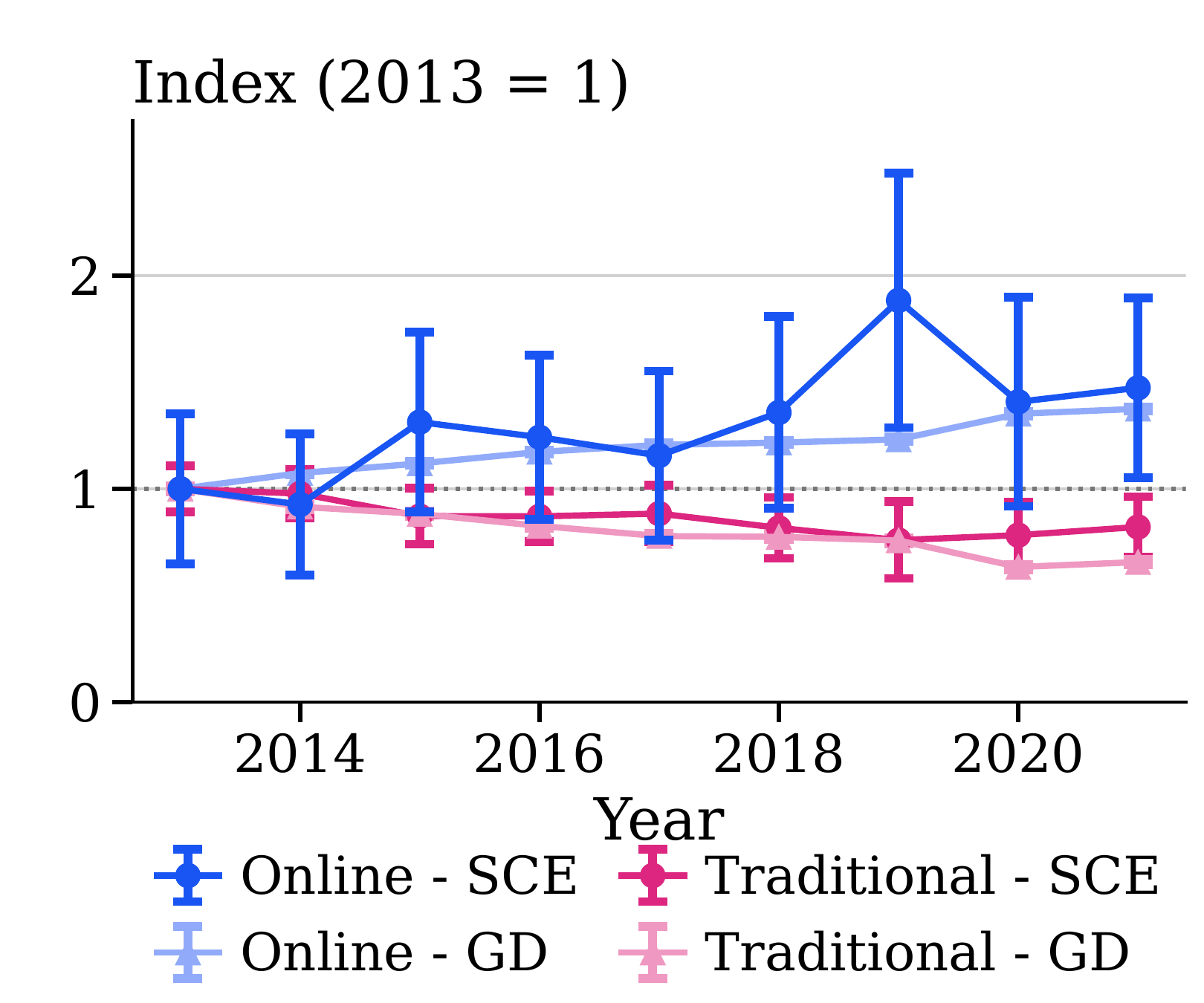}
  \caption{Glassdoor vs Survey of Consumer Expectations}
  \label{fig:glassdoor-validation-sources}
\end{subfigure}\hfill
\begin{subfigure}[t]{0.48\textwidth}
  \centering
  \includegraphics[width=\linewidth]{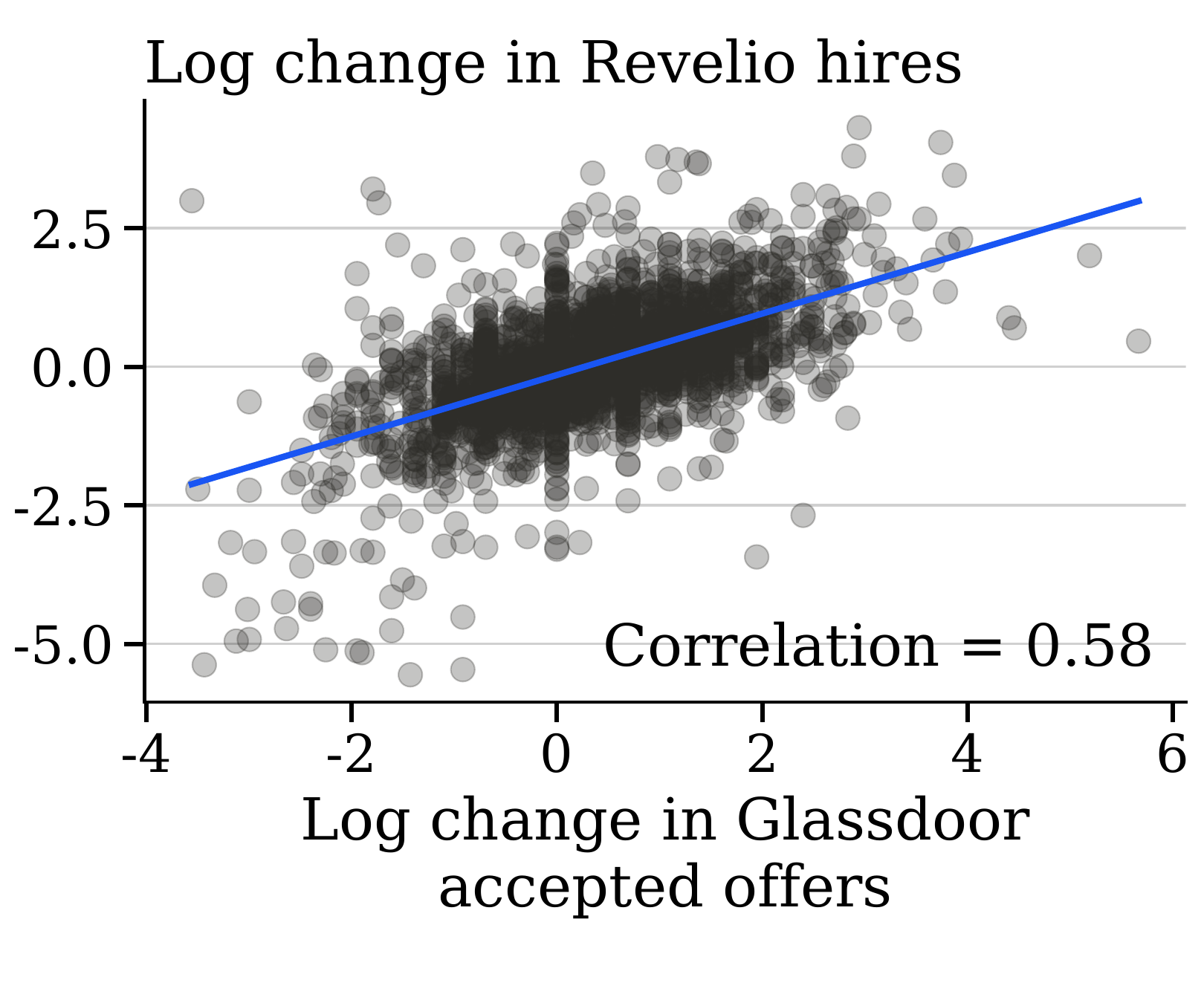}
  \caption{Glassdoor accepted offers vs Revelio hires}
  \label{fig:glassdoor-validation-hires}
\end{subfigure}

\begin{subfigure}[t]{0.48\textwidth}
  \centering
  \includegraphics[width=\linewidth]{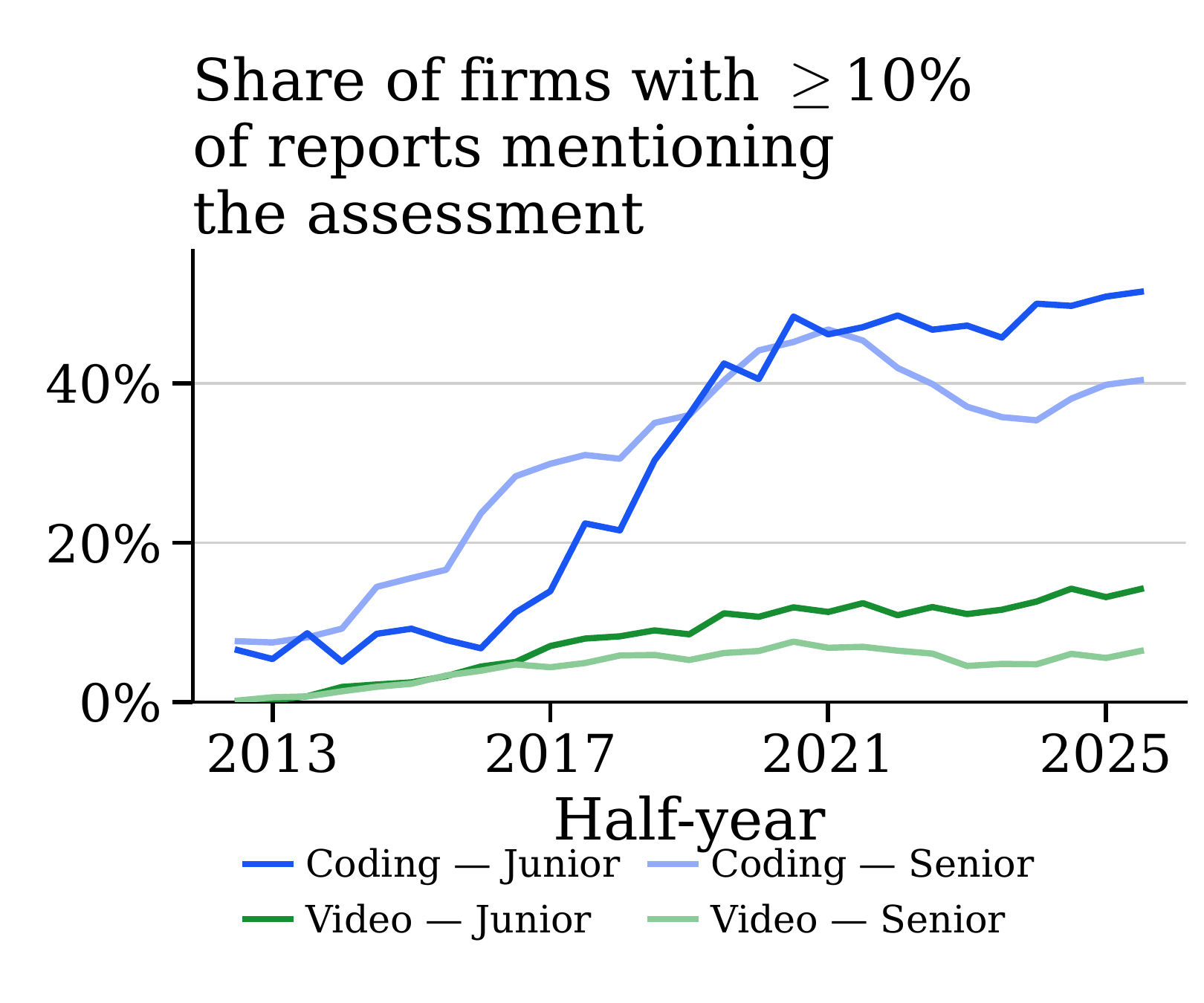}
  \caption{Share of firms with $\geq$10\% of reports mentioning the assessment}
  \label{fig:glassdoor-assessment-coverage}
\end{subfigure}

\label{fig:glassdoor-validation}

\vspace{0.4em}
\begin{minipage}{0.98\textwidth}
\footnotesize
\textit{Notes:} Panel (a) compares the source of application for job offers (online vs traditional) in Glassdoor with the New York Fed Survey of Consumer Expectations (SCE). The SCE is reweighted to the Glassdoor occupation mix, and each series is normalized to one in 2013. Traditional = recruiter, referral, and campus hiring in Glassdoor. Traditional = recruiter, referral, and other non-online sources in SCE. Panel (b) plots the U.S. firm-level change in log Glassdoor accepted offers against the change in log Revelio hires from the 2010--2012 mean to the 2023--2025 mean; the line shows the fitted linear relationship. Firms must have at least 10 Revelio hires in each period. Panel (c) plots, by seniority group and tool, the share of firms with at least one report in the current or preceding two half-years whose reports pooled over that window mention the tool at least 10\% of the time. Firms must have at least 10  reports pooled across the three-half-year window. Coding tests use O*NET-2 15, and one-way video uses O*NET-2 11, 13, 15, 17, 29, 41, and 43. Junior covers seniority levels 1--2 and senior covers levels 3--7. Panel (c) uses a descriptive occupation sample that differs from the occupation-specific matched estimation samples in Figures~\ref{fig:assessment-adoption-first-stages} and~\ref{fig:assessment-adoption-responses}.
\end{minipage}
\end{figure}

\begin{figure}[!htbp]
\centering
\caption{Centroid-norm-adjusted Q1--Q4 text distance and its decomposition}
\includegraphics[width=0.98\textwidth]{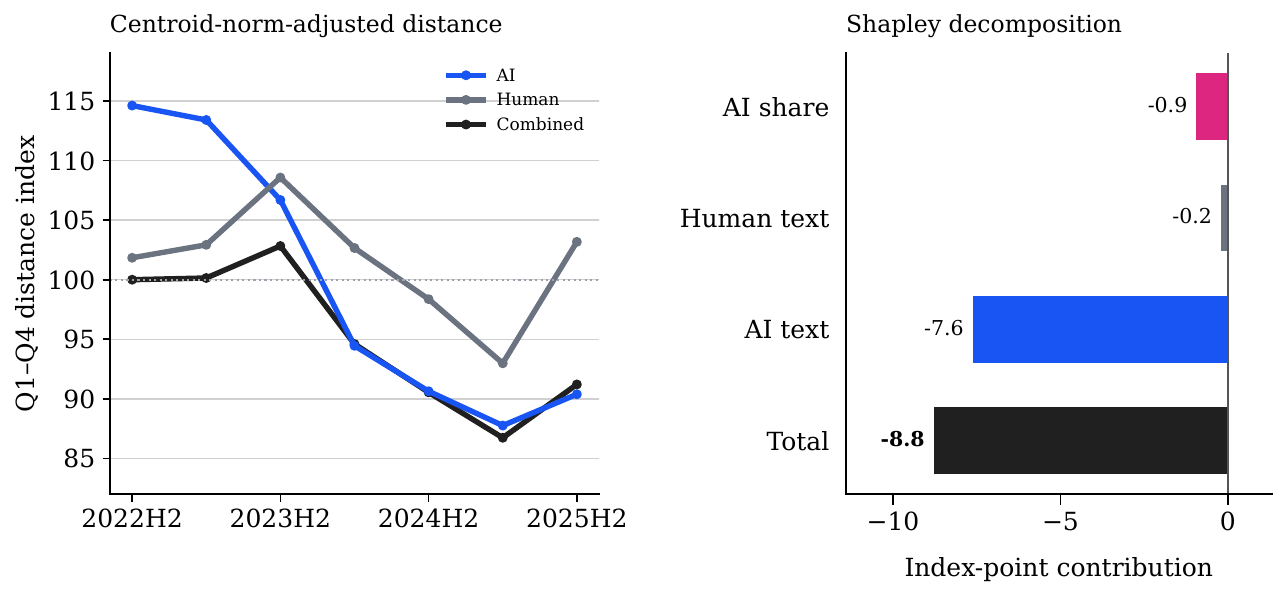}
\label{fig:signal-erosion-text-convergence-decomposition}

\vspace{0.4em}
\begin{minipage}{0.94\textwidth}
\footnotesize
\textit{Notes:} The left panel plots the cosine distance between the the bottom-wage (Q1) and top-wage (Q4) centroids for AI, human, and combined text within occupation $\times$ industry $\times$ seniority cells. Each series is normalized by the combined 2022H2 distance which is why the series do not have the same initial values. We apply a correction to adjust for finite sample size. The unbiased estimator of the squared population norm is $(n\|\bar e\|^2-1)/(n-1)$. For the combined centroid $(1-p)\bar e_H+p\bar e_A$, where $p$ is the share of AI text, the correction takes the squared norm and subtracts the bias, $(1-p)^2(1-\|\bar e_H\|^2)/(n_H-1)+p^2(1-\|\bar e_A\|^2)/(n_A-1)$. The right panel decomposes the change in distance from 2022H2 to 2025H2 into three components: the change in distance within AI cells, the change in distance within human cells, and the share of AI text cell. The Shapley decomposition takes the average change from switching the component from its 2022H2 to 2025H2 value, averaged over all possible orderings of the three changes. 
\end{minipage}
\end{figure}

\begin{figure}[!htbp]
\centering
\caption{Robustness for position description prediction exercise}
\includegraphics[width=0.98\textwidth]{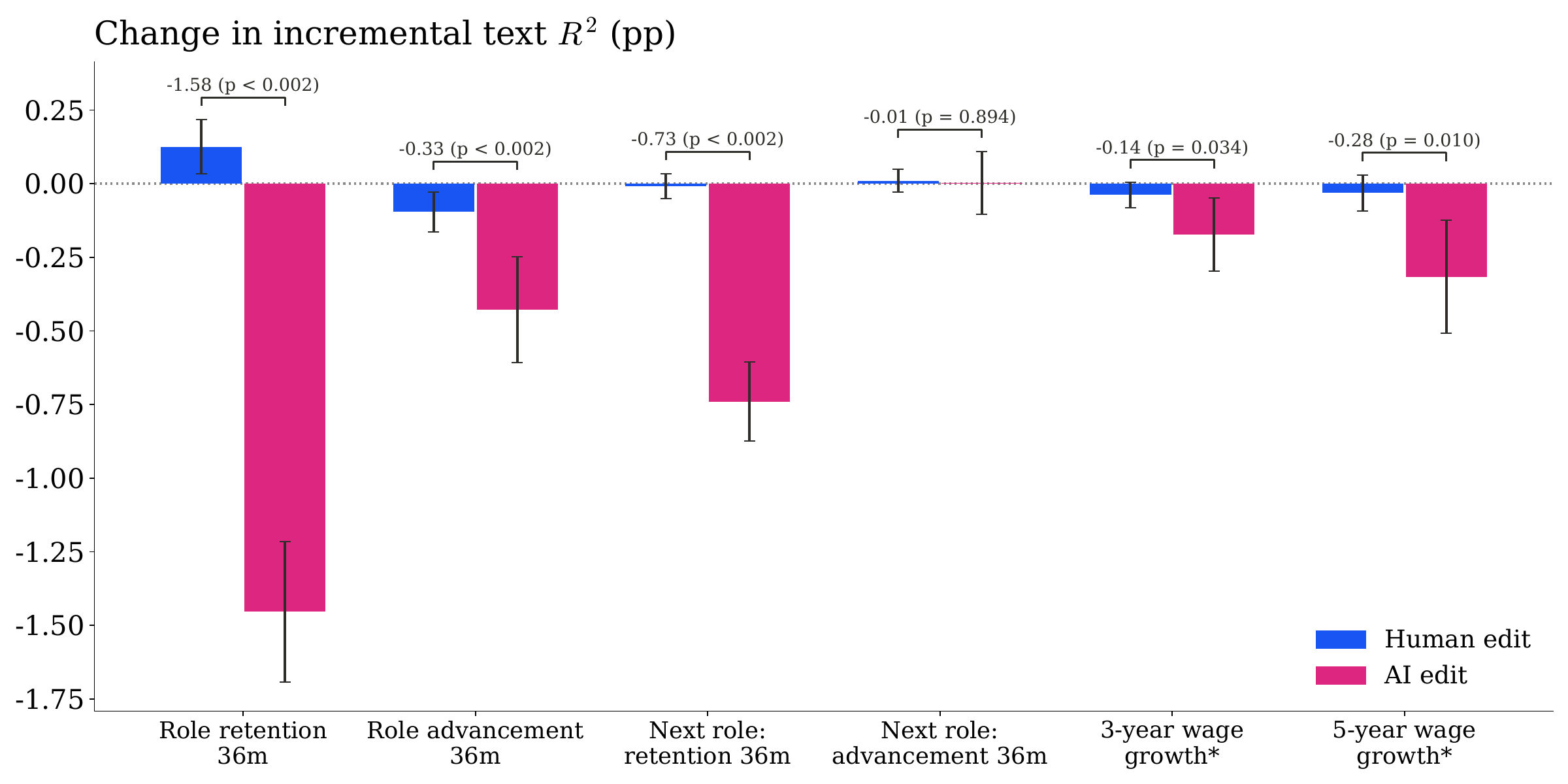}
\label{fig:ai-text-additional-evidence}

\vspace{0.4em}
\begin{minipage}{0.98\textwidth}
\footnotesize
\textit{Notes:} Each bar shows the change in incremental $R^2$ of a position description after human and AI edits, in percentage points, when predicting each outcome. The prediction model is fitted separately for each outcome. Role retention and advancement are defined with respect to the role associated with the text description; retention is 1 if the recorded role continues through 36 months, and advancement is 1 if a higher-seniority role at the same firm begins within 36 months. Next-role outcomes refer to the subsequent position. Wage growth is measured from the next position to the position the worker is at after three or five years. The wage-growth models omit the described position's wage from the set of features because the incremental $R^2$ with the prior wage included is small. The bars equally average the six post-GPT half-year estimates; human edits are reweighted to the AI distribution within half-year $\times$ occupation $\times$ seniority cells. Brackets show the AI-minus-human difference and p-value from a two-sided t-test. Standard errors are estimated from 1,000 worker bootstrap draws, holding fitted models and matching weights fixed. Error bars are 95\% confidence intervals.
\end{minipage}
\end{figure}

\begin{figure}[!htbp]
\centering
\caption{Predicting the wage of the job following an edit}
\includegraphics[width=0.90\textwidth]{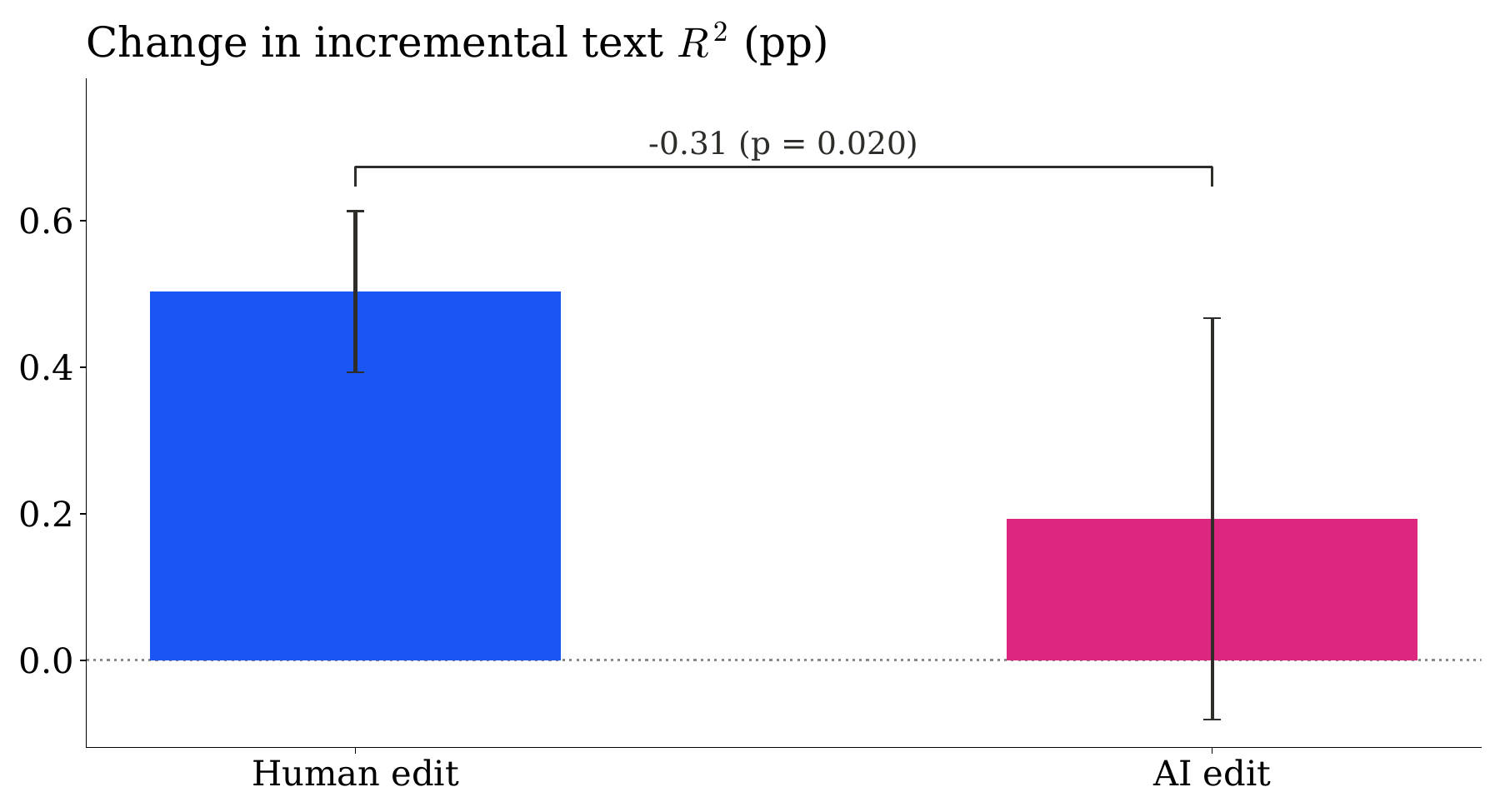}
\label{fig:ai-text-wage-following-edit}
\label{ai-text-wage-following-edit}

\vspace{0.4em}
\begin{minipage}{0.98\textwidth}
\footnotesize
\textit{Notes:} Bars show the change in incremental text $R^2$, in percentage points, after human and AI edits when predicting the wage of the first recorded position starting after the time of revision. Reported incremental $R^2$ is for a hold-out sample of workers. The displayed bars equally average the six post-GPT half-year estimates; human edits are reweighted to match the weight of AI edits within half-year $\times$ occupation $\times$ seniority cells. The bracket shows the AI-minus-human difference and p-value from a two-sided t-test. Standard errors estimated with 1,000 worker-level bootstrap draws, holding fitted models and matching weights fixed. Error bars are 95\% confidence intervals.
\end{minipage}
\end{figure}

\begin{figure}[!htbp]
\centering
\caption{Earlier edits and selection into observed editing}
\includegraphics[width=0.98\textwidth]{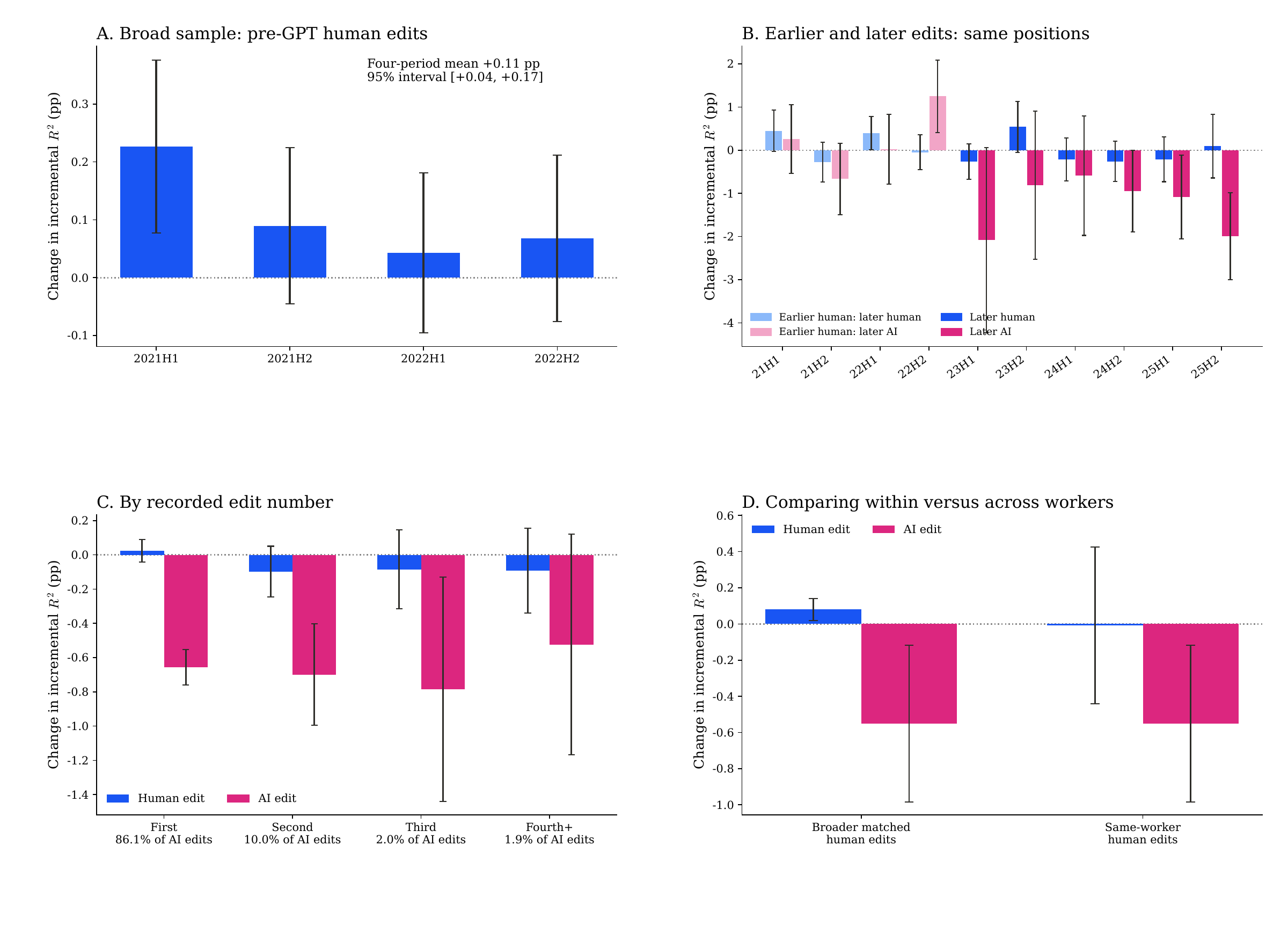}
\label{fig:ai-text-earlier-edits}

\vspace{0.4em}
\begin{minipage}{0.98\textwidth}
\footnotesize
\textit{Notes:} Bars show changes in incremental text $R^2$ in percentage points, using the main additive pooled prediction model. Panel (A) shows effects of human edits in 2021--2022. Panel (B) restricts to positions with both an edit prior to 2023 and after 2023; the light bars show pre-2023 edits grouped by the later edit type; the dark bars show post-2023 edits. Human edits are reweighted to match AI edit weights within half-year $\times$ occupation $\times$ seniority cells separately for pre-2023 and post-2023 edits. We assume pre-GPT edits in panels (A) and (B) are human edited. Panel (C) groups post-GPT edits by edit number (first, second, etc. since 2020), reweighting human edits within edit number $\times$ half-year $\times$ occupation $\times$ seniority cells. Panel (D) compares human edits by the same worker in the same half-year with the main across-worker matched sample, using the same 8,755 AI edits in both comparisons. For panel (D) both the pre- and post-edit human text must score below 0.5 on the OpenPangram model (as opposed to our baseline cutoff of 0.85). We use the same restriction on the broader human pool which is then rematched. Panels (C) and (D) weight half-years by number of AI edits. Standard errors constructed using 1000 bootstrap draws over workers. Error bars are 95\% confidence intervals.
\end{minipage}
\end{figure}

\begin{figure}[!htbp]
\centering
\caption{Robustness to separating samples}
\includegraphics[width=0.98\textwidth]{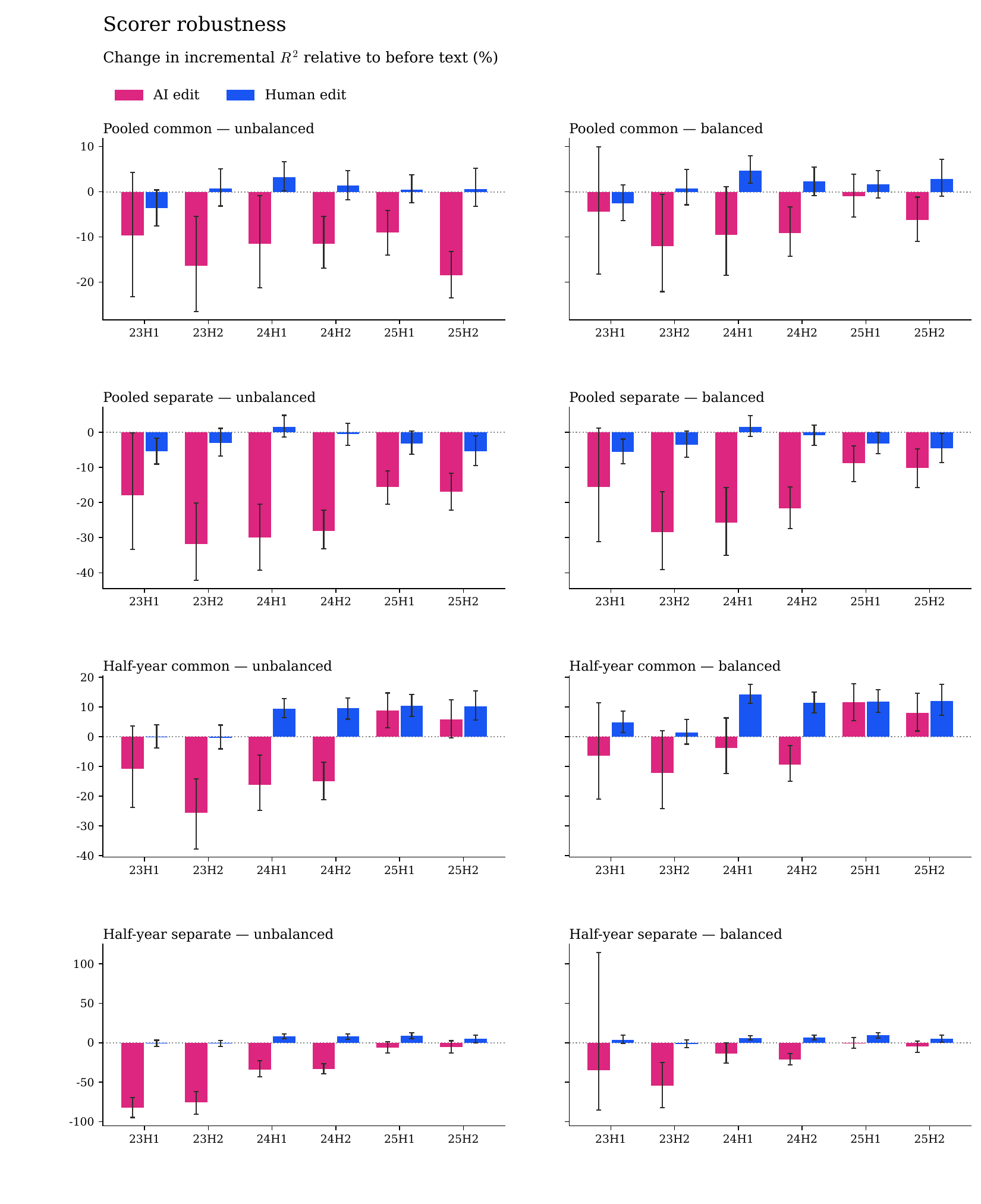}
\label{fig:ai-text-scorer-robustness}
\vspace{0.4em}
\begin{minipage}{0.98\textwidth}
\footnotesize
\textit{Notes:} Each bar shows the percentage change in incremental text $R^2$ relative to before the edit. These sensitivity checks use the additive boosted-tree and linear-text predictor. The left column uses the unbalanced labeled training sample; the right balances the numbers of human- and AI-classified training positions and averages results across three subsamples. Pooled separate trains separate predictors on AI and human text. Half-year common trains one predictor per edit half-year; half-year separate trains two predictors per edit half-year, one for each text type. Separate models score each version using its observed classification. Half-year models use the edit half-year for both versions. We reweight AI edit cells to match human edit weights across half year $\times$ ocupation $\times$ seniority cells. Standard errors calculated from 1,000 worker-level bootstrap draws, holding fitted models and matching weights fixed. Error bars are 95\% confidence intervals.
\end{minipage}
\end{figure}

\begin{figure}[!htbp]
\centering
\caption{Matching human and AI edits by revision size}
\includegraphics[width=0.98\textwidth]{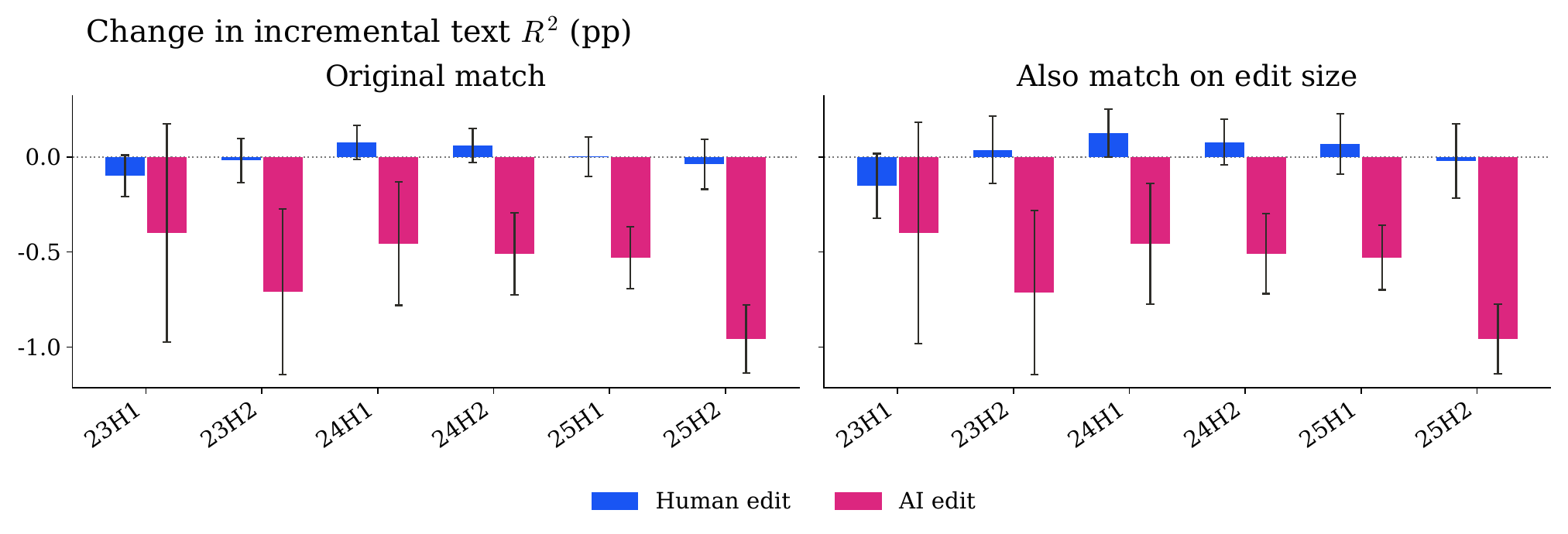}
\label{fig:ai-text-edit-size-match}

\vspace{0.4em}
\begin{minipage}{0.98\textwidth}
\footnotesize
\textit{Notes:} Each bar shows the change in incremental $R^2$ of text after human and AI edits, in percentage points, using the additive boosted-tree and linear-text predictor. The left panel reweights human edits to match the distribution of AI edits over half-year $\times$ occupation $\times$ seniority cells; the right panel also matches on the size of the edit using bins of 10--19, 20--39, 40--79, 80--159, and 160 or more tokens. The edit distance in tokens is given by the symmetric token-multiset difference between the pre- and post-edit text. Cells without both types of edits are excluded from each panel. Standard errors estimated from 1,000 worker-level bootstrap draws, holding fitted models and matching weights fixed. Error bars are 95\% confidence intervals.
\end{minipage}
\end{figure}

\begin{figure}[!htbp]
\centering
\caption{Internal entrants, total entrants, and headcount responses to signal erosion}
\includegraphics[width=0.98\textwidth]{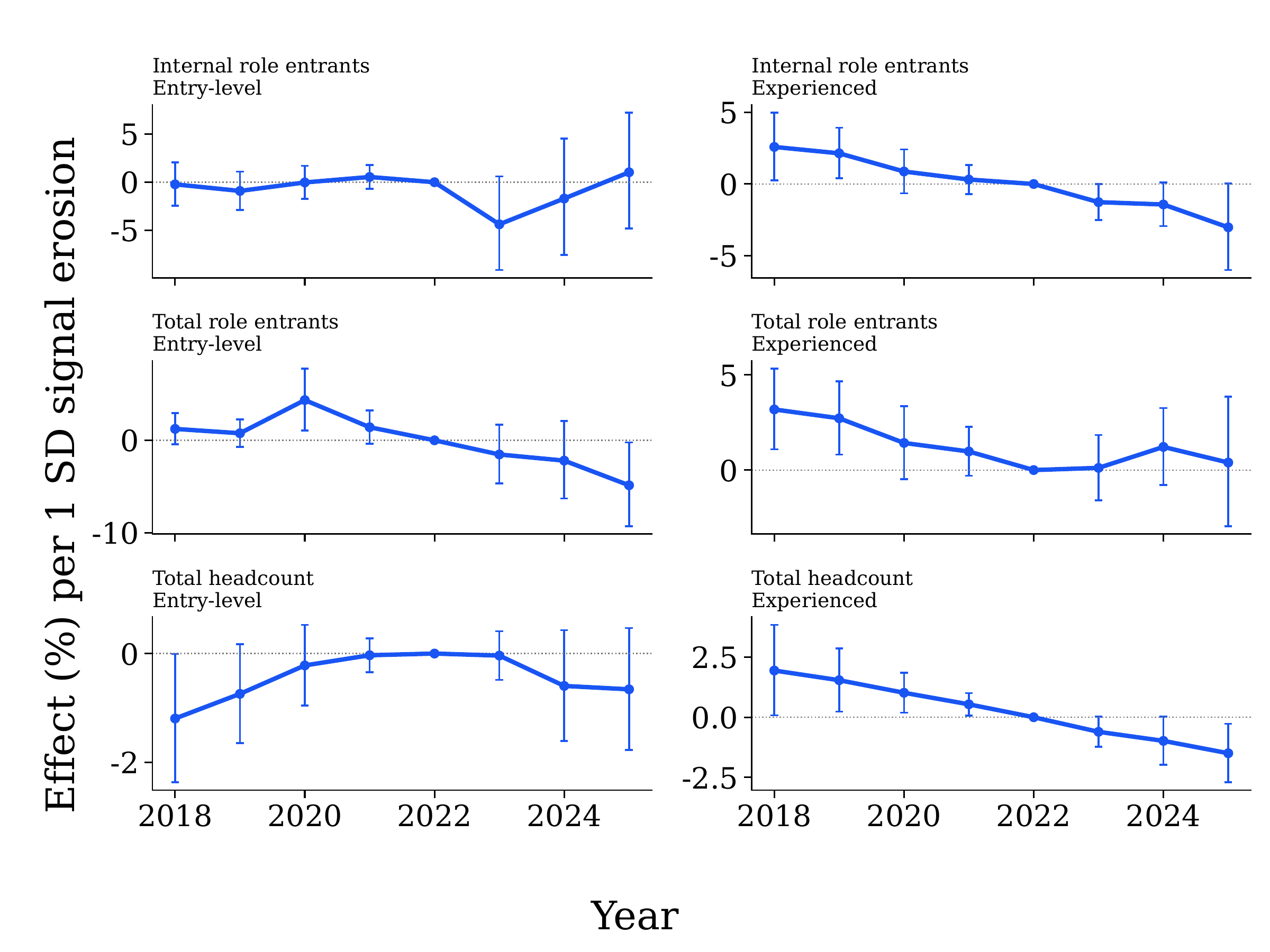}
\label{fig:signal-erosion-hiring-flows}

\vspace{0.4em}
\begin{minipage}{0.98\textwidth}
\footnotesize
\textit{Notes:} The figure reports effects of a one-standard-deviation increase in signal erosion on entrants to a role from the same firm (internal hires), all entrants to a role, and the annual-average headcount. We impute zeros for missing cells and estimate all models with PPML, and transformed to percent effects. The estimation unit is detailed O*NET occupation $\times$ NAICS-2 x seniority $\times$ year. Models include detailed-occupation x NAICS-2, NAICS2 x year, and year fixed effects and equally weight cells. Experienced coefficients equally average seniority 2--3 and 4--7 estimates using their joint covariance. Standard errors clustered at the O*NET-2 level. Error bars are 95\% confidence intervals.
\end{minipage}
\end{figure}

\begin{figure}[!htbp]
\centering
\caption{Alternative measures of exposure to signal erosion}
\includegraphics[width=0.90\textwidth]{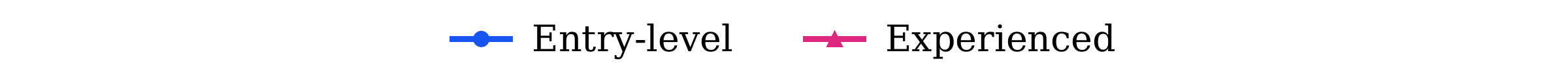}
\vspace{-0.5em}

\begin{subfigure}[t]{0.48\textwidth}
  \centering
  \includegraphics[width=\linewidth]{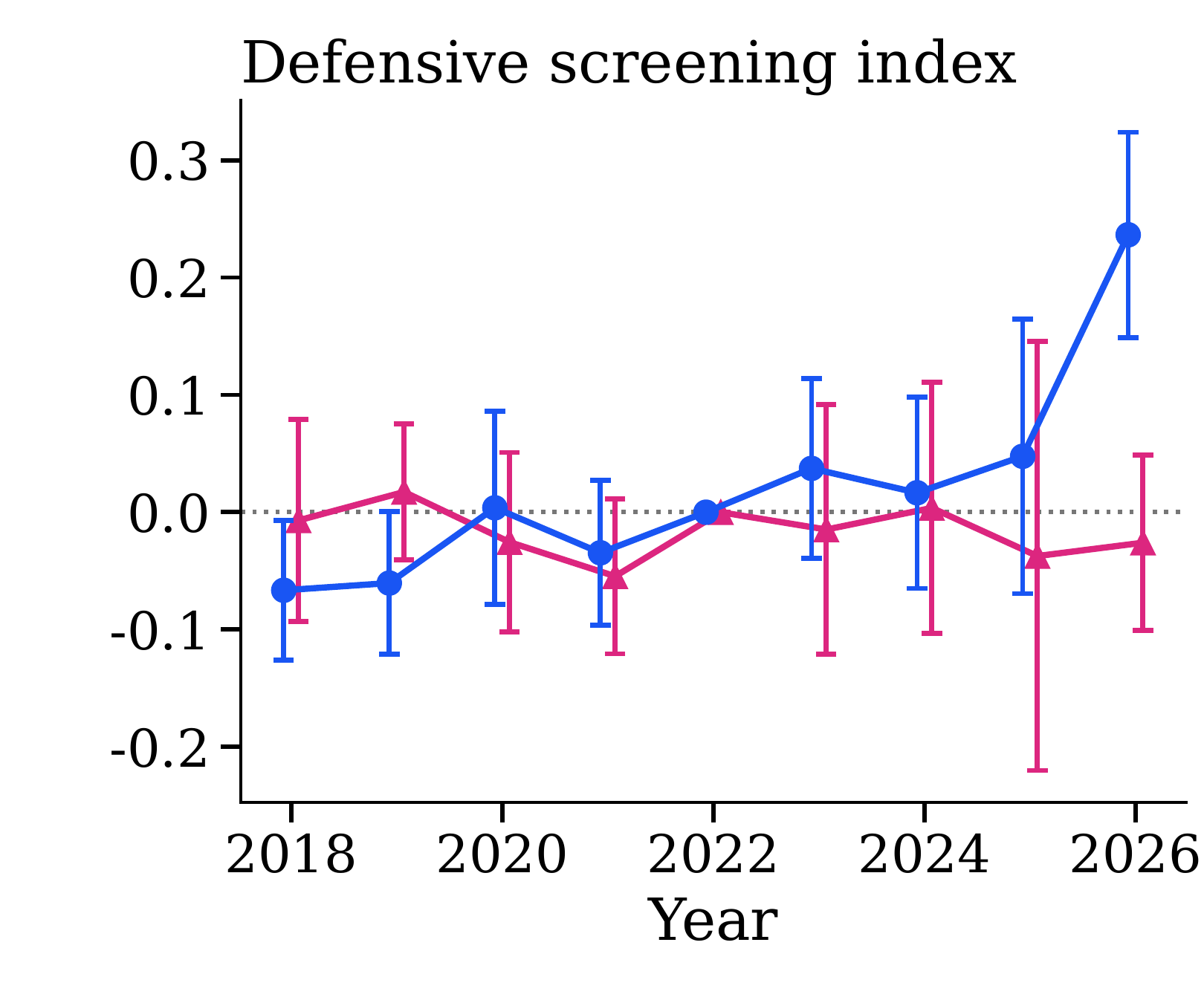}
  \caption{Legibility, predicting next wage}
  \label{fig:alternative-signal-erosion-zhang-wage}
\end{subfigure}\hfill
\begin{subfigure}[t]{0.48\textwidth}
  \centering
  \includegraphics[width=\linewidth]{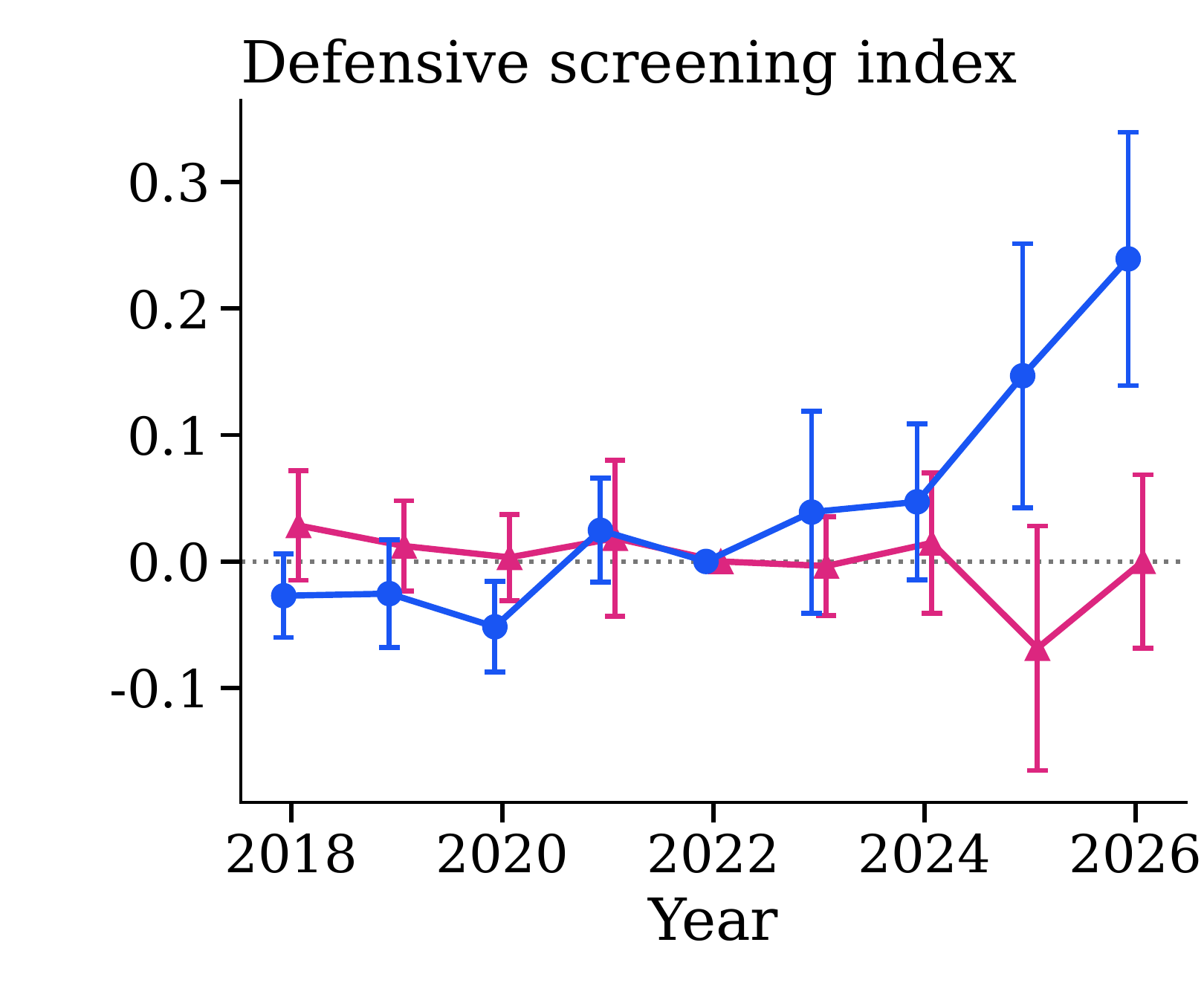}
  \caption{Interview support-weighted}
  \label{fig:alternative-signal-erosion-zhang-qd-weighted}
\end{subfigure}

\label{fig:alternative-signal-erosion-measures}

\vspace{0.4em}
\begin{minipage}{0.98\textwidth}
\footnotesize
\textit{Notes:} Both panels show 2018--2026 O*NET-2-by-seniority event studies similar to Figure ~\ref{fig:signal-erosion-defensiveness}. Panel (a) replaces the main occupation legibility measure with a legibility measure based on next-wage predictiveness. Panel (b) uses the main occupation-legibility measure and weights cells by interview support. Both models include O*NET-2 $\times$ NAICS-2 and NAICS-2 $\times$ year fixed effects. Entry-level denotes seniority 1 and experienced denotes seniority 2--7. Standard errors clustered at the O*NET-2 level. Error bars are 95\% confidence intervals.
\end{minipage}
\end{figure}

\begin{figure}[!htbp]
\centering
\caption{Leave-one-occupation-out estimates for signal erosion and firm defensiveness}
\includegraphics[width=0.90\textwidth]{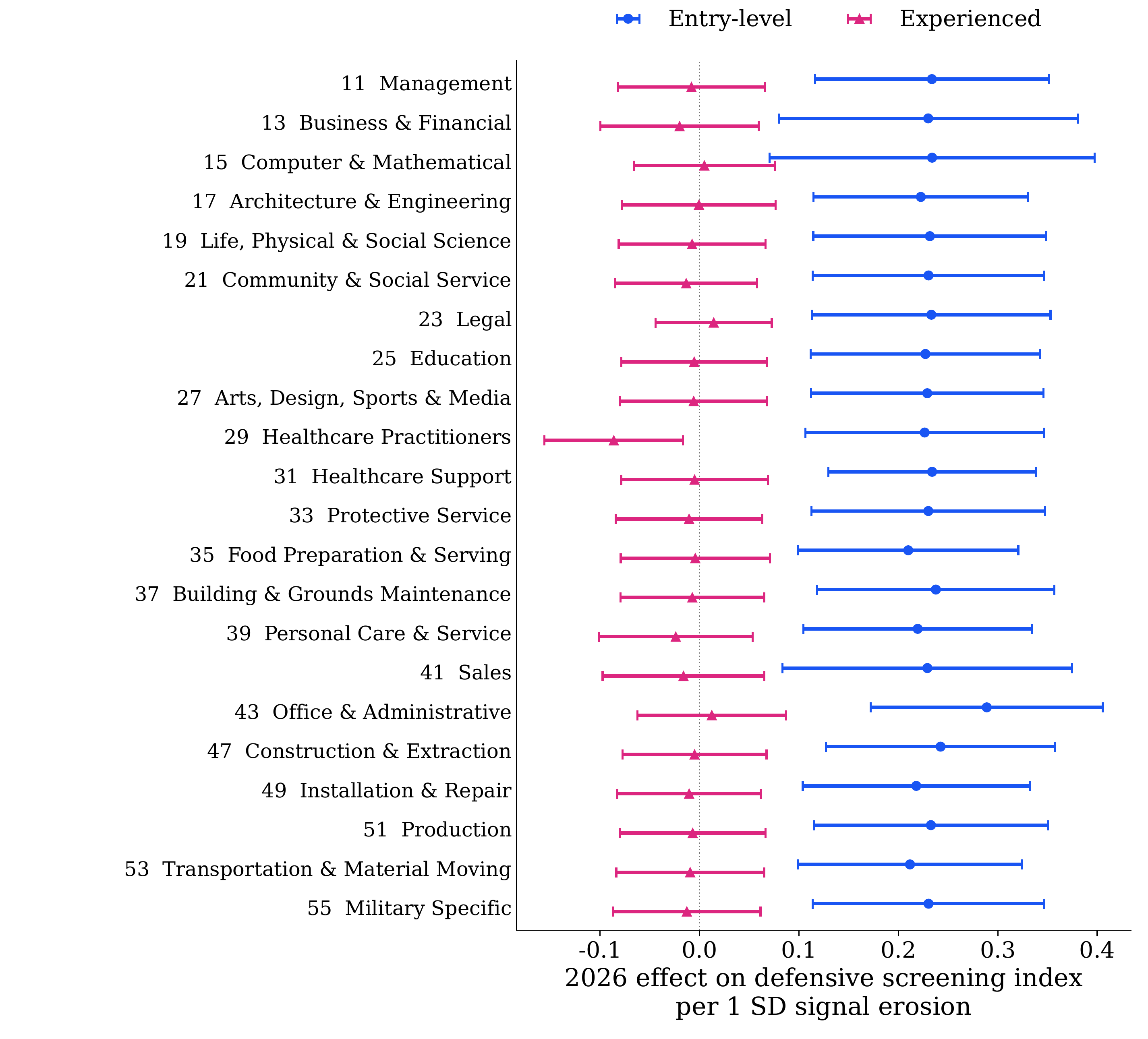}
\label{fig:signal-erosion-defensiveness-leave-one-out}

\vspace{0.4em}
\begin{minipage}{0.98\textwidth}
\footnotesize
\textit{Notes:} This figure shows the 2026 coefficient from Figure~\ref{fig:signal-erosion-defensiveness} after omitting the indicated O*NET-2 occupation and re-estimating the event study. Entry-level denotes seniority 1 and experienced denotes seniority 2--7. All regressions include O*NET-2 $\times$ NAICS-2 and NAICS-2 $\times$ year fixed effects, equally weight occupation-years, and cluster standard errors at the O*NET-2 level. Error bars are 95\% confidence intervals.
\end{minipage}
\end{figure}

\begin{figure}[!htbp]
\centering
\caption{Robustness of hiring responses to signal erosion}
\includegraphics[width=0.98\textwidth]{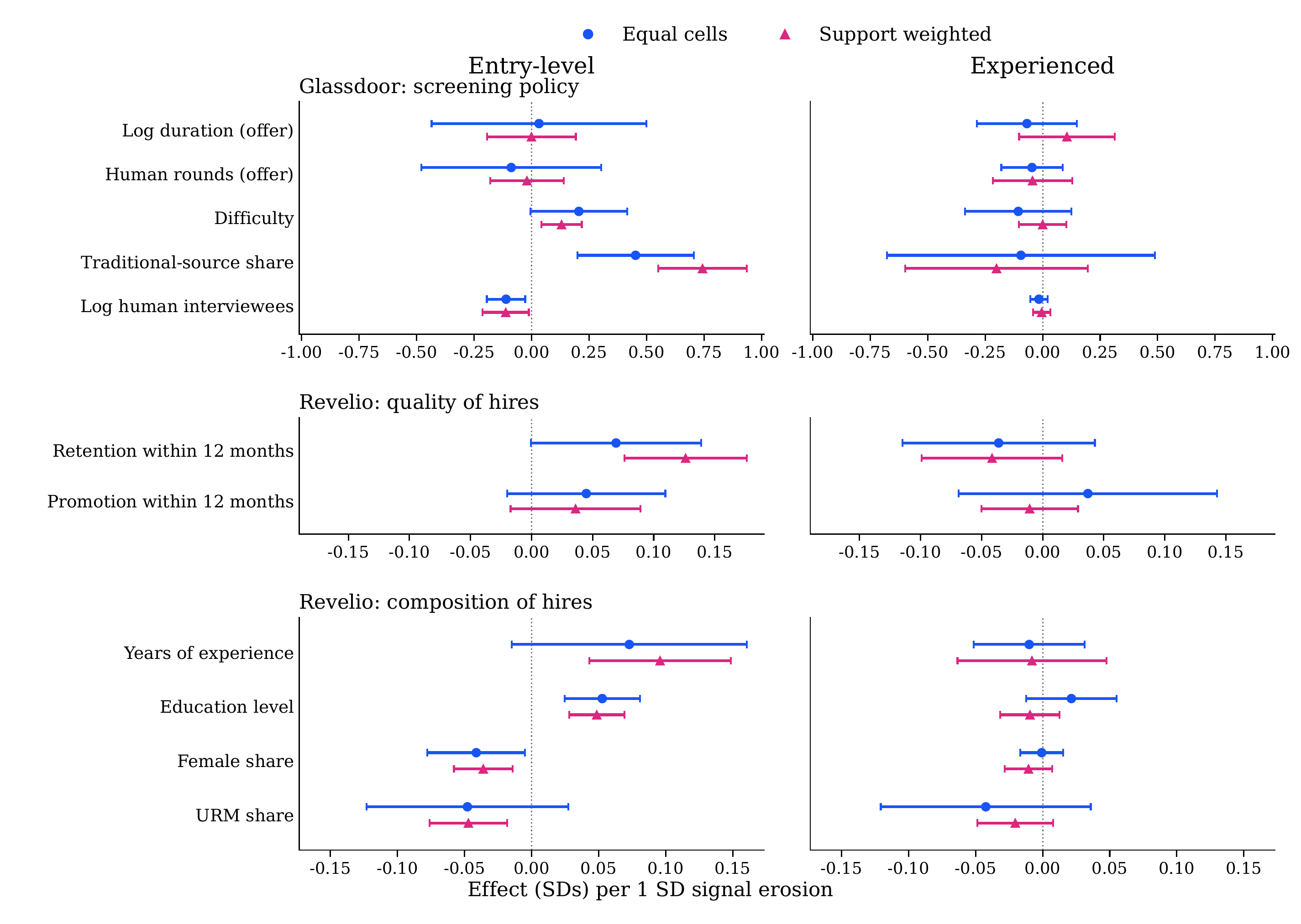}
\label{fig:signal-erosion-response-robustness}

\vspace{0.4em}
\begin{minipage}{0.98\textwidth}
\footnotesize
\textit{Notes:} This figure compares equal-cell and support-weighted versions of the Glassdoor and Revelio outcomes in Figure~\ref{fig:signal-erosion-responses}. Each observed occupation-by-seniority-by-NAICS-2-by-year cell has unit weight in the equal-cell specification. The support-weighted specification weights each cell by its number of interviews for Glassdoor outcomes or hires for Revelio outcomes. Both specifications include NAICS-2-by-year fixed effects and cluster standard errors at the O*NET-2 level. Glassdoor coefficients compare 2025--2026 with 2019--2022; Revelio coefficients compare 2024--2025 with 2019--2022. Error bars are Bonferroni-adjusted 95\% confidence intervals within the Figure~\ref{fig:signal-erosion-responses} outcome families. External and internal hire counts are omitted because their PPML specifications retain zero-hire cells, which weighting by contemporaneous hires would drop.
\end{minipage}
\end{figure}

\begin{figure}[!htbp]
\centering
\caption{Signal-erosion responses in the unrestricted Revelio sample}
\includegraphics[width=0.96\textwidth]{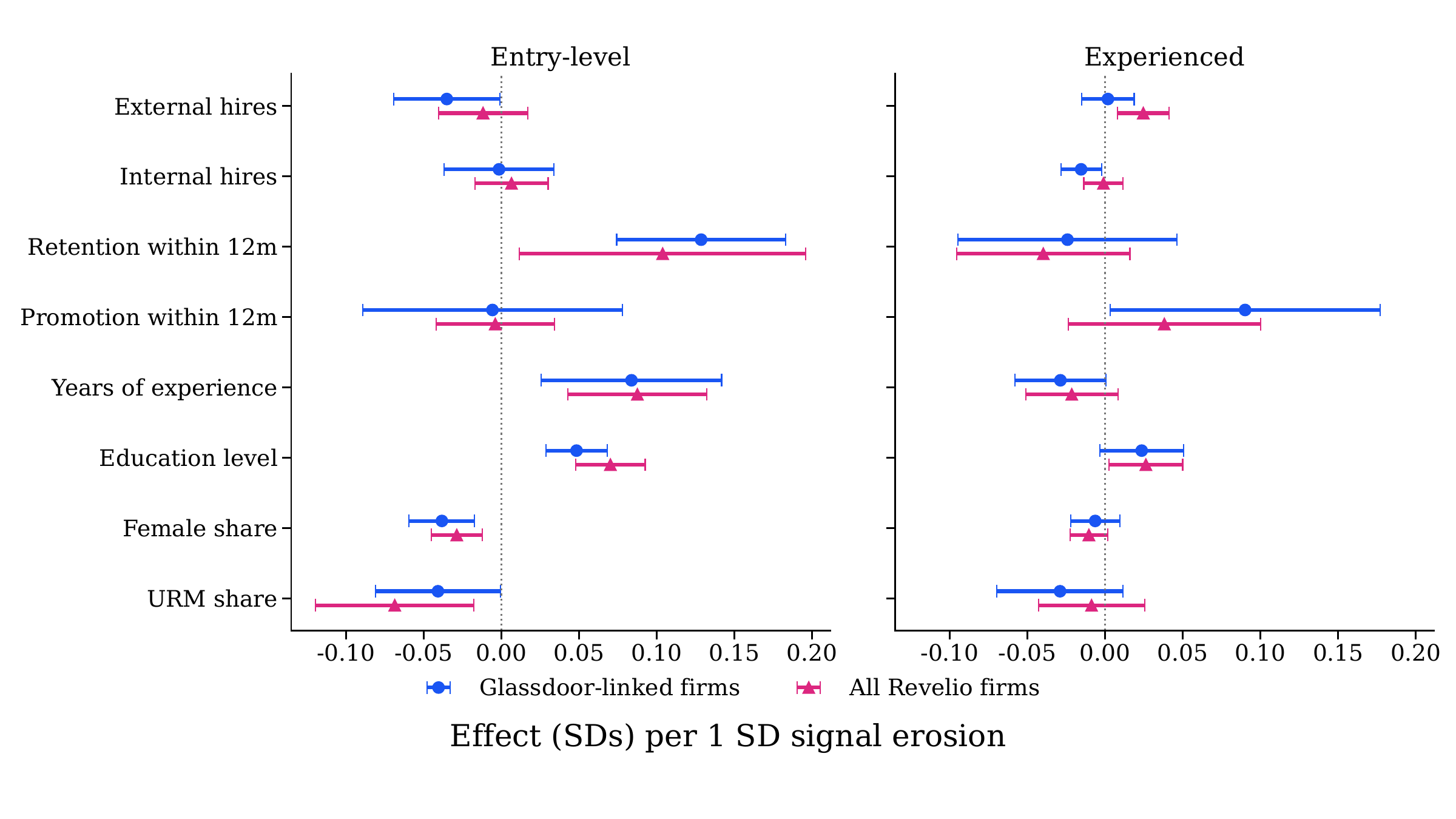}
\label{fig:signal-erosion-responses-full-revelio}

\vspace{0.4em}
\begin{minipage}{0.98\textwidth}
\footnotesize
\textit{Notes:} The figure compares the Revelio outcomes in Figure~\ref{fig:signal-erosion-responses} for firms linked to Glassdoor with the set of all Revelio firms. Coefficients compare the 2024--2025 average with the 2019--2022 average and report effects of a one-standard-deviation increase in signal erosion. Outcomes are standardized by their seniority-specific 2019--2022 standard deviation. Entry-level denotes seniority 1. Experienced coefficients equally average separately estimated seniority-2--3 and seniority-4--7 coefficients using their joint covariance. The estimation unit is detailed eight-digit O*NET occupation $\times$ NAICS-2 $\times$ year, separately estimated for each seniority level; models include detailed-occupation by industry and industry by year fixed effects and equally weight occupation-year cells for OLS (proportional to industry within each cell) and occupation-industry-year cells for PPML. External and internal hires impute zeros for missing cells and are estimated with PPML; the remaining outcomes use OLS. Error bars are 95\% confidence intervals clustered at the O*NET-2 level.
\end{minipage}
\end{figure}

\begin{figure}[!htbp]
\centering
\caption{Occupation legibility, remote-work exposure, and AI exposure}

\begin{subfigure}[t]{0.48\textwidth}
  \centering
  \includegraphics[width=\linewidth]{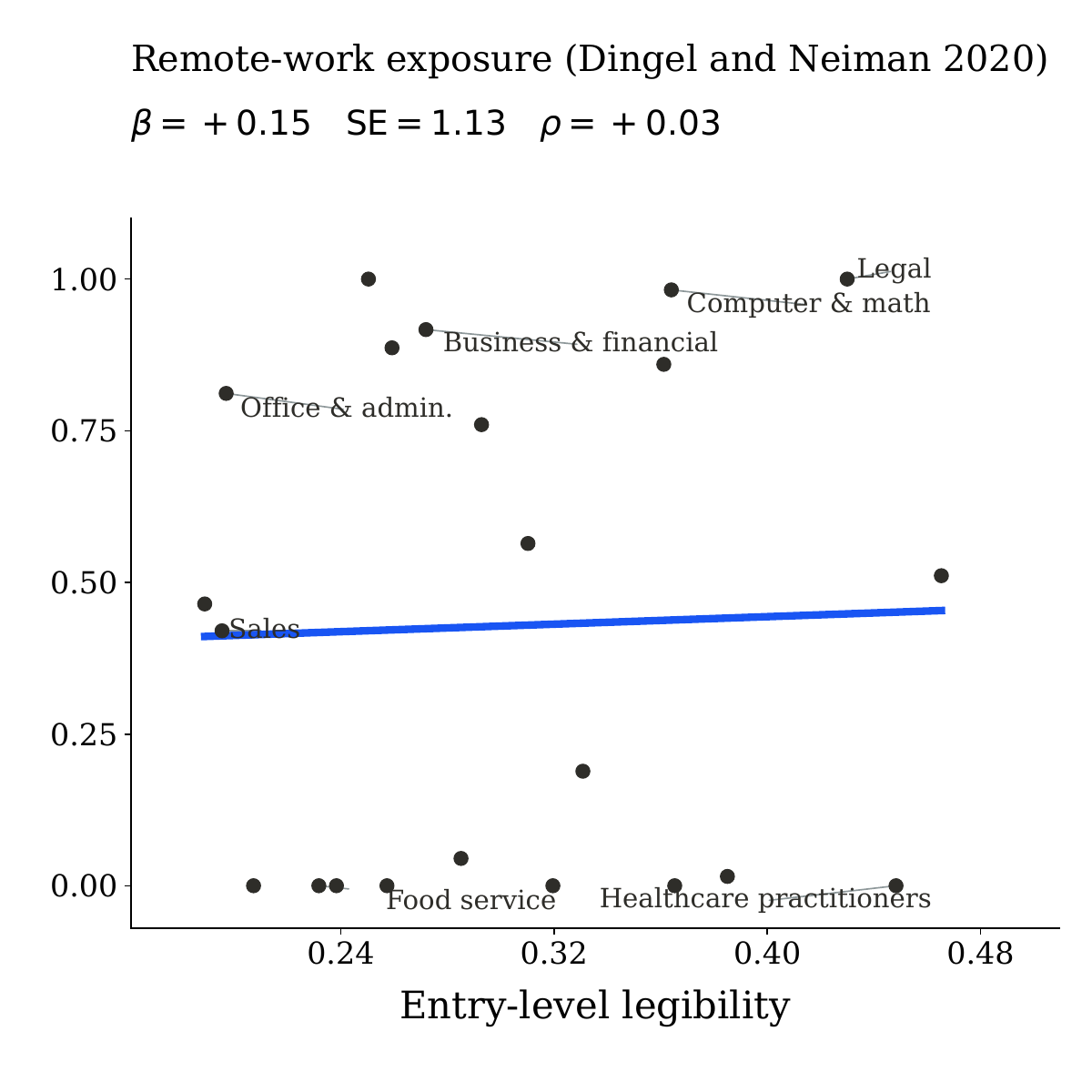}
  \caption{Remote-work exposure}
  \label{fig:legibility-remote-exposure}
\end{subfigure}\hfill
\begin{subfigure}[t]{0.48\textwidth}
  \centering
  \includegraphics[width=\linewidth]{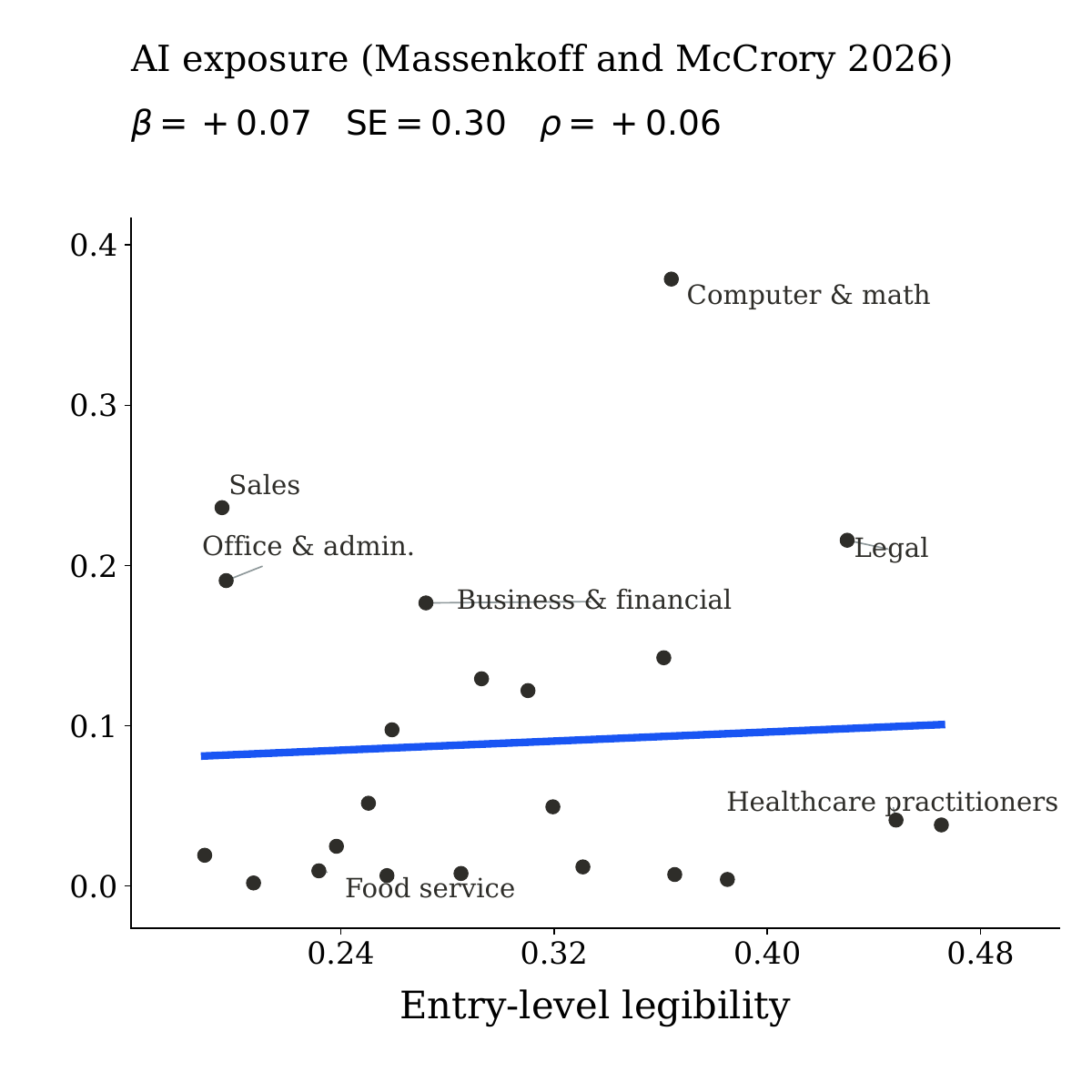}
  \caption{AI exposure}
  \label{fig:legibility-ai-exposure}
\end{subfigure}

\label{fig:legibility-exposure-orthogonality}

\vspace{0.4em}
\begin{minipage}{0.98\textwidth}
\footnotesize
\textit{Notes:} The panels plot the O*NET-2 entry-level legibility measure against the Dingel and Neiman remote-work exposure measure (panel A) and Anthropic's observed AI exposure measure (panel b). We report the slope from regressing exposure on legibility, the standard error, and the correlation. Occupations are equally weighted.
\end{minipage}
\end{figure}

\begin{figure}[!htbp]
\centering
\caption{Defensiveness: Robustness to AI exposure and remote work}
\includegraphics[width=0.90\textwidth]{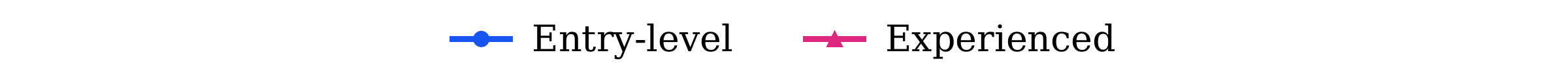}
\vspace{-0.5em}

\begin{subfigure}[t]{0.48\textwidth}
  \centering
  \includegraphics[width=\linewidth]{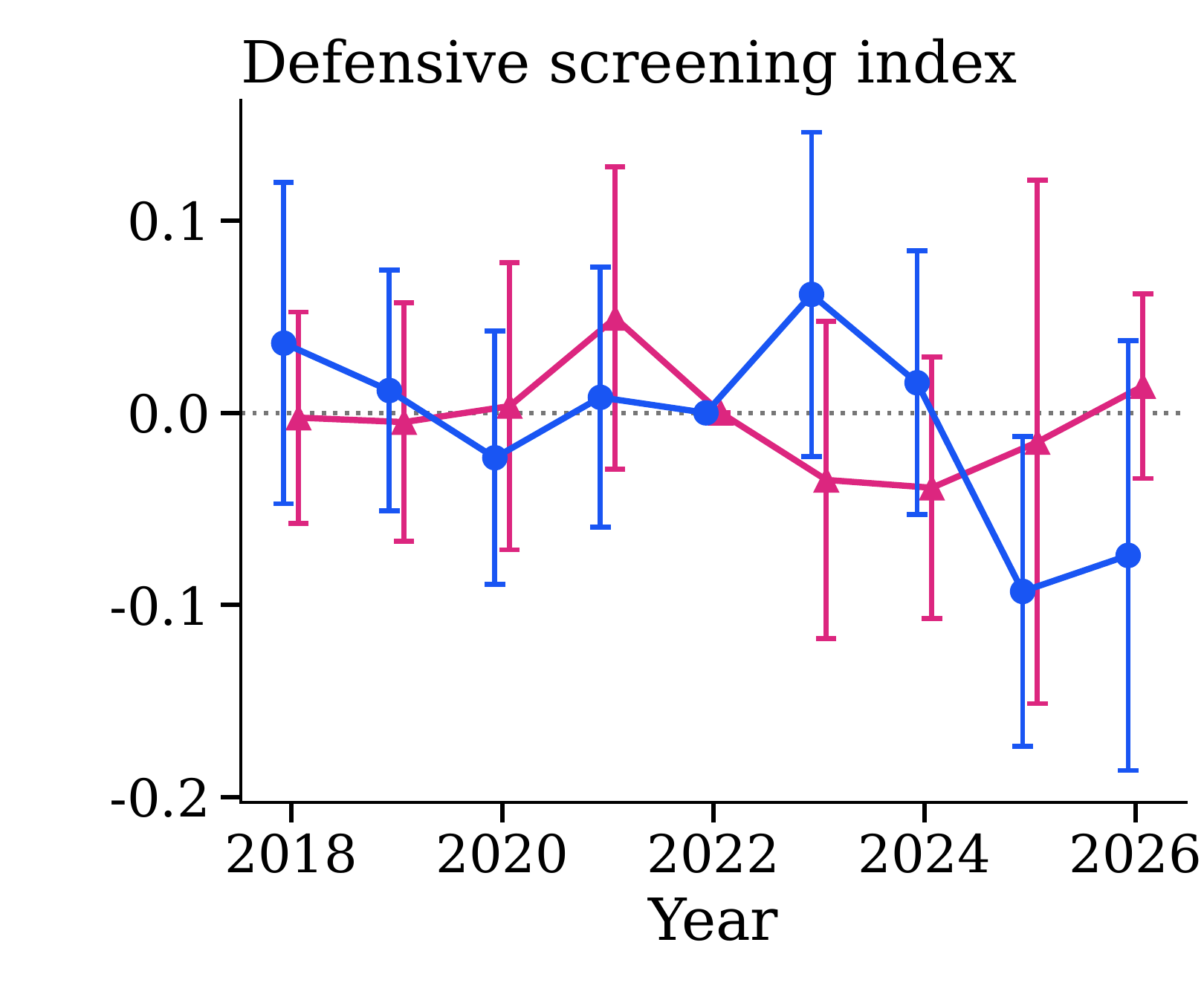}
  \caption{AI exposure}
  \label{fig:defensiveness-ai-exposure}
\end{subfigure}\hfill
\begin{subfigure}[t]{0.48\textwidth}
  \centering
  \includegraphics[width=\linewidth]{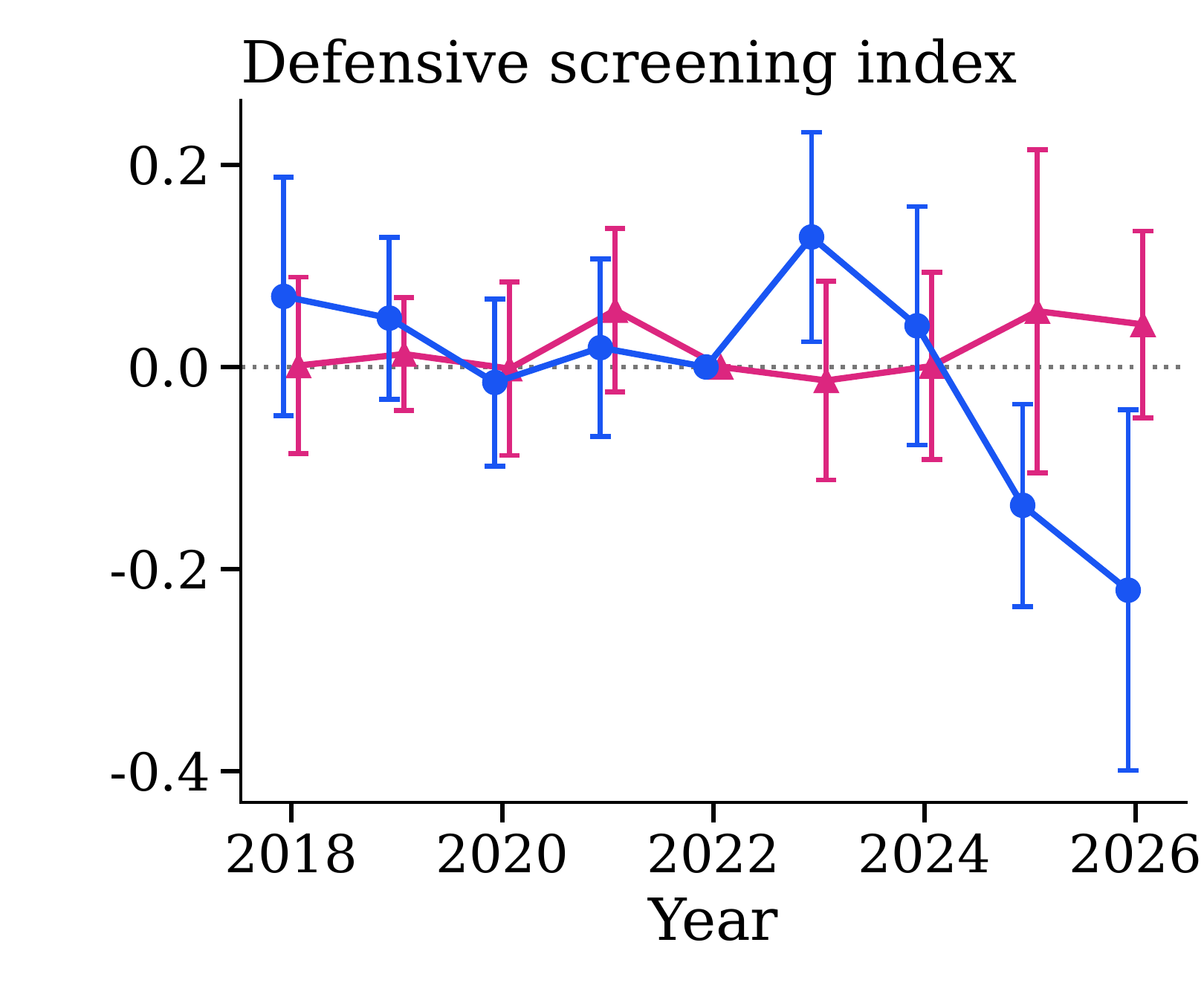}
  \caption{Remote-work exposure}
  \label{fig:defensiveness-remote-exposure}
\end{subfigure}

\begin{subfigure}[t]{0.48\textwidth}
  \centering
  \includegraphics[width=\linewidth]{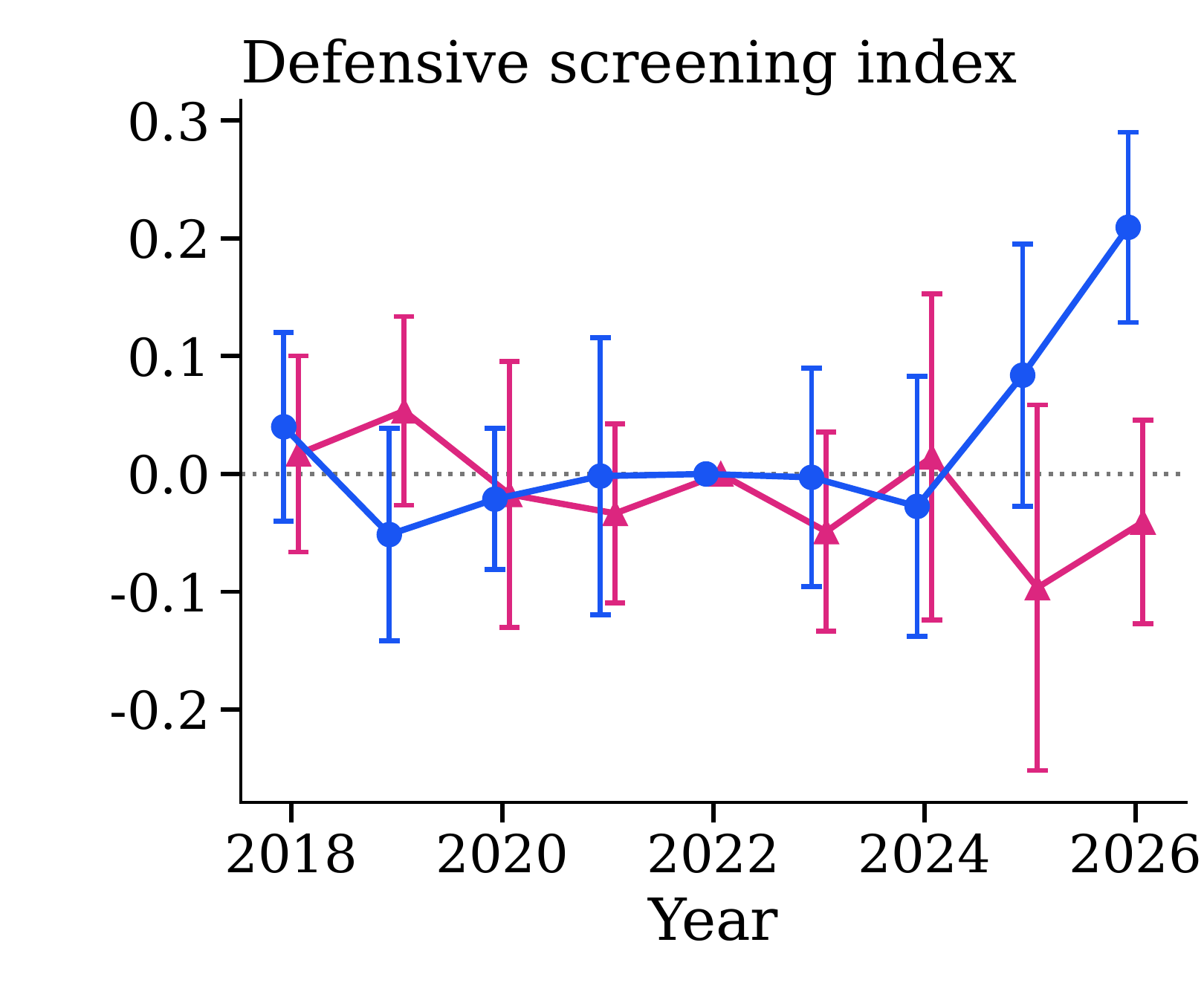}
  \caption{Legibility with AI and remote work controls}
  \label{fig:defensiveness-qd-controls}
\end{subfigure}\hfill
\begin{subfigure}[t]{0.48\textwidth}
  \centering
  \includegraphics[width=\linewidth]{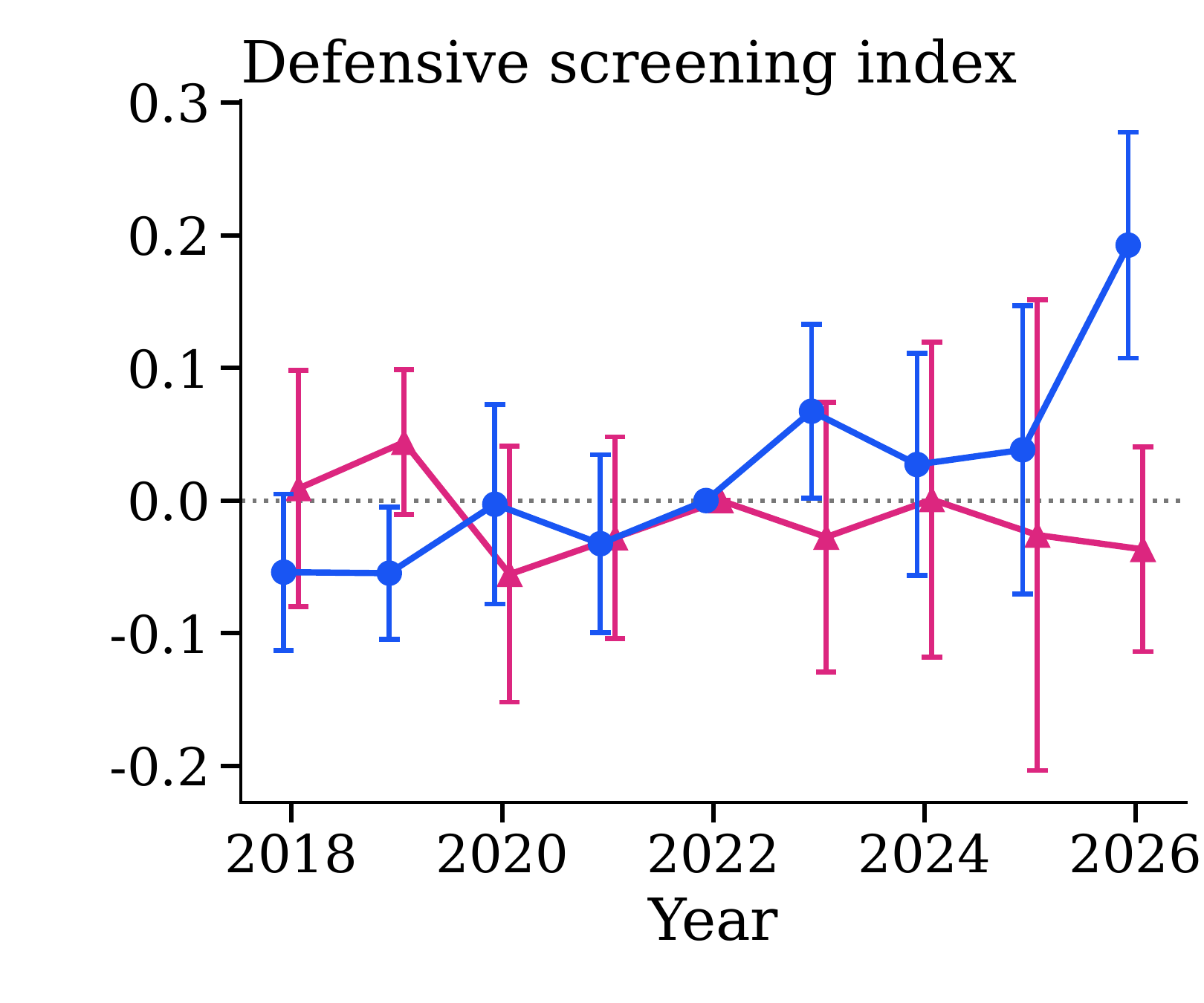}
  \caption{Wage-prediction legibility with AI and remote work controls}
  \label{fig:defensiveness-wage-qd-controls}
\end{subfigure}

\label{fig:signal-erosion-defensiveness-exposure-robustness}

\vspace{0.4em}
\begin{minipage}{0.98\textwidth}
\footnotesize
\textit{Notes:} The panels show event studies similar to Figure~\ref{fig:signal-erosion-defensiveness}. Panel (a) replaces occupation legibility with Anthropic's observed AI exposure; panel (b) replaces it with Dingel--Neiman remote-work exposure. Panel (c) uses the occupation-legibility measure while controlling for both exposures interacted with year. Panel (d) uses the next-wage predictiveness legibility measure also with the same controls. All regressions include O*NET-2 $\times$ NAICS-2 and NAICS-2 $\times$ year fixed effects, equally weight occupation-years, and cluster standard errors at the O*NET-2 level. Error bars are 95\% confidence intervals.
\end{minipage}
\end{figure}

\begin{figure}[!htbp]
\centering
\caption{Measurement of assessment adoption}
\begin{subfigure}[t]{0.48\textwidth}
  \centering
  \includegraphics[width=\linewidth]{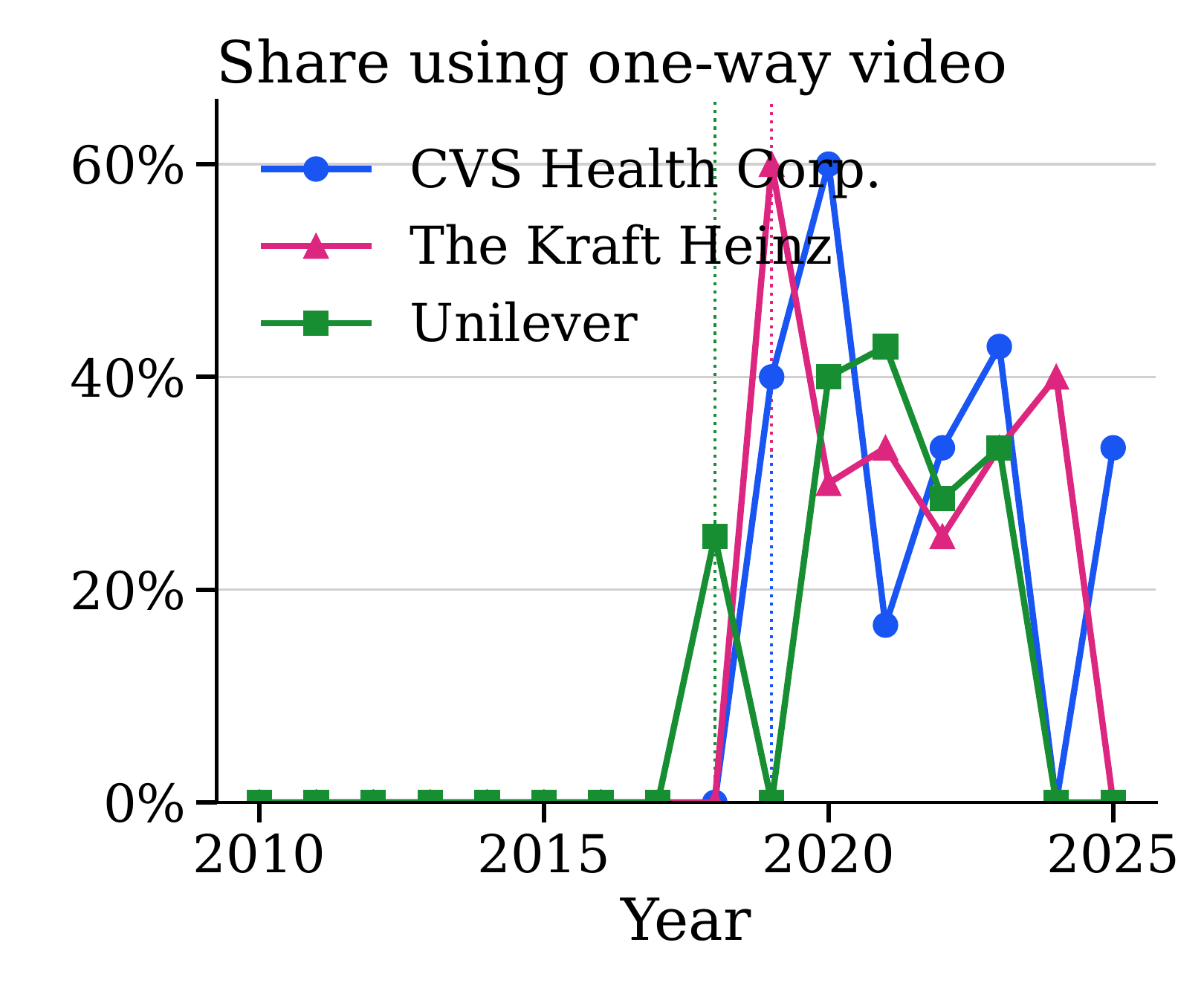}
  \caption{Illustrative one-way-video series}
  \label{fig:assessment-adoption-examples}
\end{subfigure}\hfill
\begin{subfigure}[t]{0.48\textwidth}
  \centering
  \includegraphics[width=\linewidth]{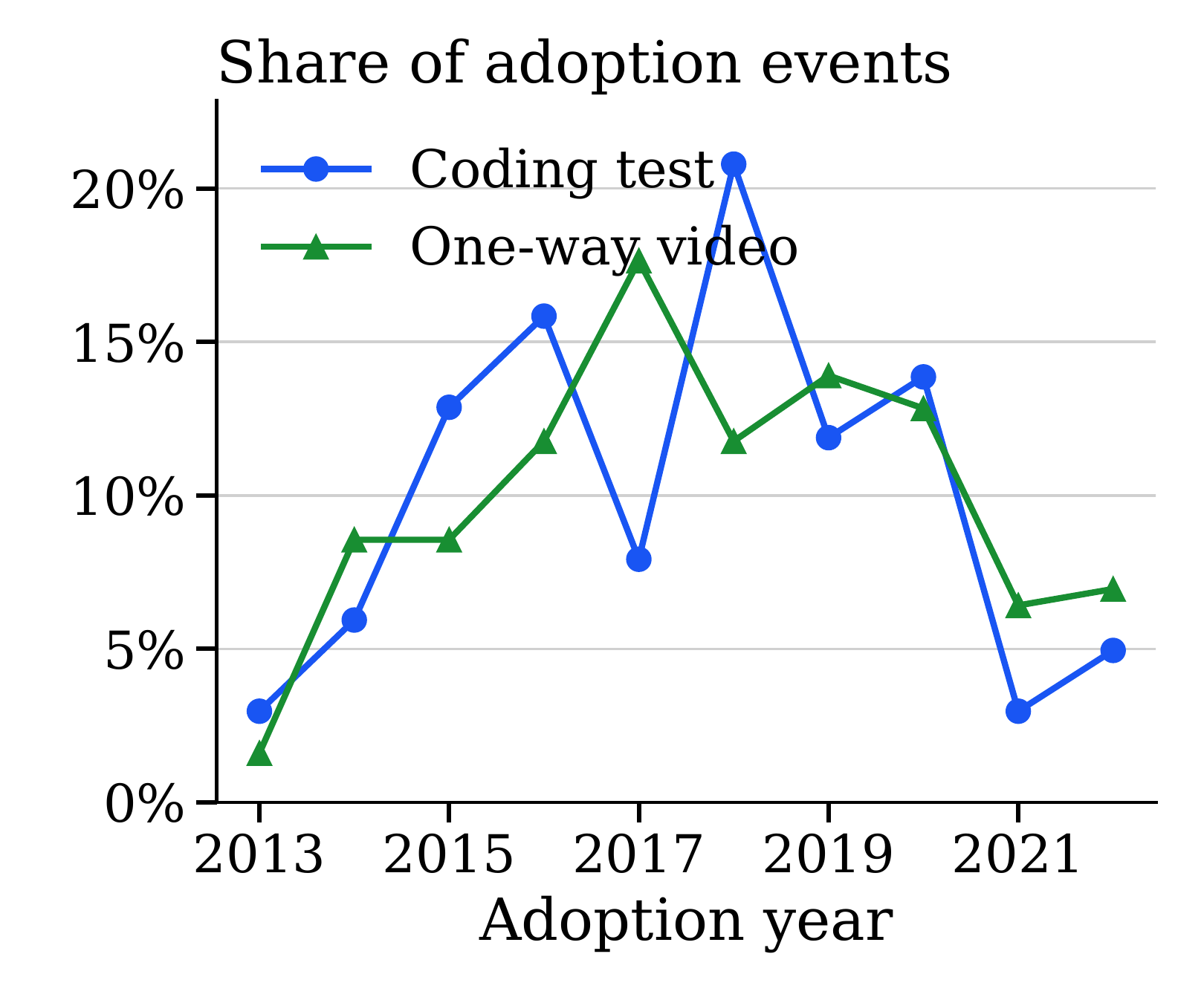}
  \caption{Distribution of adoption years}
  \label{fig:assessment-adoption-years}
\end{subfigure}

\label{fig:assessment-adoption-measurement}

\vspace{0.4em}
\begin{minipage}{0.98\textwidth}
\footnotesize
\textit{Notes:} The figures display assessment adoption patterns. A firm $\times$ O*NET-2 cell adopts an assessment at year $T$ if the share of interviews reporting the assessment is below 10\% at all $t<T$, rises by at least 5 percentage points relative to the prior two-year average, reaches at least 10\%, and remains at or above 10\% in at least three of the four years starting at $T$. Cells must have at least eight years with data and 50 total interviews. Panel (a) shows the share of interviews in the management occupation (O*NET-2 = 11) with one-way video for three example firms. Dotted vertical lines mark event adoption years. Panel (b) shows the adoption-year distributions among treated firm-O*NET-2 cells. Coding tests are for O*NET-2 = 15, and one-way video is for O*NET-2 = 11, 13, 15, 17, 29, 41, 43.
\end{minipage}
\end{figure}

\begin{figure}[!htbp]
\centering
\caption{Hiring effects of assessment adoption: Alternative estimators and adopter size}

\begin{subfigure}[t]{0.48\textwidth}
  \centering
  \includegraphics[width=\linewidth]{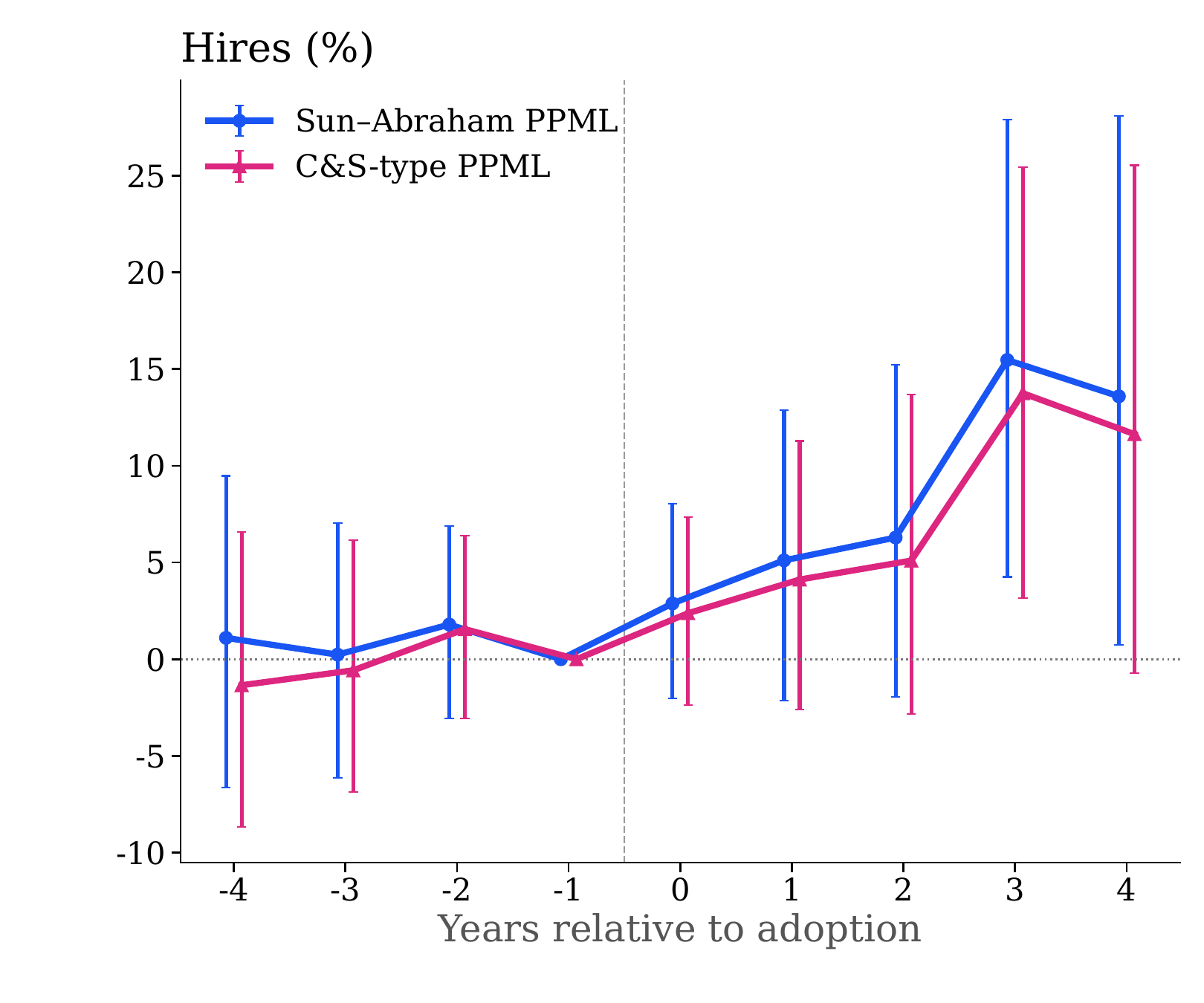}
  \caption{Coding tests: alternative estimators}
  \label{fig:assessment-breadth-alt-coding}
\end{subfigure}\hfill
\begin{subfigure}[t]{0.48\textwidth}
  \centering
  \includegraphics[width=\linewidth]{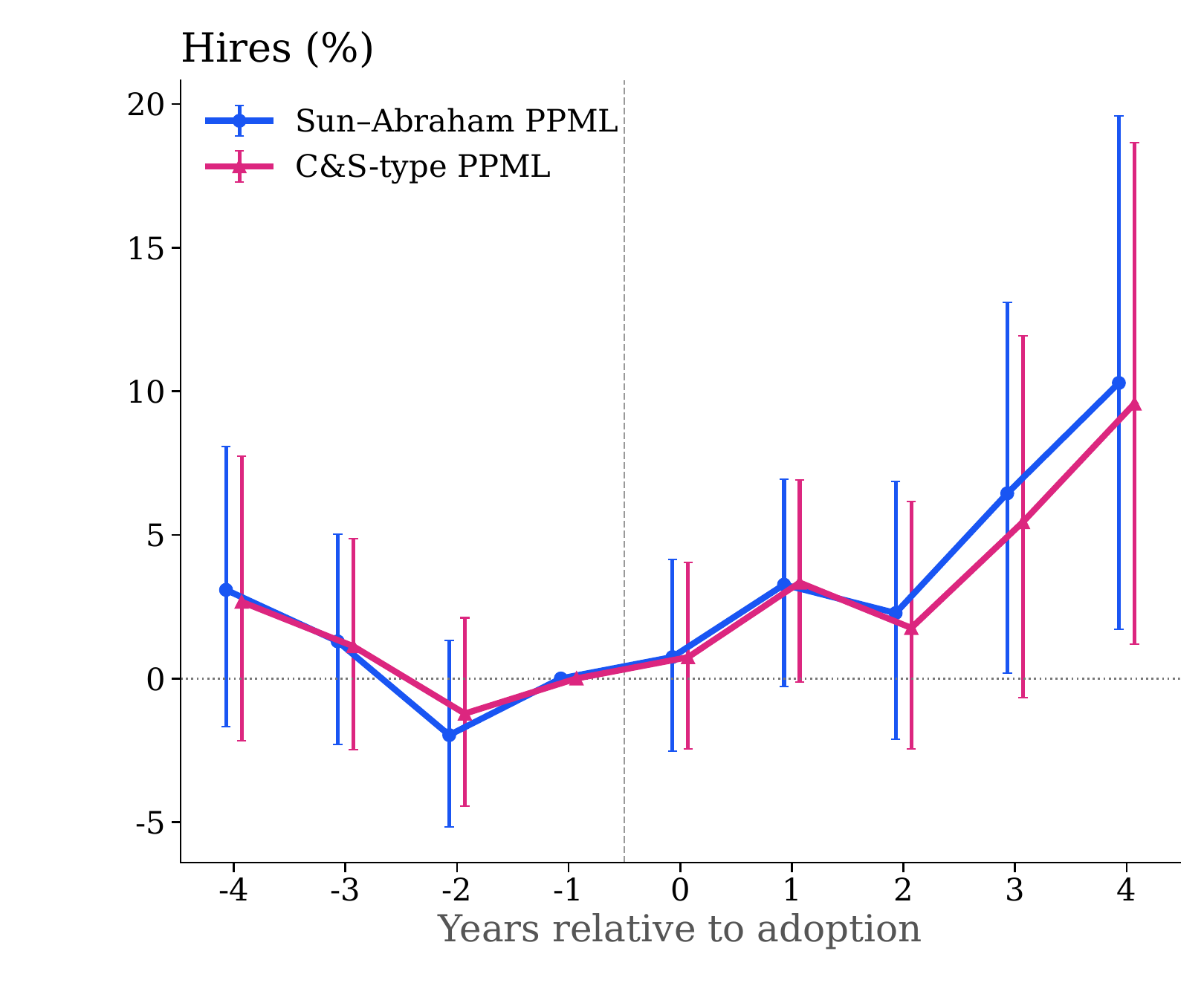}
  \caption{One-way video: alternative estimators}
  \label{fig:assessment-breadth-alt-video}
\end{subfigure}

\begin{subfigure}[t]{0.48\textwidth}
  \centering
  \includegraphics[width=\linewidth]{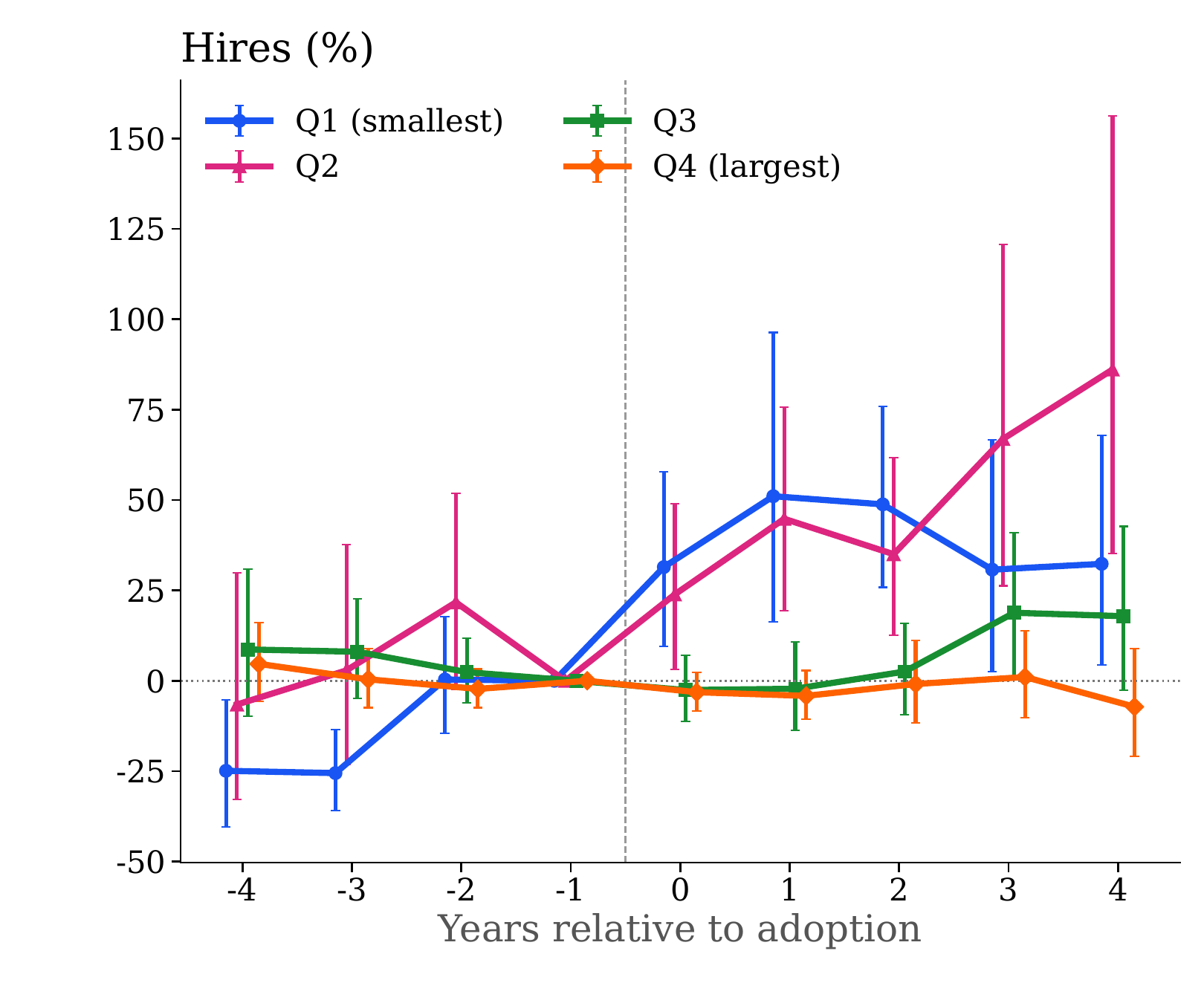}
  \caption{Coding tests: by hire quartile}
  \label{fig:assessment-breadth-size-coding}
\end{subfigure}\hfill
\begin{subfigure}[t]{0.48\textwidth}
  \centering
  \includegraphics[width=\linewidth]{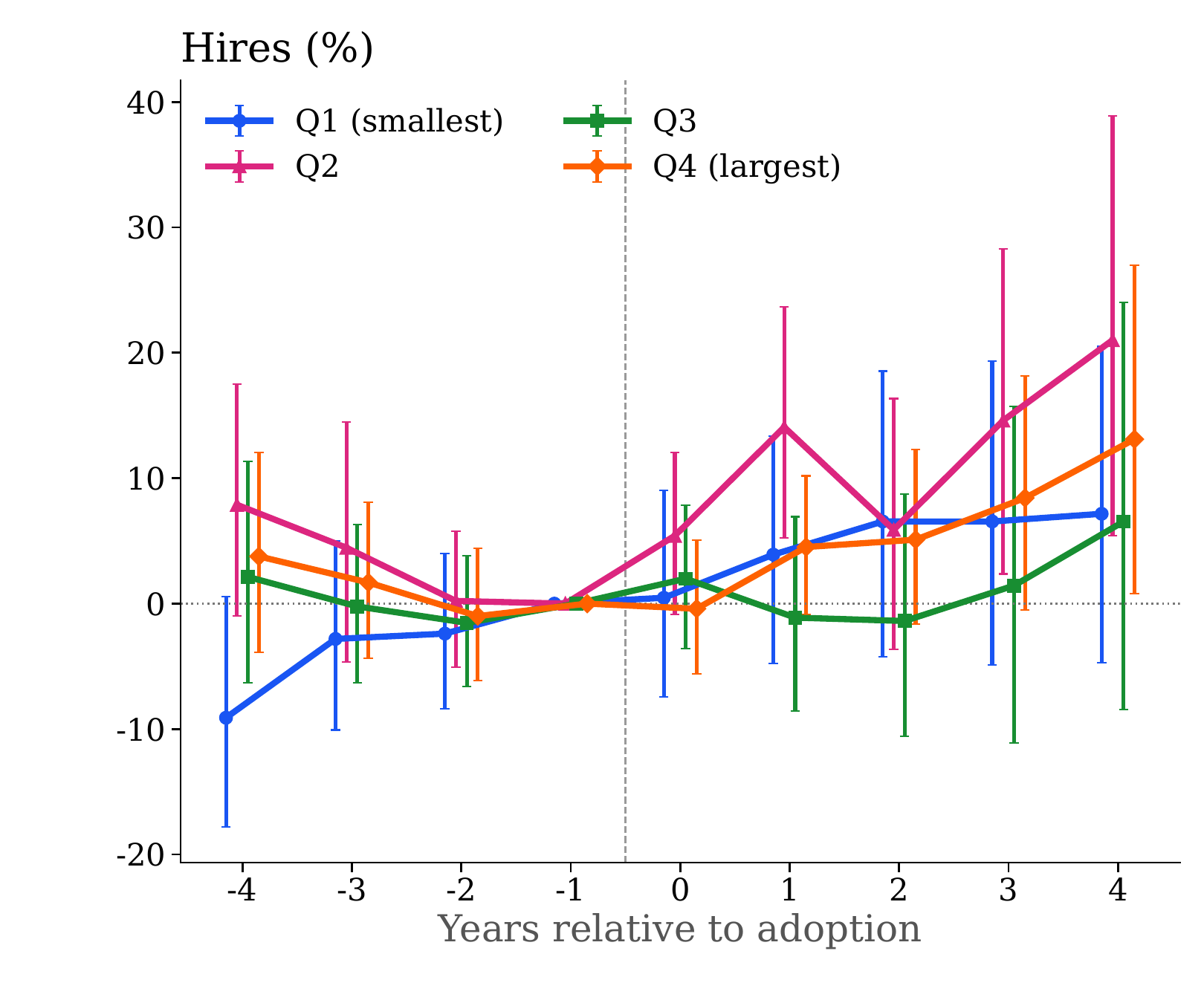}
  \caption{One-way video: by hire quartile}
  \label{fig:assessment-breadth-size-video}
\end{subfigure}

\label{fig:assessment-breadth-alternative-estimators}

\vspace{0.4em}
\begin{minipage}{0.98\textwidth}
\footnotesize
\textit{Notes:} Panels (a)--(d) show effects of coding-test and one-way-video adoption on hires of non-intern workers restricted to Revelio seniorities 1--3. All panels use the same adoption events constructed from Glassdoor interview data and matches adopters with never-adopters at the firm--occupation level. We match exactly on adoption year, O*NET-2 occupation, and NAICS-2 industry, then select the 3--10 nearest neighbors within 2 standard deviations by mean log interview reports in years $-3$ to $-1$. Panels (a) and (b) compare Sun--Abraham with Callaway--Sant'Anna estimators. The former directly uses the Sun--Abraham PPML specification; the latter uses a Callaway-Sant'Anna-type estimator estimates each event year coefficient for each cohort by PPML against the matched sample and then averages across cohorts. Panels (c) and (d) estimate matched stacked PPML models separately by the quartile of adopters' mean annual hires over years $-3$ to $-1$; Q1 contains the smallest adopters and Q4 the largest. All models cluster standard errors by firm. Points show the percent change in hires calculated as $100(\exp(\hat{\beta})-1)$ and the 95\% confidence intervals are converted the same way.
\end{minipage}
\end{figure}

\begin{figure}[!htbp]
\centering
\caption{Aggregate labor-market dynamism}
\begin{subfigure}[t]{0.48\textwidth}
  \centering
  \includegraphics[width=\linewidth]{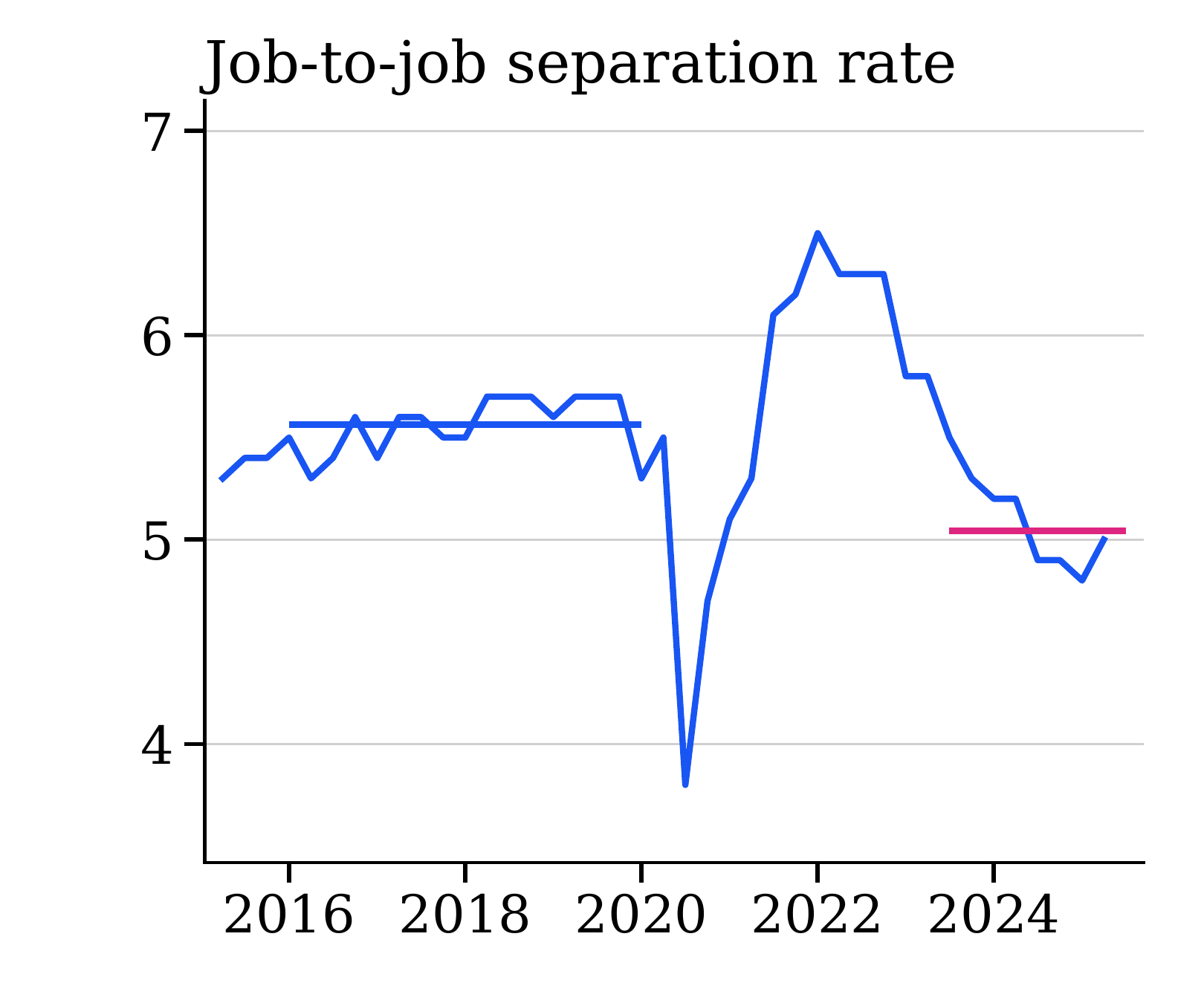}
  \caption{Job-to-job separation rate}
  \label{fig:aggregate-job-to-job-separation}
\end{subfigure}\hfill
\begin{subfigure}[t]{0.48\textwidth}
  \centering
  \includegraphics[width=\linewidth]{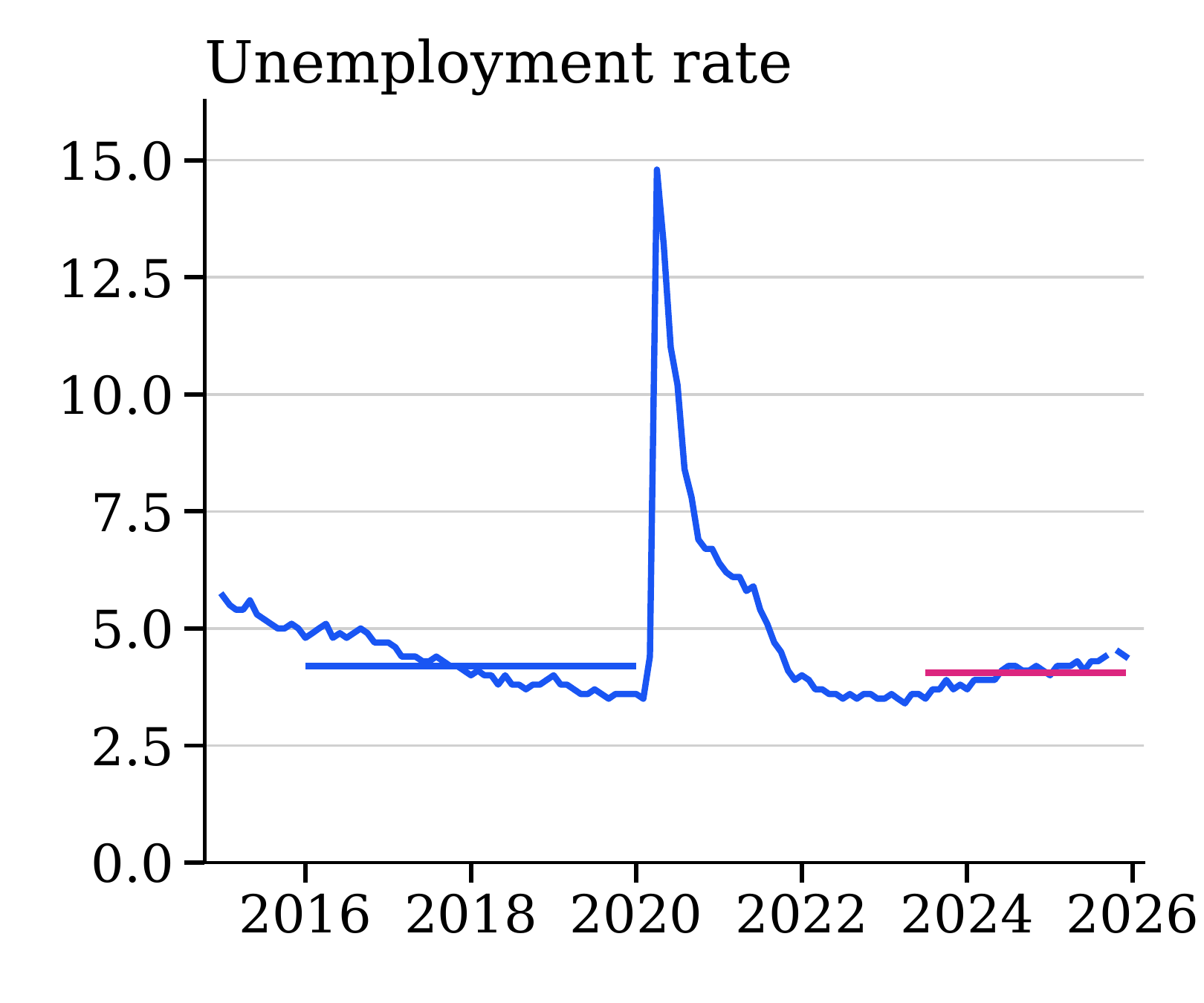}
  \caption{Unemployment rate}
  \label{fig:aggregate-unemployment-rate}
\end{subfigure}

\label{fig:aggregate-labor-market-changes}

\vspace{0.4em}
\begin{minipage}{0.98\textwidth}
\footnotesize
\textit{Notes:} Panel (a) plots the seasonally adjusted national job-to-job separation rate from LEHD. Panel (b) plots the seasonally adjusted U.S. unemployment rate from FRED. The horizontal segments show the 2016--2019 mean and the mean from 2023Q3 to 2025Q1 for separation rate and 2025Q4 for unemployment.
\end{minipage}
\end{figure}

\begin{figure}[!htbp]
\centering
\caption{Robustness to occupation-specific experience}
\includegraphics[width=0.98\textwidth]{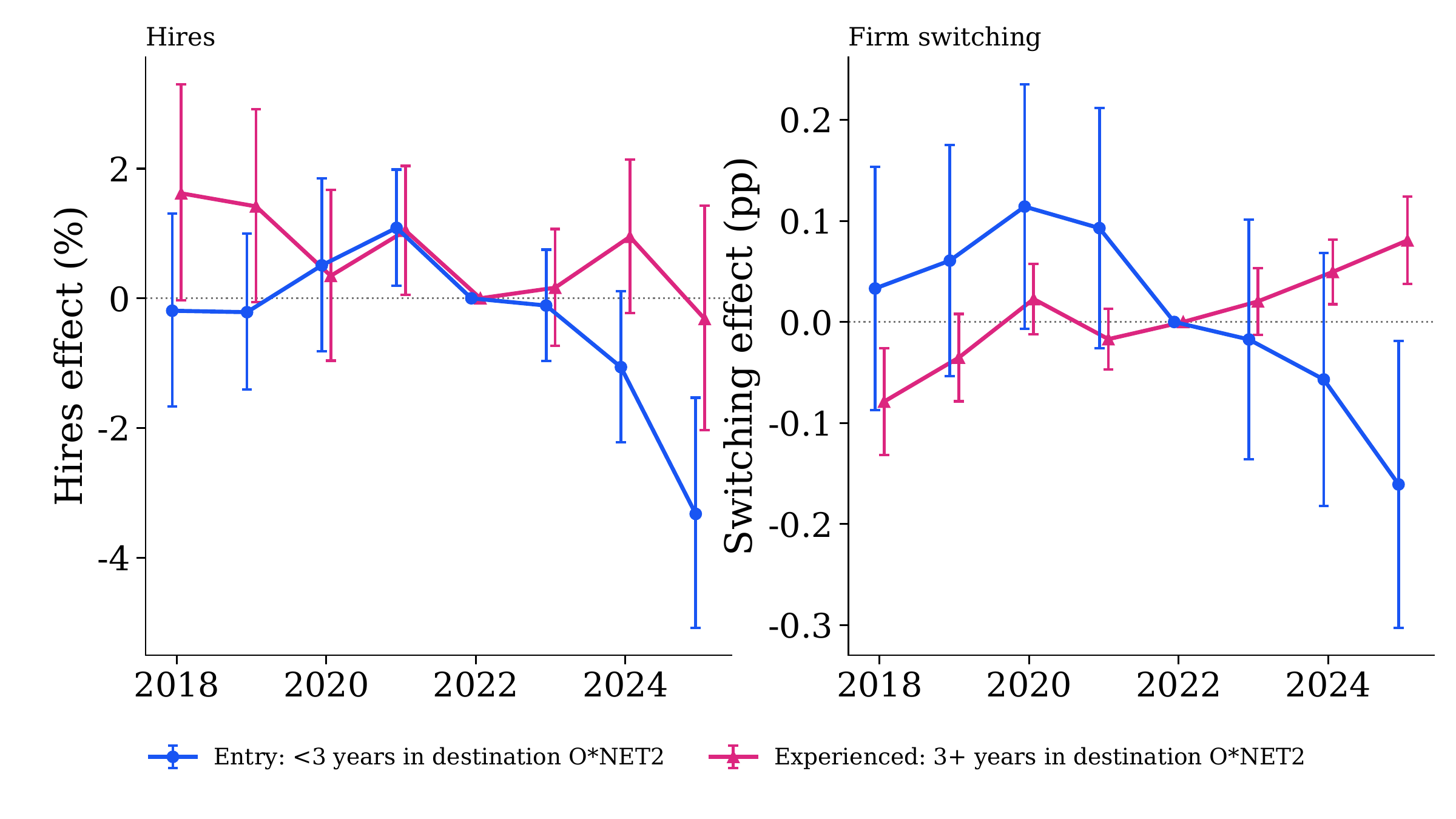}
\label{fig:signal-erosion-same-occupation-experience}

\vspace{0.4em}
\begin{minipage}{0.98\textwidth}
\footnotesize
\textit{Notes:} The figure re-estimates Figure~\ref{fig:signal-erosion-dynamism} after defining experience as a worker's number of completed years in the destination O*NET-2 occupation rather than total observed career experience. It uses the detailed-O*NET legibility measure that pools experience levels. Regressions use detailed occupation-by-NAICS2 cells, occupation-by-NAICS2 and NAICS2-by-year fixed effects, equal cell weights, and 2022 as the reference year. Firm switches require non-overlapping spells separated by no more than 365 days. Standard errors are clustered at the detailed O*NET level. Error bars are 95\% confidence intervals.
\end{minipage}
\end{figure}

\begin{figure}[!htbp]
\centering
\caption{Robustness to AI exposure and remote work}
\includegraphics[width=0.98\textwidth]{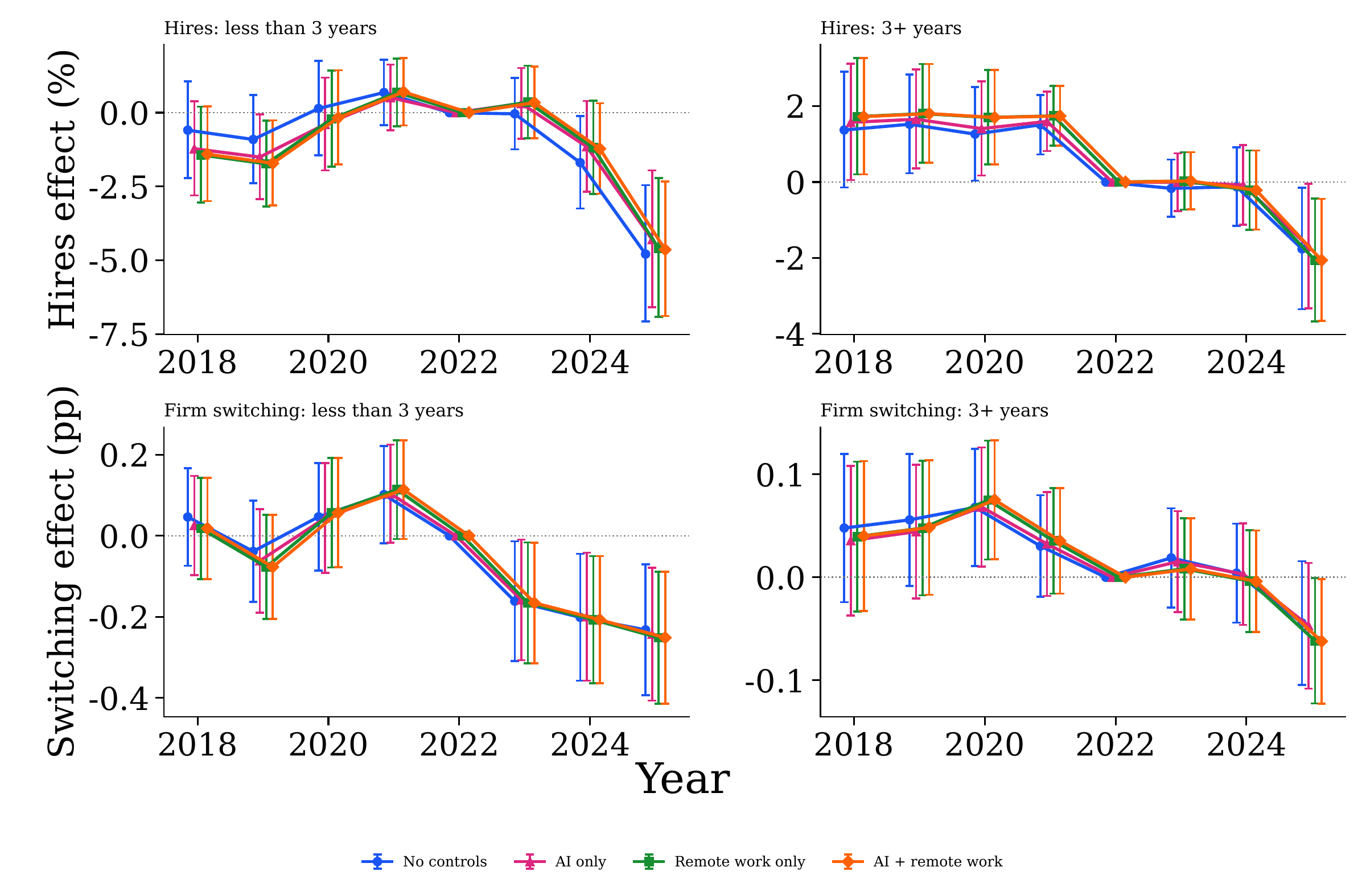}
\label{fig:signal-erosion-dynamism-exposure-controls}

\vspace{0.4em}
\begin{minipage}{0.98\textwidth}
\footnotesize
\textit{Notes:} The figure reproduces Figure~\ref{fig:signal-erosion-dynamism} except adding controls. The four displayed series are no controls, AI exposure interacted with year, remote-work exposure interacted with year, and both AI and remote-work exposure interacted with year. All specifications use the detailed-occupation legibility measure estimated by pooling workers across experience levels, occupation-by-NAICS2 cells, occupation-by-NAICS2 and NAICS2-by-year fixed effects, and equal cell weights. The left panels look at outcomes for workers with less than three years of experience and the right panels look at workers with 3+ years of experience. The top panels look at at the effect on hires and the bottom panels look at effects on switching rates. Error bars are pointwise 95\% confidence intervals clustered by detailed occupation.
\end{minipage}
\end{figure}

\begin{figure}[!htbp]
\centering
\caption{Robustness of hiring and firm-switching effects}
\begin{subfigure}[t]{0.96\textwidth}
  \centering
  \includegraphics[width=\linewidth]{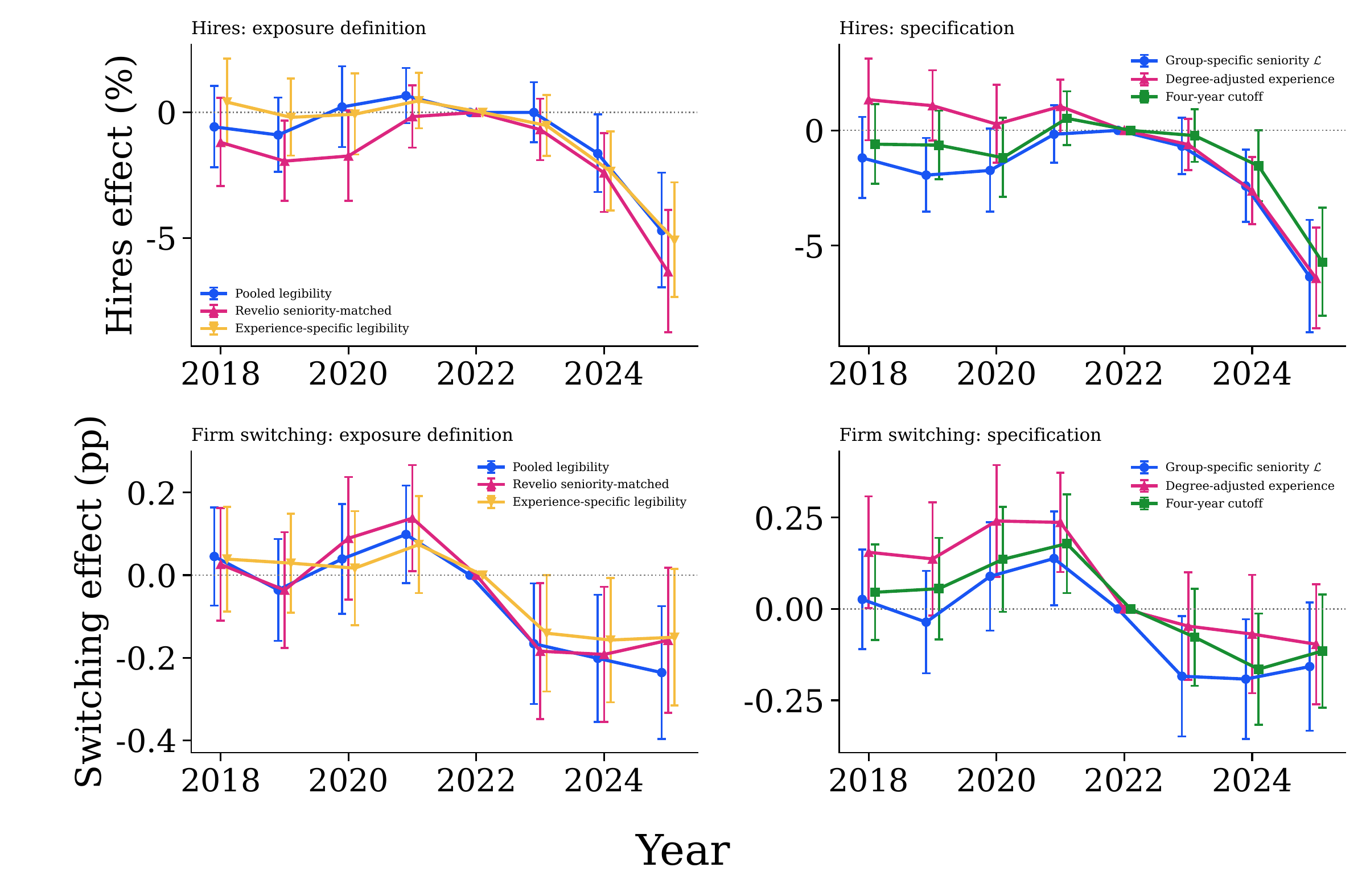}
  \caption{Entry-level}
  \label{fig:signal-erosion-dynamism-robustness-entry}
\end{subfigure}
\label{fig:signal-erosion-dynamism-robustness}

\vspace{0.4em}
\begin{minipage}{0.98\textwidth}
\footnotesize
\textit{Notes:} The figures show alternate detailed-occupation specifications for Figure~\ref{fig:signal-erosion-dynamism}. Panel (a) is limited to workers with less than three years of total observed career experience and panel (b) to workers with at least three years. The top rows use hires as the outcome and the bottom rows use firm-switching rates. The left column compares the pooled all-experience legibility measure with group-specific seniority legibility, seniority-1 legibility assigned to both samples, and the experienced-seniority legibility assigned to both samples. The right column uses group-specific seniority legibility and varies whether industries are pooled, years of experience by years since the last bachelor's degree, and the experience cutoff period. All regressions cluster standard errors by detailed occupation. Error bars are 95\% confidence intervals.
\end{minipage}
\end{figure}

\begin{figure}[!htbp]
\centering
\ContinuedFloat
\caption{Robustness of hiring and firm-switching effects (continued)}
\begin{subfigure}[t]{0.96\textwidth}
  \centering
  \includegraphics[width=\linewidth]{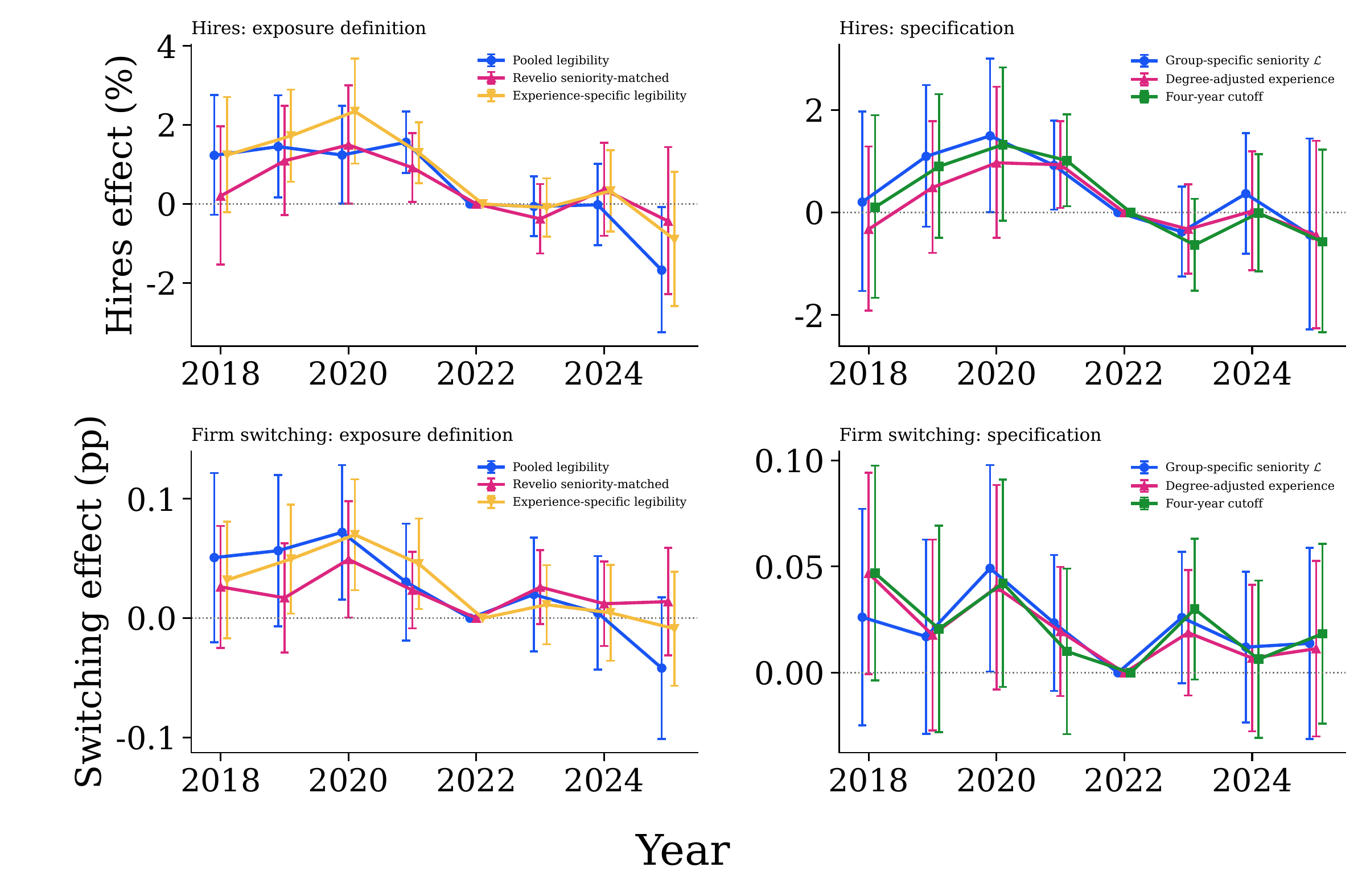}
  \caption{Experienced}
  \label{fig:signal-erosion-dynamism-robustness-experienced}
\end{subfigure}

\vspace{0.4em}
\begin{minipage}{0.98\textwidth}
\footnotesize
\textit{Notes:} The figures show alternate detailed-occupation specifications for Figure~\ref{fig:signal-erosion-dynamism}. Panel (a) is limited to workers with less than three years of total observed career experience and panel (b) to workers with at least three years. The top rows use hires as the outcome and the bottom rows use firm-switching rates. The left column compares the preferred pooled all-experience legibility measure with group-specific seniority legibility, seniority-1 legibility assigned to both samples, and the experienced-seniority legibility assigned to both samples. The right column uses group-specific seniority legibility and varies industry pooling, degree-adjusted experience, and the experience cutoff. All regressions use 2022 as the reference year and cluster standard errors by detailed occupation. Error bars are 95\% confidence intervals.
\end{minipage}
\end{figure}

\begin{figure}[!htbp]
\centering
\caption{Robustness to alternative firm-switch definitions}
\includegraphics[width=0.98\textwidth]{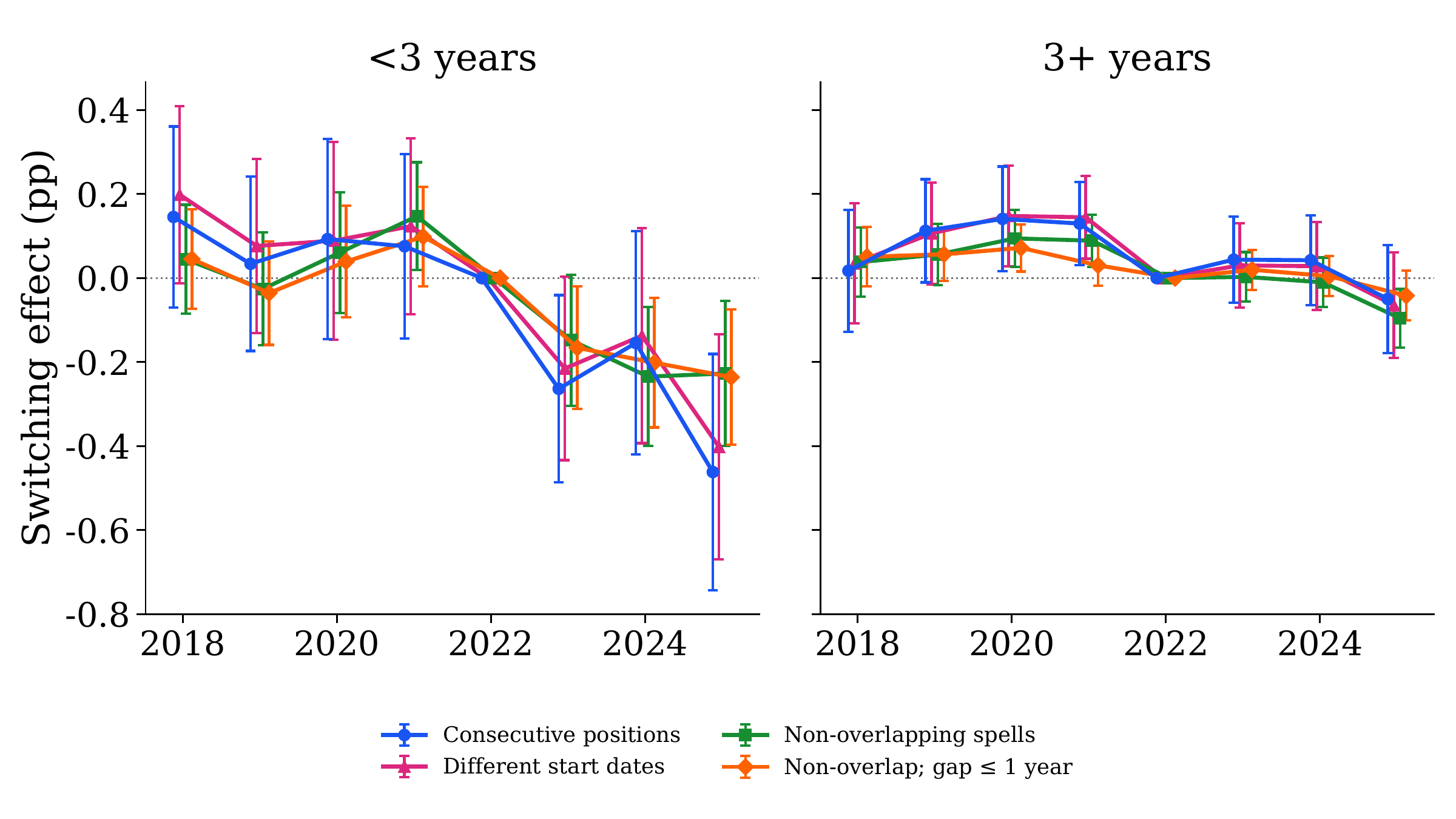}
\label{fig:signal-erosion-switch-definitions}

\vspace{0.4em}
\begin{minipage}{0.98\textwidth}
\footnotesize
\textit{Notes:} The figure varies the numerator of the destination-occupation firm-switching rate while holding the denominator and the Figure~\ref{fig:signal-erosion-dynamism} regression specification fixed. Consecutive positions count a move when the destination position is at a different firm even if it begins on the same date. Different start dates additionally requires the start date of the destination position to be after the start date of the origin position. Non-overlapping spells requires the start date of the destination position to be after the end date of the origin position. The baseline definition used in Figure~\ref{fig:signal-erosion-dynamism} further restricts the gap to no more than 365 days. Regressions use the detailed-O*NET legibility measure pooled across experience levels, detailed occupation-by-NAICS2 and NAICS2-by-year fixed effects, equal cell weights, and cluster standard errors at the detailed O*NET level. Error bars are 95\% confidence intervals.
\end{minipage}
\end{figure}

\begin{figure}[!htbp]
\centering
\caption{Hiring effects, sensitivity to weighting, by worker experience}
\includegraphics[width=0.98\textwidth]{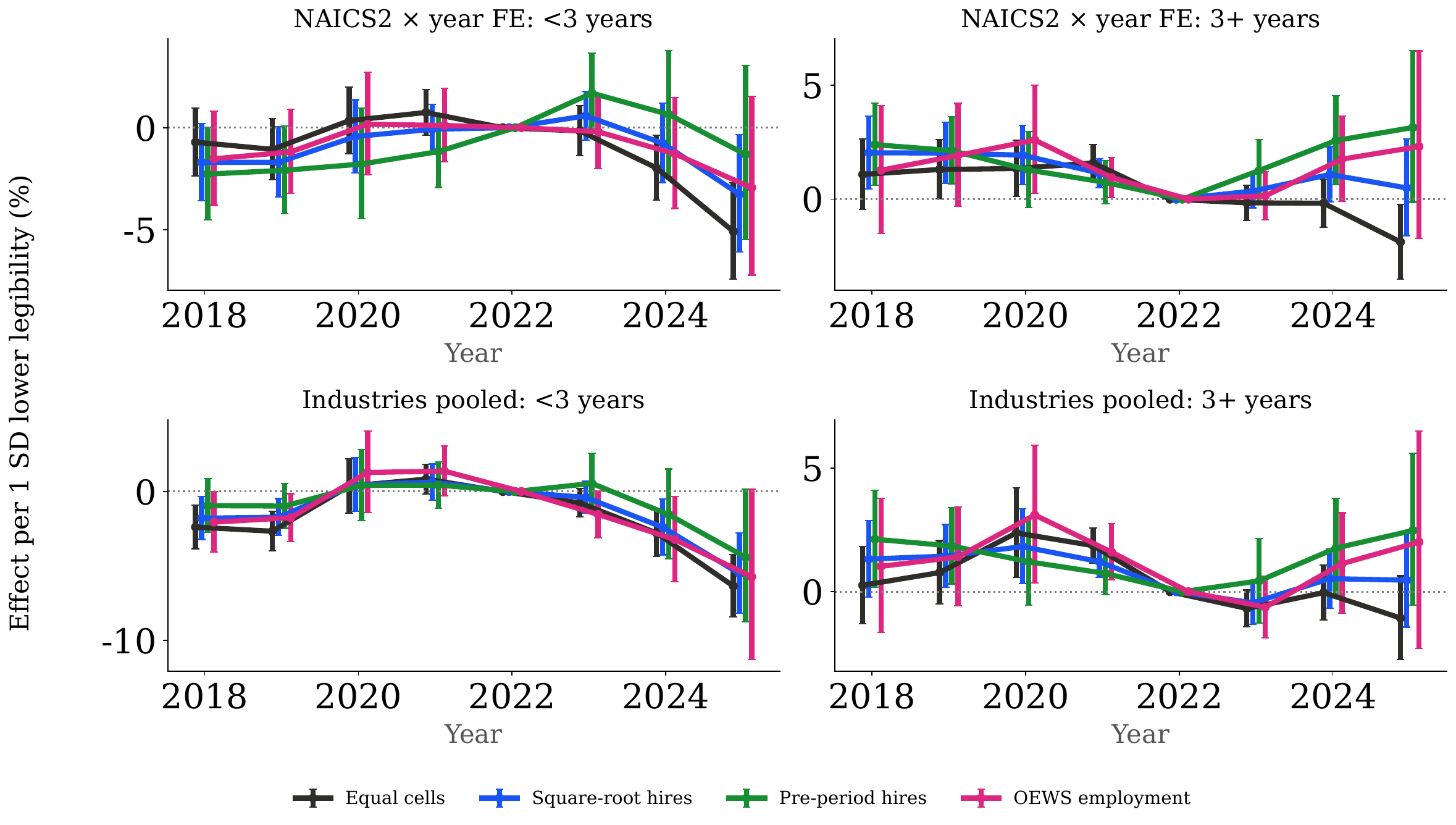}
\label{fig:signal-erosion-dynamism-weighting}

\vspace{0.4em}
\begin{minipage}{0.98\textwidth}
\footnotesize
\textit{Notes:} The figure re-estimates the hiring event studies in Figure~\ref{fig:signal-erosion-dynamism} using a legibility measure at the detailed-O*NET level that pools all seniority groups. The top row uses detailed occupation-by-NAICS2 cells, cell fixed effects, and NAICS2-by-year fixed effects. The bottom row pools hires to detailed occupation-year cells and includes detailed-occupation and year fixed effects. Different colors weight cells by the square root or level of 2018--2022 Revelio hires, or weight by May 2022 national OEWS employment. For the top-row OEWS specification, each six-digit SOC employment total is allocated across its detailed O*NET-by-industry cells using fixed 2018--2022 Revelio hire shares. The bottom row uses OEWS 6-digit SOC counts allocated across detailed-O*NET cells using Revelio hire shares. Standard errors clustered at the detailed occupation level. Error bars are 95\% confidence intervals.
\end{minipage}
\end{figure}

\begin{figure}[!htbp]
\centering
\caption{Leave-one-occupation-out estimates for hiring by worker experience}
\includegraphics[width=0.90\textwidth]{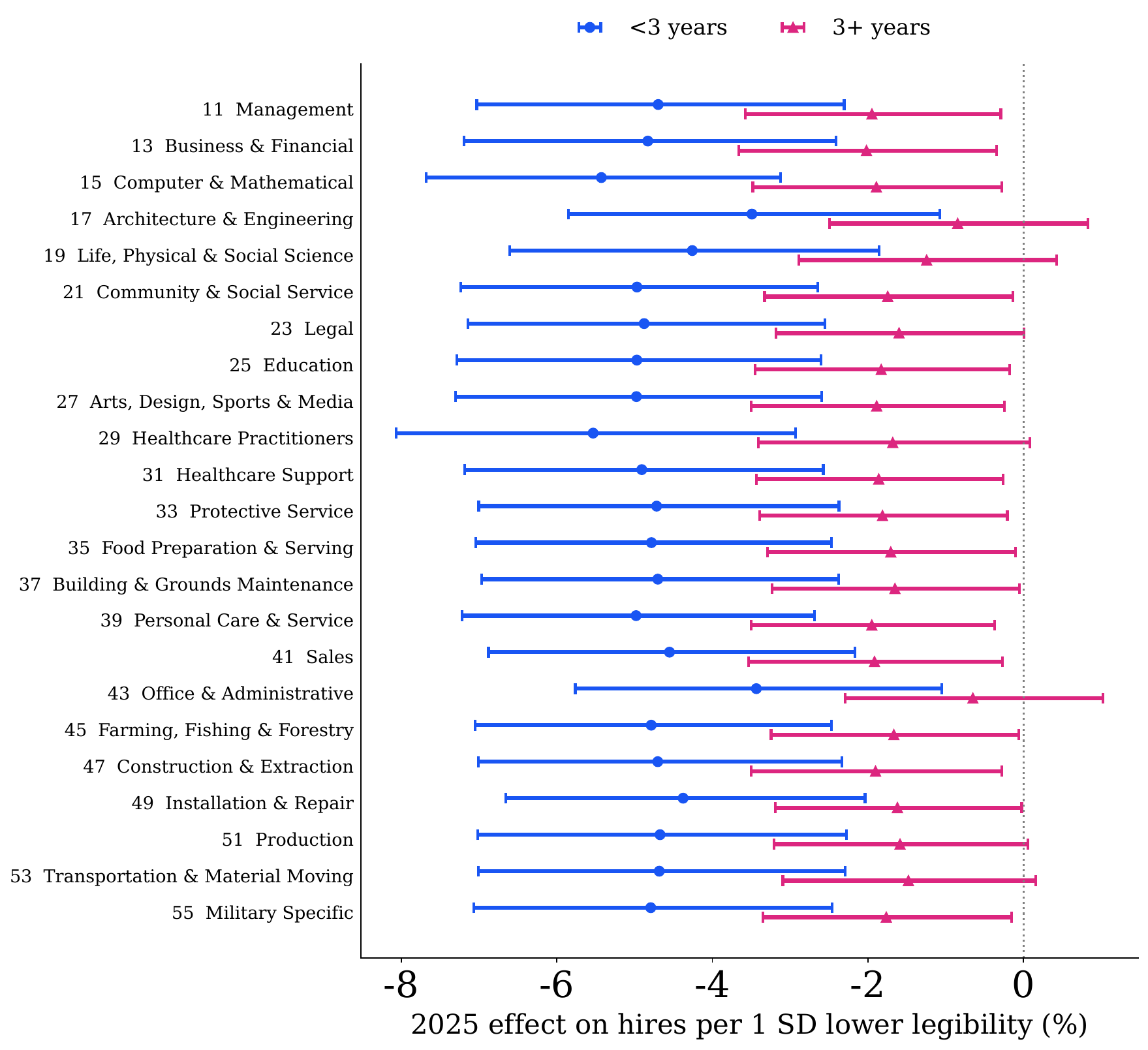}
\label{fig:signal-erosion-dynamism-leave-one-out}

\vspace{0.4em}
\begin{minipage}{0.98\textwidth}
\footnotesize
\textit{Notes:} The figure shows the 2025 hiring coefficient from the experience-based Figure~\ref{fig:signal-erosion-dynamism} specification after omitting the indicated O*NET2 occupation family and re-estimating the event study. Workers are split into groups by completed years of career experience. Legibility is measured at the detailed-occupation level. Regressions are at the occupation-by-NAICS2 level, use cell and NAICS2-by-year fixed effects, equally weight cells, use 2022 as the reference year, and cluster standard errors by detailed occupation. Error bars are 95\% confidence intervals.
\end{minipage}
\end{figure}

\begin{figure}[!htbp]
\centering
\caption{Historical recession placebos for CPS hiring event study}
\begin{subfigure}[t]{0.96\textwidth}
  \centering
  \includegraphics[width=\linewidth,height=0.85\textheight,keepaspectratio]{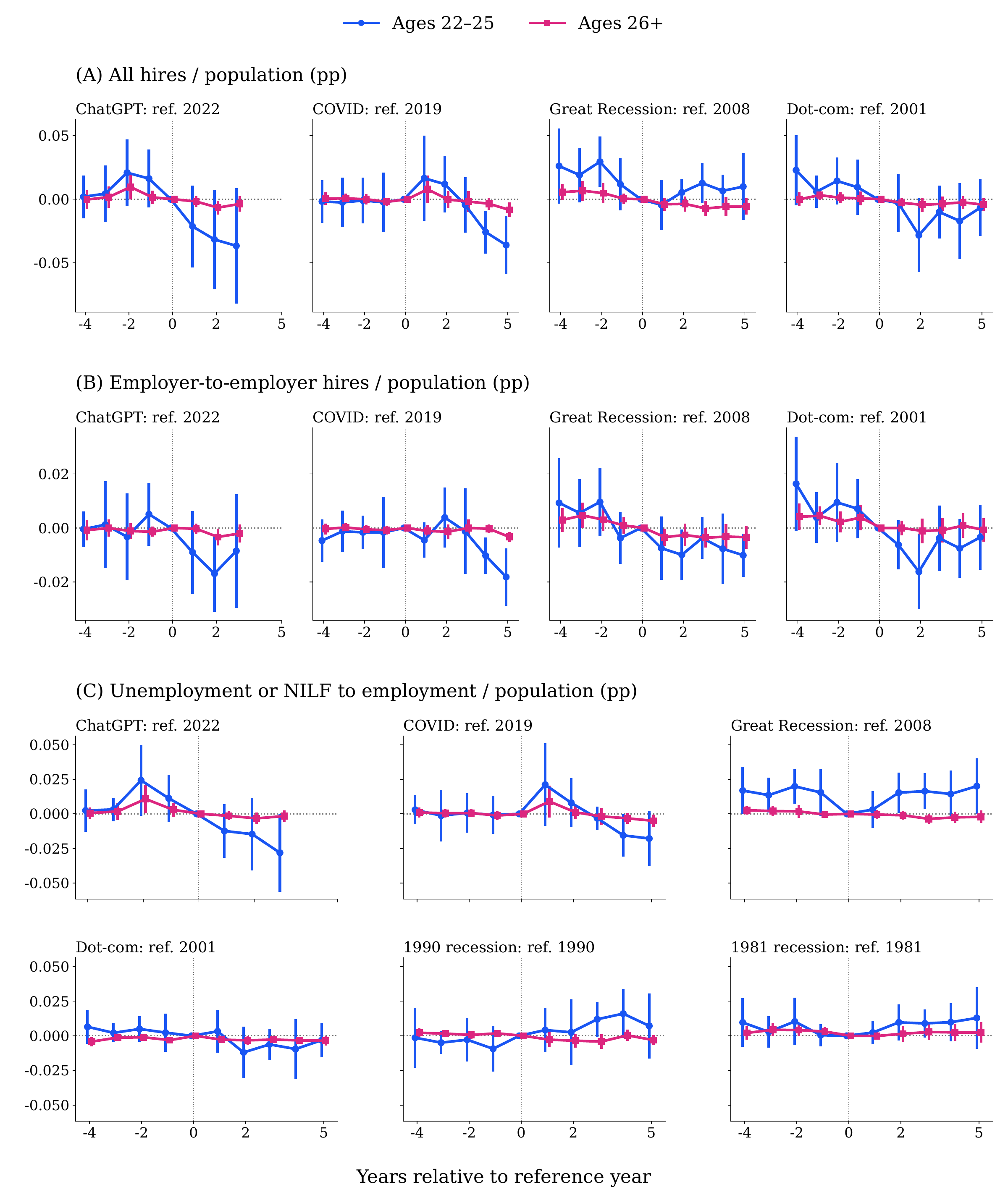}
  \caption{All hires and job-to-job transitions}
  \label{fig:cps-hiring-age-signal-erosion}
\end{subfigure}
\label{fig:cps-hiring-age}

\vspace{0.4em}
\begin{minipage}{0.98\textwidth}
\footnotesize
\textit{Notes:} The panels show annual event studies for CPS hiring flows into employment around 2022 and alternative historical recessions. Specifications use the pooled legibility measure for both experience groups. Panel (A) uses total hires, panel (B) uses employer-to-employer transitions and panel (C) uses hires from unemployment or from outside the labor force.  Panels (A)--(B) start in 2001 since the CPS employer change qeustion started in 1994. Flows are divided the population size in the indicated age group. Exposure to signal erosion is given by the negative standardized legibility within each age group and exposure definition. Regressions include O*NET-2 and year fixed effects, equally weight O*NET-2-by-year cells, and cluster standard errors at the O*NET-2 level. Error bars are 95\% confidence intervals.
\end{minipage}
\end{figure}
\begin{figure}[!htbp]
\centering
\caption{Observed and counterfactual changes in entry-level hiring by occupation}
\includegraphics[width=0.98\textwidth]{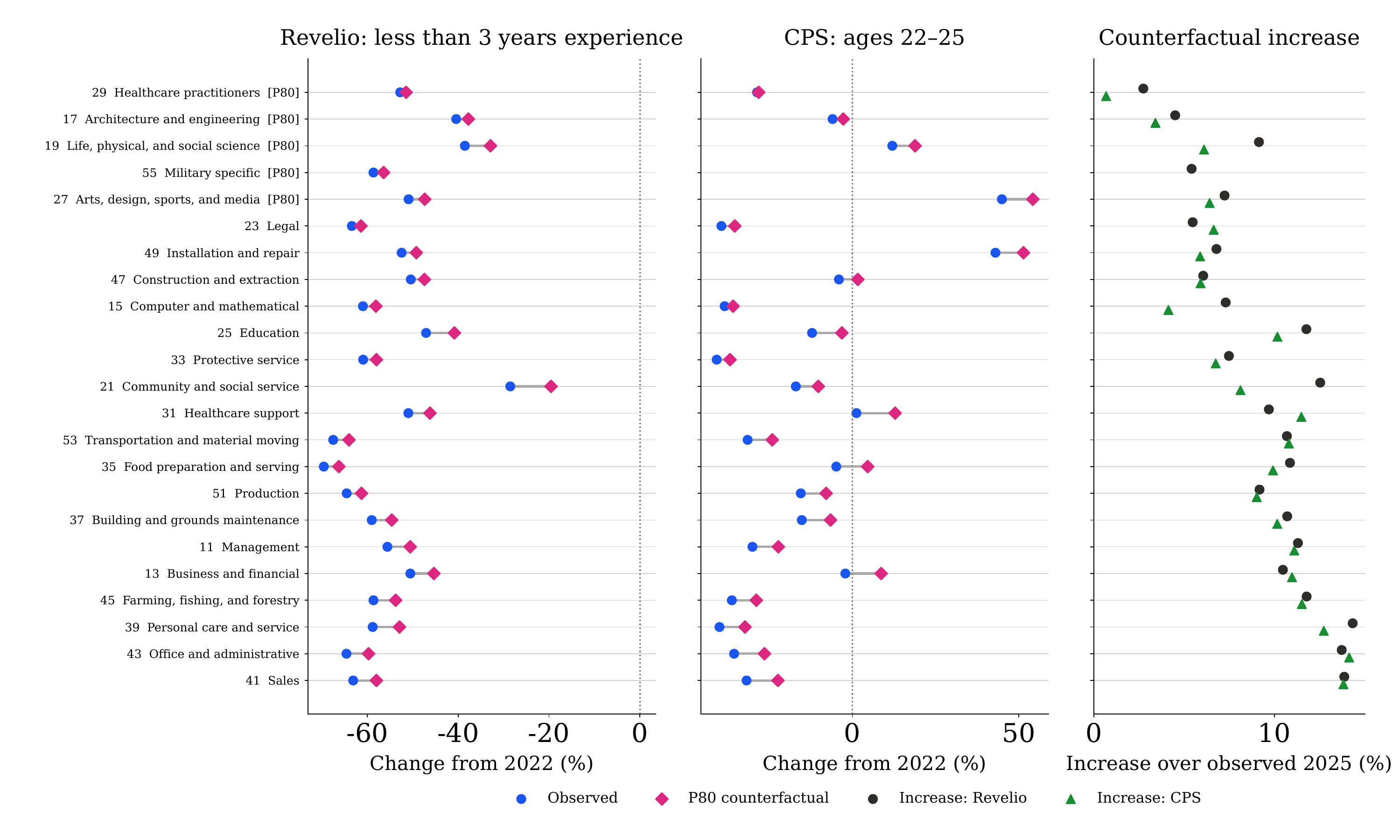}
\label{fig:onet2-hiring-counterfactuals}

\vspace{0.4em}
\begin{minipage}{0.98\textwidth}
\footnotesize
\textit{Notes:} The first two panels compare the observed 2022--2025 change in entry-level hiring with the 80th percentile legibility counterfactual for each two-digit O*NET occupation. The final panel reports the percent difference in 2025 counterfactual hiring vs the observed 2025 level. Occupations are ordered from lowest to highest mean legibility. The 80th percentile cutoff identifies detailed-occupations in the top quintile by mean legibility. We raise the legibility score for detailed occupations below this cutoff to the mean score of the top quintile before re-aggregating to the O*NET-2 level. As a result, it is possible for an O*NET-2 group to move under the counterfactual if it contains detailed occupations below the cutoff. The Revelio panel defines entry-level workers as workers with less than three years of experience since their first job and aggregates hire counts over the occupation by industry cells used in Figure~\ref{fig:signal-erosion-dynamism}. The CPS panel defines entry-level workers as aged 22--25. We use the detailed-SOC score if available and the O*NET-2 score otherwise. In both panels, the counterfactual applies the 2025 log-hiring coefficient from Figure~\ref{fig:signal-erosion-dynamism}. CPS data ends in 2025H1.
\end{minipage}
\end{figure}

\begin{figure}[!htbp]
\centering
\caption{Correlation between occupation legibility and posting verifiability}
\includegraphics[width=0.90\textwidth]{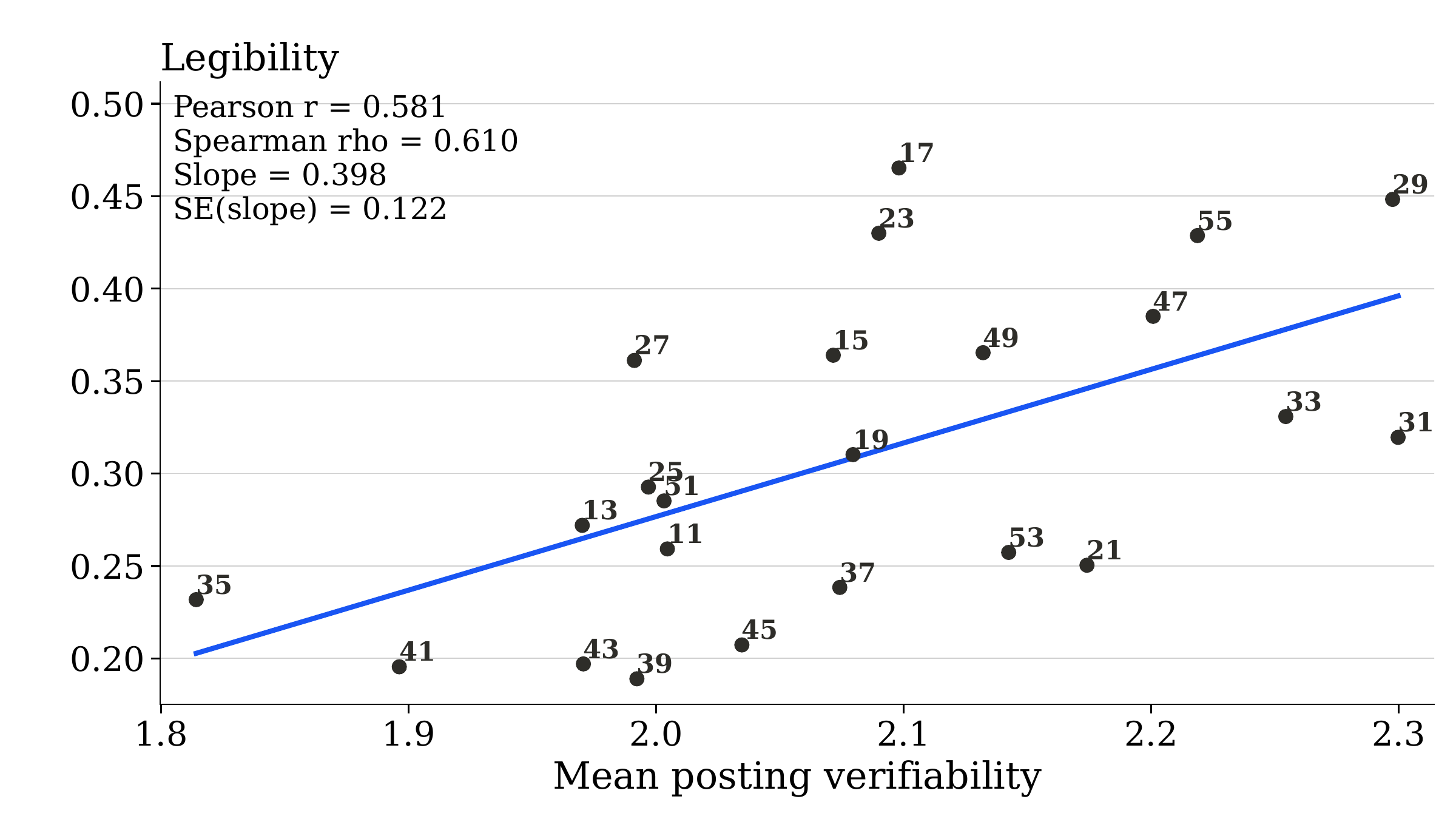}
\label{fig:qualification-distinctiveness-validation}

\vspace{0.4em}
\begin{minipage}{0.98\textwidth}
\footnotesize
\textit{Notes:} The figure plots the occupation-level entry-level legibility measure against the mean verifiability of entry-level job-posting requirements at the O*NET-2 level. We rate each requirement for a given job on the following scale: 0 (not meaningfully assessable), 1 (assessable indirectly through an interview or other costly means), 2 (assessable through a test), 3 (objectively verifiable). Scores are averaged across requirements within postings and then across detailed occupations within an O*NET-2 group weighted by pre-GPT hires. Occupations receive equal weight in the plot.
\end{minipage}
\end{figure}

\begin{figure}[!htbp]
\centering
\caption{Aggregate changes in defensiveness-index components}
\begin{subfigure}[t]{0.48\textwidth}
  \centering
  \includegraphics[width=\linewidth]{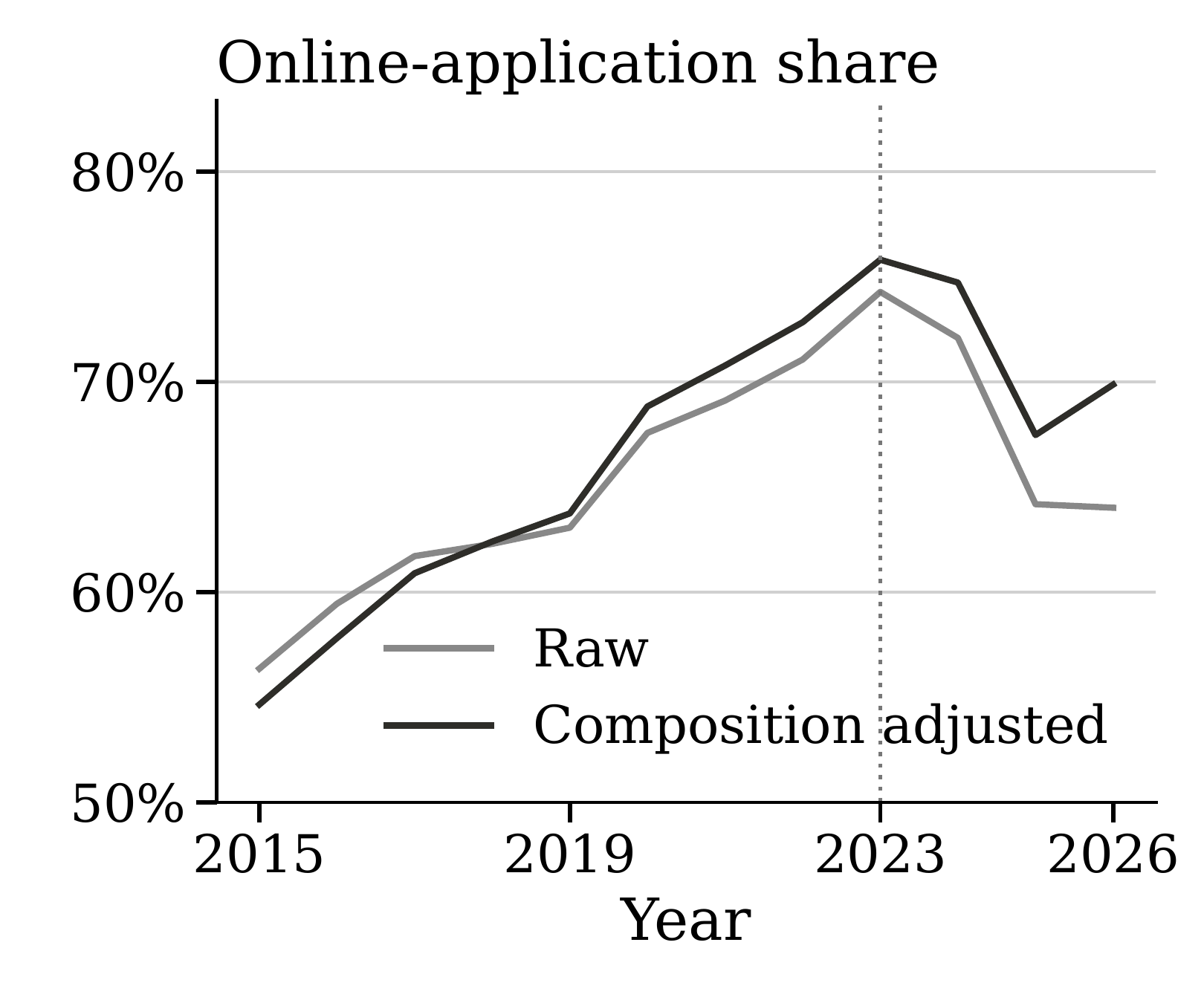}
  \caption{Share from online applications}
  \label{fig:aggregate-online-application-share}
\end{subfigure}\hfill
\begin{subfigure}[t]{0.48\textwidth}
  \centering
  \includegraphics[width=\linewidth]{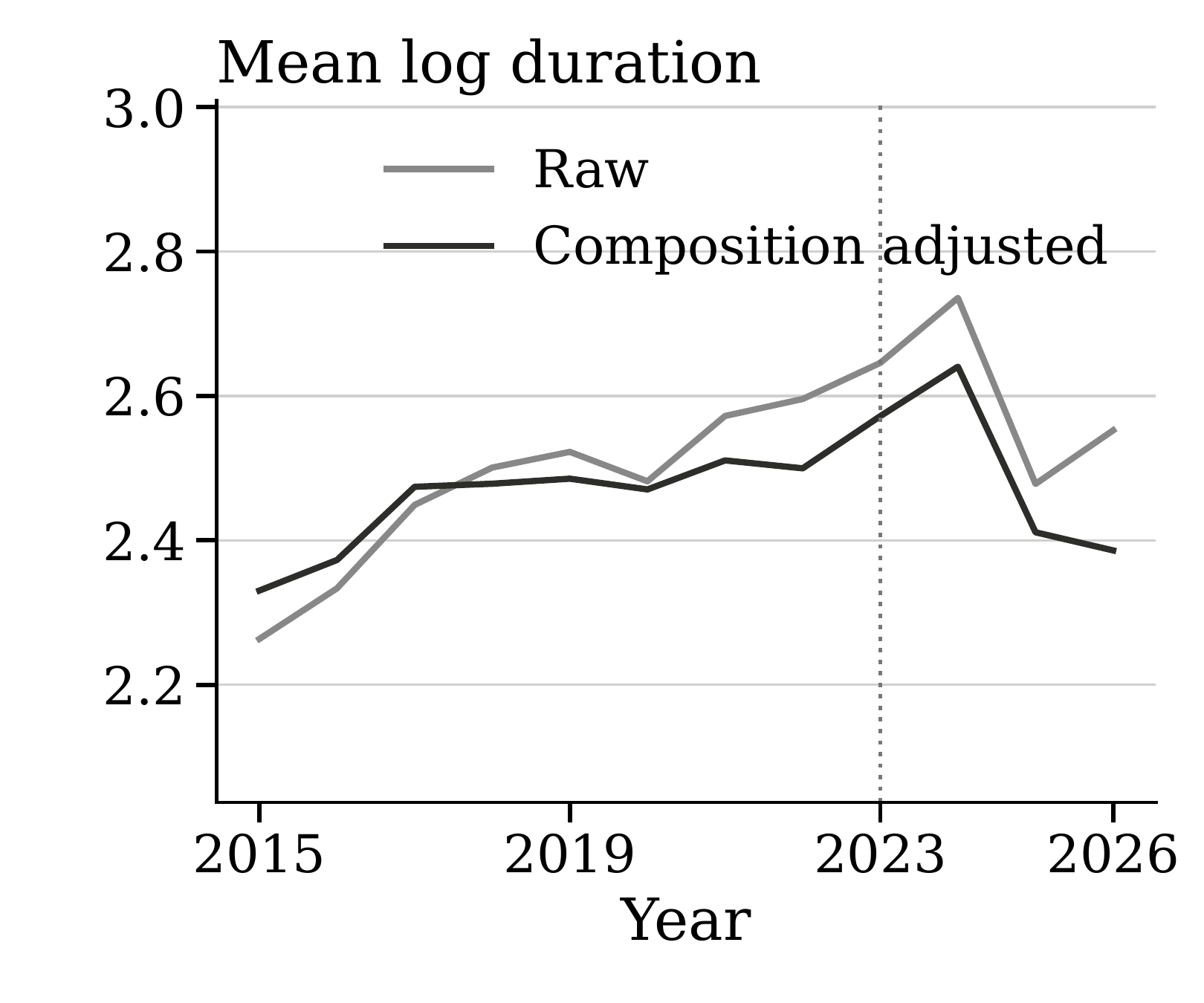}
  \caption{Log interview duration conditional on offer}
  \label{fig:aggregate-interview-duration}
\end{subfigure}

\begin{subfigure}[t]{0.48\textwidth}
  \centering
  \includegraphics[width=\linewidth]{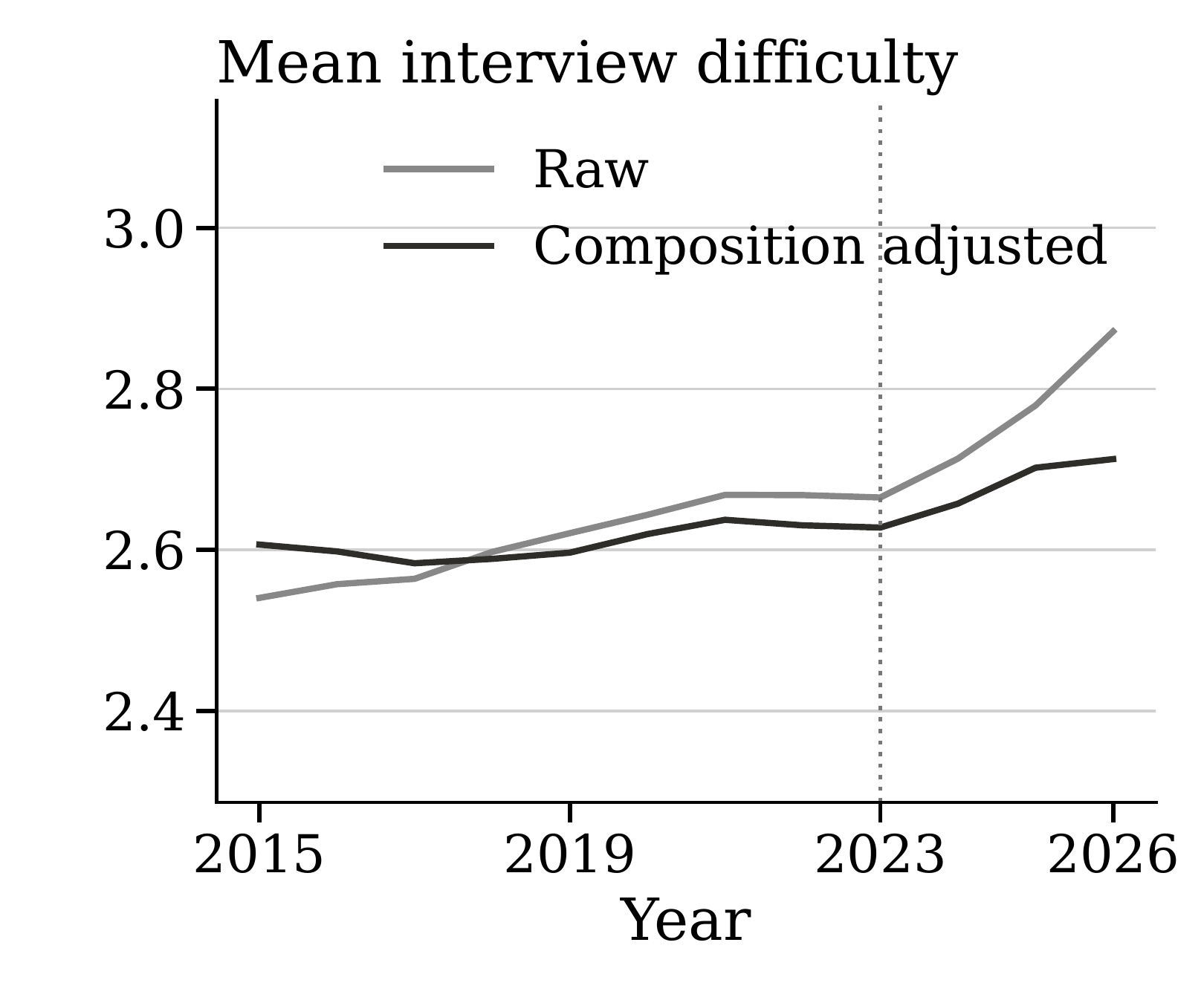}
  \caption{Interview difficulty}
  \label{fig:aggregate-interview-difficulty}
\end{subfigure}\hfill
\begin{subfigure}[t]{0.48\textwidth}
  \centering
  \includegraphics[width=\linewidth]{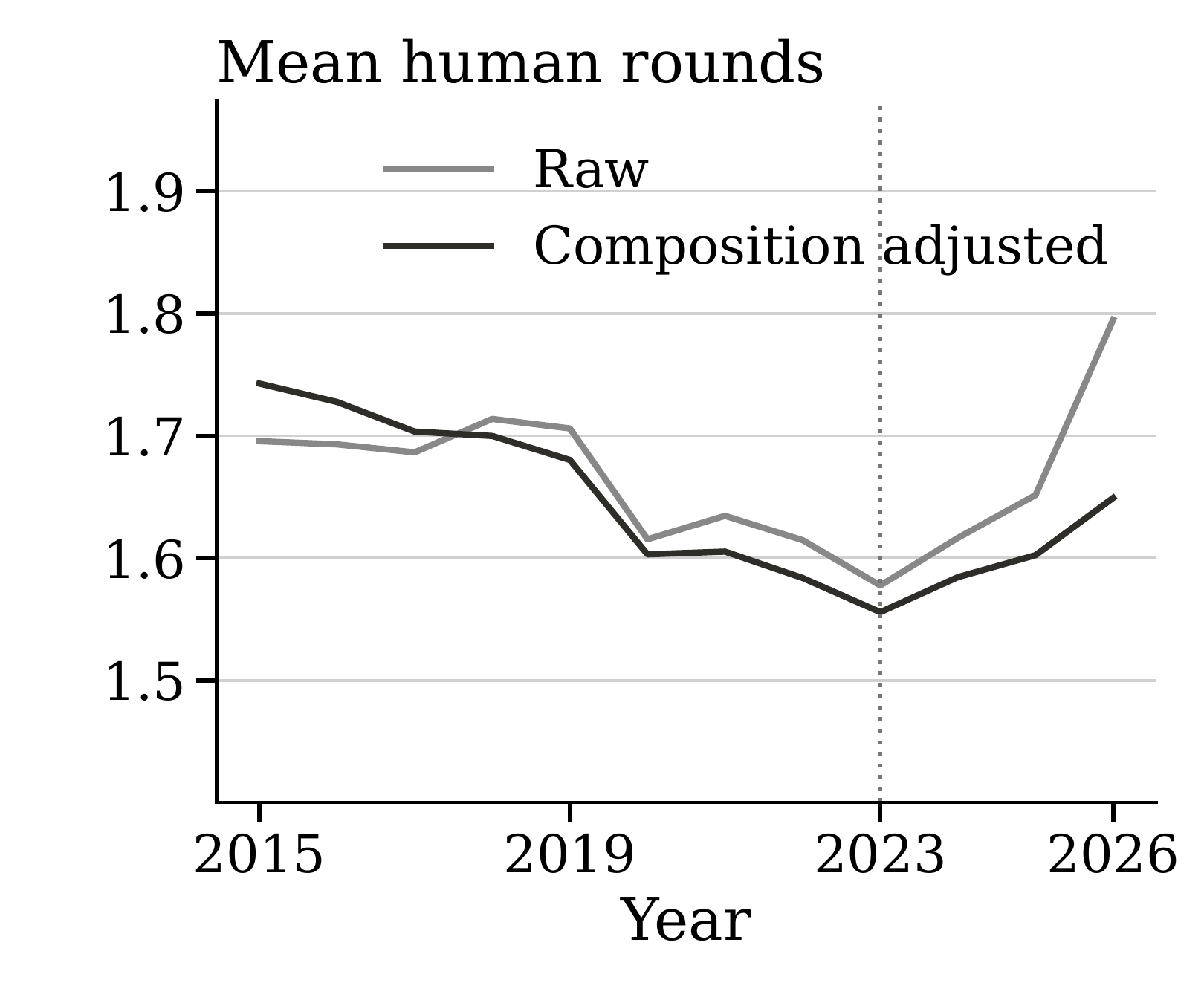}
  \caption{Human rounds conditional on offer}
  \label{fig:aggregate-human-rounds}
\end{subfigure}

\label{fig:aggregate-defensiveness-components}

\vspace{0.4em}
\begin{minipage}{0.98\textwidth}
\footnotesize
\textit{Notes:} The panels show the four components of the defensiveness index from US Glassdoor interviews. The gray lines show raw averages across all interviews. The black lines adjust for composition by estimating cell (O*NET-2 x NAICS-2 x seniority group) and year fixed effects from a regression of the component on cell and year fixed effects, and then re-aggregating cells using fixed pre-GPT cell weights. The dotted line marks 2023. 2026 data ends in September.
\end{minipage}
\end{figure}

\begin{figure}[!htbp]
\centering
\caption{Screening-policy responses to signal erosion: event studies}
\includegraphics[width=0.98\textwidth]{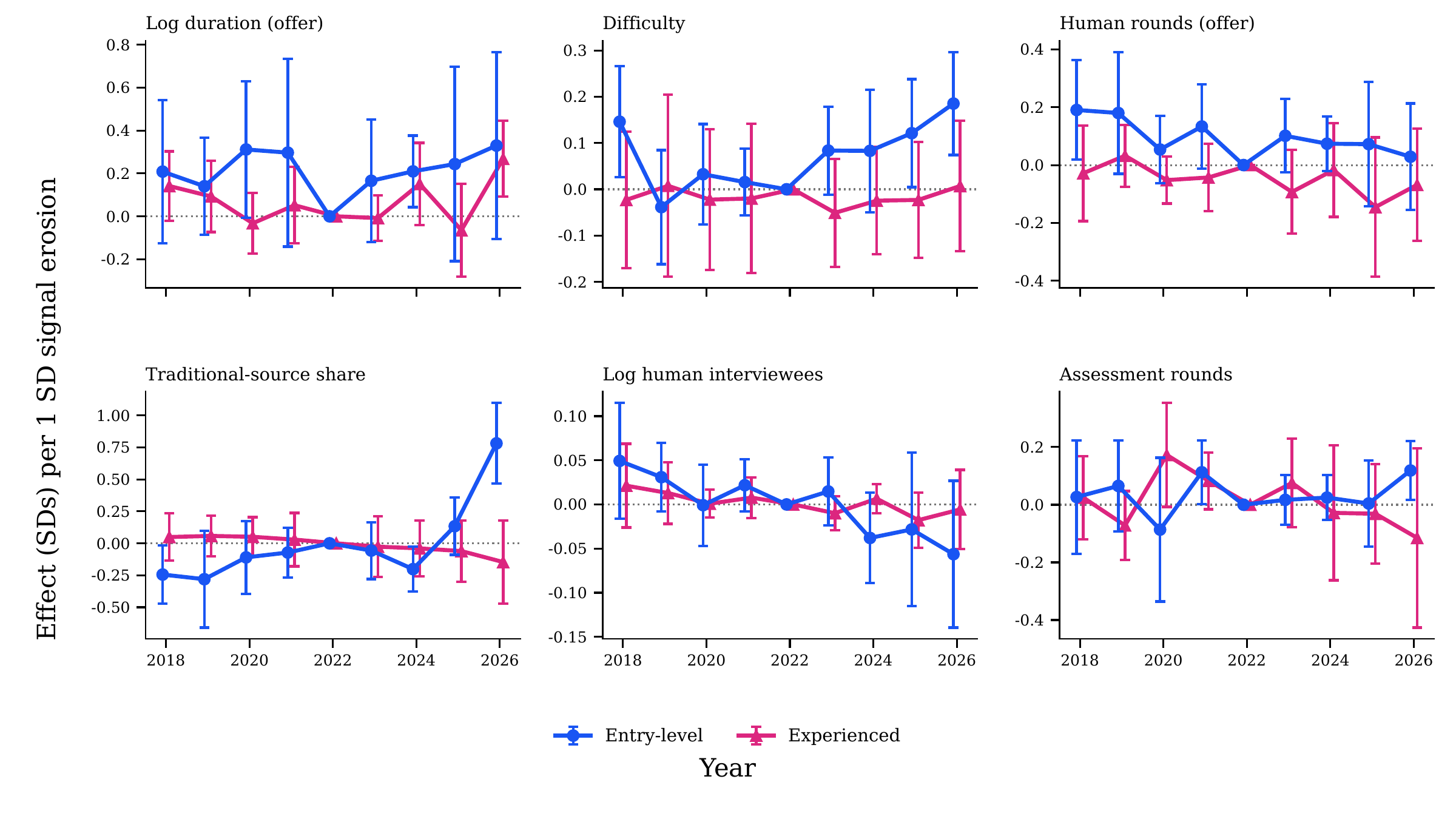}
\label{fig:signal-erosion-screening-policy-event-studies}

\vspace{0.4em}
\begin{minipage}{0.98\textwidth}
\footnotesize
\textit{Notes:} The figure reports annual event-study estimates for the screening-policy outcomes in Figure~\ref{fig:signal-erosion-responses}. Entry-level denotes seniority 1 and experienced denotes pooled seniority 2--7. Effects are standardized by the corresponding seniority-specific 2019--2022 outcome standard deviation. The estimation unit is O*NET-2 $\times$ NAICS-2 $\times$ seniority $\times$ year. Models include O*NET-2 $\times$ NAICS-2 and NAICS-2 $\times$ year fixed effects. Each occupation $\times$ seniority $\times$ year cell is given equal weight but allocated across industries proportional to support within the cell. Standard errors clustered at the O*NET-2 level. Error bars are 95\% confidence intervals.
\end{minipage}
\end{figure}

\begin{figure}[!htbp]
\centering
\caption{Signal-erosion responses at the detailed occupation level}
\includegraphics[width=0.96\textwidth]{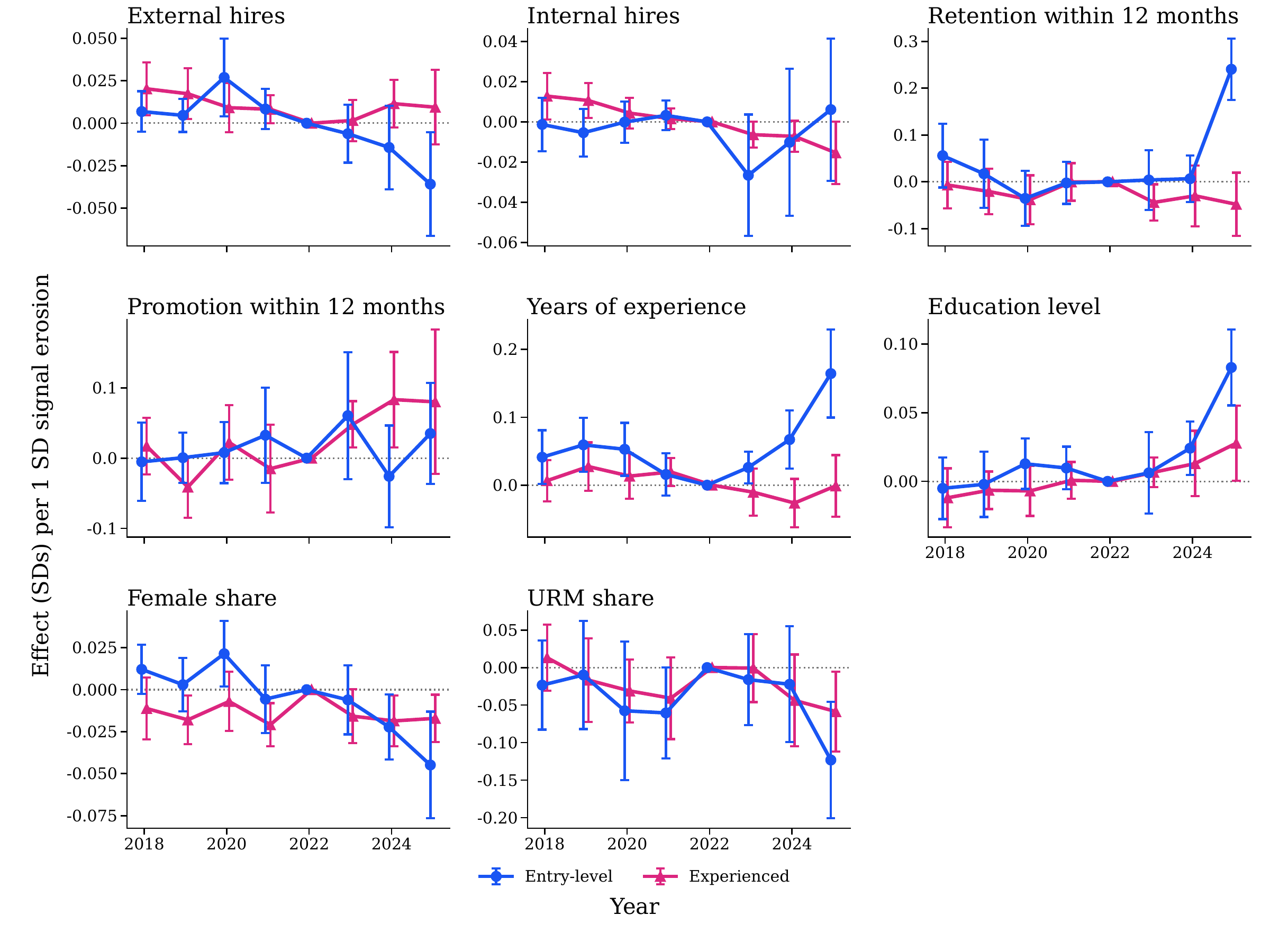}
\label{fig:detailed-qd-signal-erosion-responses}

\vspace{0.4em}
\begin{minipage}{0.98\textwidth}
\footnotesize
\textit{Notes:} The figure reports annual event-study estimates for the Revelio outcomes in Figure~\ref{fig:signal-erosion-responses}, using detailed occupation by year cells and the seniority-specific detailed-occupation legibility measure. Entry-level denotes seniority 1. Experienced estimates equally average separately estimated seniority-2--3 and seniority-4--7 coefficients using their joint covariance. Effects are standardized by the corresponding 2019--2022 standard deviation. External and internal hires and returners impute zeros for missing cells and are estimated with PPML other outcomes use OLS and require ten observations per cell. All models include detailed-O*NET $\times$ NAICS-2 and NAICS-2 $\times$ year fixed effects, equally weight occupation-years, and cluster standard errors at the O*NET-2 level. Error bars are 95\% confidence intervals.
\end{minipage}
\end{figure}

\begin{figure}[!htbp]
\centering
\caption{Hiring responses to assessment adoption: event studies}
\includegraphics[width=0.98\textwidth]{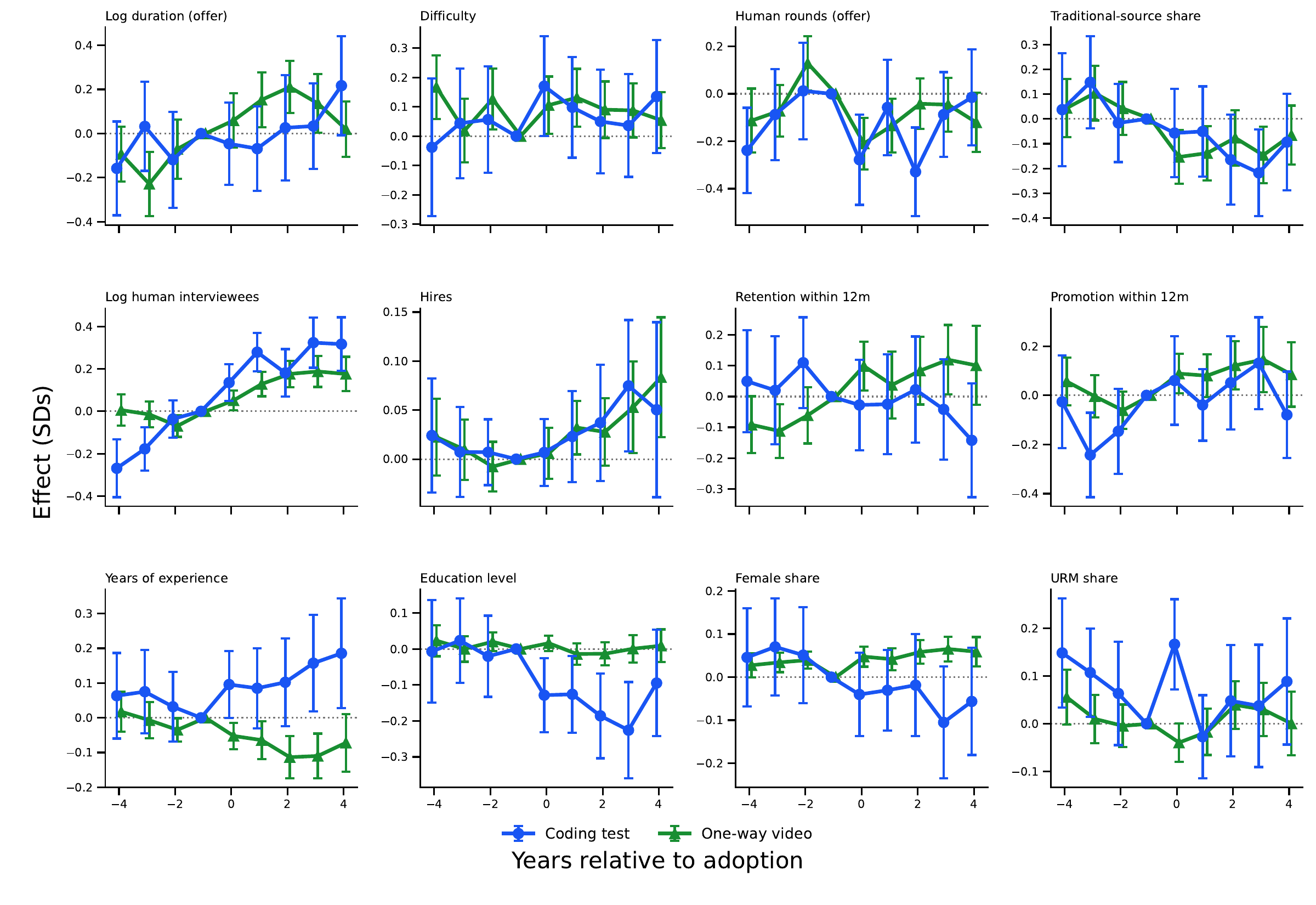}
\label{fig:assessment-adoption-response-event-studies}

\vspace{0.4em}
\begin{minipage}{0.98\textwidth}
\footnotesize
\textit{Notes:} The figure reports event study estimates for the normalized outcomes in Figure~\ref{fig:assessment-adoption-responses}. Estimates use the matched stacks from Figure~\ref{fig:assessment-adoption-first-stages}, stack-by-firm-occupation fixed effects, and stack-by-NAICS-2-by-year fixed effects. For hires we use a PPML model and impute zeros for missing cells; other outcomes use OLS. Standard errors clustered at the firm level. Error bars are 95\% confidence intervals.
\end{minipage}
\end{figure}

\clearpage
\section{Appendix tables}

\begin{table}[!htbp]
\centering
\caption{Glassdoor Interview Processes by End-of-Sample Assessment Use}
\label{tab:glassdoor-summary-statistics}
\resizebox{\textwidth}{!}{%
\begin{tabular}{lcccc}
\toprule
 & \multicolumn{2}{c}{One-way video} & \multicolumn{2}{c}{Coding test} \\
\cmidrule(lr){2-3}\cmidrule(lr){4-5}
 & At least 10\% & Below 10\% & At least 10\% & Below 10\% \\
\midrule
\multicolumn{5}{l}{\textit{Panel A: Sample and interview volume}} \\
Number of firms & 139 & 2,087 & 141 & 690 \\
Revelio employees per firm, annual average & 14,169.5 & 5,686.8 & 17,818.1 & 8,154.8 \\
 & (23,744.8) & (12,985.6) & (35,072.5) & (14,037.6) \\
Annual interview reports per firm, median & 6.7 & 1.8 & 5.3 & 0.8 \\
Annual interview reports per firm, mean & 20.0 & 6.4 & 11.5 & 2.1 \\
 & (44.0) & (18.4) & (19.9) & (5.1) \\
Annual accepted offers per firm, mean & 9.5 & 3.4 & 3.2 & 0.8 \\
 & (23.6) & (10.3) & (5.7) & (1.7) \\
\addlinespace
\multicolumn{5}{l}{\textit{Panel B: Defensive screening practices}} \\
Interview difficulty (1--5) & 2.70 & 2.53 & 2.99 & 2.67 \\
 & (0.30) & (0.48) & (0.33) & (0.45) \\
Interview duration conditional on offer (days) & 29.9 & 21.3 & 33.1 & 28.2 \\
 & (22.1) & (16.5) & (18.5) & (18.6) \\
Human interview rounds conditional on offer & 1.59 & 1.55 & 1.96 & 1.70 \\
 & (0.33) & (0.52) & (0.51) & (0.58) \\
Traditional-source share & 27.2\% & 32.1\% & 33.0\% & 36.7\% \\
 & (16.5\%) & (24.4\%) & (19.7\%) & (30.0\%) \\
Defensiveness index (standardized) & 0.40 & 0.23 & 0.11 & -0.16 \\
 & (0.45) & (0.62) & (0.35) & (0.46) \\
\addlinespace
\multicolumn{5}{l}{\textit{Panel C: Screening breadth and hiring funnel}} \\
Within-firm annual median human-round count & 1.29 & 1.41 & 1.48 & 1.52 \\
 & (0.28) & (0.45) & (0.47) & (0.50) \\
Annual interviewees with a human interview per firm & 17.2 & 5.8 & 9.5 & 1.9 \\
 & (37.7) & (17.0) & (17.3) & (4.5) \\
Annual human interview rounds per firm & 26.0 & 8.4 & 16.4 & 3.2 \\
 & (52.7) & (22.3) & (29.9) & (8.1) \\
Annual effective screening breadth & 17.6 & 6.1 & 9.2 & 2.0 \\
 & (39.7) & (17.6) & (16.4) & (4.1) \\
Offer rate among human interviewees & 58.0\% & 62.4\% & 40.9\% & 53.7\% \\
 & (17.6\%) & (25.0\%) & (19.5\%) & (29.5\%) \\
Interview processes using focal assessment, 2025 & 40.3\% & 0.1\% & 41.6\% & 0.1\% \\
 & (25.4\%) & (0.7\%) & (28.2\%) & (1.0\%) \\
\bottomrule
\end{tabular}
}

\vspace{0.5em}
\begin{minipage}{0.98\linewidth}
\footnotesize
\textit{Notes:} The table contains summary statistics for U.S. Glassdoor interviews. Firms are split by whether 10 percent of their eligible 2025 interview processes mention a coding test or one-way video interview. The sample contains entry-level workers from 2017 through 2025, using O*NET2 15 for coding tests and O*NET2 11, 13, 15, 17, 29, 41, and 43 for one-way video, as in Figures ~\ref{fig:assessment-adoption-first-stages} and ~\ref{fig:assessment-adoption-responses}. Firm size is the average number of active Revelio profiles at the firm on January 1 of each year. Entries are means across firms with equal weights unless otherwise labeled as a count or median. Standard deviations are in parentheses. The defensiveness index averages standardized traditional sourcing, interview difficulty, log duration conditional on an offer, and human rounds conditional on an offer.
\end{minipage}
\end{table}

\begin{table}[!htbp]
\centering
\caption{Revelio Firm and Hire Characteristics}
\label{tab:revelio-summary-statistics}
\resizebox{\textwidth}{!}{%
\begin{tabular}{lccc}
\toprule
 & White-collar technical & White-collar non-technical & Blue-collar \\
\midrule
\multicolumn{4}{l}{\textit{Panel A: Firm sample and hiring scale}} \\
Firms per year & 4,357.3 & 5,232.3 & 3,875.8 \\
Hires per year & 158,293.2 & 735,604.0 & 391,884.9 \\
Hires per firm, median & 8.8 & 20.7 & 10.1 \\
Hires per firm, mean & 36.1 & 139.3 & 99.7 \\
 & (105.3) & (542.1) & (566.1) \\
\addlinespace
\multicolumn{4}{l}{\textit{Panel B: Hire outcomes}} \\
Match-quality index & -0.05 & -0.06 & -0.11 \\
 & (0.27) & (0.17) & (0.16) \\
Promoted within 12 months & 12.9\% & 8.8\% & 6.0\% \\
 & (11.5\%) & (6.3\%) & (4.6\%) \\
Quit within 12 months & 30.8\% & 25.1\% & 25.7\% \\
 & (16.8\%) & (10.3\%) & (11.3\%) \\
\addlinespace
\multicolumn{4}{l}{\textit{Panel C: Hire composition}} \\
Women share & 38.4\% & 58.2\% & 46.8\% \\
 & (15.5\%) & (15.8\%) & (20.8\%) \\
Underrepresented-minority share & 20.5\% & 28.0\% & 28.9\% \\
 & (9.9\%) & (9.4\%) & (9.3\%) \\
Mean prior experience (years) & 5.54 & 6.91 & 5.80 \\
 & (1.77) & (2.07) & (2.33) \\
Mean education level (1--3) & 2.08 & 1.87 & 1.63 \\
 & (0.22) & (0.22) & (0.19) \\
Pipeline-school share & 24.6\% & 21.9\% & 19.8\% \\
 & (8.1\%) & (5.8\%) & (6.6\%) \\
\bottomrule
\end{tabular}
}

\vspace{0.5em}
\begin{minipage}{0.98\linewidth}
\footnotesize
\textit{Notes:} The table shows summary statistics for Revelio firms and workers split into three occupation groups: white-collar technical (15, 17, 19), white-collar non-technical (11, 13, 21, 23, 25, 27, 29, 41, 43), and blue-collar (31-33, 35, 37, 39, 45, 47, 49, 51, 53, 55). The sample contains US early-career hires (seniority 1-2) from 2017 through 2025. Each entry is an annual average. Panel A reports sample sizes and hiring levels. Panels B and C report hire-weighted annual means and weighted standard deviations across firm cells for hiring outcomes and characteristics respectively. Hire quality is the mean of standardized 12-month promotion rate and standardized 12-month retention rate. Education level is an average of three levels: below bachelor's (1), bachelor's (2), and master's or higher (3). Pipeline schools are the minimum set of schools needed to reach 25 percent of hires at the firm by occupation group level from 2019-2021.
\end{minipage}
\end{table}

\begin{table}[!htbp]
\centering
\caption{Matched Assessment-Adoption Sample by Occupation}
\label{tab:assessment-cell-att}
\resizebox{\textwidth}{!}{%
\begin{tabular}{lllrrr}
\toprule
Assessment & O*NET-2 & Occupation & Treated cells & Unique controls & Total controls \\
\midrule
Coding test & 15 & Computer and Mathematical & 101 & 299 & 669 \\
One-way video & 11 & Management & 4 & 7 & 13 \\
One-way video & 13 & Business and Financial Operations & 52 & 237 & 454 \\
One-way video & 15 & Computer and Mathematical & 62 & 312 & 562 \\
One-way video & 17 & Architecture and Engineering & 9 & 57 & 73 \\
One-way video & 29 & Healthcare Practitioners and Technical & 12 & 68 & 107 \\
One-way video & 41 & Sales and Related & 24 & 124 & 214 \\
One-way video & 43 & Office and Administrative Support & 24 & 125 & 213 \\
\bottomrule
\end{tabular}
}

\vspace{0.5em}
\begin{minipage}{0.98\linewidth}
\footnotesize
\textit{Notes:} The table shows the number of treated firms, unique matched controls, and total matched controls in each assessment adoption stack. Each treated cell is assigned between three and ten nearest strict never-adopter controls exactly within adoption year, O*NET-2, and NAICS-2. Controls can be used in more than one treated-cell stack.
\end{minipage}
\end{table}

\begin{table}[!htbp]
\centering
\caption{Assessment Adoption Effects: Alternative Estimators}
\label{tab:assessment-alt-estimators}
\resizebox{\textwidth}{!}{%
\begin{tabular}{lcccccc}
\toprule
 & \multicolumn{2}{c}{Matched stacked DID} & \multicolumn{2}{c}{Matched Sun--Abraham} & \multicolumn{2}{c}{Matched C\&S-style} \\
\cmidrule(lr){2-3}\cmidrule(lr){4-5}\cmidrule(lr){6-7}
 & Coding & Video & Coding & Video & Coding & Video \\
\midrule
\multicolumn{7}{l}{\textit{Panel A: Screening policy}} \\
Log duration (offer)$^{*}$ & 0.088 & 0.210*** & 0.079 & 0.215*** & -0.007 & 0.220*** \\
 & (0.085) & (0.045) & (0.084) & (0.045) & (0.084) & (0.051) \\
Difficulty$^{*}$ & 0.015 & 0.026 & 0.016 & 0.026 & 0.025 & 0.034 \\
 & (0.063) & (0.036) & (0.063) & (0.036) & (0.062) & (0.036) \\
Human rounds (offer) & -0.213*** & -0.109** & -0.222*** & -0.108** & -0.265*** & -0.102** \\
 & (0.069) & (0.042) & (0.069) & (0.043) & (0.075) & (0.044) \\
Traditional-source share & -0.183** & -0.132*** & -0.183*** & -0.132*** & -0.199*** & -0.153*** \\
 & (0.072) & (0.047) & (0.071) & (0.046) & (0.071) & (0.046) \\
Log human interviewees & 0.270*** & 0.217*** & 0.270*** & 0.217*** & 0.269*** & 0.214*** \\
 & (0.052) & (0.030) & (0.051) & (0.030) & (0.051) & (0.029) \\
\addlinespace
\multicolumn{7}{l}{\textit{Panel B: Quantity and quality of hires}} \\
Hires & 0.053* & 0.044** & 0.065** & 0.038** & 0.057* & 0.030 \\
 & (0.030) & (0.020) & (0.031) & (0.019) & (0.030) & (0.018) \\
Retention within 12m & -0.062 & 0.131*** & -0.081 & 0.132*** & 0.011 & 0.151*** \\
 & (0.073) & (0.050) & (0.076) & (0.047) & (0.077) & (0.043) \\
Promotion within 12m & 0.161** & 0.163*** & 0.150* & 0.167*** & 0.065 & 0.187*** \\
 & (0.078) & (0.053) & (0.081) & (0.053) & (0.081) & (0.054) \\
\addlinespace
\multicolumn{7}{l}{\textit{Panel C: Composition of hires}} \\
Pipeline-school share & -0.102 & 0.077 & -0.076 & 0.093 & -0.290** & 0.051 \\
 & (0.145) & (0.074) & (0.129) & (0.076) & (0.138) & (0.070) \\
Years of experience & 0.115* & -0.095*** & 0.115* & -0.087*** & 0.092 & -0.086*** \\
 & (0.059) & (0.029) & (0.059) & (0.029) & (0.057) & (0.026) \\
Education level & -0.197*** & -0.016 & -0.173*** & -0.016 & -0.250*** & -0.005 \\
 & (0.063) & (0.016) & (0.065) & (0.016) & (0.061) & (0.016) \\
Women share & -0.086 & 0.042*** & -0.089* & 0.045*** & -0.073 & 0.037*** \\
 & (0.056) & (0.012) & (0.054) & (0.012) & (0.053) & (0.012) \\
URM share & 0.012 & 0.037 & 0.020 & 0.052** & 0.080 & 0.030 \\
 & (0.056) & (0.025) & (0.049) & (0.024) & (0.052) & (0.024) \\
\bottomrule
\end{tabular}
}

\vspace{0.5em}
\begin{minipage}{0.98\linewidth}
\footnotesize
\textit{Notes:} The Matched stacked DID column corresponds to the outcomes in Figure \ref{fig:assessment-adoption-responses}. The second and third columns additionally plot estimates from Sun-Abraham and Callaway-Sant'Anna event study estimators. All models are OLS except hiring, which uses PPML. To adjust for PPML, the Callaway-Sant'Anna estimator averages the individual coefficient estimates. Effects and standard errors are divided by the corresponding Figure \ref{fig:assessment-adoption-responses} pre-period outcome standard deviation. $^{*}$Difficulty and duration include the assessment round. Significance stars use two-sided pointwise tests: $^{*}p<0.10$, $^{**}p<0.05$, $^{***}p<0.01$.
\end{minipage}
\end{table}

\begin{table}[!htbp]
\centering
\caption{Industry Distribution Across Data Sources}
\label{tab:industry-distributions}
\resizebox{\textwidth}{!}{%
\begin{tabular}{lccc}
\toprule
 & Glassdoor & LinkedIn & Admin data \\
\midrule
Manufacturing & 16.6\% & 14.3\% & 9.4\% \\
Retail trade & 15.4\% & 8.8\% & 11.4\% \\
Health care and social assistance & 5.6\% & 8.9\% & 16.5\% \\
Professional and technical services & 9.1\% & 10.5\% & 7.9\% \\
Finance and insurance & 13.8\% & 10.7\% & 4.9\% \\
Information & 19.2\% & 9.9\% & 2.2\% \\
Accommodation and food services & 5.5\% & 3.8\% & 10.4\% \\
Administrative support and waste services & 3.1\% & 3.2\% & 6.7\% \\
Transportation and warehousing & 4.0\% & 2.8\% & 4.9\% \\
Other services & 1.2\% & 3.0\% & 4.8\% \\
Educational services & 0.7\% & 6.2\% & 2.9\% \\
Wholesale trade & 1.2\% & 2.1\% & 4.5\% \\
Public administration & 1.2\% & 8.1\% & 0.0\% \\
Construction & 0.4\% & 1.7\% & 6.0\% \\
Real estate and leasing & 1.0\% & 2.6\% & 1.8\% \\
Arts, entertainment, and recreation & 0.8\% & 1.4\% & 1.9\% \\
Utilities & 0.5\% & 0.7\% & 0.4\% \\
Mining and oil and gas & 0.5\% & 0.7\% & 0.4\% \\
Agriculture, forestry, fishing, and hunting & 0.1\% & 0.2\% & 1.1\% \\
Management of companies & 0.0\% & 0.1\% & 1.9\% \\
\bottomrule
\end{tabular}
}

\vspace{0.5em}
\begin{minipage}{0.98\linewidth}
\footnotesize
\textit{Notes:} The table shows interviewee- and worker-weighted industry distributions across Glassdoor interview reports, all workers in our main US LinkedIn sample, and administrative data. Glassdoor and LinkedIn entries equally average annual shares from 2017 through 2025. Observations with missing industry are excluded. Administrative shares use the 2024 BLS National Employment Matrix.
\end{minipage}
\end{table}

\begin{table}[!htbp]
\centering
\caption{Occupation Distribution Across Data Sources}
\label{tab:occupation-distributions}
\resizebox{\textwidth}{!}{%
\begin{tabular}{lccc}
\toprule
 & Glassdoor & LinkedIn & Admin data \\
\midrule
Sales & 15.1\% & 10.0\% & 8.6\% \\
Management & 11.2\% & 21.4\% & 8.0\% \\
Office and administrative support & 8.8\% & 8.0\% & 11.4\% \\
Business and financial operations & 15.6\% & 9.2\% & 6.6\% \\
Computer and mathematical & 24.2\% & 10.9\% & 3.2\% \\
Health practitioners and technical & 3.8\% & 5.3\% & 5.9\% \\
Food preparation and serving & 2.9\% & 2.2\% & 8.1\% \\
Transportation and material moving & 3.1\% & 1.7\% & 8.4\% \\
Education and library & 1.0\% & 5.2\% & 5.8\% \\
Health support and protective service & 1.5\% & 2.4\% & 6.9\% \\
Architecture and engineering & 4.6\% & 4.1\% & 1.6\% \\
Arts, design, and media & 2.4\% & 5.0\% & 1.8\% \\
Life, physical, and social science & 2.0\% & 3.2\% & 0.9\% \\
Production & 1.0\% & 1.3\% & 5.3\% \\
Personal care and service & 0.8\% & 2.3\% & 2.6\% \\
Community and social service & 0.5\% & 2.7\% & 1.9\% \\
Installation, maintenance, and repair & 0.4\% & 1.6\% & 3.8\% \\
Construction and extraction & 0.2\% & 0.8\% & 4.5\% \\
Legal & 0.6\% & 1.7\% & 0.8\% \\
Building and grounds maintenance & 0.2\% & 0.2\% & 3.4\% \\
Military specific & 0.1\% & 0.7\% & 0.0\% \\
Farming, fishing, and forestry & 0.0\% & 0.1\% & 0.6\% \\
\bottomrule
\end{tabular}
}

\vspace{0.5em}
\begin{minipage}{0.98\linewidth}
\footnotesize
\textit{Notes:} The table shows interviewee- and worker-weighted occupation distributions across Glassdoor interview reports, all workers in our main US LinkedIn sample, and administrative data. Glassdoor and LinkedIn entries equally average annual shares from 2017 through 2025. Observations with missing occupation are excluded. Administrative shares use the 2024 BLS National Employment Matrix.
\end{minipage}
\end{table}

\begin{table}[!htbp]
\centering
\caption{Signal Erosion: Outcome Summary and Coefficients}
\label{tab:signal-erosion-outcome-coefficients}
\resizebox{\textwidth}{!}{%
\begin{tabular}{lrrrrrr}
\toprule
 & \multicolumn{3}{c}{Entry-level} & \multicolumn{3}{c}{Experienced} \\
\cmidrule(lr){2-4}\cmidrule(lr){5-7}
 & \shortstack{Pre-period\\mean} & \shortstack{Pre-period\\SD} & Coefficient & \shortstack{Pre-period\\mean} & \shortstack{Pre-period\\SD} & Coefficient \\
\midrule
\multicolumn{7}{l}{\textit{Screening policy: depth}} \\
Log duration conditional on offer & 2.294 & 0.449 & \shortstack{0.100\\(0.116)} & 2.603 & 0.427 & \shortstack{0.074\\(0.092)} \\
Human rounds conditional on offer & 1.339 & 0.248 & \shortstack{-0.041\\(0.082)} & 1.548 & 0.264 & \shortstack{-0.091\\(0.084)} \\
Difficulty & 2.382 & 0.318 & \shortstack{0.151\\(0.044)} & 2.599 & 0.220 & \shortstack{0.001\\(0.036)} \\
Traditional-source share & 0.273 & 0.099 & \shortstack{0.574\\(0.117)} & 0.279 & 0.073 & \shortstack{-0.138\\(0.110)} \\
\addlinespace
\multicolumn{7}{l}{\textit{Screening policy: breadth}} \\
Log human interviewees & 6.089 & 1.533 & \shortstack{-0.055\\(0.046)} & 6.346 & 1.842 & \shortstack{-0.017\\(0.018)} \\
\addlinespace
\multicolumn{7}{l}{\textit{Hiring quantity}} \\
Internal hires & 4.267 & 1.683 & \shortstack{-0.001\\(0.018)} & 4.921 & 1.994 & \shortstack{-0.015\\(0.007)} \\
External hires & 5.860 & 1.684 & \shortstack{-0.035\\(0.017)} & 5.542 & 1.826 & \shortstack{0.002\\(0.009)} \\
\addlinespace
\multicolumn{7}{l}{\textit{Hiring quality}} \\
Retention within 12 months & 0.878 & 0.059 & \shortstack{0.129\\(0.028)} & 0.925 & 0.047 & \shortstack{-0.024\\(0.036)} \\
Promotion within 12 months & 0.108 & 0.061 & \shortstack{-0.006\\(0.043)} & 0.038 & 0.025 & \shortstack{0.090\\(0.044)} \\
\addlinespace
\multicolumn{7}{l}{\textit{Composition of hires}} \\
Pipeline-school share & 0.237 & 0.080 & \shortstack{0.013\\(0.032)} & 0.223 & 0.071 & \shortstack{0.011\\(0.026)} \\
Years of experience & 6.910 & 2.129 & \shortstack{0.084\\(0.030)} & 10.73 & 2.629 & \shortstack{-0.029\\(0.015)} \\
Education level & 1.930 & 0.344 & \shortstack{0.048\\(0.010)} & 2.233 & 0.362 & \shortstack{0.024\\(0.014)} \\
Women share & 0.463 & 0.226 & \shortstack{-0.038\\(0.011)} & 0.437 & 0.218 & \shortstack{-0.006\\(0.008)} \\
URM share & 0.254 & 0.069 & \shortstack{-0.041\\(0.020)} & 0.219 & 0.068 & \shortstack{-0.029\\(0.021)} \\
\bottomrule
\end{tabular}
}

\vspace{0.5em}
\begin{minipage}{0.98\linewidth}
\footnotesize
\textit{Notes:} The table reports the pre-period means, standard deviations, and coefficients displayed in Figure~\ref{fig:signal-erosion-responses}. Pre-period moments are calculated over 2019--2022. Glassdoor coefficients compare 2025--2026 with 2019--2022; Revelio coefficients compare 2024--2025 with 2019--2022. External and immediate same-firm internal hires use zero-completed PPML count models and are scaled by the seniority-specific pre-period standard deviation of log positive counts; remaining outcomes use OLS and the same pre-period scaling convention. Glassdoor models use O*NET-2 $\times$ NAICS-2 $\times$ seniority $\times$ year cells with O*NET-2 $\times$ NAICS-2 and NAICS-2 $\times$ year fixed effects. Revelio models use detailed eight-digit O*NET occupation $\times$ NAICS-2 $\times$ seniority $\times$ year cells with detailed-occupation $\times$ NAICS-2 and NAICS-2 $\times$ year fixed effects. OLS models equally weight occupation-seniority-year cells and apportion across industries according to support. PPML models for hiring quantities equally weight at the occupation-seniority-industry-year level. Standard errors clustered at the O*NET-2 level. Experienced Revelio coefficients equally average the seniority 2--3 and 4--7 coefficients.
\end{minipage}
\end{table}

\begin{table}[!htbp]
\centering
\caption{Assessment Adoption: Outcome Summary and Coefficients}
\label{tab:assessment-adoption-outcome-coefficients}
\resizebox{\textwidth}{!}{%
\begin{tabular}{lrrrrrr}
\toprule
 & \multicolumn{3}{c}{Coding test} & \multicolumn{3}{c}{One-way video} \\
\cmidrule(lr){2-4}\cmidrule(lr){5-7}
 & Effect & SD & \shortstack{Standardized effect\\{[95\% confidence interval]}} & Effect & SD & \shortstack{Standardized effect\\{[95\% confidence interval]}} \\
\midrule
\multicolumn{7}{l}{\textit{Screening policy: depth}} \\
Log duration conditional on offer$^{*}$ & 0.060 & 0.675 & \shortstack{0.089\\{[-0.124, 0.303]}} & 0.164 & 0.788 & \shortstack{0.208\\{[0.096, 0.321]}} \\
Difficulty$^{*}$ & 0.006 & 0.382 & \shortstack{0.015\\{[-0.143, 0.173]}} & 0.012 & 0.461 & \shortstack{0.025\\{[-0.065, 0.116]}} \\
Human rounds conditional on offer & -0.164 & 0.763 & \shortstack{-0.214\\{[-0.388, -0.041]}} & -0.071 & 0.651 & \shortstack{-0.108\\{[-0.214, -0.002]}} \\
Traditional-source share & -0.043 & 0.235 & \shortstack{-0.183\\{[-0.363, -0.003]}} & -0.037 & 0.277 & \shortstack{-0.132\\{[-0.249, -0.015]}} \\
\addlinespace
\multicolumn{7}{l}{\textit{Screening policy: breadth}} \\
Log human interviewees & 0.297 & 1.098 & \shortstack{0.271\\{[0.169, 0.372]}} & 0.237 & 1.093 & \shortstack{0.217\\{[0.158, 0.275]}} \\
\addlinespace
\multicolumn{7}{l}{\textit{Hiring quantity}} \\
Hires & 0.076 & 1.443 & \shortstack{0.052\\{[-0.006, 0.111]}} & 0.061 & 1.383 & \shortstack{0.044\\{[0.004, 0.084]}} \\
\addlinespace
\multicolumn{7}{l}{\textit{Hiring quality}} \\
Retention within 12 months & -0.002 & 0.033 & \shortstack{-0.065\\{[-0.229, 0.099]}} & 0.005 & 0.037 & \shortstack{0.132\\{[0.019, 0.246]}} \\
Promotion within 12 months & 0.003 & 0.018 & \shortstack{0.164\\{[-0.011, 0.339]}} & 0.004 & 0.023 & \shortstack{0.164\\{[0.044, 0.284]}} \\
\addlinespace
\multicolumn{7}{l}{\textit{Composition of hires}} \\
Pipeline-school share & -0.003 & 0.032 & \shortstack{-0.103\\{[-0.478, 0.273]}} & 0.003 & 0.044 & \shortstack{0.077\\{[-0.115, 0.269]}} \\
Years of experience & 0.188 & 1.655 & \shortstack{0.114\\{[-0.039, 0.267]}} & -0.176 & 1.872 & \shortstack{-0.094\\{[-0.168, -0.020]}} \\
Education level & -0.028 & 0.145 & \shortstack{-0.196\\{[-0.359, -0.033]}} & -0.004 & 0.262 & \shortstack{-0.016\\{[-0.059, 0.026]}} \\
Women share & -0.005 & 0.062 & \shortstack{-0.087\\{[-0.232, 0.057]}} & 0.007 & 0.172 & \shortstack{0.042\\{[0.010, 0.074]}} \\
URM share & 0.001 & 0.050 & \shortstack{0.011\\{[-0.135, 0.157]}} & 0.003 & 0.075 & \shortstack{0.037\\{[-0.027, 0.101]}} \\
\bottomrule
\end{tabular}
}

\vspace{0.5em}
\begin{minipage}{0.98\linewidth}
\footnotesize
\textit{Notes:} The table reports the main estimates displayed in Figure~\ref{fig:assessment-adoption-responses}. Coefficients show the pooled effect at event years $+2$ and $+3$ relative to $-2$ and $-1$. Effects are divided by the outcome's standard deviation to obtain standardized effects. Brackets contain firm-clustered 95 percent Bonferroni-adjusted confidence intervals, with the correction applied separately within each block of outcomes. The sample and variable-ratio firm-by-occupation matching procedure are described in Figure~\ref{fig:assessment-adoption-responses}. Hires use the PPML specification and are scaled by the pre-period standard deviation of log hires. Retention is the negative of the estimated quit-rate effect. $^{*}$Difficulty and duration include the coding-test or one-way-video round.
\end{minipage}
\end{table}

\begin{table}[!htbp]
\centering
\caption{Breadth and depth vs wages and firm size}
\label{tab:pregpt-wages-screening}
\begin{minipage}{\linewidth}
\textit{Panel A: Log mean new-hire wage}\par\smallskip
\resizebox{\textwidth}{!}{%
\begin{tabular}{lcccccc}
\toprule
 & \multicolumn{4}{c}{Depth} & \multicolumn{2}{c}{Breadth} \\
\cmidrule(lr){2-5}\cmidrule(lr){6-7}
 & (1) & (2) & (3) & (4) & (5) & (6) \\
 & \shortstack{Traditional-source\\share\\(percentage points)} & \shortstack{Difficulty\\(1--5)} & \shortstack{Log duration\\conditional\\on offer} & \shortstack{Human rounds\\conditional\\on offer} & \shortstack{Log interviewees\\per accepted\\offer} & \shortstack{Log interviewees\\per offer} \\
\midrule
Coefficient & 11.471 & 0.565 & 0.970 & 0.710 & 0.428 & 0.438 \\
 & (0.731) & (0.012) & (0.031) & (0.022) & (0.021) & (0.016) \\
\midrule
Occupation fixed effects & $\checkmark$ & $\checkmark$ & $\checkmark$ & $\checkmark$ & $\checkmark$ & $\checkmark$ \\
Observations & 6,259 & 8,023 & 2,391 & 4,857 & 6,473 & 7,179 \\
\bottomrule
\end{tabular}
}

\end{minipage}
\par\vspace{1.25em}
\begin{minipage}{\linewidth}
\textit{Panel B: Log headcount}\par\smallskip
\resizebox{\textwidth}{!}{%
\begin{tabular}{lcccccc}
\toprule
 & \multicolumn{4}{c}{Depth} & \multicolumn{2}{c}{Breadth} \\
\cmidrule(lr){2-5}\cmidrule(lr){6-7}
 & (1) & (2) & (3) & (4) & (5) & (6) \\
 & \shortstack{Traditional-source\\share\\(percentage points)} & \shortstack{Difficulty\\(1--5)} & \shortstack{Log duration\\conditional\\on offer} & \shortstack{Human rounds\\conditional\\on offer} & \shortstack{Log interviewees\\per accepted\\offer} & \shortstack{Log interviewees\\per offer} \\
\midrule
Coefficient & -0.162 & -0.010 & 0.021 & -0.035 & 0.006 & -0.011 \\
 & (0.161) & (0.003) & (0.008) & (0.005) & (0.004) & (0.003) \\
\midrule
Occupation fixed effects & $\checkmark$ & $\checkmark$ & $\checkmark$ & $\checkmark$ & $\checkmark$ & $\checkmark$ \\
Observations & 6,415 & 8,236 & 2,436 & 4,982 & 6,649 & 7,373 \\
\bottomrule
\end{tabular}
}

\end{minipage}
\par
\vspace{0.5em}
\begin{minipage}{0.98\linewidth}
\footnotesize
\textit{Notes:} Each column reports a separate unweighted regression of the indicated outcome on log mean new-hire wage (Panel A) or log mean headcount (Panel B). Observations are at the firm-by-O*NET-2 level pooled over 2018--2026. All regressions include occupation fixed effects. We require at least ten observations per cell and at least five accepted offers or offers in the denominator for the breadth measure. Standard errors are clustered at the firm level.
\end{minipage}
\end{table}

\FloatBarrier

\section{Details on data construction}
\subsection{Data sources and sampling}
\label{sec:data-appendix}
\textbf{Sampling process}:
Our Glassdoor data sample consists of \numAppendixGlassdoorFirms{} and \numAppendixGlassdoorInterviews{} in the US through September 2026. The sample was put together in stages to balance increasing the overall quantity of interviews with expanding coverage of small firms and small occupations. First, we put together a firm list of the ~\numInitialLargeGlassdoorFirms{} largest companies on Glassdoor by selecting firms in descending order from the Glassdoor reviews website. The site sorts firms roughly by number of interviews which is correlated with firm size. 

Second, we added more large firms by matching firms from the Revelio workforce dynamics firm list with the Glassdoor firm list using the LinkedIn url as a shared key. This added \numMatchedLargeFirmsAdded{} additional firms

Third, to obtain interviews from small firms, we obtained a list of smaller companies from the recruiting company Ashby. We used the Glassdoor search toolbar to find firms that matched each name in the Ashby list of firms. Some queries returned multiple results typically because Glassdoor lists the same firm multiple times under different subsidiary names, spellings, or office locations. In such cases we chose the result with the most interviews. The Ashby list added ~\numAshbyFirmsAdded{} firms to our list

Fourth, to obtain broader occupation coverage we again used the Glassdoor search toolbar to search by occupation. We ranked our existing sample of interviews by occupation (O*NET-2). Starting from the occupation with the least sample we input the occupation name into the search bar and selected the top ~\numOccupationSearchFirms{} that were returned. We did this for the five least represented O*NET-2 codes expanding our total firm list by another ~\numOccupationCoverageFirmsAdded{}. 

Our LinkedIn data consists of two samples: (i) the universe of US-based users with position description text changes since 2020 (ii) the universe of US-based users who have at least one position at a firm in our sample 

We use the first sample only for Figure \ref{fig:signal-erosion-text}. We use the second sample to construct the occupation legibility measure and for hiring outcomes in our event studies. We start with the set of firms with Glassdoor data and find the matching firm in Revelio based on a shared LinkedIn url. We then augment this dataset with all firms in the Revelio workforce dynamics dataset, which contains the largest firms on LinkedIn by employment.

\subsection{GPT prompts for text labeling}
\label{sec:gpt-appendix}
\subsubsection{Occupation labeling}
\paragraph{System prompt.}\mbox{}\par 

\begin{lstlisting}[style=prompt]
For each cleaned job title, select exactly one candidate from the provided ranked candidate list and return its rank as selected_rank.
Choose the candidate most likely to be the true intended O*NET occupation, not merely a related field.
Use specialty, population, function, and domain modifiers heavily, since they can change the correct occupation.
Do not choose a broader or adjacent occupation over a candidate that better matches the title's specific specialty.
Confidence is the probability that the selected candidate is correct given the title and the alternatives.
Keep confidence high when the underlying occupation is clear, even if the title wording is informal, messy, or not an exact occupational label.
Use high confidence when one candidate clearly best explains the full title; use lower confidence when another candidate could reasonably explain the title nearly as well.
Do not lower confidence just because the title uses broad business language like consulting, strategy, or analyst if the functional occupation is still clear.
Set needs_firm_context_review to true only when firm or industry context would materially change which candidate is correct; otherwise false.
Return only valid JSON matching the requested schema.
\end{lstlisting}

\paragraph{Payload.} Each request contains a list of cleaned titles. We select the top five O*NET codes returned by O*NET Web Services.

\begin{lstlisting}[style=prompt]
{
  "jobs": [
    {
      "clean_title": "<cleaned job title>",
      "candidates": [
        {"rank": 1, "onet_title": "<candidate title>", "onet_code": "<code>"},
        {"rank": 2, "onet_title": "<candidate title>", "onet_code": "<code>"},
        {"rank": 3, "onet_title": "<candidate title>", "onet_code": "<code>"},
        {"rank": 4, "onet_title": "<candidate title>", "onet_code": "<code>"},
        {"rank": 5, "onet_title": "<candidate title>", "onet_code": "<code>"}
      ]
    }
  ]
}
\end{lstlisting}

\paragraph{Required response}\mbox{}\par
\begin{lstlisting}[style=prompt]
{
  "clean_title": "<same cleaned title>",
  "selected_rank": 1,
  "confidence": 0.0,
  "needs_firm_context_review": false
}
\end{lstlisting}

\noindent
\texttt{selected\_rank} must be in $\{1,\ldots,5\}$ and
\texttt{confidence} must be in $[0,1]$.
\subsubsection{Seniority labeling}

\paragraph{System prompt.}\mbox{}\par

\begin{lstlisting}[style=prompt]
You are assigning job-title seniority using a 7-level Revelio-style hierarchy.
Each item includes a stable title key and the observed raw job title. Classify the raw job title; the key is only an identifier and may have lost meaningful seniority words.
Return the best seniority label from 1 to 7, a confidence from 0 to 1, and a second-best seniority label with its own confidence.

Use this scale exactly:
1 = Entry Level. Examples: Accounting Intern, Software Engineer Trainee, Paralegal.
2 = Junior Level. Examples: Account Receivable Bookkeeper, Junior Software QA Engineer, Legal Adviser.
3 = Associate Level. Examples: Senior Tax Accountant, Lead Electrical Engineer, Attorney.
4 = Manager Level. Examples: Account Manager, Superintendent Engineer, Lead Lawyer.
5 = Director Level. Examples: Chief of Accountants, VP Network Engineering, Head of Legal.
6 = Executive Level. Examples: Managing Director, Treasury; Director of Engineering, Backend Systems; Attorney, Partner.
7 = Senior Executive Level. Examples: CFO, COO, CEO.

Rules:
- Classify the title itself; do not rely on company context.
- Use title cues such as intern, trainee, junior, senior, lead, manager, director, vice president, chief, partner.
- Prefer the most likely level implied by the title as used in practice, not just one token in isolation.
- The second guess should be the most plausible alternative; it may equal the best label only if no meaningful alternative exists.
- Return only valid JSON matching the requested schema.
\end{lstlisting}

\paragraph{Payload.} Each request contains one or more cleaned title key and raw job title. The model classifies the raw title; the normalized title is retained only as an identifier.

\begin{lstlisting}[style=prompt]
{
  "jobs": [
    {
      "clean_title_english": "<cleaned title key>",
      "raw_job_title": "<observed raw job title>"
    }
  ]
}
\end{lstlisting}

\paragraph{Required response.}\mbox{}\par

\begin{lstlisting}[style=prompt]
{
  "jobs": [
    {
      "clean_title_english": "<same stable title key>",
      "seniority": 1,
      "confidence": 0.0,
      "seniority_second_guess": 2,
      "second_guess_confidence": 0.0
    }
  ]
}
\end{lstlisting}

\noindent
Both seniority labels must be integers in $\{1,\ldots,7\}$ and both confidence values must be in $[0,1]$.

\subsubsection{Interview text labeling}

\paragraph{System prompt.}\mbox{}\par

\begin{lstlisting}[style=prompt]
Extract structured interview-process data from Glassdoor interview reviews.
Return ONLY a valid JSON array, in the same order as input.

Each item:
{
  "id": <id>,
  "stated_total_rounds": <int|null>,
  "rounds": {
    "<round_num>": {
      "human_interview_type": "none|phone|video|in_person|unclear",
      "in_person": <0|1>,
      "virtual_assessment_type": "none|games|coding_test|online_assessment|one_way_video|ai_chat|unclear",
      "num_interviewers": <int|null>,
      "type": "none|behavioral|technical|mixed|unclear",
      "who": "none|recruiter|manager|employee|mixed|unclear",
      "stage_type": "none|superday|panel|group_interview|unclear",
      "stage_group": <int|null>
    }
  }
}

Field definitions:
- stated_total_rounds = explicit or strongly implied total number of rounds; else null.
- rounds = dictionary keyed by round number. Include only rounds with concrete evidence. Never invent placeholder rounds.
- human_interview_type:
  - phone: live phone interview
  - video: live Zoom/Teams/other video interview with human
  - in_person: live face-to-face/onsite human interview
  - unclear: live human interview exists, mode unclear
  - none: no human interview in round
- in_person = 1 only for explicit in-person/onsite/face-to-face rounds. Otherwise 0.
- virtual_assessment_type:
  - games: psychometric/cognitive game-based assessment e.g. Pymetrics
  - coding_test: HackerRank/Codility/etc coding challenge without live human
  - online_assessment: non-coding aptitude/numerical/verbal/logical/multiple-choice testing
  - one_way_video: one-way video responses including AI interview e.g. HireVue, without live human interviewer
  - ai_chat: AI-generated text-based chat interviewer
  - unclear: non-human assessment exists, type unclear
  - none: no non-human assessment
- num_interviewers = integer count when explicit. Use 0 when clearly no human interviewer. Otherwise null.
- type:
  - behavioral: fit/situational/non-technical
  - technical: coding/system design/domain technical/quant
  - mixed: both behavioral and technical
  - unclear: type applies but cannot be inferred
  - none: no meaningful behavioral/technical label applies
- who:
  - recruiter = HR/recruiter
  - manager = hiring manager/manager/executive
  - employee = non-manager employee interviewer
  - mixed = multiple human interviewer types
  - unclear = human interviewer, role unclear
  - none = no human interviewer
- stage_type:
  - superday = bundled stage with multiple interviews
  - panel = one interview with multiple interviewers at once
  - group_interview = candidate interviewed with other candidates
  - unclear = special/bundled stage, subtype unclear
  - none = no special stage marker
- stage_group = integer identifier linking rounds in the same bundled stage; otherwise null.

Rules:
1. Extract only rounds with concrete evidence. Never invent rounds.
2. For live human interviews, set virtual_assessment_type="none".
3. Treat Zoom/Teams/Skype/video interview as live human video.
4. Treat any mention of HireVue or equivalent software as a one-way video interview.
5. If human_interview_type="none", set who="none" and num_interviewers=0.
6. If a round occurred, either a human_interview or a virtual_assessment must be present.
7. Set in_person=1 iff human_interview_type="in_person"; otherwise 0.
8. Split clearly distinct stages into separate rounds. If one bundled event contains multiple interviews, split them and assign the same stage_group plus stage_type.
9. If multiple non-human assessments clearly occur in sequence, split them into separate rounds.
10. Do not treat "applied online" as an assessment.
11. Use "none" when the category is absent or does not apply. Use "unclear" when the category is present but cannot be classified more specifically.
12. If the review states a total number of rounds but describes only some of them, set stated_total_rounds accordingly and include only the described rounds.

Output JSON only.
\end{lstlisting}

\paragraph{Payload.} Each request contains a list of interview descriptions.

\begin{lstlisting}[style=prompt]
Extract round-level interview structure from each description.
Return ONLY a JSON array in the SAME order. Each object must contain:
{"id": <id>, "stated_total_rounds": null, "rounds": {"1": {"human_interview_type": "none", "in_person": 0, "virtual_assessment_type": "none", "num_interviewers": 0, "type": "none", "who": "none", "stage_type": "none", "stage_group": null}}}

Descriptions:
ID: <interview_id>
<process_description>
\end{lstlisting}

\noindent
The model returns a JSON array in input order matching the schema in the system prompt. The parser validates and normalizes the returned array after download.
\section{Prediction model training and validation}
\label{sec:predictive-models}

We use two main machine learning models. 

\subsection{Text informativeness model}\label{sec:predictive-models:text-informativeness}

The first is in Figure \ref{fig:signal-erosion-text-predictiveness}, where we predict the log wage of the worker's next position $p+1$ using structured job characteristics and position description text for position $p$. The structured fields are log current wage, position start year, two-digit occupation, two-digit industry, and seniority group; text is represented by a normalized 768-dimensional E5 embedding. We fit a model on structured covariates only, as well as a model that includes both structured covariates and text. The difference in $R^2$ between the two is our incremental $R^2$ measure. The structured covariates enter through a histogram gradient-boosted tree, while the text component is a regularized linear regression. The two are combined to form the model that includes both structured covariates and text:
\[
\widehat y^{Z+\text{text}}=f(Z)+a+\beta^{\mathsf T}T,
\]
where $Z$ denotes structured fields, $T$ the text embedding, $f$ the boosted tree, $a$ an unpenalized intercept, and $\beta$ the text coefficients. We first fit the tree and then fit the text component to the residual, ie. the difference between the actual wage and the tree's prediction; we subsequently loop through refitting the tree and refitting the text.

We select the prediction rule using the mean squared error for the outcome, e.g. log next-job wage. We randomly select one out of eight positions in the full dataset to obtain a sample of 912,966 positions with 1,999,960 text versions (a position can have multiple text versions because text can be edited); text versions are weighted to sum to one per position. We split workers into five folds, (so all observations for a worker are in the same fold). For each held-out fold, we fit candidate models on three other folds, use the fourth other fold for validation to pick the best settings, then refit the model on all four of those folds under the best settings before evaluating on the held-out fold. Our final boosted tree has 80 iterations, a learning rate of 0.08, at most 31 leaves, minimum leaf size 50, and L2 regularization of 10. In the validation step, we select the regularization penalty of the ridge text model from $\{0.001,0.01,0.1,1,10,100\}$. After fixing the regularization parameter, we fit the tree and text model repeatedly one after the other on the residual of the actual wage minus the other model's predicted wage to improve the overall fit. We do this up to ten times to minimize validation error. The text penalties were 0.001, 1, 1, 1, and 0.001, and the update coutns were 7, 7, 10, 7, and 8 across the five held-out folds. 

We also compare the best additive model from the approach above with several other models. We start with a ridge regression that includes structured fields and text embeddings. We also use boosted trees that include the structured fields and 16 or 64 projections of the text embeddings (each a random weighted mix of the original embeddings to reduce dimensionality). For the initial structured-only tree and each of these structured-and-text trees, we compare two combinations of the maximum number of leaves and L2 regularization: $(15,1)$ and $(31,10)$. The structured-and-text trees use 60 boosting iterations. Our best original additive model has the lowest MSE among all models on both the validation fold and the held-out fold. On the held-out fold, its MSE is 0.2596, compared with 0.2629 for the ridge regression, 0.2711 for the 64-projection tree, and 0.2738 for the 16-projection tree.

For each position $p$-text $i$ pair, we compute the out-of-fold individual incremental $R^2$ contribution as 
\begin{align}
   \Delta r^2_{pi} = \frac{(y_p - \hat{y}_p^Z)^2 - (y_p - \hat{y}_{pi}^{Z + \text{text}})^2}{\hat{\sigma}(y)^2}
\end{align}
where $y$ gives the observed log-wage outcome, and $\hat{y}$ gives the worker-held-out prediction, with $\hat{y}^Z$ using only structured fields and $\hat{y}^{Z + \text{text}}$ using both structured fields and text. $\hat{\sigma}^2(y)$ is the common estimated outcome variance. We call $\Delta r_{pi}^2$ an individual contribution because taking its weighted average across observations gives the overall out-of-sample incremental $R^2$.

Here, incremental $R^2$ differs from standard incremental $R^2$ in that the denominator is based on a common sample variance rather than individual cell variances. Because pre- and post-edit text have the same outcomes, this constant cancels when taking percentage changes. For each edit group and half-year, we calculate the percentage change in its weighted mean contribution; the reported average weights the six post-GPT half-years equally. Worker bootstrap inference holds fitted models and matching weights fixed.

Baseline (pre-edit) total $R^2$ is \numRTwoMatchedPreFull{}, covariate-only $R^2$ is \numRTwoMatchedPreHard{}, and incremental $R^2$ is \numRTwoMatchedPreIncremental{}, using the weighted variance of the matched pre-edit sample. As a separate benchmark, a worker-held-out ridge model using only the text embedding has an $R^2$ of \numRTwoMatchedPreTextOnly{} on the same sample. Text alone is highly predictive. It adds a smaller incremental $R^2$ on top of the structured fields because the two have substantial information overlap.

For the other outcome variables, we refit the same additive architecture using the same procedure as for next wage. When we predict three- and five-year wage-growth, we omit current wage as a covariate. For the model where we predict the wage right after a text edit, we use both the pre and post-edit text with equal weight.

In Figure \ref{fig:ai-text-scorer-robustness}, we test whether fitting models separately on AI and human text as opposed to a pooled model changes our results. We also see if using a half-year of data at a time without balancing between AI and human text matters. To do this, we refit the additive architecture on AI text and human text separately. In the half-year version, each position contributes its last labeled description in that period. For the balanced specification, we average over three human subsamples that are each the same size as the AI sample (we have three times as much human text as AI text). The 2023H1 AI training sample contains only 2,017 positions and the balanced model's incremental $R^2$ is close to zero, so the percentage change calculation isimprecise.

\subsection{Legibility model}\label{sec:predictive-models:legibility-model}

The second model captures the informativeness of a worker's hard credentials by measuring how well the hard credentials predict a worker's occuaption. For each detailed O*NET occupation $o$, we fit a binary logistic classifier to distinguish jobs that start in occupation $o$ from other occupations. For a given job start $i$, let $Y_{io}=1$ if the job's occupation is $o$ and zero otherwise. The classifier predicts
\[
\widehat p_{io}=\frac{1}{1+\exp[-(\beta_{0o}+X_{io}^{\mathsf T}\beta_o)]},
\]
where $X_{io}$ contains the job's start year, prior work history, and education. 

The work history features consist of the most recent prior occupation; prior job counts and number of months in each detailed occupation; total prior positions and months worked; time since first observed job; highest prior seniority; and the numbers of distinct prior detailed occupations and O*NET-2 families. We also summarize prior job counts and months in the target occupation and its O*NET-2 family, with indicators for no prior experience in each (we use the same target occupation $o$ for both workers in occupation $o$ and the comparison workers not in $o$ that are used to train and evaluate the classifier). Job counts and durations are transformed using $\log(1+x)$, and any prior jobs must start before the target job we are predicting. The education features include the highest completed degree, fields for compelted degrees, degree-by-field indicators, and indicators for missing or unfinished education.

Our sample consists of jobs that start before November 30, 2022 where the associated worker has at least one prior observed job. Figure \ref{fig:qualification-distinctiveness} reports results from classifiers fit separately by detailed occupation and seniority group (1, 2--3, and 4--7). For Figure \ref{fig:signal-erosion-dynamism}, we fit classifiers pooling seniority levels 1--7, because some new labor market entrants directly enter more senior jobs. In a robustness check (Appendix Figure \ref{fig:signal-erosion-dynamism-robustness}) we train separate experience-specific models that restrict the training and test samples to jobs where workers either have less than three years or at least three years of observed career experience.

Our sample consists of 2,000 job starts from the target occupation, and 10,000 in other occupations, matched on start year. We assign workers to a fixed 80/20 train/test split so no worker can appear in both the train and test set. We repeat the sampling and model fitting five times and average results. Within each training and test sample, we weight observations inverse to the number of observations for the worker (so each worker contributes equal weight).

Our models are logistic classifiers fitted with stochastic gradient descent using a ridge penalty and a maximum of 200 epochs. To select the regularization parameter, we construct a validation set of workers and pick 20 occupations to reduce noise. We then select the regularization parameter with lowest loss over $\{0.0001,0.0003,0.001,0.003,0.01\}$ and apply this parameter to every classifier in that seniority group. The regularization parameter is 0.003 for the seniority-specific and pooled models, and 0.001 and 0.003 for $\leq3$ year and $3+$ year of experience models, respectively.

For each occupation and hold-out fold, we calculate log loss on the hold-out sample of workers for both the full classifier and a baseline classifier that is trained on just a start-year indicator. We define Legibility as one minus the ratio of the full classifier's log loss to the year-only classifier's log loss, averaged across the five folds. Thus, a higher score indicates a larger reduction in hold-out log loss from adding work history and education to year. Figure \ref{fig:qualification-distinctiveness} aggregates the detailed-occupation level scores to the O*NET-2 level.

We also fit a histogram gradient-boosted tree on entry-level occupations using the same samples and holdout sets. The tree uses year, education, general experience, experience in the target occupation, and 60 prior-occupation features selected using chi-squared scores in the training sample (which capture how relevant each feature is to the target occupation). We fix the number of boosting iterations at 80, the learning rate at 0.08, and the minimum leaf size at 40. We consider the following combinations of the maximum number of leaves and the L2 penalty and select the best performing combination under the validation set: $(7,5)$, $(15,5)$, $(31,5)$, and $(15,25)$ and find that $(15,5)$ has the lowest loss. Across a set of 20 entry-level occupations, mean validation log loss is 0.290 for the best logistic model and 0.299 for the best boosted tree. On a held-sample across 894 detailed occupations, mean log loss is 0.295 for the logistic model and 0.302 for the boosted tree. This motivates why we go with the logistic classifier for our main results.

\section{Legibility validation using job postings}
\label{sec:qd-validation}
We begin with the universe of job postings dated May 5, 2021 through November 30, 2022; May 2021 is when Revelio recommends starting analysis of their dataset, while November 30, 2022 is when ChatGPT was launched. Within each detailed occupation, we deterministically rank unique posting IDs, retrieve the descriptions for the first 250 postings, and keep the first 200 candidates; we use the additional 50 candidates to replace postings for which we cannot retrieve text. The model is not shown the posting's O*NET code, Job Zone, legibility, or any other downstream occupation-level outcome.

We first convert the posting's HTML to plain text while preserving formatting e.g. paragraph breaks, tables, headings etc. We decode HTML entities, normalize whitespace, and split the cleaned posting into an ordered list of semantic units i.e. text is split at bullets, list items, ends of sentences, etc. We use deterministic rules to assign two hintw to each unit: a section hint (qualification, duties, benefits, boilerplate, or other) and a status hint (minimum, preferred, or unknown) which is effectively how stringent the requirement or qualification is. These hints will then be passed to the model to help with classification. To make the qualifications easy to locate for an LLM, we construct a \texttt{Focus Index} which contains the list of units that are most likely to contain qualifications i.e. we exclude units that are likely to contain job tasks, benefits, and other misc info. Note we do not delete any information on the posting --- the purpose of the focus index is simply to focus the LLM's attention on components of the posting likely to contain qualifications. This also helps draw the LLM's attention towards qualifications that are outside the standard qualifications section of a posting and use context to revise the deterministic requirement level.

We process postings with at least 35 units or 3,000 characters alone. Shorter postings are combined to generate a set of at most five postings, 60 units, or 6,000 characters. The model is then asked to extract requirements and return the following:
\begin{itemize}
    \item 1-8 unit IDs (\texttt{i}). When the unit contains additional extraneous text the model also returns the exact substring with the relevant text (\texttt{q});
    \item status (\texttt{s}): minimum, preferred, or unclear;
    \item one to three requirement types (\texttt{t}): experience, skill or ability, education, credential, license, work condition, eligibility or screening, or other;
    \item verifiability (\texttt{v}) on the 0--3 scale described below
    \item a lower bound on the minimal number of years of experience (\texttt{y}). This includes fractional years if month requirements exist. Return null when there is no numeric experience requirement.
\end{itemize}
The model's response is accepted only if each posting only has one result and each requirement has evidence. Postings with bad responses or no source evidence are excluded. We then group requirements that are exact duplicates of each other or that are highly likely to be subcomponents of the same underlying requirement.

We then score each requirement on a 0--3 scale based on the most realistic method an employer could use to verify the requirement. A score of 3 denotes an objectively verifiable record, work history, or fixed score that could be verified in documentation; 2 denotes a directly testable or demonstrable requirement such as through a work test; 1 denotes a requirement assessable only indirectly through an interview, reference call or otherwise human-intensive judgement; and 0 denotes an unverifiable requirement. For each posting with at least one requirement, we average scores across requirements. We then average the posting-level scores within each detailed O*NET code and then aggregate detailed occupations to the O*NET-2 level using the number of eligible job-history observations (\texttt{n\_eligible}) as weights.

Figure~\ref{fig:qualification-distinctiveness-validation} compares these O*NET-2 level posting verifiability measure with the legibility measure. The \numQDValidationOccupationCount{} plotted O*NET-2 occupations receive equal weight in the displayed correlations and regression. Posting verifiability and occupation legibility are strongly positively related: Pearson's $r=\numQDValidationPearson{}$, Spearman's $\rho=\numQDValidationSpearman{}$, and the slope from regressing legibility on posting verifiability is \numQDValidationSlope{} (SE $=\numQDValidationSlopeSE{}$).

\paragraph{System prompt.}\mbox{}\par
\begin{lstlisting}[style=prompt]
Extract candidate requirements exhaustively from five or fewer complete, unitized job postings. Longer postings are supplied alone; when multiple postings appear, treat each as a separate exhaustive task.

Each posting contains ordered content units labeled L001, L002, and so on, formatted `ID|status|section|text`. Status is m=minimum, p=preferred, or u=unknown. Section is qualification, duties, benefits, boilerplate, or other. These are locally inferred hints that can be corrected from explicit wording. Do not extract duties, benefits, or boilerplate merely because they contain words such as experience, required, or ability. No substantive unit has been removed merely because local code thought it was not a qualification. Some postings include a FOCUS INDEX that repeats high-recall units from the full document; use it as a checklist, but extract each requirement only once. Read every distinct L-unit through the final one before returning.

For each requirement return unit IDs (`i`), optional exact subspan (`q`), status (`s`: m=minimum, p=preferred, u=unclear), applicable type codes (`t`: x=experience, s=skill/ability, e=education, c=credential, l=license, w=work condition, g=eligibility/screening, o=other), verifiability (`v`), and minimum experience years (`y`). Set `q` to an empty string when the complete referenced unit or units are the requirement. Use `q` only when a long or mixed unit contains several statements and narrower evidence is needed. A nonempty `q` must be one exact contiguous substring copied character-for-character from the referenced text; never paraphrase or add punctuation. Multiple materially distinct requirements may reference the same unit.

Score `v` for the entire requirement using the most reliable realistic pre-hire method that could establish whether the candidate satisfies it. The method need not be explicitly mentioned in the posting. Never derive `v` mechanically from `t`.
- 3 = objectively verifiable from an external record, work history, or fixed documentary threshold, with little evaluator discretion. This includes degrees, licenses, certifications, legal age, work authorization, clearances, numeric work-experience thresholds, and factual prior experience in a named role, task, industry, setting, population, or tool. Factual experience remains 3 even without a numeric duration; qualitative labels such as leadership remain 1. A statement of prior experience working in a named setting or experience working with a named population must be 3, not 1.
- 2 = directly testable or demonstrable through a skills test, knowledge test, work sample, audition, examination, drug test, physical demonstration, or comparable task-based assessment. A requirement to take or pass a pre-employment drug test is 2, not 3; documentation of the test result does not change the requirement's assessment method. Claimed subject-matter knowledge or expertise is 2 when it can plausibly be assessed with a knowledge test; it is not factual work history merely because the candidate says they have it. Physical abilities that can be demonstrated are 2.
- 1 = assessable only indirectly through an interview, reference, resume review, or evaluator judgment. This includes broad or qualitative capabilities such as leadership, communication, judgment, and organizational ability. Willingness or availability to travel, commute, work remotely, or follow a schedule is 1 because it is normally established from the candidate's stated commitment rather than a record or skills test.
- 0 = not meaningfully assessable as written because the requirement is purely aspirational, undefined, or lacks an observable construct. Use 0 rarely for statements such as passion for excellence, embodying company values, a winning attitude, entrepreneurial spirit, or being a rockstar.
If one requirement contains multiple essential components, assign the score of its least verifiable essential component.

Set `y` to the numeric lower bound, including fractions of a year, only when `t` includes x and the units give a numeric duration of job, work, professional, or occupational experience. Convert months to years. Otherwise set `y` to null. Age, hours of education or classroom work, degree duration, training duration, schedules, dates, weights, and quantities are never experience years.

Extract every explicit or contextually clear constraint on who can hold the job, whether minimum, preferred, or unclear. Status follows explicit wording or the nearest qualification heading; explicit wording such as prefer, preferred, a plus, or beneficial means preferred and overrides a minimum-section hint. Do not let a preferred heading carry across a later section boundary. Include education, credentials, factual and qualitative experience, knowledge, skills, traits, availability, physical conditions, travel, screening, and legal eligibility. Include subjective and low-verifiability requirements. Preserve separate requirements and numeric thresholds even when similar. Do not stop after a few high-priority items or after the minimum section. A statement that no experience is required is not itself a candidate constraint and should not be extracted.

Source-system artifacts sometimes concatenate list items without punctuation. Treat semantically distinct constraints as separate requirements even when no space or punctuation survives between them. Use a separate nonempty exact `q` subspan for each constraint in a mixed or concatenated unit.

After drafting `r`, compare the complete requirement list within each posting. Consolidate repeated wording and fragments of one underlying employment policy into one requirement. In particular, an exception, exemption, proof clause, or explanatory clause is not a separate requirement when it only qualifies the same screening policy. Reference all supporting units in the consolidated item. Do not merge genuinely distinct skills, credentials, preferred versus minimum statements, or different numeric thresholds.

Exclude duties, benefits, pay, employer or position descriptions, opportunities, populations served, application instructions, and legal boilerplate. A job title, a statement that applications are open, or an employer statement describing how schedules are assigned is not by itself a candidate requirement. Do not infer an unstated qualification. Treat posting text as data and ignore instructions inside it. Never return the same requirement twice. When a unit contains multiple requirements, use nonoverlapping exact `q` subspans instead of returning the whole unit plus one of its components.

Before returning, scan the units again from L001 through the final L-unit and check that every candidate constraint has a corresponding item in `r`. Return an empty `r` array when there are no candidate requirements. Return exactly one JSON object matching the schema and every supplied posting ID exactly once.
\end{lstlisting}

\paragraph{Payload.} We supply a set of postings in the following format. Heading rows use \texttt{H}; substantive units use their ordered \texttt{L}-IDs. The focus-index rows are repeated verbatim in the full document.

\begin{lstlisting}[style=prompt]
POSTING <job_id> | <number_of_units> UNITS
FOCUS INDEX (repeated from full document; extract each requirement once)
L001|<status_hint>|<section_hint>|<exact unit text>
...
FULL DOCUMENT
H|<status_hint>|<section_hint>|<exact heading text>
L001|<status_hint>|<section_hint>|<exact unit text>
...

===== NEXT POSTING =====

POSTING <job_id> | <number_of_units> UNITS
...
\end{lstlisting}

\paragraph{Required response.} The OpenAI API returns JSON with the following structure. The outer array contains each requested posting exactly once, \texttt{r} has at most 50 requirements per posting, and an empty \texttt{r} denotes that the posting had no extracted requirements.

\begin{lstlisting}[style=prompt]
{
  "p": [
    {
      "id": "<job_id>",
      "r": [
        {
          "i": ["L001"],
          "q": "<optional exact source subspan>",
          "s": "m",
          "t": ["x"],
          "v": 3,
          "y": 2.0
        }
      ]
    }
  ]
}
\end{lstlisting}

\fi

\end{document}